\documentclass[11pt,letterpaper,onecolumn]{article}
\usepackage[
  tocappendix=false,
  tocsubsubsections=false,
  tocreferences=true
]{fullversion}

\usepackage{xspace}

\newcommand{\defproblem}[3]{
    \;\par\vspace{0.5em}
    \noindent\fbox{
        \begin{minipage}{0.96\columnwidth}
            \underline{#1}
            \begin{description}
                \item[Input:] {#2}
                \item[Question:] {#3}
            \end{description}
        \end{minipage}
    }\vspace{0.5em}
    \par\;
}

\newcommand{\OpName}[1]{\mathop{\operatorname{\textup{#1}}}\nolimits}
\newcommand{\OpNameSC}[1]{\mathop{\operatorname{\textup{\textsc{#1}}}}\nolimits}

\renewcommand{\Vec}[1]{\bm{#1}}
\newcommand{\norm}[1]{\left\Vert{#1}\right\Vert}

\newcommand{\Supp}{\OpName{supp}}
\newcommand{\CycleSpace}{\OpNameSC{cyc}}

\newcommand{\Span}{\OpName{span}}
\newcommand{\Drop}{\OpNameSC{drop}}
\newcommand{\Cone}{\OpName{cone}}
\newcommand{\SeqCone}{\operatorname{SeqCone}\nolimits}

\newcommand{\Rank}{\operatorname{rank}\nolimits}

\newcommand{\PolyF}[1]{\operatorname{poly}\left(#1\right)}

\newcommand{\dimcyc}{\dim_{\textup{cyc}}}

\newcommand{\Reach}{\OpName{Reach}}

\newcommand{\Size}{\OpNameSC{size}}

\newcommand{\PSPACE}{\ensuremath{\mathsf{PSPACE}}\xspace}

\newcommand{\NP}{\ensuremath{\mathsf{NP}}\xspace}
\newcommand{\NL}{\ensuremath{\mathsf{NL}}\xspace}
\newcommand{\EXPSPACE}{\ensuremath{\mathsf{EXPSPACE}}\xspace}

\newcommand{\TOWER}{\ensuremath{\mathsf{TOWER}}\xspace}

\newcommand{\ACKERMANN}{\ensuremath{\mathsf{ACKERMANN}}\xspace}

\newcommand{\RotToEq}{\mathbin{\underline{\curvearrowright}}}
\newcommand{\NotRotToEq}{\mathbin{\not\kern -0.3em \RotToEq}}
\newcommand{\Inner}[1]{\langle {#1} \rangle}

\newcommand{\NN}{\ensuremath{\mathbb{N}}}
\newcommand{\ZZ}{\ensuremath{\mathbb{Z}}}

\newcommand{\QQ}{\ensuremath{\mathbb{Q}}}
\newcommand{\Eff}{\ensuremath{\OpNameSC{eff}}}

\newcommand{\MinLen}{\ell}

\newcommand{\bigO}{\mathcal{O}}
\newcommand{\restr}[2]{#1\!\upharpoonright_{#2}}

\newcommand{\rev}{\OpNameSC{rev}}

\newcommand{\reduceto}{\leadsto}

\usepackage[utf8]{inputenc}
\usepackage{CJKutf8}
\usepackage{xcolor}
\usepackage[most]{tcolorbox}

\definecolor{col1}{HTML}{0056b3} %
\definecolor{col2}{HTML}{1b5e20} %
\definecolor{col3}{HTML}{b71c1c} %
\definecolor{col4}{HTML}{4a148c} %
\definecolor{col5}{HTML}{e65100} %
\definecolor{col6}{HTML}{006064} %
\definecolor{col7}{HTML}{880e4f} %
\definecolor{col8}{HTML}{756000} %

\newcommand{\reach}{\xrightarrow{*}}

\newcommand{\Cclass}{\mathfrak C}

\newcommand{\Hybrid}[3]{{#1}^{\le #2,#3}}
\newcommand{\Arith}[2]{{#1}^{\le #2}}

\usepackage{tikz}
\usetikzlibrary{arrows.meta,shapes.geometric}

\title{Reachability in 3-VASS Is PSPACE-Complete}

\author{Weijun Chen}
\affiliation{BASICS, Shanghai Jiao Tong University, China}
\email{cwj2018@sjtu.edu.cn}
\orcid{https://orcid.org/0009-0007-2611-0338}

\author{Bo Fu}
\affiliation{BASICS, Shanghai Jiao Tong University, China}
\email{fubo0970@sjtu.edu.cn}
\orcid{https://orcid.org/0009-0002-6513-8935}

\author{Yuxi Fu\footnote{Corresponding author}}
\affiliation{BASICS, Shanghai Jiao Tong University, China}
\email{fu-yx@cs.sjtu.edu.cn}
\orcid{0000-0001-6429-7550}

\author{Huan Long}
\affiliation{BASICS, Shanghai Jiao Tong University, China}
\email{longhuan@sjtu.edu.cn}
\orcid{https://orcid.org/0000-0002-1328-6197}

\author{Chengfeng Xue}
\affiliation{BASICS, Shanghai Jiao Tong University, China}
\email{xcf123@sjtu.edu.cn}

\author{Qizhe Yang}
\affiliation{Shanghai Normal University, China}
\email{qzyang@shnu.edu.cn}
\orcid{https://orcid.org/0009-0000-9010-5364}

\makeatletter
\newcommand{\sharedaffiliation}[1]{%
  \csgappto{fv@name@\thefv@authorcount}{%
    \begingroup
      \def\fv@affiliation@shared{#1}%
      \fv@affiliationmark{shared}\textsuperscript{\normalfont,}%
    \endgroup}}
\makeatother

\author{Yangluo Zheng}
\sharedaffiliation{BASICS, Shanghai Jiao Tong University, China}
\affiliation{University of Warsaw, Poland}
\email{y.zheng4@uw.edu.pl}
\orcid{https://orcid.org/0009-0000-1028-5458}

\funding{
    Authors affiliated with BASICS, Shanghai Jiao Tong University are supported by the NSFC grant no.\ 62572319.
    Qizhe Yang is supported by the NSFC grant no.\ 62502313.
    Yangluo Zheng is additionally supported by the European Research Council (ERC) grant POLARIS, agreement no. 101231447.
}

\begin{document}
\makefrontmatter{The reachability problem for vector addition systems with states (VASS) asks whether a finite-state machine with nonnegative counters can reach from source configuration to target configuration.
For the case with three counters ($3$-VASS), it is known to be \PSPACE-hard and to belong to \EXPSPACE under binary encoding.
We settle it as \PSPACE-complete, which is the first completeness result for fixed-dimensional VASS with non-semilinear reachable sets.

To prove the \PSPACE membership, we establish an exponential upper bound on the shortest reachability witness in $3$-VASS.
Instead of proving this bound directly, we extend the existing research framework for VASS reachability by generalizing the endpoints from vectors to linear sets.
We prove that every pair in this extended framework on $3$-VASS admits the linear endpoint property (LEP): if the pair is reachable, then there is an exponential-length witness for some pair of vectors in the endpoint sets, whose norm is linearly bounded by the base norm of the linear sets.
We then define a hierarchy of subclasses of extended $3$-VASS instances, namely pumping classes, and use special reductions to transfer LEP along this hierarchy, called LEP-reflecting reductions, from the most well-structured pumping class to the general class.}
\usetikzlibrary{automata,positioning}
\section{Introduction}
\label{sec:introduction}
A vector addition system with states (VASS) is a finite-state machine equipped with nonnegative integer counters. 
Each transition adds a fixed integer vector and is enabled only when all counters remain nonnegative.  A configuration is a pair $p(\Vec x)$ with a state $p$ and the counter vector $\Vec x\in \mathbb{N}^d$.
The reachability problem asks whether a prescribed target configuration can be reached from a given source configuration. 
VASS, equivalent to Petri nets, provide a standard model of concurrent systems and resource allocation. The following directed graph defines a 3-VASS~\cite{DBLP:journals/tcs/HopcroftP79}.
It contains $2$ states labeled by $p,q$ and $4$ transition rules labeled by $\Vec{t}_0:=(0,1,-1)$, $\Vec{t}_1:=(0,0,0)$, $\Vec{t}_2:=(0,-1,2)$ and $\Vec{t}_3:=(1,0,0)$ respectively. A {\em run} is a finite sequence of configurations defined by a sequence of transition instances.
A particular run is
$p(0,0,1) \stackrel{\Vec{t}_0}{\longrightarrow} p(0,1,0) \stackrel{\Vec{t}_1}{\longrightarrow} q(0,1,0) \stackrel{\Vec{t}_2}{\longrightarrow} q(0,0,2) \stackrel{\Vec{t}_3}{\longrightarrow} p(1,0,2)$.
One writes $p(0,0,1) \rightarrow p(0,1,0) \rightarrow q(0,1,0) \rightarrow q(0,0,2) \rightarrow p(1,0,2)$, or simply $p(0,0,1) \xrightarrow{*} p(1,0,2)$ if one is not concerned with the labels.
More generally, one gets
$p(0, 0, 1) \xrightarrow{*} p(n, 0, 2^n)$ for every $n \in\NN$.
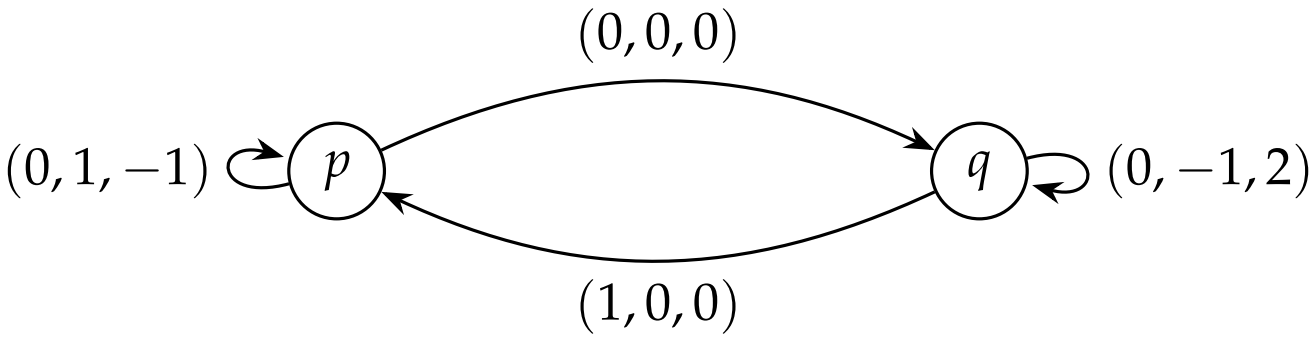
\begin{center}
\begin{tikzpicture}[scale=0.9,
  transform shape,
  node distance=4cm,
  auto,
  semithick,
  >=Stealth,
  every state/.style={inner sep=1pt, minimum size=20pt},
  every edge/.style={draw, ->}
]
  \node[state] (p) {$p$};
  \node[state] (q) [right=of p] {$q$};
  \path
  (p) edge[bend left=25]
      node[above, align=center]
      {$\left(0,0,0\right)$}
      (q)

  (q) edge[bend left=25]
      node[below, align=center]
      {$\left(1,0,0\right)$}
      (p)

  (p) edge[loop left]
      node[left, align=center]
      {$\left(0,1,-1\right)$}
      (p)

  (q) edge[loop right]
      node[right, align=center]
      {$\left(0,-1,2\right)$}
      (q);
\end{tikzpicture}
\end{center}
\vspace*{-2mm}

VASS reachability is a central challenge in the verification of infinite-state systems.
We say that a triple $(V,p(\Vec{a}),q(\Vec{b}))$ is a {\em reachable instance} if $p(\Vec{a})\xrightarrow{*}q(\Vec{b})$ in $V$.
We will call the pair $p(\Vec{a}),q(\Vec{b})$, and the pair $\Vec{a},\Vec{b}$ as well, the {\em endpoints} of the instance. 
Lipton proved $\EXPSPACE{}$-hardness in 1976~\cite{Lipton76}. The decidability proofs of Mayr, Kosaraju, and Lambert led to the KLM algorithm~\cite{DBLP:journals/siamcomp/Mayr84,DBLP:conf/stoc/Kosaraju82,DBLP:journals/tcs/Lambert92}.
Leroux and Schmitz later proved an Ackermannian upper bound~\cite{LS2019}. The lower bound was raised from $\TOWER$-hardness~\cite{CzerwinskiTowerLB19} to $\ACKERMANN$-hardness~\cite{DBLP:conf/focs/CzerwinskiO21,DBLP:conf/focs/Leroux21}.
This establishes $\ACKERMANN$-completeness. 
The current research on VASS reachability aims to characterize the precise relationship between the dimension of VASS and the algorithmic complexity of the reachability problem.

To streamline the account of what has been achieved in the study of fixed-dimensional VASS reachability, let's say that the infinite inclusion sequence of complexity classes
\[\mathfrak{R}_0\subseteq\mathfrak{R}_1\subseteq\mathfrak{R}_2\subseteq\mathfrak{R}_3\subseteq\cdots\subseteq\mathfrak{R}_d\subseteq\cdots\subseteq\ACKERMANN\] 
is {\em the reachability hierarchy} of VASS if for each $d\in\mathbb{N}$, the $d$-VASS reachability problem is a complete problem in $\mathfrak{R}_d$ under binary encoding.
Currently we know that $\mathfrak{R}_1=\NP$~\cite{DBLP:conf/concur/HaaseKOW09} and $\mathfrak{R}_2=\PSPACE$~\cite{JACM2021}.
The $\NP$-hardness is proved by reducing from the subset sum problem, while the $\PSPACE$-hardness is established by composing several reductions. Runs in 2-VASS can be characterized by linear path schemes whose size is exponential. A linear path scheme defines a system of equations whose solutions encode runs. 
Results from integer programming yield a $\PSPACE$ upper bound for the $2$-VASS reachability problem.
The linear path schemes for 1-VASS exhibit a particularly simple form. A guess-and-verify algorithm is sufficient for checking its reachability.
For fixed dimension $d \ge 3$, our understanding of $\mathfrak{R}_d$ is far from conclusive.
Refinements of the KLM algorithm~\cite{FYZ2024} show that $\mathfrak{R}_d\subseteq\mathsf{F}_d$, which improves the bound $\mathfrak{R}_d\subseteq\mathsf{F}_{d+4}$ derived in~\cite{LS2019}.
Some lower bounds for dimensions $4$ through $8$ are given in~\cite{CzerwinskiO22fixed-lower-bound}.

The search for $\mathfrak{R}_3$ has been instructive. Hopcroft and Pansiot~\cite{DBLP:journals/tcs/HopcroftP79} showed that the reachability relation for $d$-VASS is not semilinear when $d\ge 3$. Consequently, existing effective techniques, such as the linear path scheme, cannot be applied directly. For a long time, the only known upper bound was $\mathsf{F}_7$~\cite{LS2019}. An innovative combination of low-dimensional methods and the generalized KLM algorithm yielded a proof that $\mathfrak{R}_3\subseteq\mathsf{F}_3=\TOWER$. This is the best upper bound we can obtain if we insist on an exact characterization of the reachability relation, since the reachability set itself can be $\TOWER$-large. Subsequently by considering the length of the shortest run, the authors of~\cite{CJLO2025} proposed a novel technique called \emph{polynomially approximable sets} to effectively represent the reachable set and established the first elementary upper bound by showing that $\mathfrak{R}_3\subseteq 2$-\EXPSPACE{}.
A subsequent work further improved the bound to $\mathfrak{R}_3\subseteq\EXPSPACE{}$~\cite{EXPSPACE2026} based on a hierarchical pumpability analysis. However, such a proof relies on iterating the length bound for short runs in a $k$-component sequential VASS. In the worst case, this iteration may be applied $k$ times, potentially yielding a run of doubly exponential length even when the iterating function is only $x^2$.
On the lower-bound side, \PSPACE{}-hardness follows from $\mathfrak{R}_2\subseteq\mathfrak{R}_3$.
These results left a gap between \PSPACE{}-hardness and \EXPSPACE{} membership for the $3$-VASS reachability problem.
Closing this gap will say a lot about the structure of the reachability hierarchy.
 
If counters contain tokens rather than numbers, like in Petri nets, unary encoding makes sense.
Both the 1-VASS reachability problem and the 2-VASS reachability problem are \NL{}-complete~\cite{10.1016/S0022-0000(75)80005-5,englert2016reachabilitytwodimensionalunaryvector} under unary encoding.

\paragraph{Main Contribution}
Based upon what we know so far about the complexity of fixed-dimensional VASS reachability problems, it is tempting to formulate the reachability hierarchy conjecture: for each $i\in\mathbb{N}$, the inclusion $\mathfrak{R}_i\subseteq\mathfrak{R}_{i+1}$ is strict.
In this paper, we show that this conjecture is false.
Our main result is the following.

\begin{theorem}\label{thm:main}
Reachability in 3-VASS is \PSPACE-complete.
\end{theorem}
In our opinion, \cref{thm:main} is very significant.
The equality $\mathfrak{R}_2=\mathfrak{R}_3$ forces us to raise the question: is there any $i>3$, or are there infinitely many $i>3$ such that $\mathfrak{R}_i=\mathfrak{R}_{i+1}$?
The reachability hierarchy of VASS appears more fascinating than we thought. 

\cref{thm:main} is proved by showing that there is an exponential function $F$ such that for each reachable instance $(V,s,t)$, there is a run $s\xrightarrow{*}t$ in $V$ whose length is bounded by $F(\textsc{size}(V,s,t))$. 
This improves the double exponential bound of~\cite[Proposition~1.2]{EXPSPACE2026}, which in turn improves on the triple exponential bound of~\cite[Lemma~2]{CJLO2025}.
The technical advance that contributes to the substantial reduction in the length bound is the discovery of the {\em linear endpoint property (LEP)} for VASS.
The property provides a reachable pair of endpoints with small norms, together with a run between them whose length is exponential in the size of the input instance.
To state the main theorem about LEP, we need to fix some notation.

Inspired by previous results, we generalize the source and target of a VASS instance from individual configurations to linear sets.
A linear set $X=\Vec{a}+P^*$ consists of a nonnegative integer base $\Vec{a}$ plus arbitrary nonnegative integer combinations of the vectors in $P\subseteq\NN^3$.
For a source $p(X)$ and target $q(Y)$, where $Y=\Vec{b}+R^*$, two vectors $\Vec{x}\in X$ and $\Vec{y}\in Y$ are \emph{compatible} if there is a run from $p(\Vec{x})$ to $q(\Vec{y})$.
We say that $p(X)$ reaches $q(Y)$ if there are compatible $\Vec{x}\in X$ and $\Vec{y}\in Y$.
The \emph{reachability distance} $\MinLen_V(p(\Vec{x}),q(\Vec{y}))$ is the minimum length of a run from $p(\Vec{x})$ to $q(\Vec{y})$.
We write $\norm{\cdot}$ for the maximum norm and $\Size(V)$ for the size of $V$ in unary.
A \emph{$k$-component sequential VASS} has the form
\[
  V = (V_1)\,u_1\,(V_2) \cdots u_{k-1}\,(V_k),
\]
where the \emph{components} $V_i $ are pairwise disjoint strongly connected VASS, and each \emph{bridge} $u_i = (q_i, \Vec{a}_i, p_{i+1})$ links a state $q_i$ in $V_i$ to a state $p_{i+1}$ in $V_{i+1}$.

We can now state the second main theorem of the paper. 

\begin{theorem}[Linear Endpoint Property]
\label{thm:lep}
There is a fixed polynomial $f$ such that, for every sequential $3$-VASS $V$ with $k$ components and nonnegative linear endpoint sets $X=\Vec{a}+P^*$ and $Y=\Vec{b}+R^*$, if $p(X)$ reaches $q(Y)$, then there are compatible $\Vec{x}\in X$ and $\Vec{y}\in Y$ rendering true the following. 
\begin{align*}
 \norm{\Vec{x}}+\norm{\Vec{y}}+1
 &\le \bigl{(}\Size(V)+\max\{1,\norm{P},\norm{R}\}\bigr{)}^{f(k)}
       \bigl{(}\norm{\Vec{a}}+\norm{\Vec{b}}+1\bigr{)},\\
 \MinLen_V(p(\Vec{x}),q(\Vec{y}))
 &\le \bigl{(}\Size(V)+\max\{1,\norm{P},\norm{R}\}
        +\norm{\Vec{x}}+\norm{\Vec{y}}+1\bigr{)}^{f(k)}.
\end{align*}
\end{theorem}

It should be emphasized that the upper bound on the endpoint norm $\norm{\Vec{x}}+\norm{\Vec{y}}$ is linear in $\|\Vec{a}\| + \|\Vec{b}\|$.
Its coefficient depends only on $\textsc{size}(V)$, the period norms $\|P\|$ and $\|R\|$, and the number $k$ of components, and is independent of the base vectors $\Vec{a}$ and $\Vec{b}$.
The separation of the endpoint norms from the polynomial of the VASS and the period norms is the key to our proof of the \PSPACE{} upper bound. 

To derive~\cref{thm:main} from~\cref{thm:lep}, let $(V,p(\Vec s),q(\Vec t))$ be a reachable $3$-VASS instance of input size $n$.
Every run $p(\Vec{s})\xrightarrow{*}q(\Vec{t})$ traverses a sequence of SCCs connected by transitions, and this sequence induces a sequential sub-VASS whose structural size is not larger than that of $V$.
We apply~\cref{thm:lep} to this sub-VASS with the singleton endpoint sets $X = \{\Vec{s}\}$ and $Y = \{\Vec{t}\}$, that is, with $P = R = \emptyset$.
It follows that if $p(\Vec{s})\xrightarrow{*}q(\Vec{t})$, then there is a run from $p(\Vec{s})$ to $q(\Vec{t})$ of length at most
\[
  \bigl(\textsc{size}(V) + \|\Vec{s}\| + \|\Vec{t}\| + 1\bigr)^{f(k)}.
\]
Here $k$ is no more than the number of states of $V$.
Under binary encoding, the base of this bound is at most $2^{\mathcal{O}(n)}$ and the exponent $f(k)$ is a polynomial in $n$.
The length of the run is therefore at most $2^{\PolyF{n}}$, which is singly exponential in $n$.
The \PSPACE{} membership now follows.

\paragraph{Organization.}
\Cref{sec:preliminaries} introduces the model and the necessary terminology and notation.
\Cref{sec:overview} defines pumping classes and shows that LEP is preserved under reductions between them; it also gives an overview of the main technical ingredients of the overall proof.
\cref{sec:slps} and~\cref{sec:hybrid_repr} provide the tools used in \cref{sec:c33_lep} and~\cref{sec:reductions}.
\section{Preliminaries}
\label{sec:preliminaries}

We first introduce basic notation used in this paper.

\paragraph{Numbers and Vectors.}
Let $\NN$, $\ZZ$, and $\QQ$ denote the nonnegative integers, integers, and rational numbers, respectively.
We use subscripts to restrict number sets; for example, $\QQ_{\ge 0}$ denotes the nonnegative rational numbers.
For integers $m$ and $n$, write $[m,n]=\{i \in \ZZ: m \le i \le n\}$, and abbreviate $[1,n]$ as $[n]$.
Let $\infty$ denote positive infinity, which is greater than every rational number, and set $\NN_\infty := \NN\cup\{\infty\}$.
For a finite set $X\subseteq\QQ$, we write $\min X$ and $\max X$ for its minimum and maximum, respectively, with the conventions $\min\varnothing=\infty$ and $\max\varnothing=0$.

We denote vectors by boldface symbols such as $\Vec{x}$, $\Vec{y}$, and $\Vec{a}$.
For $\Vec{x}\in\QQ^d$ and $i\in[d]$, let $\Vec{x}(i)$ denote the $i$-th coordinate of $\Vec{x}$.
The \emph{norm} of $\Vec{x}$ is defined as $\norm{\Vec{x}}=\max_{i\in[d]}|\Vec{x}(i)|$.
The norm of a finite set $X\subseteq\QQ^d$ is $\norm{X}=\max_{\Vec{x}\in X}\norm{\Vec{x}}$.
The \emph{support} of $\Vec{x}$ is $\Supp(\Vec{x})=\{i\in[d]:\Vec{x}(i)\ne 0\}$.
For $\Vec{x},\Vec{y}\in\QQ^d$, we write $\Vec{x}\le\Vec{y}$ if $\Vec{x}(i)\le\Vec{y}(i)$ for every $i\in[d]$.
We use $\Vec{0}$ and $\Vec{1}$ to denote the all-zero and all-one vectors, respectively, with dimensions determined by the context.
A vector $\Vec{x}\in\QQ^d$ is said to be \emph{nonnegative} if $\Vec{x}\ge\Vec{0}$.
The inner product of two vectors is denoted as $\Inner{\Vec{x}, \Vec{y}} := \sum_{i = 1}^d \Vec{x}(i) \Vec{y}(i)$.
The \emph{kernel} of a given vector $\Vec{n} \in \QQ^d$ is defined as $\ker \Vec{n}:=\{\Vec{x} \in \QQ^d: \Inner{\Vec{n}, \Vec{x}} = 0\}$.

For a set $X\subseteq\QQ^d$, its \emph{span} and \emph{cone} are the sets of all finite rational and nonnegative rational linear combinations of vectors in $X$, respectively.
Formally,
\[
    \Span(X):=\left\{\sum_{i=1}^m\lambda_i\Vec{x}_i:\lambda_i\in\QQ, \Vec{x}_i \in X,m\in\NN\right\},
    \Cone(X):=\left\{\sum_{i=1}^m\lambda_i\Vec{x}_i:\lambda_i\in\QQ_{\ge0}, \Vec{x}_i \in X,m\in\NN\right\}.
\]
The \emph{rank} of a set $X\subseteq\QQ^d$ is defined as $\Rank(X):=\dim\Span(X)$.
For a matrix $A\in\QQ^{m\times n}$, its rank $\Rank(A)$ is the rank of the set of its column vectors.
For each $i \in [m]$, let $A(i)$ denote the $i$-th row of $A$.
The norm of $A$ is defined as $\norm{A}:=\max_{i\in[m]}\norm{A(i)}$.

\paragraph{Linear Sets and Hybrid Sets.}
For a finite set $P=\{\Vec{p}_1,\ldots,\Vec{p}_m\}\subseteq\NN^d\setminus\{\Vec{0}\}$, we define
\[
P^*=\left\{\sum_{i=1}^m\Vec{\lambda}(i)\Vec{p}_i:\Vec{\lambda}\in\NN^m\right\}.
\]
In particular, $\varnothing^*=\{\Vec{0}\}$.
A \emph{linear set} is a set of the form $\Vec{a}+P^*$, where $\Vec{a}\in\NN^d$ is its \emph{base} and the vectors in $P$ are its \emph{periods}.
A \emph{semilinear set} is a finite union of linear sets.
We also identify $P$ with the matrix whose columns are $\Vec{p}_1,\ldots,\Vec{p}_m$, so that $P\Vec{\lambda}=\sum_{i=1}^m\Vec{\lambda}(i)\Vec{p}_i\in P^*$ for every $\Vec{\lambda}\in\NN^m$.

\emph{Hybrid sets}, introduced by \cite{CJLO2025} in order to succinctly capture reachable sets in 2-VASS, restrict the combination coefficients in semilinear sets by a linear constraint.
Let $\Vec{a}\in\NN^d$, let $\Vec{w}\in\NN^m$, and let $K\in\NN$.
We use the following notation for weighted nonnegative combinations of periods
\[
    \Hybrid{P}{\Vec{w}}{K}
    :=\{P\Vec{\lambda}:\Vec{\lambda}\in\NN^m,\ \Inner{\Vec{w},\Vec{\lambda}}\le K\}.
\]
A \emph{hybrid set} is a set of the form $H=\Vec{a}+\Hybrid{P}{\Vec{w}}{K}$, where $\Vec{a}\in\NN^d$.
The vector $\Vec{a}$ is its \emph{base}, the columns of $P$ are its \emph{periods}, and $\Vec{w}(i)$ is the \emph{weight} of the $i$-th period.
The \emph{total weight} of $\Vec{\lambda}$ is $\Inner{\Vec{w},\Vec{\lambda}}$, which is bounded above by $K$.
Periods of zero weight are called \emph{free}, and those of positive weight are called \emph{restricted}.
The \emph{period norm} and \emph{weight norm} of this representation are $\norm{P}$ and $\norm{\Vec{w}}$, respectively.
Every linear set is a hybrid set with only free periods.
Conversely, every hybrid set $H=\Vec{a}+\Hybrid{P}{\Vec{w}}{K}$ is essentially semilinear.
Indeed, let $P_0$ and $P_1$ consist of the free and restricted periods, respectively, and let $\Vec{w}_1$ be the vector of weights of the restricted periods.
Then $H = \bigcup_{\Vec{b}\in B} (\Vec{b}+P_0^*)$, where $B := \Vec{a}+\Hybrid{P_1}{\Vec{w}_1}{K}$ is finite.
We remark that unwrapping a hybrid set into a semilinear set could introduce a blow-up in base norm that depends on $K$.

\paragraph{VASS, Runs, and Reachability.}
A $d$-dimensional \emph{vector addition system with states}, or \emph{$d$-VASS}, is a finite directed multigraph $V=(Q,T)$, where $Q$ is its set of \emph{states} and $T\subseteq Q\times\ZZ^d\times Q$ is its set of \emph{transitions}.
Each transition $e=(p,\Vec{v},q)\in T$ has source state $p$, target state $q$, and \emph{effect} $\Eff(e):=\Vec{v}$.
The \emph{transition norm} is $\norm{T}:=\max_{e\in T}\norm{\Eff(e)}$.
A \emph{configuration} is a pair $p(\Vec{x})$ with $p\in Q$ called its state and $\Vec{x}\in\NN^d$ called its \emph{counter vector}.
The norm of the configuration is $\norm{p(\Vec{x})}:=\norm{\Vec{x}}$.
A transition $e=(p,\Vec{v},q)$ is \emph{enabled} at $p(\Vec{x})$ if $\Vec{x}+\Vec{v}\ge\Vec{0}$.
In this case, it leads to the configuration $q(\Vec{x}+\Vec{v})$, written $p(\Vec{x})\xrightarrow{e}q(\Vec{x}+\Vec{v})$ in $V$.
The unary \emph{size} of $V$ is
\[
    \Size(V):=\max\bigl(2,|Q|+|T|+d\cdot|T|\cdot \norm{T}\bigr).
\]

A \emph{path} is a sequence $\pi=e_1\cdots e_m$ of transitions such that the target state of $e_i$ is the source state of $e_{i+1}$ for every $i<m$. Its source state is that of $e_1$, while its target state is that of $e_m$.
Its \emph{length} is $|\pi|=m$.
We allow an empty path $\varepsilon$ of length zero whose source and target states are identical and can be any state.
The \emph{effect} of a path is the sum of its transition effects $\Eff(\pi)=\sum_{i=1}^m\Eff(e_i)$.
A path is a \emph{cycle} if its source and target states coincide.
A \emph{simple cycle} is a nonempty cycle that visits no state more than once, except for its source and target state.
A cycle of length one is called a \emph{self-loop}.
For paths $\alpha$ and $\beta$, their concatenation $\alpha\beta$ is defined when the target state of $\alpha$ is the source state of $\beta$.
For a cycle $\beta$ and $r\in\NN$, we write $\beta^r$ for its $r$-fold concatenation.

A path $\pi=e_1\cdots e_m$ induces a \emph{run} from a configuration $p_0(\Vec{x}_0)$  in $V$ if there exists a sequence of configurations $p_i(\Vec{x}_i)$ such that
\[
    p_0(\Vec{x}_0)\xrightarrow{e_1}p_1(\Vec{x}_1)
    \xrightarrow{e_2}\cdots
    \xrightarrow{e_m}p_m(\Vec{x}_m).
\]
In particular, all counter values along a run are nonnegative.
We write $p(\Vec{x})\xrightarrow{\pi}q(\Vec{y})$ in $V$ if $\pi$ induces a run from $p(\Vec{x})$ to $q(\Vec{y})$, and $p(\Vec{x})\reach q(\Vec{y})$ in $V$ if such a run exists.

A \emph{VASS instance}, or simply an instance, is a triple $(V,s,t)$, where $s$ and $t$ are two configurations of $V$.
A VASS instance $(V,s,t)$ is \emph{reachable} if $s\reach t$ in $V$.
The reachability problem in $d$-VASS can be formulated as follows:
\defproblem{Reachability in $d$-VASS}{
A $d$-VASS instance $(V,s,t)$.
}{
Does $s \reach t$ hold in $V$?
}

A \emph{$\ZZ$-configuration} is a pair $p(\Vec{x})$ with $p\in Q$ and $\Vec{x}\in\ZZ^d$.
A \emph{$\ZZ$-run} is defined analogously to a run, except that each counter may be negative.
Thus, every path $\pi$ from $p$ to $q$ induces a $\ZZ$-run from $p(\Vec{x})$ to $q(\Vec{x}+\Eff(\pi))$ in $V$ for any $\Vec{x}\in\ZZ^d$.
For $\ZZ$-runs and $\ZZ$-reachability, we write $\xrightarrow{\pi}_\ZZ$ and $\xrightarrow{*}_\ZZ$, respectively.
The \emph{drop} of a path $\pi=e_1\cdots e_m$ records the largest decrease of each counter along its prefixes.
Formally, $\Drop(\pi)\in\NN^d$ is defined by
\[
    \Drop(\pi)(j):=\max_{0\le i\le m}
    \left(-\sum_{h=1}^i\Eff(e_h)(j)\right)
    \quad\text{for every }j\in[d].
\]
Thus, for any path $\pi$ starting at state $p$, the induced $\ZZ$-run from $p(\Vec{x})$ is a run if and only if $\Vec{x}\ge\Drop(\pi)$. A valid run is also called an $\NN$-run.
The \emph{reachability distance} $\MinLen_V(p(\Vec{x}),q(\Vec{y})) \in \NN_\infty$ is the minimum length of a run from $p(\Vec{x})$ to $q(\Vec{y})$, with value $\infty$ if no such run exists.

\paragraph{Reverse VASS.}
The \emph{reverse VASS} $V^{\rev}$ replaces each transition $(p,\Vec{v},q)$ by $(q,-\Vec{v},p)$.
Reversing the order of a path and reversing its transitions exchanges the endpoints of its run.
Consequently, $p(\Vec{x})\reach q(\Vec{y})$ in $V$ if and only if $q(\Vec{y})\reach p(\Vec{x})$ in $V^{\rev}$.

\paragraph{Sequential VASS.}
A VASS $V=(Q,T)$ is \emph{strongly connected} if its underlying directed multigraph is strongly connected.
For $k \ge 1$, a \emph{$k$-component VASS} consists of $k$ pairwise disjoint strongly connected VASS $V_i=(Q_i,T_i)$, called its \emph{SCCs}, connected in order by \emph{bridges} $u_i=(q_i,\Vec{a}_i,p_{i+1})$ for $i\in[k-1]$, where $q_i\in Q_i$ and $p_{i+1}\in Q_{i+1}$.
Its state and transition sets are 
\[
    Q=\bigcup_{i\in[k]}Q_i,\qquad T=\bigcup_{i\in[k]}T_i\cup\{u_i: i\in[k-1]\},
\] 
respectively.
We often abbreviate this sequential representation as
\[
    V=(V_1)u_1(V_2)u_2\cdots u_{k-1}(V_k).
\]
We call such a VASS a \emph{sequential VASS} when the number of components $k$ is unspecified.
For a $k$-component VASS instance $(V,s,t)$, we always assume that $s$ belongs to the first component $V_1$ and $t$ to the last component $V_k$.
Consequently, every path from $s$ to $t$ has the form $\pi_1u_1\pi_2u_2\cdots u_{k-1}\pi_k$, where each $\pi_i$ is a path within $V_i$.

Let $\pi$ be a run from $s$ to $t$ in an arbitrary VASS $V$.
The SCCs traversed by $\pi$ form a chain, and their internal transitions together with the bridges used by $\pi$ define a sequential sub-VASS $V'$ containing $\pi$.
Consequently, $\Size(V')\le\Size(V)$ and $\MinLen_V(s,t)\le\MinLen_{V'}(s,t)\le|\pi|$.
Therefore, to bound reachability distances, it suffices to consider reachable instances on sequential VASS.

\paragraph{Geometric Dimensions.}
Let $V=(Q,T)$ be a VASS, and let $E$ be the set of effects of all simple cycles in $V$.
The \emph{cycle space} and \emph{cone} of $V$ are defined as $\CycleSpace(V):=\Span(E)$ and $\Cone(V):=\Cone(E)$.
Geometric dimension has emerged as an important parameter in the study of reachability and related problems in VASS~\cite{FYZ2024,Zheng2025,CGOSZ2026,CFZ2026}.
Different notions of geometric dimension have been considered in the literature.
In this paper, we define the \emph{cycle-dimension} of a VASS $V$ as the dimension of its cycle space, i.e.,
\[
    \dimcyc(V):=\dim\CycleSpace(V).
\]
We say that a VASS $V$ is \emph{geometrically $2$-dimensional} if $\dimcyc(V)\le 2$.
This class of $3$-VASS has played a central role in recent advances on $3$-VASS reachability~\cite{CJLO2025,EXPSPACE2026}.

\paragraph{Linear Path Schemes.}
A $d$-dimensional \emph{linear path scheme} ($d$-LPS) is a regular expression
\[
    \Lambda=\alpha_0\beta_1^*\alpha_1\cdots\beta_k^*\alpha_k,
\]
where $k\in\NN$, each $\alpha_i\in(\ZZ^d)^*$ is a sequence of vectors, and each $\beta_i\in(\ZZ^d)^*$ is a nonempty sequence of vectors.
The sequences $\alpha_i$ are its \emph{bridges}, and the sequences $\beta_i$ are its \emph{loops}.
The scheme represents all sequences $\alpha_0\beta_1^{r_1}\alpha_1\cdots\beta_k^{r_k}\alpha_k$ with $r_1,\ldots,r_k\in\NN$.
Each such sequence $\pi$ is uniquely determined by its \emph{exponent vector} $(r_1,\ldots,r_k)\in\NN^k$.
For $\Vec{s},\Vec{t}\in\NN^d$, the triple $(\Lambda,\Vec{s},\Vec{t})$ is also called an \emph{instance}.
We call $\pi$ a \emph{run} from $\Vec{s}$ to $\Vec{t}$, written $\Vec{s}\xrightarrow{\pi}\Vec{t}$, if successive additions of the vectors in $\pi$ transform $\Vec{s}$ into $\Vec{t}$ with all intermediate vectors in $\NN^d$.
We write $\Vec{s}\xrightarrow{\Lambda}\Vec{t}$ if some sequence represented by $\Lambda$ is a run from $\Vec{s}$ to $\Vec{t}$.
For $H\subseteq\NN^d$, its \emph{reachability set} under $\Lambda$ is
\[
    \Reach_\Lambda(H):=\{\Vec{t}\in\NN^d:\Vec{s}\xrightarrow{\Lambda}\Vec{t}\text{ for some }\Vec{s}\in H\}.
\]

The \emph{length} of $\Lambda$ is the total number of vector occurrences in its bridges and loops, counting each loop once, i.e., $|\Lambda|:=\sum_{i=0}^k|\alpha_i|+\sum_{i=1}^k|\beta_i|.$
Its \emph{norm} $\norm{\Lambda}$ is the maximum norm of all vectors occurring in $\Lambda$.
A \emph{$d$-dimensional simple linear path scheme} ($d$-SLPS) is a $d$-LPS in which every loop consists of a single vector.
In this case, $|\Lambda|=k+\sum_{i=0}^k|\alpha_i|$.
We omit the dimension and write LPS or SLPS when it is clear from the context.

\paragraph{Integer Programming.}
Linear systems over the nonnegative integers are useful for characterizing reachability in VASS.
For example, the reachability relation of an LPS can be characterized by a finite family of such systems.
In this paper, we consider linear systems of the form
\[
    A\Vec{x}=\Vec{b},\qquad
    C\Vec{x}\ge\Vec{d},\qquad
    \Vec{x}\in\NN^n,
\]
where $A\in\ZZ^{m_1\times n}$ and $C\in\ZZ^{m_2\times n}$ are the coefficient matrices, and $\Vec{b}\in\ZZ^{m_1}$ and $\Vec{d}\in\ZZ^{m_2}$ are the inhomogeneous terms.
The proof of our main theorem requires semilinear representations of the solution sets of such systems, with polynomial bounds on their base and period norms.
In particular, we need to distinguish the contributions of different column blocks of the coefficient matrix and those of the inhomogeneous terms to these bounds.
The following lemma provides such refined bounds.

\begin{restatable}{lemma}{PrelimLinearSystem}
    \label{lem:linear_system}
    Let $A\in\ZZ^{m_1\times n}$, $C\in\ZZ^{m_2\times n}$, $\Vec{b}\in\ZZ^{m_1}$, and $\Vec{d}\in\ZZ^{m_2}$.
    Suppose the combined coefficient matrix is represented in a given block form  $\begin{pmatrix}A\\ C\end{pmatrix}
        =\begin{pmatrix}B_1 & B_2 & \cdots & B_k\end{pmatrix}$.
    Let $r:=\Rank(A)$ and $r_i:=\Rank(B_i)$ for every $i\in[k]$.
    There exist finite sets $X_0,P\subseteq\NN^n$ such that
    \begin{gather*}
        \{\Vec{x}\in\NN^n:A\Vec{x}=\Vec{b},\ C\Vec{x}\ge\Vec{d}\}
        =\bigcup_{\Vec{x}_0\in X_0}(\Vec{x}_0+P^*),\text{ with}\\
        \norm{X_0}\le(n+1-r)\cdot M\cdot
        \max\{\norm{\Vec{b}},\norm{\Vec{d}}\},
        \qquad
        \norm{P}\le(n-r)\cdot M,
    \end{gather*}
    where $M:=(\sum_{i=1}^k r_i+1)!\prod_{i=1}^k\norm{B_i}^{r_i}$.
    Moreover, $P^*$ is exactly the set of nonnegative integer solutions of the corresponding homogeneous system $A\Vec{x}=\Vec{0}$, $C\Vec{x}\ge\Vec{0}$.
\end{restatable}

Intuitively, the contribution of the norm of each block to the base and period bounds is polynomial, with degree given by the rank of that block.
The proof is given in \cref{app:linear_equations_and_inequalities}.

\paragraph{Asymptotic Notation.}
Throughout this paper, $\bigO(x)$ denotes a nonnegative integer function bounded by $cx$ for some constant $c$ independent of all instance parameters.
We use $\PolyF{x_1,\ldots,x_k}$ to denote a polynomial in $x_1,\ldots,x_k$ with fixed degree and coefficients.
\section{Reduction Strategy}
\label{sec:overview}
As we have discussed in the introduction, to establish~\cref{thm:main}, it suffices to prove the linear endpoint property (LEP) for every sequential $3$-VASS instance, as stated in \cref{thm:lep}.
Our proof proceeds by reduction, with LEP as the key invariant.
We introduce pumping classes to track the progress of the reduction.
More specifically, the reduction may pass through a finite sequence of distinct instances in the same pumping class before it reaches either an instance in a more restricted class or a base case.  
\Cref{fig:ReductionFramework} provides an overview of the reduction framework developed in our work.

\begin{figure}[htb]
    \centering
\[
\begin{array}{@{}ccccccccccc@{}}
  \Cclass_{00}
    & \reduceto & \cdots & \reduceto
    & \Cclass & \reduceto & \Cclass'
    & \reduceto & \cdots & \reduceto & \Cclass_{33}
  \\[0pt]
  \scriptstyle \operatorname{LEP}
    & & & &
  \scriptstyle \operatorname{LEP}
    & \scriptstyle \text{LEP-reflecting reduction}
    & & & & &
  \scriptstyle \operatorname{LEP}
  \\[-1pt]
  \scriptstyle \text{\cref{thm:lep}}
    & & & &
  \scriptstyle \text{\cref{prop:lep-transfer}}
    & \scriptstyle \text{\cref{thm:pumping-class-reductions}}
    & & & & &
  \scriptstyle \text{\cref{thm:c33_lep}}
\end{array}
\]
    \caption{The proof proceeds from right to left, starting at the class $\Cclass_{33}$ and ending at the class $\Cclass_{00}$, which contains all reachable instances.}
    \label{fig:ReductionFramework}
\end{figure}

To make the reduction composable, we first generalize the source and target of a $3$-VASS instance from individual configurations to linear sets of configurations.
Let $V$ be a $d$-VASS.
For a state $r$ of $V$ and a set $U\subseteq\NN^d$, write $r(U):=\{r(\Vec{u}):\Vec{u}\in U\}$.
An \emph{extended VASS instance}, or simply an \emph{extended instance}, is a triple $\mathcal{V}=(V,p(X),q(Y))$, where $p,q$ are states of $V$ and $X,Y\subseteq\NN^d$ are linear sets.
We refer to $p$ and $q$ as the source state and the target state of the instance, respectively.
We write $p(X)\reach q(Y)$ in $V$ if $p(\Vec{x})\reach q(\Vec{y})$ in $V$ for some $\Vec{x}\in X$ and $\Vec{y}\in Y$.
In this case, the extended instance $\mathcal{V}$ is said to be \emph{reachable}.

Let $V=(Q,T)$ be a $d$-VASS with source and target states $p$ and $q$, respectively.
For two finite period sets $P,R\subseteq\NN^d$, the \emph{augmented VASS} $W=V[+P,-R]$ is defined as $W=(Q,T')$, where
\begin{equation*}
    T'=T\cup\bigl\{(p,\Vec{v},p):\Vec{v}\in P\bigr\}
    \cup\bigl\{(q,-\Vec{v},q):\Vec{v}\in R\bigr\}.
\end{equation*}
That is, $W$ is obtained from $V$ by adding self-loops at the source state with effects in $P$ and self-loops at the target state with effects in $-R$.
Every extended instance $\mathcal{V}=(V,p(X),q(Y))$ with $X=\Vec{a}+P^*$ and $Y=\Vec{b}+R^*$ induces an \emph{augmented instance} $\mathcal{W}=(W,p(\Vec{a}),q(\Vec{b}))$ such that $p(X) \xrightarrow{*} q(Y)$ in $V$ if and only if $p(\Vec{a})\reach q(\Vec{b})$ in $W$.

For $\mathcal{V}=(V,p(X),q(Y))$ over a $k$-component $3$-VASS $V$, with $X=\Vec{a}+P^*$ and $Y=\Vec{b}+R^*$, put
\begin{equation}
\label{eq:instance-size-notation}
    D=\max(1,\norm{P},\norm{R}), \qquad
    H=\Size(V)+D,\qquad
    E=\norm{\Vec{a}}+\norm{\Vec{b}}+1.
\end{equation}
Unless stated otherwise, we use these parameters throughout this paper.

With this generalization in place, we now define the linear endpoint property for extended instances.
\begin{definition}
\label{def:class-lep}
A class of extended instances over sequential $3$-VASS has the \emph{linear endpoint property} (LEP) if the following holds for a fixed polynomial $f$.
Every reachable $k$-component instance $\mathcal{V}=(V,p(X),q(Y))$ in the class admits $\Vec{x}\in X$ and $\Vec{y}\in Y$ with $p(\Vec{x})\reach q(\Vec{y})$ in $V$ and
\begin{align}
 \norm{\Vec{x}}+\norm{\Vec{y}}+1
 &\le H^{f(k)}E,\\
 \MinLen_V(p(\Vec{x}),q(\Vec{y}))
 &\le (H+\norm{\Vec{x}}+\norm{\Vec{y}}+1)^{f(k)}.
\end{align}
\end{definition}

\subsection{Pumping Classes}
\label{subsec:pumping-classes}
We introduce the following definition to capture, intuitively, the number of dimensions that can be pumped up.
\begin{definition}
\label{def:pumping-index}
For a linear set $X=\Vec{a}+P^*\subseteq\NN^3$, let
\begin{equation}
 I(X):=\bigl{\{}j\in[3]:\sup_{\Vec{x}\in X}\Vec{x}(j)=\infty\bigr{\}}
 =\bigcup_{\Vec{v}\in P}\Supp(\Vec{v}).
\end{equation}
The \emph{pumping index} of $X$ is $\iota(X):=|I(X)|$.

For extended instances over sequential 3-VASS with $p$ and $q$ in the first and last components, respectively, the \emph{pumping classes} are given, for $0\le i\le j\le 3$, by
\begin{equation}
 \Cclass_{ij}:=\Bigl{\{}(V,p(X),q(Y))\,:
 \min\bigl{\{}\iota(X),\iota(Y)\bigr{\}}\ge i\text{ and }
 \max\bigl{\{}\iota(X),\iota(Y)\bigr{\}}\ge j\Bigr{\}}.
\end{equation}
\end{definition}
By definition, the pumping classes form the following sequence:
\begin{equation}
 \Cclass_{33}\subseteq\Cclass_{23}\subseteq\Cclass_{22}
 \subseteq\Cclass_{12}\subseteq\Cclass_{11}
 \subseteq\Cclass_{01}\subseteq\Cclass_{00}.
 \label{equ:allClasses}
\end{equation}

\begin{example} 
$\mathcal{V}=(V,p(X),q(Y))$ is an extended instance over a sequential $3$-VASS with $p$, $q$ given as above and
\begin{align*}
    X &= (2,0,1)+\{(1,0,0), (0,2,0), (1,1,0)\}^*, \\
    Y &= (1,1,1)+\{(1,0,0), (0,2,0), (0,3,1)\}^*.
\end{align*}
Then $\iota(X)=2$ and $\iota(Y)=3$, so $\mathcal{V}\in\Cclass_{23}$.
\end{example}

We will show that each class in~\eqref{equ:allClasses} has LEP.
We start with the most restricted case $\Cclass_{33}$, and proceed to $\Cclass_{00}$, establishing LEP for all reachable instances.

\subsection{LEP-Reflecting Reductions}
\label{subsec:linear-reductions}
To preserve the required quantitative bounds when composing successive reductions, we impose stronger conditions on the reductions, formalized by the notion of a linear reduction defined next.
\begin{definition}
\label{def:linear-reduction}
Let $g\ge1$ be a polynomial and $c$ a constant.
A \emph{linear reduction} with bounds $g$ and $c$ replaces a reachable extended instance $\mathcal{V}=(V,p(X),q(Y))$ by a reachable extended instance $\mathcal{V}'=(V',p'(X'),q'(Y'))$ with parameters $k',D',H',E'$ and satisfies the following conditions.
\begin{enumerate}
 \item The resulting instance satisfies
 \begin{equation*}
  k'\le k,\qquad \Size(V')\le\Size(V),\qquad D'\le H^{g(k)},\qquad E'\le H^{g(k)}E.
 \end{equation*}
 \item For every run $\pi'$ from $p'(\Vec{u})$ to $q'(\Vec{v})$ with $\Vec{u}\in X'$ and $\Vec{v}\in Y'$, there is a run $\pi$ from $p(\Vec{x})$ to $q(\Vec{y})$ for some $\Vec{x}\in X$ and $\Vec{y}\in Y$ such that
 \begin{equation*}
  \begin{aligned}
   \norm{\Vec{x}}+\norm{\Vec{y}}+1
   &\le H^{g(k)}(E+\norm{\Vec{u}}+\norm{\Vec{v}}),\\
   |\pi|&\le |\pi'|+(H+E+\norm{\Vec{u}}+\norm{\Vec{v}})^c.
  \end{aligned}
 \end{equation*}
\end{enumerate}
\end{definition}

Now we can formalize reductions among different pumping classes $\Cclass_{ij}$, where $0\le i\le j\le 3$.
\begin{definition}
\label{def:reduction-between-classes}
Let $\Cclass,\Cclass'$ be classes of extended instances over sequential $3$-VASS.
There is an \emph{LEP-reflecting reduction} from $\Cclass$ to $\Cclass'$ if there is a directed graph $G$ on reachable extended instances that contains every reachable instance in $\Cclass$ and satisfies the following conditions.
\begin{itemize}
 \item Every non-sink vertex belongs to $\Cclass$.
 \item Each sink belongs to $\Cclass'$ or is a \emph{zero-component instance}, a one-state instance with no transitions and, by convention, $k=0$.
\end{itemize}
For some polynomial $g\ge1$ and constant $c$, all edges of $G$ are linear reductions with $g$ and $c$.
Every edge to a non-sink vertex must be a \emph{component-decreasing reduction}, which satisfies
\begin{equation}
 k'<k \quad\text{ and }\quad D'\le D\Size(V)^{g(k)}.
 \label{eq:period-growth}
\end{equation}
We write $\Cclass\reduceto\Cclass'$ when such a reduction exists.
\end{definition}

For the reduction basis, the following lemma provides a bound on the witness norm that is linear in $E$, thereby showing that the base cases satisfy LEP.
The proof is given in~\cref{app:terminal-intersection}.
\begin{restatable}{lemma}{TerminalIntersection}
\label{lem:terminal-intersection}
Let $\mathcal{V}=(V,r(X),r(Y))$ be a zero-component instance with $X=\Vec{a}+P^*$ and $Y=\Vec{b}+R^*$.
Then $r(X)\reach r(Y)$ in $V$ if and only if $X\cap Y\ne\varnothing$.
In that case, for a fixed polynomial $g$, some $\Vec{z}\in X\cap Y$ satisfies
\begin{equation}
  \norm{\Vec{z}}+1\le g(D)E.
\end{equation}
\end{restatable}

Finally, \cref{prop:lep-transfer} completes the reduction framework by proving that LEP is preserved under LEP-reflecting reductions.
The proof is given in~\cref{app:lep-transfer}.
\begin{restatable}{proposition}{LEPTransfer}
\label{prop:lep-transfer}
If $\Cclass\reduceto\Cclass'$ and $\Cclass'$ has LEP, then $\Cclass$ has LEP.
\end{restatable}

\subsection{\texorpdfstring{LEP for All Reachable Instances}{Proof of the Linear Endpoint Property}}
\label{subsec:proof-of-lep}

\cref{prop:lep-transfer} suggests a two-step strategy for proving LEP for all reachable instances, namely those in $\Cclass_{00}$. We first establish LEP for all instances in $\Cclass_{33}$. We then show that LEP transfers at each step along the chain in~\eqref{equ:allClasses}, from $\Cclass_{33}$ to $\Cclass_{00}$. The following theorems establish these two steps.

\begin{restatable}{theorem}{DiagonalClassLEP}
\label{thm:c33_lep}
$\Cclass_{33}$ has LEP.
\end{restatable}

\begin{restatable}{theorem}{PumpingClassReductions}
\label{thm:pumping-class-reductions}
Let $(\Cclass,\Cclass')$ be an ordered pair of consecutive classes in the chain~\eqref{equ:allClasses}, i.e.,
\begin{equation}
\label{eq:reduction-pairs}
 (\Cclass,\Cclass')\in \bigl{\{}(\Cclass_{00},\Cclass_{01}), (\Cclass_{01},\Cclass_{11}),
 (\Cclass_{11},\Cclass_{12}), (\Cclass_{12},\Cclass_{22}),
 (\Cclass_{22},\Cclass_{23}), (\Cclass_{23},\Cclass_{33})\bigr{\}}.
\end{equation}
If $\Cclass'$ has LEP, then $\Cclass \reduceto \Cclass'$.
\end{restatable}

\cref{sec:c33_lep} and~\cref{sec:reductions} are devoted to the proofs of~\cref{thm:c33_lep} and~\cref{thm:pumping-class-reductions}, respectively. 
We conclude this section with the proof of~\cref{thm:lep}. One can also refer to~\cref{fig:ReductionFramework} for a summary.

\begin{proof}[Proof of \cref{thm:lep}]
By~\cref{thm:c33_lep}, $\Cclass_{33}$ has LEP.
For each pair $(\Cclass,\Cclass')$ in~\eqref{eq:reduction-pairs}, LEP for $\Cclass'$ yields the reduction $\Cclass\reduceto\Cclass'$, which in turn implies LEP for $\Cclass$ by~\cref{prop:lep-transfer}. Starting from $\Cclass_{33}$ and proceeding from right to left, we thus establish each reduction in the chain
\begin{equation*}
  \Cclass_{00}\reduceto\Cclass_{01}\reduceto\Cclass_{11}
  \reduceto\Cclass_{12}\reduceto\Cclass_{22}\reduceto\Cclass_{23}
  \reduceto\Cclass_{33}
\end{equation*}
and prove that every class in the chain has LEP. 
In particular, $\Cclass_{00}$ has LEP. Since $\Cclass_{00}$ contains every reachable extended instance over a sequential $3$-VASS, the theorem follows.
\end{proof}

\section{Shaping Runs in Geometrically 2-Dimensional 3-SLPS}
\label{sec:slps}

In the analysis of reachability in $3$-VASS, many cases can be reduced to reachability in $2$-VASS via dimension reduction~\cite{CJLO2025,Zheng2025,CFZ2026,EXPSPACE2026}.
The reachability relation of a $2$-VASS can be captured by a finite family of $2$-LPS of polynomially bounded length~\cite{DBLP:conf/lics/BlondinFGHM15}, which can further be converted into $2$-SLPS~\cite{englert2016reachabilitytwodimensionalunaryvector}.
A standard approach to characterizing reachability in a linear path scheme is to encode it by linear systems over the nonnegative integers.
For a $2$-SLPS $\Lambda$ with $k$ loops, this approach, together with~\cref{lem:linear_system}, yields a semilinear representation of its reachability relation, with both base and period norms bounded by $(|\Lambda|\norm{\Lambda}+1)^{\bigO(k+1)}$.
However, the exponent depends on the number of loops $k$, which may be polynomially large in $\Size(V)$ under existing dimension reduction and flattening techniques.
Hence, the above bounds on the base and period norms may be doubly exponential in the binary input length, making them insufficient for establishing a PSPACE upper bound.

The authors of~\cite{CCMOSW2024} took a different approach by characterizing the ``shape'' of runs in $2$-SLPS.
They showed that the reachability relation of a $2$-SLPS can be characterized by considering only runs in which, except for a constant number of loops, each loop is repeated either a polynomial number of times or almost maximally.
This structural characterization inspired the hybrid-set representation of reachability sets in $2$-VASS developed in~\cite{CJLO2025}, which played a central role in establishing the first elementary ($2$-EXPSPACE) upper bound for reachability in $3$-VASS.
The technique was further generalized in~\cite{EXPSPACE2026}, leading to an improved EXPSPACE upper bound.

To establish LEP for $3$-VASS, we also need a characterization of runs and a hybrid-set representation of reachability sets.
However, we require finer bounds on the base, period, and weight norms of the resulting hybrid sets, which in turn call for a more refined characterization of runs.
In this section, we focus on the characterization of runs, leaving the hybrid-set representation to~\cref{sec:hybrid_repr}.

\subsection{Returning Runs and Detailings}
\label{subsec:returning_runs_and_detailings}

We now give a characterization of runs in geometrically $2$-dimensional $3$-SLPS analogous to that established for $2$-SLPS in~\cite{CCMOSW2024}.
Rather than requiring runs to follow a strict zigzag pattern, we allow a more relaxed structure.
We first formalize this structure through the notions of returning runs and detailings, and then show in~\cref{thm:normal_form} that every reachable instance has a run whose suffix has the desired form.

Let $\Lambda=\alpha_0\beta_1^*\alpha_1\cdots\beta_k^*\alpha_k$ be a $3$-SLPS.
We extend the cycle space notation to SLPS by defining $\CycleSpace(\Lambda):=\Span\{\beta_i:i\in[k]\}$.
We say that $\Lambda$ is \emph{geometrically $2$-dimensional} if $\dim\CycleSpace(\Lambda)\le 2$.
Since the loop effects are integral, this is equivalent to the existence of a nonzero vector $\Vec{n}\in\ZZ^3$ such that
\[
    \CycleSpace(\Lambda)\subseteq\ker\Vec{n}=\{\Vec{x}\in\QQ^3:\Inner{\Vec{n},\Vec{x}}=0\}.
\]

\begin{definition}
    \label{def:returning-run}
    Let $\iota \in [3]$ be an index, $B \in \NN$, and $(\Lambda,\Vec{s},\Vec{t})$ be a $3$-SLPS instance.
    A run $\Vec{s}\xrightarrow{\pi}\Vec{t}$ of $\Lambda$ is \emph{$(\iota, B)$-returning} if there exists a decomposition $\Lambda=\Gamma_1\cdots\Gamma_m$ into nonempty SLPS such that
    \begin{enumerate}
        \item for each $i \in [m]$, each $\Gamma_i$ contains at most two loops; if $\Gamma_i$ contains two loops, at least one has nonzero effect in coordinate $\iota$;
        \item for each $i \in [m-1]$, the subrun $\Vec{s}_i \xrightarrow{\pi_i} \Vec{t}_i$ of $\pi$ corresponding to $\Gamma_i$ satisfies $\Vec{t}_i(\iota) \le B$.
    \end{enumerate}
\end{definition}

Intuitively, an $(\iota,B)$-returning run consists of several blocks.
Each block contains at most two loops, and the run returns to the band $\{\Vec{x}\in\NN^3:\Vec{x}(\iota)\le B\}$ at every boundary between consecutive blocks.
Compared with~\cite{CCMOSW2024}, we do not require each $\Gamma_i$ to consist of exactly two loops with opposite signs in coordinate $\iota$.
What matters for our subsequent analysis is that fixing the value of coordinate $\iota$ at each endpoint leaves at most one degree of freedom in the loop exponents.
It therefore suffices to require that, whenever $\Gamma_i$ contains two loops, at least one has nonzero effect in coordinate $\iota$.
This will become clear in~\cref{sec:hybrid_repr}.

A \emph{detailing} of $\Lambda$ is an SLPS obtained by replacing each loop $\beta_i^*$ with a fixed sequence $\beta_i^{\Vec f(i)}$ whenever $\Vec f(i)<\infty$, for some $\Vec{f}\in\NN_\infty^k$.
We also refer to such a replacement as \emph{unfolding} a loop.
We are now ready to state the main theorem of this section.

\begin{theorem}
    \label{thm:normal_form}
    Let $(\Lambda, \Vec s, \Vec t)$ be a $3$-SLPS instance with $\Vec{s}\xrightarrow{\Lambda}\Vec{t}$ and $\Vec n$ be a nonzero integer vector such that $\CycleSpace(\Lambda) \subseteq\ker\Vec{n}$.
    There exists a run captured by $\Lambda$ of the form
    \[
        \Vec{s}\xrightarrow{\pi_{\rm pre}}\Vec{z}
        \xrightarrow{\pi_{\rm suf}}\Vec{t}
    \]
    satisfying the following conditions.
    \begin{enumerate}
        \item Either $\pi_{\rm pre}=\varepsilon$ or $\norm{\Vec{z}}\le \PolyF{\norm{\Lambda}, \norm{\Vec n}}\cdot(|\Inner{\Vec n, \Vec{s}}|+|\Lambda|+1)$.
        \item The suffix $\pi_{\rm suf}$ is an $(\iota, B)$-returning run captured by a detailing $\Lambda'$ of the corresponding suffix of $\Lambda$, for some $\iota\in[3]$ and $B\in\NN$.
        Moreover, some $\Vec{v}\in\ker\Vec{n}$ satisfies $\Vec{v}(\iota)\ne0$, and
        \[
            |\Lambda'|\le \PolyF{\norm{\Lambda}, \norm{\Vec n}}\cdot(|\Lambda|+1), \qquad B \le \PolyF{\norm{\Lambda}, \norm{\Vec n}}.
        \]
    \end{enumerate}
\end{theorem}

An important feature of \cref{thm:normal_form} is its refined bounds, in particular the linear dependence of $|\Lambda'|$ on $|\Lambda|$.
One might attempt to obtain such bounds by first reducing geometrically $2$-dimensional $3$-VASS to $2$-VASS and then applying the characterization in~\cite{CCMOSW2024}.
The following example illustrates why existing dimension reduction techniques are not directly suited to this purpose.

\begin{example}
    Consider a $3$-VASS $V=(Q,T)$ whose cycle space is
    \[
        \CycleSpace(V)=\{(x,y,z)\in\QQ^3:x+y=0\},
    \]
    and let $(N,0,0)$ be the source vector.
    Since every cycle preserves the sum of the first two counters, exhaustively removing cycles from the underlying path of any run does not change the total effect on this sum.
    The remaining path has length at most $|Q|$, and each transition increases the sum by at most $2\norm{T}$.
    Hence, the sum of the first two coordinates of every reachable counter vector is at most $N+2|Q|\norm{T}$.
    The dimension reduction techniques in~\cite{Zheng2025,CFZ2026} encode the values of these two counters into states, resulting in an undesirable quadratic blow-up in the source norm $N$.
    Therefore, we establish~\cref{thm:normal_form} directly in three dimensions.
\end{example}

\subsection{SLPS with \texorpdfstring{$\ZZ$}{Z}-Counters}
\label{subsec:slps_z}

To obtain the desired returning structure, we need to modify the loop exponents of a witnessing run while preserving its validity.
This task becomes simpler when some counter remains sufficiently large, as bounded changes to the loop exponents cannot make it negative.
However, ensuring that a counter remains sufficiently large is not always easy.
In some cases, it is more convenient to temporarily disregard its nonnegativity constraint altogether.
This motivates us to extend SLPS by allowing some counters to take arbitrary integer values.

\paragraph{SLPS with $\ZZ$-Counters.}
Let $\Lambda$ be a $d$-SLPS and let $\mathbb{I}\subseteq[d]$.
We call the counters indexed by $\mathbb{I}$ the \emph{$\ZZ$-counters} and the remaining counters the \emph{$\NN$-counters}.
The counter vectors now range over the set $X_{\mathbb I} := \{\Vec{x}\in\ZZ^d:\Vec{x}(i)\ge 0\text{ for every }i\in[d]\setminus\mathbb{I}\}$.
For $\Vec{s},\Vec{t}\in X_{\mathbb{I}}$, we write $\Vec{s}\xrightarrow{\pi}_{\mathbb{I}}\Vec{t}$ if successive additions of the vectors in $\pi$ transform $\Vec{s}$ into $\Vec{t}$, with all intermediate counter vectors belonging to $X_{\mathbb{I}}$.
We write $\Vec{s}\xrightarrow{\Lambda}_{\mathbb{I}}\Vec{t}$ if $\Vec{s}\xrightarrow{\pi}_{\mathbb{I}}\Vec{t}$ for some path $\pi$ captured by $\Lambda$.
When $\mathbb{I}=\varnothing$, we omit the subscript and recover the usual reachability semantics of SLPS.

Following the notation for VASS with integer counters in~\cite{BiziereCGLMOPS26}, we also refer to such a scheme as a $(d-|\mathbb{I}|)$-SLPS+$|\mathbb{I}|\ZZ$ when only the numbers of $\NN$-counters and $\ZZ$-counters matter.
For example, a $3$-SLPS with $|\mathbb{I}|=1$ is referred to as a $2$-SLPS+$1\ZZ$.
The notions of detailing and $(\iota,B)$-returning runs extend naturally to SLPS with $\ZZ$-counters, with reachability interpreted under the corresponding semantics.

\subsubsection{Runs with One Safe Coordinate}
\label{subsubsec:one_safe_coordinate}

We first consider the case where the nonnegativity constraint on one coordinate can be safely disregarded when modifying loop exponents.
To formalize this condition, we first identify the locations at which nonnegativity needs to be checked.
Since each loop in an SLPS consists of a single vector, it suffices to consider the following distinguished locations.

\paragraph{Midpoints.} 
Let $\pi=\alpha_0\beta_1^{e_1}\alpha_1\cdots\beta_k^{e_k}\alpha_k$ be a run of an SLPS $\Lambda$ with $\ZZ$-counters $\mathbb I$.
The \emph{midpoints} of $\pi$ are the counter vectors at the entry and exit of each loop segment $\beta_i^{e_i}$, together with all counter vectors along the bridges $\alpha_i$.
Strictly speaking, a midpoint consists of a position in $\Lambda$ and the corresponding counter vector in $\pi$.
For simplicity, we identify a midpoint with its counter vector, leaving its position implicit.
A midpoint is called \emph{internal} if it is neither the initial nor the final midpoint.
As observed in~\cite{CCMOSW2024}, a path $\pi$ captured by an SLPS induces a valid run if and only if all its midpoints are nonnegative.
In our extended model, it suffices to check nonnegativity in coordinates outside $\mathbb{I}$, that is, to check whether every midpoint belongs to $X_{\mathbb{I}}$.

\paragraph{Safe Coordinates.}
Let $B\in\NN$.
A coordinate $i\in[3]$ is called \emph{$B$-safe} for an instance $(\Lambda, \mathbb{I},\Vec{s},\Vec{t})$ if either $i\in\mathbb{I}$ or every internal midpoint $\Vec{x}$ of every run from $\Vec{s}$ to $\Vec{t}$ captured by $\Lambda$ satisfies $\Vec{x}(i)\ge B$.
An adjustment of the loop exponents that preserves the endpoints preserves nonnegativity in a $B$-safe $\NN$-counter if it decreases that counter by at most $B$ at each internal midpoint.
Note that $B$-safety is a property of an instance, rather than of a particular witnessing run.
Thus, any modification that yields another valid run with the same endpoints preserves the $B$-safety of each coordinate.

Throughout this subsection, we fix a $3$-SLPS $\Lambda$, a set $\mathbb{I}\subseteq[3]$ of $\ZZ$-counter indices, and a nonzero vector $\Vec{n}\in\ZZ^3$ such that $\CycleSpace(\Lambda)\subseteq\ker\Vec{n}$.
Unless otherwise specified, all runs and reachability are interpreted with respect to $\mathbb{I}$.
We then show that the desired returning structure can be obtained whenever one coordinate is $B$-safe.

\begin{restatable}{proposition}{OneSafeCoordinate}
    \label{prop:one_safe_coordinate}
    There exists a threshold $B\le\PolyF{\norm{\Lambda}}$ such that the following holds.
    Let $\Vec{s},\Vec{t}\in X_{\mathbb{I}}$ satisfy $\Vec{s}\xrightarrow{\Lambda}_{\mathbb{I}}\Vec{t}$.
    Suppose that coordinate $3$ is $B$-safe for $(\Lambda,\mathbb{I},\Vec{s},\Vec{t})$.
    Then there exists a detailing $\Lambda'$ of $\Lambda$ that captures a $(\iota,B)$-returning run from $\Vec{s}$ to $\Vec{t}$, with $\iota \in [2]$ and
    \[
        |\Lambda'|\le\PolyF{\norm{\Lambda}}\cdot(|\Lambda|+1).
    \]
    Moreover, $\iota$ can be chosen to be any index in $[2]$ such that $\Vec{v}(\iota)\ne0$ for some $\Vec{v}\in\ker\Vec{n}$.
\end{restatable}

Note that the two-dimensional space $\ker\Vec{n}$ cannot be contained in the one-dimensional space $\{\Vec{x}\in\QQ^3:\Vec{x}(1)=\Vec{x}(2)=0\}$.
Hence, up to exchanging coordinates $1$ and $2$ (and relabeling $\mathbb{I}$ accordingly), we may assume that some $\Vec{v}\in\ker\Vec{n}$ satisfies $\Vec{v}(1)\ne0$.
We establish the proposition with $\iota=1$ under this convention.

\subsubsection{Structuring a Single Returning Block}
\label{subsubsec:single_returning_block}

Under the assumption of~\cref{prop:one_safe_coordinate}, coordinate $3$ is already $B$-safe for some polynomial $B$.
We first consider a segment where coordinate $1$ is also $B$-safe.
We show that such a segment admits a detailing with at most two loops, satisfying the structural requirements of a single returning block, without imposing bounds on its endpoints.

\begin{restatable}{lemma}{TwoSafeCoordinates}
    \label{lem:two_safe_coordinates}
    There exists a threshold $B\le\PolyF{\norm{\Lambda}}$ such that the following holds.
    Let $\Gamma$ be any infix of $\Lambda$ and let $\Vec{s},\Vec{t}\in X_{\mathbb{I}}$ satisfy $\Vec{s}\xrightarrow{\Gamma}_{\mathbb{I}}\Vec{t}$.
    Suppose that coordinates $1$ and $3$ are both $B$-safe for $(\Gamma,\mathbb{I},\Vec{s},\Vec{t})$.
    Then there exists a detailing $\Gamma'$ of $\Gamma$ such that
    $\Vec{s}\xrightarrow{\Gamma'}_{\mathbb{I}}\Vec{t}$ and
    \[
        |\Gamma'|\le\PolyF{\norm{\Lambda}}\cdot(|\Gamma|+1).
    \]
    Moreover, $\Gamma'$ contains at most two loops, and if it contains two loops $\beta_1,\beta_2$, then $|\beta_1(1)|+|\beta_2(1)|>0$.
\end{restatable}

We are ready to prove~\cref{prop:one_safe_coordinate} as follows.
Let $B$ be the threshold given by~\cref{lem:two_safe_coordinates}.
We choose a witnessing run $\pi$ maximizing the number of internal midpoints whose first coordinate is at most $B$.
By cutting $\Lambda$ at the positions of these midpoints, we decompose $\Lambda$ into a sequence of infixes and $\pi$ into the corresponding subruns.
For each resulting infix instance, coordinate $1$ is $B$-safe by maximality, while coordinate $3$ inherits its $B$-safety from the original instance.
Applying the lemma to each infix and concatenating the resulting detailings yields a detailing of $\Lambda$.
Since the first coordinate at every boundary between consecutive subruns is at most $B$, the resulting run is $(1,B)$-returning.
The full proof is deferred to~\cref{app:one_safe_coordinate}.

It remains to prove~\cref{lem:two_safe_coordinates}.
The proof focuses on identifying conditions under which loop exponents are bounded or can be reduced while preserving reachability.
For the latter, we employ an operation called \emph{shifting}, inspired by~\cite{CCMOSW2024}.
By combining these two techniques, we reshape a run so that all but a few loops have bounded exponents, and then unfold these loops to obtain the desired detailing.
We refer the interested reader to~\cref{app:two_safe_coordinates} for the technical details.

\subsection{Characterizing Runs in the General Case}
\label{subsec:general_case}

With~\cref{prop:one_safe_coordinate} in hand, we now turn to the general case.
Recall that~\cref{thm:normal_form} allows us to separate off a prefix $\pi_{\rm pre}$ that is either empty or ends at a vector $\Vec{z}$ of sufficiently small norm.
By suitably choosing a threshold $C$ and such a prefix, we aim to ensure that a fixed coordinate is sufficiently large at every internal midpoint of every run of the remaining suffix.
When this is not possible, we show that the original instance can be reduced to a $2$-SLPS+$1\ZZ$ instance.
In either case, we can apply~\cref{prop:one_safe_coordinate}.

Throughout this subsection, we fix a geometrically $2$-dimensional $3$-SLPS $\Lambda=\alpha_0\beta_1^*\alpha_1\cdots\beta_k^*\alpha_k$, a nonzero vector $\Vec{n}\in\ZZ^3$ satisfying $\CycleSpace(\Lambda)\subseteq\ker\Vec{n}$, and two vectors $\Vec{s},\Vec{t}\in\NN^3$ satisfying $\Vec{s}\xrightarrow{\Lambda}\Vec{t}$.

\paragraph{Drift and Its Geometric Implications.}
The deviation of counter vectors from the cycle space plays an important role in the dimension reduction techniques developed in~\cite{Zheng2025,CFZ2026}.
In our setting, we track the inner product of a counter vector with $\Vec{n}$, which we call the drift.
The \emph{drift} of a vector $\Vec{x}\in\ZZ^3$ with respect to $\Vec{n}$ is defined as $\delta(\Vec{x}):=\Inner{\Vec{n},\Vec{x}}$.

There are exactly $|\Lambda|+1$ midpoint positions in $\Lambda$, which we index by $[0,|\Lambda|]$ in their order of occurrence.
For each $i\in[0,|\Lambda|]$, let $\Vec{\Sigma}_i$ be the sum of all bridge vectors occurring before position $i$.
For any $\Vec{x}\in\ZZ^3$, we define $\delta_{\Vec{x}}^i:=\Inner{\Vec{n},\Vec{x}+\Vec{\Sigma}_i}$.
Since every loop effect lies in $\ker\Vec{n}$, the drift changes only along bridges.
This gives the following observation.
The proof is given in~\cref{app:drift}.

\begin{restatable}{observation}{ConfigurationDrift}
    \label{obs:drift}
    Let $i,j\in[0,|\Lambda|]$, and let $\Vec{x}_i$ and $\Vec{x}_j$ be the midpoints at positions $i$ and $j$ of a run starting from $\Vec{s}$ captured by $\Lambda$.
    Then $\delta(\Vec{x}_i)=\delta_{\Vec{s}}^i$. Moreover,
    \[
        |\delta(\Vec{x}_i)|
        \le|\delta(\Vec{s})|+3\norm{\Vec{n}}\norm{\Lambda}i,
        \qquad
        |\delta(\Vec{x}_j)-\delta(\Vec{x}_i)|
        \le 3\norm{\Vec{n}}\norm{\Lambda}|j-i|.
    \]
\end{restatable}

The above observation shows that, regardless of the length of a run, the drift changes at a bounded rate with the position in the SLPS.
The resulting plane equation $\Inner{\Vec{n},\Vec{x}_i}=\delta_{\Vec{s}}^i$ constrains the possible values of the three counters.
We next identify conditions under which a bound on a single coordinate suffices to bound all three coordinates.
The proof is given in~\cref{app:drift_dichotomy}.

\begin{restatable}{lemma}{DriftDichotomy}
    \label{lem:drift_dichotomy}
    At least one of the following holds.
    \begin{enumerate}
        \item\label{item:drift_dichotomy_1} There exists $\iota\in[3]$ such that every midpoint $\Vec{x}_i$ of a run starting from $\Vec{s}$ captured by $\Lambda$ satisfies
        \[
            \Vec{x}_i(\iota)
            \le\norm{\Vec{x}_i}
            \le\norm{\Vec{n}}\Vec{x}_i(\iota)+|\delta_{\Vec{s}}^i|.
        \]
        \item\label{item:drift_dichotomy_2} Up to permutation and sign, we have $\Vec{n}(1)\ge0$, $\Vec{n}(2)=0$, and $\Vec{n}(3)<0$.
    \end{enumerate}
\end{restatable}

\begin{proof}[Proof of~\cref{thm:normal_form}]
We now consider the two cases of~\cref{lem:drift_dichotomy} in turn.

\paragraph{Case I: Bounding the Norm by One Small Coordinate.}
Suppose that (\ref{item:drift_dichotomy_1}) of~\cref{lem:drift_dichotomy} holds.
We may assume w.l.o.g. that $\iota=3$.
Let $B\le\PolyF{\norm{\Lambda}}$ be a common threshold given by~\cref{prop:one_safe_coordinate} for all suffixes of $\Lambda$.
Such a threshold exists since increasing the threshold preserves the validity of the proposition.
Define
\[
    C:=\norm{\Vec{n}}B+|\delta(\Vec{s})|
    +3\norm{\Vec{n}}\norm{\Lambda}|\Lambda|
    \le\PolyF{\norm{\Lambda},\norm{\Vec{n}}}
    \cdot(|\delta(\Vec{s})|+|\Lambda|+1).
\]
Among all runs from $\Vec{s}$ to $\Vec{t}$ captured by $\Lambda$, we choose a run $\pi$ maximizing the number of internal midpoints whose third coordinate is at most $B$.
Let $\Vec{z}$ be the last such midpoint of $\pi$ if one exists, and let $\Vec{z}:=\Vec{s}$ otherwise.
This gives a decomposition of $\pi$ of the form
\[
    \Vec{s}\xrightarrow{\pi_{\rm pre}}\Vec{z}
    \xrightarrow{\pi_{\rm suf}}\Vec{t}.
\]
Let $\Lambda_{\rm suf}$ be the suffix of $\Lambda$ corresponding to $\pi_{\rm suf}$.
By the maximality of $\pi$, coordinate $3$ is $B$-safe for the instance $(\Lambda_{\rm suf},\varnothing,\Vec{z},\Vec{t})$.
Hence, by~\cref{prop:one_safe_coordinate}, there exists a detailing $\Lambda_{\rm suf}'$ of $\Lambda_{\rm suf}$ capturing a $(\kappa,B)$-returning run from $\Vec{z}$ to $\Vec{t}$ for some $\kappa\in\{1,2\}$, with
\[
    |\Lambda_{\rm suf}'|
    \le\PolyF{\norm{\Lambda}}\cdot(|\Lambda_{\rm suf}|+1)
    \le\PolyF{\norm{\Lambda}}\cdot(|\Lambda|+1).
\]
Finally, if $\pi_{\rm pre}\ne\varepsilon$, then $\Vec{z}(3)\le B$, and hence by~\cref{obs:drift,lem:drift_dichotomy},
\[
    \norm{\Vec{z}}
    \le\norm{\Vec{n}}B+|\delta(\Vec{z})|
    \le\norm{\Vec{n}}B+|\delta(\Vec{s})|
    +3\norm{\Vec{n}}\norm{\Lambda}|\Lambda|
    =C.
\]
This completes the proof of the first case.

\paragraph{Case II: Relaxing One Counter to a $\ZZ$-Counter.}
Suppose that (\ref{item:drift_dichotomy_2}) of~\cref{lem:drift_dichotomy} holds.
Up to permutation and sign, we may assume that $\Vec{n}=(a,0,-c)$ with $a\ge0$ and $c>0$.
We first show that in this case, the nonnegativity of the third counter can be enforced by imposing a suitable position-dependent lower bound on the first counter.

By~\cref{obs:drift}, every midpoint $\Vec{x}_i$ at position $i$ of a path starting from $\Vec{s}$ captured by $\Lambda$ satisfies $a\Vec{x}_i(1)-c\Vec{x}_i(3)=\delta_{\Vec{s}}^i$.
For each $i\in[0,|\Lambda|]$, we set
\[
    h_i:=\max\left\{0,
    \left\lceil\frac{\delta_{\Vec{s}}^i}{\max\{1,a\}}\right\rceil
    \right\}.
\]
\begin{restatable}{claim}{DriftThresholdTest}
    \label{clm:drift_threshold_test}
    $\Vec{x}_i(1)\ge0\ \text{and}\ \Vec{x}_i(3)\ge0$ if and only if $\Vec{x}_i(1)\ge h_i$.
\end{restatable}
To apply~\cref{prop:one_safe_coordinate}, we now construct a $2$-SLPS+$1\ZZ$ by imposing the lower bounds $h_i$ on the first counter and relaxing the third counter.

\proofparagraph{Construction.}
We construct an SLPS $\widehat{\Lambda}$ from $\Lambda$ by replacing each bridge vector $\Vec{b}$ between positions $i$ and $i+1$ with $\Vec{b}+(h_i-h_{i+1},0,0)$.
Since the drift does not change along loops, all loop vectors remain unchanged.
Let $\widehat{\Vec{s}}:=\Vec{s}-(h_0,0,0)$ and $\widehat{\Vec{t}}:=\Vec{t}-(h_{|\Lambda|},0,0)$.
Set $\mathbb{I}:=\{3\}$.

The construction preserves the number and order of midpoint positions.
Fix an exponent vector $\Vec{e}$, and let $\Vec{x}_i$ and $\widehat{\Vec{x}}_i$ be the corresponding midpoint vectors in $\Lambda$ and $\widehat{\Lambda}$, respectively.
By construction, for every position $i$, we have $\widehat{\Vec{x}}_i=\Vec{x}_i-(h_i,0,0)$.
Together with~\cref{clm:drift_threshold_test}, this establishes the correspondence between runs in the two SLPS, as formalized below.

\begin{restatable}{claim}{RelaxedRunEquivalence}
    \label{clm:relaxed_run_equivalence}
    For every exponent vector $\Vec{e}$, the path captured by $\Lambda$ with exponents $\Vec{e}$ induces a run from $\Vec{s}$ to $\Vec{t}$ if and only if the corresponding path captured by $\widehat{\Lambda}$ induces a run from $\widehat{\Vec{s}}$ to $\widehat{\Vec{t}}$.
    Moreover,
    \[
        |\widehat{\Lambda}|=|\Lambda|,
        \qquad
        \norm{\widehat{\Lambda}}
        \le(1+3\norm{\Vec{n}})\norm{\Lambda}.
    \]
\end{restatable}
Let $\widehat{B}$ be the threshold given by~\cref{prop:one_safe_coordinate} for $\widehat{\Lambda}$.
Since $3\in\mathbb{I}$, coordinate $3$ is $\widehat{B}$-safe for the instance $(\widehat{\Lambda},\mathbb{I},\widehat{\Vec{s}},\widehat{\Vec{t}})$.
Since $(0,1,0)\in\ker\Vec{n}$, we apply~\cref{prop:one_safe_coordinate} with $\iota=2$, which yields a detailing $\widehat{\Lambda}'$ of $\widehat{\Lambda}$ capturing a $(2,\widehat{B})$-returning run from $\widehat{\Vec{s}}$ to $\widehat{\Vec{t}}$, with
\[
    |\widehat{\Lambda}'|
    \le\PolyF{\norm{\widehat{\Lambda}}}\cdot\left(|\widehat{\Lambda}|+1\right).
\]
Let $\Vec{e}$ be the exponent vector of the run captured by $\widehat{\Lambda}'$, viewed as a run of $\widehat{\Lambda}$.
By~\cref{clm:relaxed_run_equivalence}, the same exponent vector also induces a run from $\Vec{s}$ to $\Vec{t}$ captured by $\Lambda$.
Since $\widehat{\Lambda}'$ is obtained by unfolding selected loop occurrences of $\widehat{\Lambda}$, we can perform the same unfolding in $\Lambda$ to obtain a detailing $\Lambda'$ that captures the corresponding run.

\begin{restatable}{claim}{RelaxedReturningDetailing}
    \label{clm:relaxed_returning}
    There exists a detailing $\Lambda'$ of $\Lambda$ capturing a $(2,\widehat{B})$-returning run from $\Vec{s}$ to $\Vec{t}$, with
    \[
        |\Lambda'|=|\widehat{\Lambda}'|
        \le\PolyF{\norm{\Lambda},\norm{\Vec{n}}}\cdot(|\Lambda|+1),
        \qquad
        \widehat{B}\le\PolyF{\norm{\Lambda},\norm{\Vec{n}}}.
    \]
\end{restatable}
Taking $\pi_{\rm pre}=\varepsilon$ and $\Vec{z}=\Vec{s}$, we obtain the desired decomposition by~\cref{clm:relaxed_returning}.
This completes the proof of~\cref{thm:normal_form}.
The proofs of the three claims are given in~\cref{app:normal_form}.
\end{proof}

\section{Hybrid-Sets for Geometrically 2-Dimensional Reachability}
\label{sec:hybrid_repr}

\begin{figure}[!htbp]
\centering
\begin{tikzpicture}[
    x=0.75cm, y=0.75cm, >=Latex, font=\small,
    scheme state/.style={circle, draw, minimum size=5.5mm, inner sep=1pt},
    scheme edge/.style={-{Latex[length=1.9mm,width=1.4mm]}, semithick},
    firing/.style={-{Latex[length=1.9mm]}, draw=col3, line width=0.9pt,
        shorten <=2.4pt, shorten >=2.4pt},
    period/.style={-{Latex[length=2.1mm,width=1.6mm]}, draw=col1!70!black,
        line width=1.1pt, shorten <=2pt, shorten >=1.8pt}
]
    \foreach \i in {0,...,5} {
        \node[scheme state] (q\i) at ({1.12*\i},2.4) {$q_{\i}$};
    }
    \draw[scheme edge] (q0) -- (q1);
    \draw[scheme edge] (q1) -- (q2);
    \draw[scheme edge] (q2) -- (q3);
    \draw[scheme edge] (q3) -- (q4);
    \draw[scheme edge] (q4) -- (q5);
    \foreach \i in {1,3} {
        \path (q\i) edge[loop above,scheme edge] node[font=\footnotesize] {$(-1,1)$} (q\i);
    }
    \foreach \i in {2,4} {
        \path (q\i) edge[loop below,scheme edge] node[font=\footnotesize] {$(2,-1)$} (q\i);
    }

    \begin{scope}[xshift=6.2cm]
        \filldraw[fill=col1!12,draw=col1!75,thin] (2,0) -- (8,0) -- (0,4) -- (0,2) -- cycle;
        \filldraw[fill=col1!48,draw=col1!75,thin] (2,0) -- (8,0) -- (2,3) -- cycle;
        \draw[black!16, very thin, step={(1,1)}] (0,0) grid (8,4);
        \draw[->] (-0.18,0) -- (8.58,0) node[right] {$a$};
        \draw[->] (0,-0.18) -- (0,4.5) node[above] {$b$};
        \foreach \a in {0,2,4,6,8} {
            \draw (\a,0) -- +(0,-0.08) node[below] {$\a$};
        }
        \foreach \b in {1,...,4} {
            \draw (0,\b) -- +(-0.08,0) node[left] {$\b$};
        }

        \foreach \froma/\fromb/\toa/\tob in {2/0/1/1,1/1/0/2,0/2/2/1,2/1/1/2,1/2/3/1} {
            \draw[firing] (\froma,\fromb) -- (\toa,\tob);
        }
        \foreach \b in {0,...,4} {
            \pgfmathtruncatemacro{\firsta}{max(0,2-\b)}
            \pgfmathtruncatemacro{\lasta}{8-2*\b}
            \foreach \a in {\firsta,...,\lasta} {
                \fill (\a,\b) circle[radius=1.75pt];
            }
        }
        \draw[period] (2,0) -- (2,1);
        \draw[period] (2,0) -- (3,0);
        \filldraw[fill=white,draw=col1!70!black,line width=0.9pt] (2,0) circle[radius=2.4pt];
        \node[fill=white,inner sep=2pt,font=\footnotesize] (hybrid)
            at (5.5,3.65) {$(2,0)+\Hybrid{\{(0,1),(1,0)\}}{(2,1)}{6}$};
        \draw[-{Latex[length=1.8mm]},semithick] (hybrid.south) -- (4.6,1.35);
    \end{scope}
\end{tikzpicture}
\caption{The SLPS $\Lambda_2$ (left) and its reachability set from $(2, 0)$ (right).
The shallow shading marks the area $a+b\ge 2$ and $a+2b\le 8$.
The dark triangle marks the hybrid set based at $(2,0)$, with $(0,1)$ and $(1,0)$ which covers part of the reachability set.
The red arrows trace a run from $(2,0)$ to $(3,1)$.}
\label{geo:fig:zigzag-example}
\end{figure}
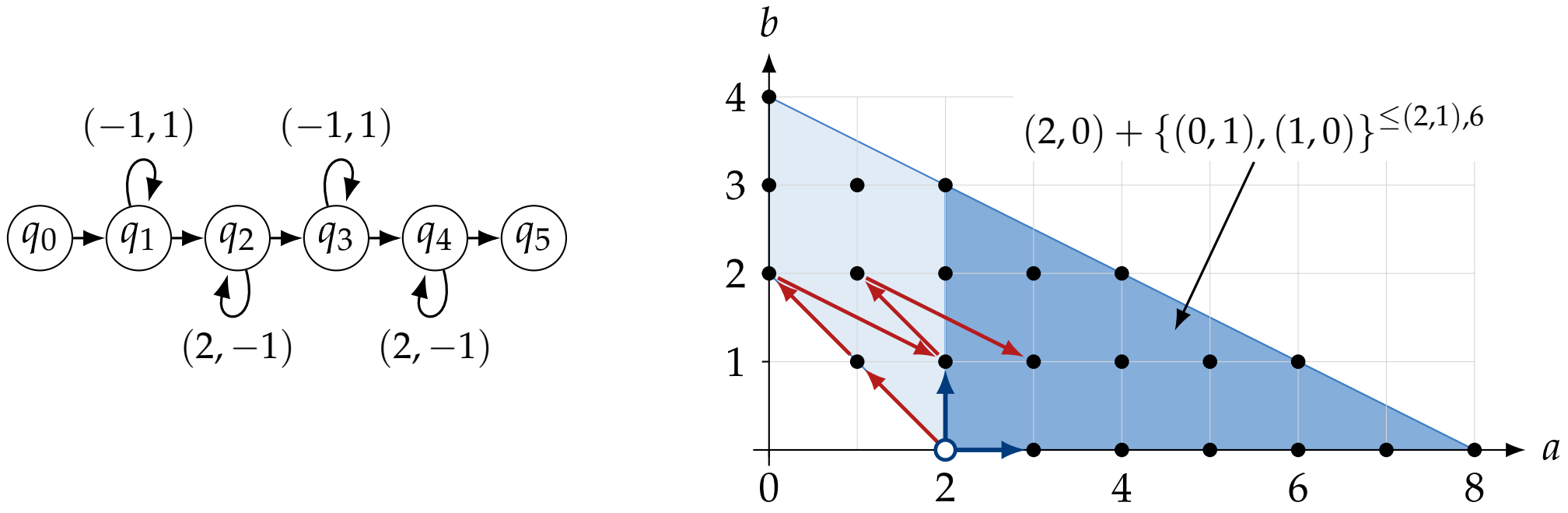

The reachability relation of a geometrically 2-dimensional 3-VASS can be captured by linear path schemes which are also geometrically 2-dimensional~\cite[Theorem~3.4]{FYZ2024}. 
Reachability sets of linear path schemes can be naturally represented as a semilinear set.
The size of such a representation may however be exponentially large, even if the linear path scheme exhibits some simple and finite behavior.
To see this, consider the $2$-SLPS $\Lambda_k=\bigl((-1,1)^*(2,-1)^*\bigr)^k$, which consists of two loops $(-1, 1)$ and $(2, -1)$ repeated $k$ times connected by zero-effect bridges.
From a fixed source $(x,0)$ with $x\in\NN$, its reachable set is $R_k = \{(a, b) : a + b \ge x \text{ and } a + 2b \le 2^k x\}$.
Every linear set in a semilinear representation of this finite set must be a singleton. The representation must contain the exponentially large point $(2^k x, 0)$.
\Cref{geo:fig:zigzag-example} illustrates the case $x=k=2$.

In the previous section, \cref{thm:normal_form} shows that runs in such linear path schemes can be converted into a normal form with returning suffixes from a bounded midpoint.
Returning behavior of runs in SLPS was already exploited in
\cite{CJLO2025}, where the authors observed that the set of points reachable by a returning run in 2-SLPS can be viewed as an ``initial segment'' of the whole orthant $\NN^2$ shifted to some minimal points.
In order to study such reachability sets quantitatively, they introduced the notion of hybrid sets to succinctly capture the reachable sets from a fixed source. 
In the above example, the set $R_k$ can be represented as a union of hybrid sets $H_i = \Vec{b}_i + \Hybrid{\{(0, 1), (1, 0)\}}{\Vec{w}_i}{K_i}$, where $\Vec{b}_i$ is a minimal point of $R_k$ and $\Vec{w}_i, K_i$ corresponds to the upper bound $a + 2b \le 2^k x$.
In~\cref{geo:fig:zigzag-example}, the hybrid set based at $(2, 0)$ is illustrated.
It was shown~\cite{CJLO2025} that all numbers in this representation except $K_i$ can be bounded polynomially by the size of $V$ and the norm of the source configuration.
This result was later generalized in \cite{EXPSPACE2026}, where the source is allowed to be a hybrid set instead of a single point.

In this section, we will prove finer-grained results for capturing reachability in geometrically 2-dimensional 3-SLPS.
In particular, we will separate the variables that contribute only linear factors to the description size of the hybrid-set representation, instead of putting all these variables into a polynomial function. 
These results are stated in~\cref{sec:sub-hybrid-repr}.
The major goal of this section, stated in~\cref{sec:hybrid-lep}, is to apply this finer-grained technique to establish LEP for a subclass of 3-VASS called the ``half-space 3-VASS'', where reachability is limited to ``band-respecting runs'', which appears naturally for diagonal 3-VASS that do not satisfy the ``wideness'' condition.
This is an important subclass of $\Cclass_{33}$ which will be studied in~\cref{sec:c33_lep}.
Intuitively, they are 3-VASSes where runs inside each component visit only configurations close to some 2-dimensional plane.
These planes need not be the same for all components.
Hence they are not simply geometrically 2-dimensional 3-VASSes.
All proofs of this section are moved into~\cref{app:hybrid_repr}. In this section, we state the results and sketch high-level ideas of their proofs.

\subsection{Hybrid-Set Representation of Geometrically 2-Dimensional 3-SLPS and 3-VASS}
\label{sec:sub-hybrid-repr}

In this section, we establish hybrid-set representations for geometrically 2-dimensional 3-SLPSes and 3-VASSes. 
Let $\Lambda$ be a geometrically 2-dimensional 3-SLPS.
We study the reachability set of $\Lambda$ when the source is a hybrid set $S = \Vec{s} + \Hybrid{P}{\Vec{w}}{K}$.
We need to assume that the periods in $P$ and the effects of loops in $\Lambda$ lie in a common 2-dimensional plane.
Without this assumption, the reachability set may be 3-dimensional.
The following lemma represents the reachability set as a union of hybrid sets whose periods also lie in the same plane.
We remark that the base norm and the weight norm of the output hybrid sets have linear dependence on those of the input hybrid sets.
This is also true for period norms when the input periods have rank at most 1.
Thus iterating these lemmas amounts to iteratively multiplying a polynomial factor instead of iteratively applying a polynomial.

\begin{restatable}{lemma}{SLPSHybridPropagation}
    \label{guard:hybrid-propagation}
    Let $\Vec{n}\in\ZZ^3$ be nonzero with $\CycleSpace(\Lambda)\subseteq\ker\Vec{n}$, and let $S=\Vec s + \Hybrid{P}{\Vec{w}}{K}$ be a hybrid set with $P\subseteq\ker\Vec{n}$.
    Then $\Reach_\Lambda(S)$ is a finite union of hybrid sets $H = \Vec{t} + \Hybrid{R}{\Vec{w}'}{K'}$ with $R\subseteq\ker\Vec{n}$, each of which satisfies the following norm restrictions:
    \begin{eqnarray*}
        \norm{\Vec t} &\le& \PolyF{\norm{\Lambda}, \norm{P}, \norm{\Vec{n}}}\cdot (\norm{\Vec{s}}+|\Lambda|+1), \\
        \norm{\Vec{w'}} &\le& \PolyF{\norm{\Lambda}, \norm{P}, \norm{\Vec{n}}}\cdot (\norm{\Vec{w}} + 1), \\
        \norm{R} &\le& \PolyF{\norm{\Lambda}, \norm{P}, \norm{\Vec{n}}}. 
    \end{eqnarray*}
    Moreover, if $\Rank(P) \le 1$, the third inequality can be strengthened to $\norm{R}\le \PolyF{\norm{\Lambda}, \norm{\Vec{n}}}\cdot (\norm{P} + 1)$.
\end{restatable}

As mentioned before, 3-VASS that are geometrically 2-dimensional can be captured by geometrically 2-dimensional SLPS~\cite{FYZ2024}. 
Hence the above result generalizes to geometrically 2-dimensional 3-VASS as well.
Here we consider sequential 3-VASS where the cycle effects of all SCCs lie in a common 2-dimensional plane. 

Let $V=(V_1)u_1(V_2)\cdots u_{k-1}(V_k)$ be a geometrically $2$-dimensional sequential $3$-VASS.
We consider the maximum size of each component and each bridge, and put
\begin{equation} \label{eq:M-of-geo-2d-3-vass}
    M := 1+\max_{1\le i\le k}\Size(V_i)
    +\max_{1\le i<k} \norm{\Eff(u_i)}.
\end{equation}
For states $p,q$ and a set $S\subseteq\NN^3$, write $\Reach_V^q(p(S))$ for the set of
vectors $\Vec{y}$ such that $q(\Vec{y})$ is reachable in $V$ from $p(\Vec{x})$ for some $\Vec{x}\in S$.

\begin{restatable}{lemma}{VASSHybridPropagation}\label{geo:hybrid-propagation}
    Let $\Vec{n}\in\ZZ^3$ be nonzero with $\CycleSpace(V)\subseteq\ker\Vec{n}$, and let $S=\Vec{s}+\Hybrid{P}{\Vec{w}}{K}$ be a hybrid set with $P\subseteq\ker\Vec{n}$.
    For any states $p,q$ of $V$, the set $\Reach_V^q(p(S))$ is a finite union of hybrid sets $H = \Vec{t} + \Hybrid{R}{\Vec{w}'}{K'}$ with $R\subseteq\ker\Vec{n}$,  each of which satisfies the following norm restrictions:
    \begin{eqnarray}
        \norm{\Vec{t}} &\le& \PolyF{M, \norm{P}, \norm{\Vec{n}}} \cdot(\norm{\Vec{s}}+k+1), \label{2026-12-08-0901} \\
        \norm{\Vec{w}'} &\le& \PolyF{M, \norm{P}, \norm{\Vec{n}}} \cdot(\norm{\Vec{w}}+1), \label{2026-12-08-0902} \\
        \norm{R} &\le& \PolyF{M, \norm{P}, \norm{\Vec{n}}}. \label{2026-12-08-0855}
    \end{eqnarray}
    Moreover, if $\Rank(P) \le 1$, the inequality~(\ref{2026-12-08-0855}) can be strengthened to $\norm{R}\le \PolyF{M, \norm{\Vec{n}}}\cdot (\norm{P} + 1)$.
\end{restatable}

In~(\ref{2026-12-08-0901}), (\ref{2026-12-08-0902}) and~(\ref{2026-12-08-0855}), we separate the dependence on the size of individual components/bridges and the number $k$ of components, confer the definition of $M$ in~\cref{eq:M-of-geo-2d-3-vass}.
We remark that similar results was first shown by \cite[Lemma~35]{CJLO2025} where the source is a fixed point. It is later improved in \cite[Lemma~C.10 and Theorem~4.2]{EXPSPACE2026} where the source can be a hybrid set as here.
None of those results separate linear factors out of polynomials.
Separation of linear factors plays a crucial role in establishing LEP for half-space 3-VASS.

\subsection{Half-Space 3-VASS and LEP for Band-Respecting Runs}
\label{sec:hybrid-lep}

Techniques in the previous subsection handle 3-VASS where the cycle spaces of all components lie in a common plane.
This is also useful for analyzing runs in an arbitrary 3-VASS that stay close to a fixed plane, as the deviation from configurations to this plane can be encoded into states to produce a geometrically 2-dimensional 3-VASS.
In this section we generalize this model further.
We consider runs that decompose into several segments, each stays close to some plane that may differ from each other.
This is the model which appears in the analysis of the so-called ``non-wide'' 3-VASS~\cite{CJLO2025,EXPSPACE2026}.
In~\cite{CJLO2025} the authors exploit the geometric 2-dimensional property of the first component, and leave the remaining components to inductive treatment.
In~\cite{EXPSPACE2026} the authors handle the whole sequence of components in one go, and by doing so, obtain a double-exponential witness bound.
In this section, we will refine the latter approach by characterizing configurations reachable in the intersections of segments, which eventually establishes the LEP for this model.

Let $V = (V_1) u_1 (V_2) \cdots u_{k-1} (V_k)$ be a sequential 3-VASS. 
We say $V$ is a \emph{half-space 3-VASS} if there exists non-zero vectors $\Vec{n}_1, \ldots, \Vec{n}_k \in \ZZ^3$ such that for all $i \in [k]$ and every simple cycle $\gamma$ in $V_i$ we have $\Inner{\Vec{n}_i, \Eff(\gamma)} \ge 0$.
That is, the cycle cone of each component lies in some half-space.
Moreover, we say that $V$ is a \emph{uniform half-space 3-VASS} if such a sequence of normal vectors can be chosen to be collinear, that is $c_1\Vec{n}_1 = \cdots = c_k\Vec{n}_k$ for some non-zero integers $c_1, \ldots, c_k \in \ZZ$.

For a general half-space 3-VASS $V$, fix a sequence of normal vectors $\tilde{\Vec{n}} = \Vec{n}_1, \ldots, \Vec{n}_k$, and let $B \in \NN$.
A run $\pi$ in $V$ is called \emph{$B$-band-respecting (with respect to $\tilde{\Vec{n}}$)} if every configuration $q(\Vec{x})$ visited on $\pi$ satisfies $|\Inner{\Vec{n}_i, \Vec{x}}| \le B$ if $q$ is a state in $V_i$.
We use the notation $\Reach_V^{q, \le B}(p(\Vec{x}))$ to denote the set of vectors $\Vec{y}$ such that the configurations $q(\Vec{y})$ is reachable from $p(\Vec{x})$ by a $B$-band-respecting run. The sequence of normal vectors $\tilde{\Vec{n}}$ should always be clear from the context; hence they are omitted from the notation. In symbols,
\begin{equation*}
    \Reach_V^{q, \le B}(p(\Vec{x})) = \{
        \Vec{y} \in \NN^3 : p(\Vec{x}) \xrightarrow{\pi} q(\Vec{y}) \text{ for some $B$-band-respecting run } \pi
    \}.
\end{equation*}
The single configuration $p(\Vec{x})$ naturally generalizes to a set $p(S)$ of configurations.

\paragraph{Uniform Half-Space 3-VASS.}
We start by looking at uniform half-space 3-VASS. Since all components have collinear normal vectors, they can be converted into a geometrically 2-dimensional 3-VASS simultaneously.
Fix a uniform half-space 3-VASS $V = (V_1) u_1 (V_2) \cdots u_{k-1} (V_k)$.
Let $\Vec{n}_1, \ldots, \Vec{n}_k \in \ZZ^3$ be a sequence of collinear non-zero vectors such that for every $i \in [k]$ we have $\Inner{\Vec{n}_i, \Eff{\gamma}} \ge 0$ for every simple cycle $\gamma$ in $V_i$.
Let $\Vec{n} \in \ZZ^3$ be a non-zero vector that spans the line containing the normal vectors $\Vec{n}_1, \ldots, \Vec{n}_k$.
We will capture the band-respecting reachability set $\Reach_V^{q, \le B}(p(S))$ by a finite union of hybrid sets.

\begin{restatable}{lemma}{UniformHalfSpaceHybrid}\label{lem:uniform-half-space-hybrid}
    Let $V$, $\Vec{n}$ be given as above. 
    Let $B \in \NN$ be a number.
    And let $S = \Vec{s} + \Hybrid{P}{\Vec{w}}{K}$ be a hybrid set such that $P \subseteq \ker \Vec{n}$.
    For every pair of states $p, q$, the set $\Reach_V^{q, \le B}(p(S))$ is a finite union of hybrid sets $H = \Vec{t} + \Hybrid{R}{\Vec{w}'}{K'}$ with $R \subseteq \ker\Vec{n}$, each of which satisfies the following norm restrictions:
    \begin{eqnarray*}
        \norm{\Vec{t}} &\le& \PolyF{\Size(V), \norm{\Vec{n}}, \norm{P}}(\norm{\Vec{s}} + B + 1),\\
        \norm{\Vec{w}'} &\le& \PolyF{\Size(V), \norm{\Vec{n}}, \norm{P}}(\norm{\Vec{w}} + 1),\\
        \norm{R} &\le& \PolyF{\Size(V), \norm{\Vec{n}}, \norm{P}}.
    \end{eqnarray*}
    If $\Rank(P) \le 1$, the third inequality can be strengthened to $\norm{R} \le \PolyF{\Size(V), \norm{\Vec{n}}} \cdot (\norm{P} + 1)$.
\end{restatable}

\paragraph{Switching Normal Vectors.}

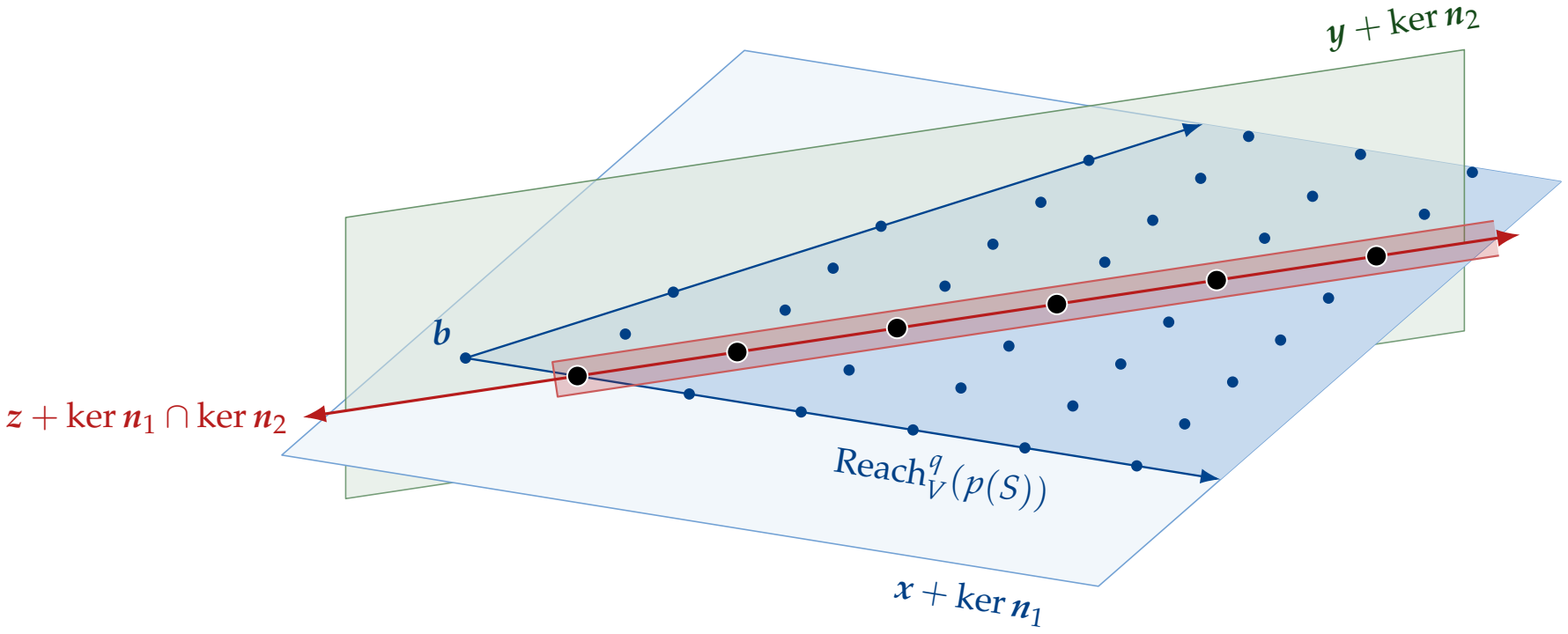
\begin{figure}[!htbp]
\centering
\scalebox{0.75}{%
\begin{tikzpicture}[x={(1.12cm,-0.18cm)}, y={(0.48cm,0.42cm)}, z={(0cm,0.88cm)},
    font=\small, line join=round]
    \filldraw[fill=col2!9,draw=col2!60]
        (-0.45,-0.45,-1) -- (6.55,6.55,-1) -- (6.55,6.55,0) -- (-0.45,-0.45,0) -- cycle;
    \filldraw[fill=col1!5,draw=col1!55]
        (-0.55,-1.55,0) -- (6.75,-1.55,0)
        node[pos=0.85,sloped,below=1pt,text=col1!75!black] {$\Vec{x} + \ker\Vec{n}_1$}
        -- (6.75,8.1,0) -- (-0.55,8.1,0) -- cycle;
    \coordinate (base) at (0,1,0);
    \fill[col1!22] (base) -- (6.75,1,0) -- (6.75,8.1,0) -- (3.55,8.1,0) -- cycle;
    \filldraw[fill=col2!18,fill opacity=0.55,draw=col2!65]
        (-0.45,-0.45,0) -- (-0.45,-0.45,2.2) -- (6.55,6.55,2.2)
        node[pos=0.95,sloped,above=1pt,text=col2!80!black,text opacity=1] {$\Vec{y} + \ker\Vec{n}_2$}
        -- (6.55,6.55,0) -- cycle;
    \draw[->,>=Latex,semithick,col1!80!black] (base) -- (6.75,1,0)
        node[pos=0.64,sloped,below=2pt,text=col1!75!black] {$\Reach_V^q(p(S))$};
    \draw[->,>=Latex,semithick,col1!80!black] (base) -- (3.55,8.1,0);
    \foreach \i in {0,...,6} {
        \pgfmathtruncatemacro{\lastj}{min(2*\i,7)}
        \foreach \j in {0,...,\lastj}
            \fill[col1!75!black] (\i,{1+\j},0) circle[radius=1.6pt];
    }
    \coordinate (slice-start) at (0.86,0.86,0);
    \coordinate (slice-end) at (6.75,6.75,0);
    \filldraw[fill=col3,fill opacity=0.22,draw=col3!72,line width=0.55pt]
        ($(slice-end)!5pt!-90:(slice-start)$) -- ($(slice-start)!5pt!90:(slice-end)$) --
        ($(slice-start)!5pt!-90:(slice-end)$) -- ($(slice-end)!5pt!90:(slice-start)$);
    \draw[col3,thick,<->,>=Latex] (-0.72,-0.72,0)
        node[left] {$\Vec{z} + \ker\Vec{n}_1\cap\ker\Vec{n}_2$} -- (6.9,6.9,0);
    \foreach \i in {1,...,6}
        \filldraw[fill=black,draw=white,line width=0.5pt] (\i,\i,0) circle[radius=2.9pt];
    \node[above left,text=col1!75!black] at (base) {$\Vec{b}$};
\end{tikzpicture}}
\caption{Intersecting the reachability with a different plane.
The points of $\Reach_V^q(p(S))$ lie in the affine plane $\Vec{x}+\ker\Vec{n}_1$.
This plane intersects with another plane $\Vec{y}+\ker\Vec{n}_2$ in the red line $\Vec{z}+(\ker\Vec{n}_1\cap\ker\Vec{n}_2)$.
The reachable points on that line have inner product $\ell=\Inner{\Vec{n}_2,\Vec{y}}$ with $\Vec{n}_2$ and can be represented as a finite union of arithmetic sets.}
\label{geo:fig:plane-slice}
\end{figure}

A general half-space 3-VASS can be split into a sequence of several uniform half-space 3-VASSes.
Band-respecting runs in a single uniform half-space 3-VASSes can be handled by~\cref{lem:uniform-half-space-hybrid}.
It does not however allow us to derive a hybrid-set representation of reachability sets of two consecutive uniform half-space 3-VASSes by simple induction.
Consider a VASS $V = (V_1)u_1(V_2)$ where $V_1$ and $V_2$ are both uniform, and their cycle cones have nonparallel normal vectors $\Vec{n}_1, \Vec{n}_2$. 
Hybrid sets representing reachable points in $V_1$ have periods belonging to $\ker \Vec{n}_1$.
They might not belong to $\ker \Vec{n}_2$.
This implies that these hybrid sets cannot be taken for granted as the source set of $V_2$ when applying \cref{lem:uniform-half-space-hybrid}.
A crucial observation is that the configuration visited just before the bridge $u_1$ on any $B$-band-respecting run must be close to both $\ker \Vec{n}_1$ and $\ker \Vec{n}_2$, as illustrated in~\cref{geo:fig:plane-slice}.
Thus we may restrict the hybrid set representing reachable points of $V_1$ to some affine copy of the intersection $\ker \Vec{n}_1 \cap \ker \Vec{n}_2$.
We remark that $\ker \Vec{n}_1 \cap \ker \Vec{n}_2$ is geometrically one-dimensional. 
In symbols, we now focus on the intersection 
\begin{equation} \label{eq:reach-cap-another-plane}
    \Reach_V^{q, \le B}(p(S)) \cap \{ \Vec{x} \in \NN^3 : \Inner{\Vec{n}_2, \Vec{x}} = \ell \},
\end{equation}
where $\ell$ can be any value bounded in absolute value by $B$.

In order to deal with the reachability set of the form in~(\ref{eq:reach-cap-another-plane}), we start from the analysis of geometrically 2-dimensional 3-SLPS again.
Notice that reachability set in an SLPS is essentially the solutions to an integer linear programming~\cite{DBLP:conf/lics/BlondinFGHM15}.
Intersecting this set with the affine plane $\Inner{\Vec{n}_2, \Vec{x}} = \ell$ merely introduces an additional  linear constraint.
The two affine planes intersect in a line because their normal vectors $\Vec{n}_1$ and $\Vec{n}_2$ are nonparallel.
The reachable points on that line can be captured by a finite union of \emph{arithmetic sets} $\Vec{t} + \Vec{p}^{\le K}$, which are special cases of hybrid sets whose periods have rank at most 1.
Formally, an arithmetic set has the form $\Vec{t} + \Vec{p}^{\le K}$ where $\Vec{t}, \Vec{p} \in \NN^3$ and $K \in \NN \cup \{\infty\}$. 
It contains exactly the vectors of the form $\Vec{t} + k\Vec{p}$ where $k \in \NN$ and $k \le K$.
The corresponding representation lemmas for 3-SLPS is stated as follows.

\begin{restatable}{lemma}{SLPSArithmeticSlice}\label{slps:arithmetic-slice}
    Let $\Vec{n}_1,\Vec{n}_2\in\ZZ^3$ be nonparallel nonzero vectors, let $\ell\in\ZZ$, and put $N=\max\{\norm{\Vec{n}_1},\norm{\Vec{n}_2}\}$.
    Let $\Lambda$ be a $3$-SLPS with $\CycleSpace(\Lambda)\subseteq\ker\Vec{n}_1$, and let $S=\Vec{s}+\Hybrid{P}{\Vec{w}}{K}$ be a hybrid set with $P\subseteq\ker\Vec{n}_1$.
    Then the set
    \[
        \Reach_\Lambda(S)\cap\{\Vec{x}\in\NN^3:\Inner{\Vec{n}_2,\Vec{x}}=\ell\}
    \]
    is a finite union of arithmetic sets $\Vec{t}+\Arith{\Vec{d}}{K'}$ with $\Vec{d}\in\ker\Vec{n}_1\cap\ker\Vec{n}_2$, each rendering true the following: 
    \[
       \norm{\Vec{t}}\le\PolyF{\norm{\Lambda},\norm{P},N}\cdot(\norm{\Vec{s}}+|\Lambda|+|\ell|+1)
       \text{ and } \norm{\Vec{d}}\le\PolyF{\norm{\Lambda},\norm{P},N}.
    \]
    Moreover, if $\Rank(P)\le1$, the second inequality can be strengthened to $\norm{\Vec{d}}\le\PolyF{\norm{\Lambda},N}\cdot(\norm{P}+1)$.
\end{restatable}

This lemma generalizes to geometrically 2-dimensional 3-VASS easily. We omit its statement here, and refer the reader to~\cref{geo:arithmetic-slice}.
We mention that similar to~\cref{geo:hybrid-propagation}, 
the bounds of the arithmetic-set representation depend separately on the individual component sizes and bridge norms (the number $M$ defined in~\cref{eq:M-of-geo-2d-3-vass}), and on the number of components.

Finally, we move on to band-respecting reachability sets of uniform half-space 3-VASS.
By encoding the bounded inner product with the normal vector, we obtain a geometrically 2-dimensional 3-VASS where the size of each component is bounded by the original VASS.

\begin{restatable}{lemma}{UniformHalfSpaceArithmeticSlice}\label{lem:uniform-half-space-arithmetic-slice}
    Let $V$, $\Vec{n}$ be as in~\cref{lem:uniform-half-space-hybrid}, and let $B\in\NN$.
    Let $S = \Vec{s} + \Hybrid{P}{\Vec{w}}{K}$ be a hybrid set such that $P \subseteq \ker \Vec{n}$.
    Let $\Vec{m}\in\ZZ^3$ be nonzero and nonparallel to $\Vec{n}$, let $\ell\in\ZZ$, and put $N=\max\{\norm{\Vec{n}},\norm{\Vec{m}}\}$.
    For every pair of states $p,q$ of $V$, the set
    \[
        \Reach_V^{q,\le B}(p(S))\cap\{\Vec{x}\in\NN^3:\Inner{\Vec{m},\Vec{x}}=\ell\}
    \]
    is a finite union of arithmetic sets $\Vec{t}+\Arith{\Vec{d}}{K'}$ with $\Vec{d}\in\ker\Vec{n}\cap\ker\Vec{m}$, each rendering true the following. 
    \[
        \norm{\Vec{t}}\le\PolyF{\Size(V),\norm{P},N}\cdot(\norm{\Vec{s}}+B+|\ell|+1)
        \text{ and } \norm{\Vec{d}}\le\PolyF{\Size(V),\norm{P},N}.
    \]
    If $\Rank(P)\le1$, the second inequality can be strengthened to $\norm{\Vec{d}}\le\PolyF{\Size(V),N}\cdot(\norm{P}+1)$.
\end{restatable}

\paragraph{LEP for Band-Respecting Reachability in Half-Space 3-VASS.}
Now we are at the stage to handle a general half-space 3-VASS.
Consider such a VASS $V = (V_1) u_1 (V_2) u_2 \cdots u_{k-1} (V_k)$.
Let $\tilde{\Vec{n}} = \Vec{n}_1, \Vec{n}_2, \ldots, \Vec{n}_k$ be nonzero normal vectors to cycle cones of the components.
We may group neighboring components that have parallel normal vectors and split $V$ into several uniform half-space 3-VASS.
Choose indices $0=i_0<\cdots<i_\ell=k$ so that each sub-VASS
\begin{equation*}
    U_j := (V_{i_{j-1}+1})u_{i_{j-1}+1}(V_{i_{j-1}+2})\cdots u_{i_j-1}(V_{i_j}),
    \qquad j=1,\ldots,\ell,
\end{equation*}
is a uniform half-space $3$-VASS with respect to the given normals, and $\Vec{n}_{i_j}$ and $\Vec{n}_{i_j+1}$ are nonparallel for every $j<\ell$.
Now we have $V=(U_1)e_1(U_2)\cdots e_{\ell-1}(U_\ell)$ where $e_{j} := u_{i_j}$.
We handle the VASSes $U_1, \ldots, U_\ell$ one by one.

Suppose we care about configurations reachable from $p(S)$ by some $B$-band-respecting run, where $S$ is a hybrid set whose periods lie in $\ker \Vec{n}_1$, and $p$ is a state in $V_1$.
When $\ell\ge2$, write $e_1=(s_1,\Vec{c}_1,r_1)$ and fix $b\in[-B,B]$ as the value of the inner product with $\Vec{n}_{i_1+1}$ immediately after $e_1$. By~\cref{lem:uniform-half-space-arithmetic-slice}, the set
\begin{equation*}
    \Reach_{U_1}^{s_1,\le B}(p(S))\cap
    \{\Vec{x}\in\NN^3:\Inner{\Vec{n}_{i_1+1},\Vec{x}}=b-\Inner{\Vec{n}_{i_1+1},\Vec{c}_1}\}
\end{equation*}
is a finite union of arithmetic sets $\Vec{t}_1+\Arith{\Vec{d}_1}{K_1}$.
Now we move on to $U_2$. The source is an arithmetic set and thus can be viewed as a hybrid set whose periods have rank at most $1$. Thus the norm of the period given by \cref{lem:uniform-half-space-arithmetic-slice} grows linearly in $\norm{\Vec{d}_1}$.
Iterating this procedure through $U_2, U_3, \ldots, U_{\ell - 1}$, we note that the period norm of the final arithmetic set is linear in $\norm{\Vec{d}_1}$.
Similarly, the base norm of the final arithmetic set is linear in $\norm{\Vec{s}}$.
Finally, we apply \cref{lem:uniform-half-space-hybrid} to analyze the last uniform VASS $U_\ell$ as there is no additional inner-product constraint at the end.
In this way, we represent the band-respecting reachability set of the whole VASS $V$ as a finite union of hybrid sets.

\begin{restatable}{lemma}{HalfSpaceHybrid}\label{lem:half-space-hybrid}
    Let $V$ be a half-space $3$-VASS with $k$ components and normal vectors $\Vec{n}_1,\ldots,\Vec{n}_k$.
    Let $B\in\NN$, and let $S=\Vec{s}+\Hybrid{P}{\Vec{w}}{K}$ be a hybrid set with $P\subseteq\ker\Vec{n}_1$.
    Put $N=\Size(V)+\max_{i\in[k]}\norm{\Vec{n}_i}$.
    For every state $p$ in $V_1$ and every state $q$ in $V_k$, the set $\Reach_V^{q,\le B}(p(S))$ is a finite union of hybrid sets $H=\Vec{t}+\Hybrid{R}{\Vec{w}'}{K'}$ with $R\subseteq\ker\Vec{n}_k$, each rendering true the following.
    \begin{eqnarray*}
            \norm{\Vec{t}} &\le& \PolyF{N, \norm{P}}^{k^2}(\norm{\Vec{s}}+B+1), \\
            \norm{R} &\le& \PolyF{N, \norm{P}}^{k},\\
            \norm{\Vec{w}'} &\le& \PolyF{N, \norm{P}}^{k}(\norm{\Vec{w}}+1).
    \end{eqnarray*}
\end{restatable}

This lemma is crucial to establishing LEP for band-respecting runs in half-space 3-VASS, which we state below.

\begin{restatable}{theorem}{BandedHalfSpaceLEP}
    \label{thm:banded_half_space_lep}
    Let $V$ be a half-space $3$-VASS with $k$ components and normal vectors $\Vec{n}_1,\ldots,\Vec{n}_k$.
    Let $B\in\NN$,
    and let $S = \Vec{s} + \Hybrid{P}{\Vec{w}}{K}$ and $H = \Vec{t} + \Hybrid{R}{\Vec{w}'}{K'}$ be two hybrid sets.
    Put $N=\Size(V)+\max_{i\in[k]}\norm{\Vec{n}_i}$.
    For every state $p$ in $V_1$ and every state $q$ in $V_k$,
    if there is a $B$-band-respecting run $p(S) \xrightarrow{*} q(H)$, then there are endpoints $\Vec{x}\in S,\Vec{y}\in H$ and a $B$-band-respecting run $\pi$ between them such that
    \begin{align*}
        \norm{\Vec{x}}+\norm{\Vec{y}}+1&\le \PolyF{N, \norm{P}, \norm{R}}^{k^2}(\norm{\Vec{s}} + \norm{\Vec{t}}+B+1),\\
        |\pi|&\le \PolyF{N, \norm{P}, \norm{R}}^{k^3} \cdot \PolyF{(\norm{\Vec{s}} + \norm{\Vec{t}}+B+1)}.
    \end{align*}
\end{restatable}

Here the periods in $P$ and $R$ are not necessarily contained in $\ker\Vec{n}_1$ and $\ker\Vec{n}_k$, respectively.
Notice that the source and target of any $B$-band-respecting run have inner products with $\Vec{n}_1$ and $\Vec{n}_k$ in $[-B,B]$, respectively.
Hence we may express these inner-product constraints as linear equations and solve them using~\cref{lem:linear_system}, which provides hybrid-set representations whose periods lie in $\ker\Vec{n}_1$ and $\ker\Vec{n}_k$, respectively.
This makes it eligible to invoke~\cref{lem:half-space-hybrid}, which requires periods to be orthogonal to the normal vector.
Applying to the source $p(S)$, this lemma gives hybrid-set $H'$ characterizing the reachability sets at state $q$.
The intersection $H \cap H'$ can be captured by a system of linear inequalities.
Now~\cref{lem:linear_system} gives a concrete target $\Vec{y}\in H$ whose norm satisfies the desired bound.
We separate this result as follows.

\begin{restatable}{lemma}{HybridSetIntersection}
    \label{lem:hybrid_set_intersection}
    Let $H=\Vec{t}+\Hybrid{R}{\Vec{w}}{K}$ and $H'=\Vec{t}'+\Hybrid{R'}{\Vec{w}'}{K'}$ be hybrid sets in $\NN^3$.
    If $H\cap H'\ne\varnothing$, then there exists a vector $\Vec{y}\in H\cap H'$ such that
    \[
        \norm{\Vec{y}}
        \le\PolyF{\norm{R},\norm{R'}}
        \cdot(\norm{\Vec{t}}+\norm{\Vec{t}'}+1).
    \]
\end{restatable}

We then apply~\cref{lem:half-space-hybrid} in the reversed VASS with source $q(\Vec{y})$.
A similar argument finds a concrete source $\Vec{x} \in S$ whose norm also satisfies the desired bound.

It remains to bound the length of a run from $\Vec{x}$ to $\Vec{y}$. If the half-space 3-VASS has only one SCC, then it can be easily converted into a geometrically 2-dimensional 3-VASS.
We can thus apply~\cite[Corollary~6.22]{CFZ2026}, which provides a polynomial bound on the reachability distance in geometrically $2$-dimensional VASS of arbitrary dimension.

\begin{restatable}[{\cite[Corollary~6.22]{CFZ2026}}]{lemma}{GeometricRunLength} \label{lem:geometric_two_dimensional_run_length}
    Let $V$ be a geometrically 2-dimensional 3-VASS.
    For every reachable pair $p(\Vec{x}),q(\Vec{y})$ in $V$, it holds that
    \[
        \MinLen_V(p(\Vec{x}),q(\Vec{y}))\le \PolyF{\Size(V), \norm{\Vec{x}}, \norm{\Vec{y}}}.
    \]
\end{restatable}

If the half-space $3$-VASS has more than one SCC, we apply the following lemma to bound, for each bridge, the norm of the counter vector immediately after that bridge in some $B$-band-respecting run from $p(\Vec{x})$ to $q(\Vec{y})$.

\begin{restatable}{lemma}{BandedSwitchingPoint}
    \label{lem:bounded_bridge_configuration}
    Suppose that there is a $B$-band-respecting run from $p(\Vec{x})$ to $q(\Vec{y})$ in $V$, where $p, q$ are two states in $V_1$ and $V_k$, respectively.
    For every $i\in[k-1]$, let $r_i$ be the target state of $u_i$.
    Then there exists a $B$-band-respecting run
    \[
        p(\Vec{x})\xrightarrow{\pi_1}r_i(\Vec{z})
        \xrightarrow{\pi_2}q(\Vec{y}),
    \]
    where $\pi_1$ ends with $u_i$, such that
    \[
        \norm{\Vec{z}}
        \le\PolyF{N}^{k^2}
        \cdot(\norm{\Vec{x}}+\norm{\Vec{y}}+B+1).
    \]
\end{restatable}

Iterating this lemma at most $k-1$ times, we get a run from $p(\Vec{x})$ to $q(\Vec{y})$ where every sub-run inside an SCC has source and target bounded. 
Applying the single-SCC case to each $V_i$ and concatenating the resulting runs with the bridges yields the length bound $|\pi|$ in~\cref{thm:banded_half_space_lep}.

\section{Linear Endpoint Property for Class \texorpdfstring{$\Cclass_{33}$}{C33}}
\label{sec:c33_lep}

In this section, we establish the linear endpoint property for the most restricted class in~\eqref{equ:allClasses}. The main result is the following theorem.
\DiagonalClassLEP*
For an extended instance $\mathcal{V}=(V,p(X),q(Y))$, write
$X=\Vec a+P^*$ and $Y=\Vec b+R^*$.
Its augmented instance is $\mathcal{W}=(W,p(\Vec a),q(\Vec b))$,
where $W=V[+P,-R]$. For instances in $\Cclass_{33}$, the augmentation
has the following property, called \emph{diagonality} in~\cite{EXPSPACE2026}.

\begin{definition}
    A configuration $p(\Vec{a})$ of a $3$-VASS $V$ is \emph{diagonal} in $V$ if $p(\Vec{a})\reach p(\Vec{a}+\Vec{u})$ for some $\Vec{u}\ge\Vec{1}$.
    An instance $(V,s,t)$ is \emph{forward diagonal} if $s$ is diagonal in $V$, and \emph{backward diagonal} if $t$ is diagonal in $V^{\rev}$.
    It is \emph{diagonal} if it is both forward and backward diagonal.
\end{definition}

If $\mathcal{V}\in\Cclass_{33}$, the periods in each of $P$ and $R$
sum to a vector that is strictly positive in every coordinate.
The source loops in $W$ and the target loops in $W^{\rev}$ therefore
show that $\mathcal{W}$ is diagonal.
The reachability problem for diagonal $3$-VASS has been studied in detail in~\cite{CJLO2025,EXPSPACE2026}.
Both works classify instances according to the geometric properties of their sequential cones.
We adopt the same classification in our analysis.

\paragraph{Sequential Cones and Wideness.}
We first recall the notion of \emph{sequential cones} introduced by \cite{CzerwinskiLLP19}.
For sets $X_1,\ldots,X_k\subseteq\QQ^d$, their \emph{sequential cone} is defined as
\[
    \SeqCone(X_1,\ldots,X_k)
    :=\left\{
    \sum_{i=1}^k\Vec{x}_i:
    \Vec{x}_i\in\Cone(X_i)
    \text{ and }
    \sum_{j=1}^i\Vec{x}_j\ge\Vec{0}
    \text{ for every }i\in[k]
    \right\}.
\]
For a sequential $3$-VASS $V=(V_1)u_1(V_2)u_2\cdots u_{k-1}(V_k)$, its \emph{sequential cone} is defined as
\[
    \SeqCone(V):=\SeqCone(\Cone(V_1),\ldots,\Cone(V_k)).
\]
We use the terminology of~\cite{CJLO2025,EXPSPACE2026} for the following classification.
A sequential $3$-VASS $V=(V_1)u_1\cdots u_{k-1}(V_k)$ is \emph{wide} if
$\SeqCone(V)=\QQ_{\ge 0}^3$, and \emph{non-wide} otherwise.

In the wide case, we use the cycles available at the endpoints of
a diagonal instance to lift a short $\ZZ$-run to an $\NN$-run.
The wideness condition guarantees that we can choose additional cycles in each component to balance the effects of the endpoint cycles, so that the total effect of the run remains unchanged.

\begin{proposition}
    \label{prop:wide_diagonal_run_length}
    Let $V$ be a wide sequential $3$-VASS with $k$ components,
    and suppose that $(V,p(\Vec a),q(\Vec b))$ is diagonal.
    If $p(\Vec a)\reach q(\Vec b)$ in $V$, then
    \[
     \MinLen_V(p(\Vec a),q(\Vec b)) \le \PolyF{\Size(V)}^k(\norm {\Vec a}+\norm {\Vec b}+1).
    \]
\end{proposition}

The non-wide case is more involved.
We show that the original VASS $V$ is a half-space $3$-VASS and that the witnessing run is $B$-band-respecting, for a suitably chosen bound $B$.
We can then apply~\cref{thm:banded_half_space_lep}.
The details are given in~\cref{subsec:nonwide_case}.

\begin{proposition}
    \label{prop:nonwide_endpoint_and_run_bounds}
    Let $\mathcal{V}=(V,p(X),q(Y))$ be an extended instance, where $V$ is a $k$-component $3$-VASS, $X=\Vec a+P^*$ and $Y=\Vec b+R^*$.
    Let $\mathcal{W}=(W,p(\Vec a),q(\Vec b))$ be its augmented instance.
    If $p(X)\reach q(Y)$ in $V$ and $W$ is non-wide, then there are
    compatible $\Vec x\in X$ and $\Vec y\in Y$ such that
    \begin{align}
        \norm {\Vec x}+\norm {\Vec y}+1&\le \PolyF{\Size(W)}^{k^3}(\norm {\Vec a}+\norm {\Vec b}+1),\label{eq:nonwide_endpoint_bound}\\
        \MinLen_V(p(\Vec x),q(\Vec y))&\le \PolyF{\Size (W)+\norm {\Vec x}+\norm {\Vec y}+1}^{k^4}.
        \label{eq:nonwide_run_length}
    \end{align}
\end{proposition}

We remark that previous analyses of the non-wide case rely on the diagonality of the augmented instance.
In contrast, our approach does not require $\mathcal{W}$ to be diagonal.

Using~\cref{prop:wide_diagonal_run_length,prop:nonwide_endpoint_and_run_bounds}, we are able to prove~\cref{thm:c33_lep}.
\begin{proof}[Proof of~\cref{thm:c33_lep}]
    Consider a reachable extended instance $\mathcal{V}=(V,p(X),q(Y))$ in $\Cclass_{33}$, with $X=\Vec a+P^*$ and $Y=\Vec b+R^*$.
    Let $\mathcal{W}=(W,p(\Vec a),q(\Vec b))$ be its augmented instance.
    Then $\mathcal{W}$ is reachable and diagonal.
    The augmentation adds at most $|P|+|R|$ self-loops, with effect norms at most $\max\{\norm{P},\norm{R}\}$.
    Since $|P|\le(\norm{P}+1)^3$ and $|R|\le(\norm{R}+1)^3$, the size $\Size(W)$ is polynomial in $\Size(V)+\max\{1,\norm{P},\norm{R}\}$.
    Thus it suffices to prove the two bounds in~\cref{def:class-lep} with $\Size(W)$ as the size parameter.

    If $W$ is non-wide, we are done by~\cref{prop:nonwide_endpoint_and_run_bounds}.
    If $W$ is wide, apply~\cref{prop:wide_diagonal_run_length} to $\mathcal{W}$.
    A shortest run $\pi$ from $p(\Vec a)$ to $q(\Vec b)$ in $W$ then has length at most
    \[
        |\pi| \le \PolyF{\Size(W)}^k(\norm {\Vec a}+\norm {\Vec b}+1).
    \]

    Let $\Vec\lambda\in \NN^{|P|}$ and $\Vec\mu\in \NN^{|R|}$ record the numbers of occurrences of the transitions in $+P$ and $-R$ along $\pi$, respectively.
    The total number of these self-loop occurrences is at most $|\pi|$.
    Since these transitions are self-loops, we may move all transitions in $+P$ to the beginning and all transitions in $-R$ to the end.
    Let $\alpha$ and $\beta$ denote the paths formed by these transitions in $+P$ and $-R$, respectively.
    We obtain
    \[
        p(\Vec a)
        \xrightarrow{\alpha}
        p(\Vec a+P\Vec\lambda)
        \xrightarrow{\pi'}
        q(\Vec b+R\Vec\mu)
        \xrightarrow{\beta}
        q(\Vec b),
    \]
    where $\Eff(\alpha)=P\Vec\lambda$, $\Eff(\beta)=-R\Vec\mu$, and $\pi'$ is obtained from $\pi$ by deleting all transitions in $+P$ and $-R$.
    Here $P$ and $R$ are viewed as matrices whose columns are their respective period vectors.
    Moving the nonnegative transitions to the beginning and the nonpositive transitions to the end can only increase the counter values in the middle of the path.
    Thus $\pi'$ is a valid run in $V$.
    Now let $\Vec x = \Vec a + P\Vec\lambda$ and $\Vec y = \Vec b + R\Vec\mu$.
    Then $p(\Vec x)\reach q(\Vec y)$.
    Since $\Vec a\le\Vec x$ and $\Vec b\le\Vec y$, the length of the run from $p(\Vec x)$ to $q(\Vec y)$ is bounded by
    \[
        \MinLen_V(p(\Vec x),q(\Vec y)) \le |\pi'|\le \PolyF{\Size(W)}^k(\norm {\Vec a}+\norm {\Vec b}+1)\le \PolyF{\Size(W)+\norm {\Vec x}+\norm {\Vec y}+1}^{k+1}.
    \]
    Moreover, we have $\Vec x\in X$ and $\Vec y\in Y$ since $P\Vec\lambda\in P^*$ and $R\Vec\mu\in R^*$.
    Each moved loop contributes at most $\Size(W)$ to the sum of the endpoint norms, so
    \[
        \begin{aligned}
            \norm {\Vec x}+\norm {\Vec y}+1&\le \norm {\Vec a}+\norm {\Vec b}+1 + \norm{P\Vec{\lambda}}+\norm{R\Vec{\mu}}\le \norm {\Vec a}+\norm {\Vec b}+1 +\Size(W) |\pi|
            \\&\le (\norm {\Vec a}+\norm {\Vec b}+1)(1+\Size(W)\cdot\PolyF{\Size(W)}^k)\\
            &\le \PolyF{\Size(W)}^{k+1}(\norm {\Vec a}+\norm {\Vec b}+1).
        \end{aligned}
    \]
    Here we emphasize again that $\Size(W)$ is polynomial in $\Size(V)+\max\{1,\norm{P},\norm{R}\}$.
    Hence we have established LEP in the wide case.
\end{proof}

\subsection{The Wide Case}
\label{subsec:wide_case}

We now prove~\cref{prop:wide_diagonal_run_length}. The proof idea is quite straightforward: we show the existence of a short $\ZZ$-run and then demonstrate how the $\ZZ$-run is lifted to an $\NN$-run.
Proposition~4.11 of~\cite{JACM2021} provides an LPS representation of $\ZZ$-reachability.
Combining this result with~\cref{lem:linear_system}, we obtain the following bound on the length of $\ZZ$-runs.
We give its proof in~\cref{app:c33_lep}.

\begin{restatable}{proposition}{ShortIntegerRun}
    \label{prop:short_integer_run}
    Let $V$ be a $d$-VASS with $d$ understood as a fixed parameter.
    If $p(\Vec a)\reach q(\Vec b)$ in $V$,
    then there is a $\ZZ$-run $\sigma$ with $p(\Vec a)\xrightarrow{\sigma}_\ZZ q(\Vec b)$ and
    \[
        |\sigma|\le \PolyF{\Size(V)}(\norm{\Vec a}+\norm{\Vec b}+1).
    \]
\end{restatable}

The $\ZZ$-run obtained in \cref{prop:short_integer_run} may not be a valid $\NN$-run. 
We lift it to an $\NN$-run by first inserting pumping cycles at its endpoints.
To obtain the LEP bound, these cycles must have lengths bounded solely in terms of $\Size(V)$, independently of the endpoint configurations.
We show that diagonality guarantees the existence of such short pumping cycles.

\begin{restatable}{lemma}{Shortpumpcycle}
    \label{lem:short_pumping_cycle}
    Let $p(\Vec{a})$ be a diagonal configuration in a given $3$-VASS $V$.
    Then there exists a cycle $\alpha$ at state $p$ with $|\alpha| \le \PolyF{\Size(V)}$ such that $p(\Vec a) \xrightarrow{\alpha} p(\Vec a+\Vec u)$ for some $\Vec u \ge \Vec 1$. 
\end{restatable}

With~\cref{lem:linear_system,lem:short_pumping_cycle} in hand, the proof of~\cref{prop:wide_diagonal_run_length} follows essentially the argument of~\cite{CJLO2025}.

\begin{proof}[Proof of~\cref{prop:wide_diagonal_run_length}]
    Assume that $s=p(\Vec a)$ and $t=q(\Vec b)$. Let $h_1,h_2$ be the fixed polynomials given in~\cref{prop:short_integer_run,lem:short_pumping_cycle}. 
    By~\cref{prop:short_integer_run} there exists a $\ZZ$-run $\sigma$ from $p(\Vec a)$ to $q(\Vec b)$ with $|\sigma|\le h_1(\Size(V))(\norm {\Vec a}+\norm {\Vec b}+1)$.
    Decompose $\sigma$ as $\sigma=\sigma_1u_1\sigma_2u_2\cdots u_{k-1}\sigma_k$ where $\sigma_i$ lies entirely within $V_i$ and $u_i$ is a transition that goes from $V_i$ to $V_{i+1}$.
    This gives the following sequence.
    \[
        p(\Vec a)=s=s_1
        \xrightarrow{\sigma_1}_{\ZZ}t_1
        \xrightarrow{u_1}_{\ZZ}s_2
        \;\cdots\;
        t_{k-1}
        \xrightarrow{u_{k-1}}_{\ZZ}s_k
        \xrightarrow{\sigma_k}_{\ZZ}t_k=t=q(\Vec b).
    \]
    Since $(V,s,t)$ is diagonal, by~\cref{lem:short_pumping_cycle} there exist $\alpha,\beta$ with $\Eff(\alpha)\ge \Vec 1, \Eff(\beta)\le -\Vec 1$,
    \[
        p(\Vec a)\xrightarrow{\alpha} p(\Vec a+\Eff(\alpha))\text{ and }q(\Vec b-\Eff(\beta))\xrightarrow{\beta} q(\Vec b).
    \]
    Both $|\alpha|$ and $|\beta|$ are bounded by $h_2(\Size(V))$, here $f$ is the fixed polynomial in~\cref{lem:short_pumping_cycle}.
    Repeating the cycle $\alpha$ can raise all counter values as high as necessary.
    Dually, repeating $\beta$ can raise the counter values when traversed backward.
    We seek additional cycles that offset the effect difference of $\alpha,\beta$ while maintaining positivity on the run.
    To show this, let $\theta_{i,1},\ldots,\theta_{i,m_i}$ be all simple cycles with distinct effects in $V_i$, and $D_i$ be the matrix whose $j$-th column is $\Eff(\theta_{i,j})$. Recall for each $i$, $V_i=(Q_i,T_i)$. Hence the norm of the effect of simple cycle in $V_i$ is bounded by $|Q_i|\cdot\norm T_i$. 
    Clearly we have for every $i\in [k]$,
    \[
        \Rank(D_i)\le 3,\quad \norm{D_i}\le |Q|\cdot\norm T\leq \Size(V)^2, \quad m_i\le (2|Q|\cdot\norm T+1)^3\leq \Size(V)^7.
    \]
    For each $V_i$, let $\theta_i$ be a cycle that begins at the entrance state of $V_i$ and visits all the states in $V_i$.
    The cycle is such that $|\theta_i|\le |Q_i|^2$ and consequently $\norm{\Eff(\theta_i)}\le |Q_i|^2{\cdot}\|T_i\|\leq\Size(V)^3$.
    Now consider the system:
    \[
        \begin{aligned}
            \Eff(\alpha) x + \sum_{i=1}^k D_i\Vec\lambda_i +\sum_{i=1}^k \Eff(\theta_i) +\Eff(\beta)y &=\Vec 0,\\
             \Eff(\alpha) x+\sum_{i=1}^j D_i\Vec\lambda_i+\sum_{i=1}^j \Eff(\theta_i)&\ge \Vec 1 \quad \text{for every $0\le j\le k$.}
        \end{aligned}
    \]
    Since $V$ is wide, the above system is feasible. Now let $g$ be a fixed polynomial such that \(g(x)\geq \max\{h_1(x),xh_2(x),x^3\}\).
    By~\cref{lem:linear_system}, there exists a non-negative solution $x_{\alpha},y_\beta,\Vec\lambda_0$ satisfying
    \[
        |x_\alpha|, |y_\beta|, \norm{\Vec{\lambda}_0} \le (3k+1)\cdot g(\Size(V))^k\le \Size(V)\cdot g(\Size(V))^k,
    \]
    where $\Vec\lambda_0=(\Vec\lambda_{0,1},\ldots,\Vec\lambda_{0,k})$, and $\Vec\lambda_{0,i}$ is a sequence of variables that match the columns of $D_i$.
    For each $i$, construct a closed path $\gamma_i$ from $\theta_i$ by adjoining $\Vec\lambda_{0,i}(j)$ copies of $\theta_{i,j}$ in $\theta_i$ at the place where $\theta_i$ first meets $\theta_{i,j}$.
    Clearly $\Eff(\gamma_i)=\Eff(\theta_i)+D_i\Vec\lambda_{0,i}$, and moreover
    \[
        |\gamma_i|
        \le |\theta_i| +\sum_{j=1}^{m_i}\Vec\lambda_{0,i}(j)|\theta_{i,j}|
        \le |Q|^2+|Q|m_i\norm{\Vec\lambda_0}
        \le \Size(V)^8\cdot g(\Size(V))^k.
    \]
    Let $\delta=\norm{\Drop(\sigma)}$ and $h=\max_{1\le i\le k}\norm{\Drop(\gamma_i)} + \max_{1\le i\le k}\norm{\Eff(\gamma_i)}$ and $m=\delta+h+1$. $m$ is bounded by:
\[
\begin{aligned}
    m &\leq \Size(V) h_1(\Size(V))(\norm{\Vec a}+\norm{\Vec b}+1)
          + \Size(V)^9\cdot g(\Size(V))^k+1\\
      &\leq \Size(V)^9\cdot g(\Size(V))^k
          (\norm{\Vec a}+\norm{\Vec b}+1).
\end{aligned}
\]
    Construct the path
    \[
        \sigma'
        =
        \alpha^{mx_\alpha}
        \gamma_1^m\sigma_1u_1
        \gamma_2^m\sigma_2u_2
        \cdots
        u_{k-1}\gamma_k^m\sigma_k
        \beta^{my_\beta}.
    \]
    The total effect of the inserted cycles is
    \[
        m\left(
            x_\alpha\Eff(\alpha)
            +\sum_{i=1}^k\Eff(\gamma_i)
            +y_\beta\Eff(\beta)
        \right)=\Vec0.
    \]
    Thus $\sigma'$ is also a $\ZZ$-run from $s$ to $t$.
    We now verify that $\sigma'$ is an $\NN$-run.
    By monotonicity, both $\alpha$ and $\beta$ can be repeated $mx_\alpha$ and $my_\beta$ times starting from $p(\Vec a)$ and $q(\Vec b-my_\beta\Eff(\beta))$, respectively.
    In $\sigma'$, every configuration along $\sigma_i$ and its following bridge is shifted by $m(x_\alpha\Eff(\alpha)+\sum_{j=1}^i\Eff(\gamma_j))$.
    After the completion of $\gamma_i^m$, the counter vector is at least
    \[
        -\Drop(\sigma)+m(x_\alpha\Eff(\alpha)+\sum_{j=1}^i\Eff(\gamma_j)) \geq -\delta\Vec 1+ m\Vec 1 =(h+1)\Vec 1.
    \]
    It remains to check that $\gamma_1^m,\ldots,\gamma_k^m$ stay completely in $\NN^3$.
    Let $s\xrightarrow{\alpha^{mx_\alpha} \gamma_1^m\sigma_1u_1 \cdots \gamma_j^m\sigma_ju_{j}}_{\ZZ} p_j(\Vec z_j)\xrightarrow{\gamma_{j+1}^m}_{\ZZ}p_j(\Vec z'_j)$.
    We have the following inequalities.
    \[
        \begin{aligned}
            \Vec z_j &\ge -\Drop(\sigma) + m(x_\alpha\Eff(\alpha)+\sum_{i=1}^j\Eff(\gamma_i)) \ge (h+1)\Vec 1\ge \Drop(\gamma_{j+1}),\\
            \Vec z'_j &\ge -\Drop(\sigma) + m(x_\alpha\Eff(\alpha)+\sum_{i=1}^{j+1}\Eff(\gamma_i)) \ge (h+1)\Vec 1 \ge \Drop(\gamma_{j+1}) + \Eff(\gamma_{j+1}).
        \end{aligned}
    \]
    This means we can fire the first copy and the last copy of $\gamma_{j+1}$. Hence $\gamma_{j+1}^m$ induces an $\NN$-run from $p_j(\Vec z_j)$ due to the monotonicity. 
    Finally, the length of $\sigma'$ is bounded by:
    \[
        \begin{aligned}
            |\sigma'|
            &=|\sigma|
              +m\left(
                  x_\alpha|\alpha|
                  +\sum_{i=1}^k|\gamma_i|
                  +y_\beta|\beta|
                \right) \\
            &\le \left(h_1(\Size(V))+\Size(V)^9(\Size(V)^9+2h_2(\Size(V))\right)g(\Size(V))^k(\norm{\Vec a}+\norm{\Vec b}+1)\\
            &= \PolyF{\Size(V)}^k(\norm{\Vec a}+\norm{\Vec b}+1) .
        \end{aligned}
    \]
    This completes the proof.
\end{proof}
\subsection{The Non-Wide Case}
\label{subsec:nonwide_case}
In this section we prove~\cref{prop:nonwide_endpoint_and_run_bounds}. Following the
geometric approach of~\cite{EXPSPACE2026}, we use two properties of sequential cones. The first property is that the vector occurring in any configuration in any run cannot be far away from $\SeqCone(V)$. This property is originally proved for diagonal 3-VASS~\cite{EXPSPACE2026}. 
We now generalize it to all 3-VASS.
\begin{restatable}{lemma}{Distancebound}
    \label{lem:sequential_cone_distance}
    For a run from $p(\Vec a)$ to $q(\Vec z)$, there exists $\Vec c\in\SeqCone(V)$ rendering true the inequality
    \[\norm{\Vec z-\Vec c}\le \PolyF{\Size(V)}^k(\norm {\Vec a}+1).\] 
\end{restatable}

The second property is that the non-wideness allows one to find a nonzero vector $\Vec n_i$, for every $i\in[k]$,
that weakly separates $\SeqCone(V_1,\ldots,V_i)$ from
$\SeqCone(V_k^{\rev},\ldots,V_i^{\rev})$. 
For $\Vec{n}\in\QQ^d$, $X\subseteq\QQ^d$, and $\bowtie\;\in\{=,\ge,\le\}$, we write $\Inner{\Vec{n},X}\bowtie 0$ if $\Inner{\Vec{n},\Vec{x}}\bowtie 0$ for every $\Vec{x}\in X$.

\begin{restatable}{lemma}{Separatevector}
    \label{lem:separating_normal}
If $V$ is non-wide, then for each $i\in[k]$ there exists a nonzero vector $\Vec n_i$ with $\norm{\Vec n_i}\le \PolyF{\Size(V)}^k$ rendering true the following statements. 
\begin{enumerate}
    \item $\Inner{\Vec n_i,\Cone(V_i)}\ge 0$.
    \item $\Inner{\Vec n_i,\SeqCone(V_1,\ldots,V_{i-1})}\ge0$ and $\Inner{\Vec n_i,\SeqCone(V_k^{\rev},\ldots,V_{i+1}^{\rev})}\le0$.
\end{enumerate}
\end{restatable}

Now consider a configuration $r(\Vec z)$ in $V_i$ along a run
from $p(\Vec a)$ to $q(\Vec b)$. Applying the distance bound both from the sequential cone and the reversed sequential cone, we can finally obtain a common bandwidth $B$ for every run from $p(\Vec a)$ to $q(\Vec b)$, with $B$ bounded linearly in
$\norm{\Vec a}+\norm{\Vec b}+1$.

\begin{restatable}{corollary}{Corbands}
 \label{cor:nonwide_run_band}
If $V$ is non-wide, then there exists a bound $B$, and for every $i$ there exists a normal vector $\Vec n_i$ rendering true the following statements. 
\begin{enumerate}
\item $\norm{\Vec n_i} \le \PolyF{\Size(V)}^k$ and $B\le\PolyF{\Size(V)}^k(\norm{\Vec a}+\norm{\Vec b}+1)$.
\item $\Inner{\Vec n_i,\Cone(V_i)}\ge 0$ for $i\in[k]$.
\item For any run $p(\Vec a)\xrightarrow{\pi}q(\Vec b)$, any $i\in[k]$, and any configuration $r(\Vec z)$ in $\pi$ that appears in $V_i$, the inequality $|\Inner{\Vec n_i,\Vec z}|\le B$ is valid.
\end{enumerate}   
\end{restatable}

Now we are ready to prove~\cref{prop:nonwide_endpoint_and_run_bounds}:
\begin{proof}[Proof of~\cref{prop:nonwide_endpoint_and_run_bounds}]
    Let $\mathcal{V}=(V,p(X),q(Y))$ and $\mathcal{W}=(W,p(\Vec a),q(\Vec b))$ be as in the proposition, with $W=V[+P,-R]$.
    The added self-loops preserve the SCC state sets and the bridges, so $W=(W_1)u_1\cdots u_{k-1}(W_k)$, where $V_i$ is a sub-VASS of $W_i$.
    Choose a run $\rho$ in $V$ from $p(\Vec x_0)$ to $q(\Vec y_0)$, where $\Vec x_0\in X$ and $\Vec y_0\in Y$.
    Prepending the corresponding $+P$ loops at $p$ and appending the corresponding $-R$ loops at $q$ gives the run
    \[
        p(\Vec a)
        \reach p(\Vec x_0)
        \xrightarrow{\rho}q(\Vec y_0)
        \reach q(\Vec b)
    \]
    in $W$.
    Since $W$ is non-wide, applying~\cref{cor:nonwide_run_band} to $\mathcal{W}$ gives nonzero integer vectors $\Vec n_1,\ldots,\Vec n_k$ and a common bound $B\le\PolyF{\Size(W)}^k(\norm{\Vec a}+\norm{\Vec b}+1)$ such that
    \[
        \Inner{\Vec n_i,\Cone(W_i)}\ge0,\qquad
        \norm{\Vec n_i}\le\PolyF{\Size(W)}^k.
    \]
    For every run in $W$ from $p(\Vec a)$ to $q(\Vec b)$, every configuration $r(\Vec z)$ on that run with $r$ in $W_i$ satisfies $|\Inner{\Vec n_i,\Vec z}|\le B$.
    The component state sets are the same in $V$ and $W$, so $\rho$ is $B$-band-respecting in $V$.
    Also, $\Cone(V_i)\subseteq\Cone(W_i)$ for each $i$, so $V$ is a half-space $3$-VASS with these normal vectors.
    The $+P$ loops at $p$ give $\Inner{\Vec n_1,P}\ge 0$.
    The $-R$ loops at $q$ give $\Inner{\Vec n_k,-R}\ge 0$, hence $\Inner{\Vec n_k,R}\le 0$.

    Apply~\cref{thm:banded_half_space_lep} to $V$ with the endpoint sets $X$ and $Y$, viewed as hybrid sets with only free periods.
    It gives compatible endpoints $\Vec x\in X$ and $\Vec y\in Y$ and a run $\pi$ between them in $V$ with
    \[
        \begin{aligned}
            \norm{\Vec x}+\norm{\Vec y}+1
            &\le
            \PolyF{\Size(W)}^{k^3}
            (\norm{\Vec a}+\norm{\Vec b}+1+B),\\
            |\pi|
            &\le
            \PolyF{\Size(W)}^{k^4}
            \PolyF{(\norm{\Vec a}+\norm{\Vec b}+1+B)}.
        \end{aligned}
    \]
    Since $\norm{\Vec a}+\norm{\Vec b}+1+B \le \PolyF{\Size(W)}^k(\norm{\Vec a}+\norm{\Vec b}+1)$, the first inequality gives~\eqref{eq:nonwide_endpoint_bound}.
    Using this bandwidth bound and $\norm{\Vec a}+\norm{\Vec b}+1\le\norm{\Vec x}+\norm{\Vec y}+1$ in the second inequality, we obtain
    \[
        \MinLen_V(p(\Vec x),q(\Vec y))
        \le|\pi|
        \le
        \PolyF{\Size(W)+\norm{\Vec x}+\norm{\Vec y}+1}^{k^4},
    \]
    which proves~\eqref{eq:nonwide_run_length}.
\end{proof}

\section{LEP-Reflecting Reductions}
\label{sec:reductions}
In this section, we study LEP-reflecting reductions between pumping classes.
The goal is to prove the following result stated in~\cref{sec:overview}.

\PumpingClassReductions*

For each pair $(\Cclass,\Cclass')$ in the theorem, we will build the LEP-reflecting reduction as in \cref{def:reduction-between-classes}.
An edge of the directed graph is a linear reduction from a reachable instance $\mathcal{V}$ in $\Cclass$ to another reachable instance $\mathcal{V}'$ distinct from $\mathcal{V}$.
There are three possibilities for $\mathcal{V}'$:
(i) the instance $\mathcal{V}'$ is in $\Cclass\setminus\Cclass'$ and the linear reduction must be a component-decreasing reduction;
(ii) the instance $\mathcal{V}'$ is in $\Cclass'$; and (iii) $\mathcal{V}'$ is a zero-component instance.
In the latter two cases, $\mathcal{V}'$ is called \emph{terminal}.

The construction of linear reduction is treated differently for classes $\Cclass_{ij}$ with $i=2$ and classes with $i<2$.
We shall deal with these two classes in~\cref{subsec:sources-pumping-index-two} and in~\cref{subsec:sources-pumping-index-at-most-one} respectively.

\subsection{Sources with Pumping Index Two}
\label{subsec:sources-pumping-index-two}

In this subsection, we prove \cref{thm:pumping-class-reductions} for the pairs $(\Cclass_{22},\Cclass_{23})$ and $(\Cclass_{23},\Cclass_{33})$.
Fix one of these two pairs $(\Cclass,\Cclass')$ and assume that $\Cclass'$ has LEP with a nondecreasing polynomial $f$.
We construct one-step reductions that go from instances in $\Cclass$ to terminal instances.
Fix a reachable extended instance $\mathcal{V}\in\Cclass$.
If $\mathcal{V}$ is already terminal, the reduction is vacuous.
Otherwise, write $\mathcal{V}=(V,p(X),q(Y))$, where $X=\Vec{a}+P^*$ and $Y=\Vec{b}+R^*$.
Without loss of generality, we assume $\iota(X)=2$.
Since $\mathcal{V}$ is non-terminal, $\iota(Y)=2$ when $\Cclass=\Cclass_{22}$ and $\iota(Y)=3$ when $\Cclass=\Cclass_{23}$.

\paragraph{Forward-Diagonal Case.}
\label{par:index-two-forward-diagonal}
If the augmented instance of $\mathcal{V}$ is forward diagonal, we use the following lemma, proved in \cref{app:forward-diagonal-source}.

\begin{restatable}{lemma}{ForwardDiagonalSource}
\label{lem:forward-diagonal-source}
Suppose $\mathcal{V}=(V,p(\Vec{a}+P^*),q(Y))$ is a reachable extended instance over a sequential $3$-VASS and its augmented instance is forward diagonal.
Then there is a linear reduction from $\mathcal{V}$ to $(V,p(X'),q(Y))$, where $X'=\Vec{a}+(P\cup\{\Vec{\delta}\})^*$ for some $\Vec{\delta}\ge\Vec{1}$ of norm at most $\PolyF{H}$.
\end{restatable}
Recall that $H=\Size(V)+D$.
The added period $\Vec{\delta}\ge\Vec{1}$ gives $\iota(X')=3$.
The new instance belongs to $\Cclass_{23}$ when $\Cclass=\Cclass_{22}$ and $\iota(Y)=2$, and to $\Cclass_{33}$ when $\Cclass=\Cclass_{23}$ and $\iota(Y)=3$.
In both cases, the new instance is terminal, giving the required one-step reduction.

\paragraph{The Diagonal-Avoiding Prefix.}
\label{par:index-two-diagonal-avoiding-prefix}
Suppose the augmented instance is not forward diagonal.
Since $\iota(X)=|I(X)|=2$, there is a unique coordinate $j\in[3]\setminus I(X)$.
The projection $\restr{V}{j}$ of $V$ onto $j$ is the $1$-VASS obtained by keeping the same states and replacing each transition effect $\Vec{v}$ by $\Vec{v}(j)$.
We use diagonality for configurations of $\restr{V}{j}$ in the sense of \cref{sec:c33_lep}.

Since $j\notin I(X)$, the $j$-th coordinate of every vector in $X$ is $\Vec{a}(j)$.
The assumption that the augmented instance is not forward diagonal implies the following claim.
\begin{claim}
\label{clm:source-config-non-diagonal}
$p(\Vec{a}(j))$ is not diagonal in $\restr{V}{j}$.
\end{claim}
\begin{claimproof}[Proof of \cref{clm:source-config-non-diagonal}]
Suppose $p(\Vec{a}(j))$ is diagonal in $\restr{V}{j}$.
Then there is a cycle $\alpha$ at $p$ in $V$ such that $\restr{\alpha}{j}$ is enabled at $p(\Vec{a}(j))$ in $\restr{V}{j}$ and $\Eff(\alpha)(j)\ge1$.
Since $\iota(X)=|I(X)|=2$, we can choose $\Vec{u}\in P^*$ as the sum of at most two periods, with $\Vec{u}(j)=0$ and $\Vec{u}(i)\ge1$ for $i\in I(X)$.
Let $\beta$ consist of the corresponding loops at $p$ in $V[+P,-R]$, so $\Eff(\beta)=\Vec{u}$.
The run of $\restr{\alpha}{j}$ from $p(\Vec{a}(j))$ gives $\Drop(\alpha)(j)\le\Vec{a}(j)$.
Since $\Eff(\alpha)\ge-\Drop(\alpha)$, we can choose $m=1+\norm{\Drop(\alpha)}$, which gives
\begin{equation*}
 \Vec{a}+m\Vec{u}\ge\Drop(\alpha),
 \qquad
 m\Vec{u}+\Eff(\alpha)\ge\Vec{1}.
\end{equation*}
The loops in $\beta$ have nonnegative effects, so $V[+P,-R]$ admits the run
\begin{equation*}
 p(\Vec{a})\xrightarrow{\beta^m}p(\Vec{a}+m\Vec{u})
 \xrightarrow{\alpha}p(\Vec{a}+m\Vec{u}+\Eff(\alpha)).
\end{equation*}
Since $\Eff(\beta^m\alpha)\ge\Vec{1}$, the augmented instance of $\mathcal{V}$ is forward diagonal, a contradiction.
\end{claimproof}

Fix a witness $p(\Vec{x})\xrightarrow{\pi}q(\Vec{y})$ for $\mathcal{V}$ in $V$, with $\Vec{x}\in X$ and $\Vec{y}\in Y$.
Its projection $\restr{\pi}{j}$ starts at $p(\Vec{x}(j))=p(\Vec{a}(j))$, which is not diagonal by \cref{clm:source-config-non-diagonal}.
Next we decompose the witness $\pi$ as $\pi_0\tau\pi_1$ at the first diagonal configuration of its projection, if one exists.
\begin{equation}
 \label{eq:index-two-witness-decomposition}
 p(\Vec{x})\xrightarrow{\pi_0}q_\ast(\Vec{y}_0)
 \xrightarrow{\tau}p_\ast(\Vec{x}_1)\xrightarrow{\pi_1}q(\Vec{y}).
\end{equation}
If $\restr{\pi}{j}$ visits a diagonal configuration, let $\tau$ be the transition into $p_\ast(\Vec{x}_1)$, whose projection $p_\ast(\Vec{x}_1(j))$ is the first such configuration.
In this case, we call the witness $\pi$ \emph{diagonal-reaching}.
If $\restr{\pi}{j}$ visits no diagonal configuration, we call $\pi$ \emph{diagonal-avoiding} and set $\pi_0=\pi$, $\tau=\pi_1=\varepsilon$, and $q_\ast(\Vec{y}_0)=p_\ast(\Vec{x}_1)=q(\Vec{y})$.
In both cases, we call $\pi_0$ the \emph{diagonal-avoiding prefix} of $\pi$, since $\restr{\pi_0}{j}$ visits no diagonal configuration.

Write $V=(Q,T)$.
The following claim bounds the $j$-th counter along $\pi_0$.
\begin{claim}
\label{clm:diagonal-avoiding-prefix-bound}
Every configuration $w(\Vec{z})$ along $\pi_0$ satisfies $\Vec{z}(j)\le\Vec{a}(j)+(|Q|-1)\norm{T}$.
\end{claim}
\begin{claimproof}[Proof of \cref{clm:diagonal-avoiding-prefix-bound}]
Fix a prefix $\eta$ of $\pi_0$ ending at $w(\Vec{z})$.
Delete the prefix of $\eta$ ending at the last visit to $p$. If a transition follows that visit, keep it and apply the same rule to the suffix starting at its target.
The transitions we keep then form a simple path $\eta'$ from $p$ to $w$, because each deletion leaves the state at its last visit in $\eta$.

Each deleted cycle $\gamma$ occurs along $\eta$, so $\restr{\gamma}{j}$ is enabled at a non-diagonal configuration of $\restr{V}{j}$, which also means $\Eff(\gamma)(j)\le0$.
Thus
\begin{equation*}
 \Vec{z}(j)=\Vec{a}(j)+\Eff(\eta)(j)
 \le\Vec{a}(j)+\Eff(\eta')(j)
 \le\Vec{a}(j)+(|Q|-1)\norm{T}.
\end{equation*}
\end{claimproof}

Set $B:=\Vec{a}(j)+(|Q|-1)\norm{T}$.
Then by \cref{clm:diagonal-avoiding-prefix-bound}, we can encode the $j$-th counter in the states, which is a very standard construction for VASS.
Let $\widetilde{V}=(\widetilde{Q},\widetilde{T})$ be the $3$-VASS, where
\begin{equation*}
 \begin{aligned}
  \widetilde{Q}
  &=\{(s,m)\in Q\times\{0,\ldots,B\}:s(m)\text{ is not diagonal in }\restr{V}{j}\},\\
  \widetilde{T}
  &=\bigl{\{}((s,m),\Vec{v},(t,m+\Vec{v}(j))): (s,\Vec{v},t)\in T,\,
           (s,m),(t,m+\Vec{v}(j))\in\widetilde{Q}\bigr{\}}.
 \end{aligned}
\end{equation*}
Take the sequential sub-VASS of $\widetilde{V}$ determined by the encoded run of $\pi_0$.
If $\tau\ne\varepsilon$, add a new state $\widehat{p}_\ast=(p_\ast,\Vec{x}_1(j))$ and the transition $\bigl{(}(q_\ast,\Vec{y}_0(j)),\Eff(\tau),\widehat{p}_\ast\bigr{)}$.
Otherwise, let $\widehat{p}_\ast$ be the last state of the encoded run of $\pi_0$.
Denote the resulting sequential VASS by $\widehat{V}$, with starting state $\widehat{p}=(p,\Vec{a}(j))$ and final state $\widehat{p}_\ast$.
The encoding of $\pi_0\tau$ gives a witness for $\widehat{p}(X)\reach\widehat{p}_\ast(\{\Vec{x}_1\})$ in $\widehat{V}$.
By our construction, every run in $\widehat{V}$ from $\widehat{p}(\Vec{x})$ to $\widehat{p}_\ast(\Vec{z})$ with $\Vec{x}\in X$ satisfies $\Vec{z}(j)=\Vec{x}_1(j)$ and corresponds to a run in $V$ from $p(\Vec{x})$ to $p_\ast(\Vec{z})$ of the same length.

Write $\widehat{V}=(\widehat{V}_1)\widehat{u}_1\cdots\widehat{u}_{\widehat{k}-1}(\widehat{V}_{\widehat{k}})$.
Then $\widehat{V}$ satisfies the following properties.
\begin{enumerate}[label=(\roman*),ref=\roman*]
    \item\label{item:index-two-component-count} $\widehat{k}\le |Q|(B+1)+1\le\PolyF{H}E$.
    \item\label{item:index-two-bridge-norm} For all $1\le i<\widehat{k}$, $\norm{\Eff(\widehat{u}_i)}\le\norm{T}\le\Size(V)$.
    \item\label{item:index-two-component-size} For all $i\in[\widehat{k}]$, $\Size(\widehat{V}_i)\le\Size(V)$.
    \item\label{item:index-two-cycle-space} $\CycleSpace(\widehat{V})\subseteq\ker(\Vec{e}_j)$, where $\Vec{e}_j$ denotes the $j$-th unit vector.
\end{enumerate}

Properties (\ref{item:index-two-component-count}) and (\ref{item:index-two-bridge-norm}) follow directly from the construction.
For (\ref{item:index-two-component-size}), the appended transition, if present, adds only the singleton component $\{\widehat{p}_\ast\}$, which already satisfies the size bound, so it suffices to consider the components from $\widetilde{V}$.
If $(s,m)$ and $(s,m')$ lie in one such component, the paths between them in both directions project to cycles in $\restr{V}{j}$ enabled at $s(m)$ and $s(m')$, respectively.
Since neither configuration is diagonal, their effects $m'-m$ and $m-m'$ are both nonpositive, so $m=m'$.
Thus each component contains at most one copy of each state and transition of $V$, giving the bound $\Size(\widehat{V}_i)\le\Size(V)$.
For (\ref{item:index-two-cycle-space}), each cycle starts and ends with the same label $m$, so its effect is zero in the $j$-th coordinate.

Since we also have $P\subseteq\ker(\Vec{e}_j)$, \cref{geo:hybrid-propagation} gives a finite union
\begin{equation*}
 \Reach_{\widehat{V}}^{\widehat{p}_\ast}(\widehat{p}(X))
 =\bigcup_{i=1}^{N}\mathcal{H}_i,
 \qquad \mathcal{H}_i=\Vec{c}_i+\Hybrid{P_i}{\Vec{w}_i}{K_i}.
\end{equation*}
Each $\mathcal{H}_i$ has $P_i\subseteq\ker(\Vec{e}_j)$ and satisfies
\begin{equation*}
 \norm{\Vec{c}_i}\le\PolyF{H}(\norm{\Vec{a}}+\widehat{k}+1)\le\PolyF{H}E,
 \qquad \max\{\norm{P_i},\norm{\Vec{w}_i}\}\le\PolyF{H}.
\end{equation*}
The encoded run of $\pi_0\tau$ and the correspondence between runs in $\widehat{V}$ and $V$ give
\begin{equation*}
 \Vec{x}_1\in\bigcup_{i=1}^{N}\mathcal{H}_i\subseteq\Reach_V^{p_\ast}(p(X)).
\end{equation*}
Choose $i\in[N]$ with $\Vec{x}_1\in\mathcal{H}_i$.

\paragraph{Diagonal-Avoiding Case.}
\label{par:index-two-diagonal-avoiding-witness}
If $\pi$ is a diagonal-avoiding witness, then $p_\ast=q$ and $\Vec{x}_1\in Y$, so $\mathcal{H}_i\cap Y\ne\varnothing$.
By \cref{lem:hybrid_set_intersection}, choose $\Vec{z}\in\mathcal{H}_i\cap Y$ with
\begin{equation*}
 \begin{aligned}
  \norm{\Vec{z}}+1
  &\le {\PolyF{\norm{P_i},\norm{R}}}(\norm{\Vec{c}_i}+\norm{\Vec{b}}+1)\\
  &\le\PolyF{H}(\PolyF{H}E+\norm{\Vec{b}}+1)\\
  &\le\PolyF{H}E.
 \end{aligned}
\end{equation*}
Take the zero-component instance $(V',q(\{\Vec{z}\}),q(\{\Vec{z}\}))$ on $q$, which has $\Size(V')=2$, $D'=1$, and $E'=2\norm{\Vec{z}}+1\le\PolyF{H}E$.
To lift the empty run $q(\Vec{z})\xrightarrow{\varepsilon}q(\Vec{z})$ to a run in $\mathcal{V}$ with the bounds required for a linear reduction, we use the following claim.
\begin{claim}
\label{clm:encoded-prefix-lift}
There is a constant $c$ such that for every $\Vec{z}\in\bigcup_{i=1}^{N}\mathcal{H}_i$, there are $\Vec{x}\in X$ and a run $p(\Vec{x})\xrightarrow{\eta}p_\ast(\Vec{z})$ in $V$ satisfying
\begin{equation}
 \label{eq:index-two-prefix-lift}
 \norm{\Vec{x}}+1\le\PolyF{H}(E+\norm{\Vec{z}}),
 \qquad |\eta|\le(H+E+\norm{\Vec{z}})^c.
\end{equation}
\end{claim}
\begin{claimproof}[Proof of \cref{clm:encoded-prefix-lift}]
Since $\CycleSpace(\widehat{V}^{\rev})=\CycleSpace(\widehat{V})$, \cref{geo:hybrid-propagation} gives
\begin{equation*}
 \Reach_{\widehat{V}^{\rev}}^{\widehat{p}}(\widehat{p}_\ast(\{\Vec{z}\}))
 =\bigcup_{h=1}^{N'}\mathcal{G}_h,
 \qquad \mathcal{G}_h=\Vec{d}_h+\Hybrid{R_h}{\Vec{w}'_h}{K'_h}.
\end{equation*}
Each $\mathcal{G}_h$ has $R_h\subseteq\ker(\Vec{e}_j)$ and satisfies
\begin{equation*}
 \norm{\Vec{d}_h}\le\PolyF{H}(\norm{\Vec{z}}+\widehat{k}+1)\le\PolyF{H}(E+\norm{\Vec{z}}),
 \qquad \max\{\norm{R_h},\norm{\Vec{w}'_h}\}\le\PolyF{H}.
\end{equation*}
Since $\Vec{z}\in\Reach_{\widehat{V}}^{\widehat{p}_\ast}(\widehat{p}(X))$, some $\mathcal{G}_h$ intersects $X$, and \cref{lem:hybrid_set_intersection} gives $\Vec{x}\in X\cap\mathcal{G}_h$ with
\begin{equation*}
 \begin{aligned}
  \norm{\Vec{x}}+1
  &\le {\PolyF{\norm{P},\norm{R_h}}}(\norm{\Vec{a}}+\norm{\Vec{d}_h}+1)\\
  &\le\PolyF{H}(E+\norm{\Vec{z}}).
 \end{aligned}
\end{equation*}
By \cref{lem:geometric_two_dimensional_run_length} and the size bounds on $\widehat{V}$, there is a run from $\widehat{p}(\Vec{x})$ to $\widehat{p}_\ast(\Vec{z})$ of length at most $(H+E+\norm{\Vec{z}})^c$.
The corresponding run in $V$ is the required run $\eta$.
\end{claimproof}
Applying \cref{clm:encoded-prefix-lift} at $\Vec{z}$ lifts the empty run and gives the required one-step reduction.

\paragraph{Diagonal-Reaching Case.}
\label{par:index-two-diagonal-reaching-witness}
If $\pi$ is a diagonal-reaching witness, write $\mathcal{H}=\mathcal{H}_i=\Vec{c}+\Hybrid{F_1}{\Vec{w}}{K}+F_0^*$, where $F_0$ and $F_1$ are its free and restricted periods, respectively.
The hybrid source $p_\ast(\mathcal{H})$ contains the configuration $p_\ast(\Vec{x}_1)$ along the original witness $\pi$, and this configuration projects to the first diagonal configuration $p_\ast(\Vec{x}_1(j))$ along $\restr{\pi}{j}$.
We use this diagonal configuration to construct a free period $\Vec{\delta}\ge\Vec{1}$ that gives the reduced source pumping index three and makes the reduced instance terminal.
\begin{enumerate}
    \item \textbf{Short positive cycle in $j$.}\par
    Apply \cref{lem:short_pumping_cycle} in the SCC of $p_\ast$ in the projected $1$-VASS $\restr{V}{j}$ (using three copies of its counter) to obtain a cycle enabled at the diagonal configuration $p_\ast(\Vec{x}_1(j))$.
    The corresponding cycle $\sigma$ at $p_\ast$ in $V$ satisfies $|\sigma|\le\PolyF{H}$ and $\Eff(\sigma)(j)\ge1$.
    \item \textbf{Source loops for $I(X)$.}\par
    For each $i\in I(X)$, choose a loop $\beta_{i}$ from $\{(p,\Vec{v},p):\Vec{v}\in P\}$ with $\Eff(\beta_{i})(i)\ge1$.
    Their concatenation $\beta$ gives $\Vec{u}=\Eff(\beta)\in P^*$, positive on $I(X)$, with $\Vec{u}(j)=0$ and $\norm{\Vec{u}}\le2D$.
    \item \textbf{Combination.}\par
    Set $\lambda=1+|\sigma|\Size(V)$ and $\Vec{\delta}=\lambda\Vec{u}+\Eff(\sigma)$.
    For $i\in I(X)$, $\Vec{\delta}(i)=\lambda\Vec{u}(i)+\Eff(\sigma)(i)\ge\lambda-|\sigma|\Size(V)=1$.
    We also have $\Vec{\delta}(j)=\Eff(\sigma)(j)\ge1$.
    Thus $\Vec{\delta}\ge\Vec{1}$ and $\norm{\Vec{\delta}}\le\PolyF{H}$.
\end{enumerate}

We now show that every configuration in $p_\ast(\mathcal{H}+\{\Vec{\delta}\}^*)$ can be reached from $p(X)$ by a run with the bounds required for a linear reduction.
\begin{claim}
\label{clm:positive-period-lift}
There is a constant $c$ such that for every $\Vec{z}\in\mathcal{H}+\{\Vec{\delta}\}^*$, there are $\Vec{x}'\in X$ and a run $p(\Vec{x}')\xrightarrow{\rho}p_\ast(\Vec{z})$ in $V$ satisfying
\begin{equation*}
 \norm{\Vec{x}'}+1\le\PolyF{H}(E+\norm{\Vec{z}}),
 \qquad |\rho|\le(H+E+\norm{\Vec{z}})^c.
\end{equation*}
\end{claim}
\begin{claimproof}[Proof of \cref{clm:positive-period-lift}]
Fix $\Vec{z}=\Vec{z}_0+m\Vec{\delta}$ with $\Vec{z}_0\in\mathcal{H}$ and $m\in\NN$.
We construct a run $p(\Vec{x}')\xrightarrow{\rho}p_\ast(\Vec{z})$ with $\rho=\eta\sigma^m$.
Apply \cref{clm:encoded-prefix-lift} to $\Vec{z}_0$ to obtain a run $\eta$ from $p(\Vec{x}_0)$ to $p_\ast(\Vec{z}_0)$ for some $\Vec{x}_0\in X$.
Put $\Vec{x}'=\Vec{x}_0+m\lambda\Vec{u}\in X$ and show that
\begin{equation*}
 p(\Vec{x}')\xrightarrow{\eta\sigma^m}
 p_\ast(\Vec{z}_0+m\lambda\Vec{u}+m\Eff(\sigma))=p_\ast(\Vec{z}).
\end{equation*}
By monotonicity, $p(\Vec{x}')\xrightarrow{\eta}p_\ast(\Vec{z}_0+m\lambda\Vec{u})$.
It suffices to verify that $\sigma^m$ is enabled at $p_\ast(\Vec{z}_0+m\lambda\Vec{u})$.
If the first $h$ copies of $\sigma$ have been executed, with $0\le h<m$, the counter vector is
\begin{equation*}
 \Vec{z}_0+m\lambda\Vec{u}+h\Eff(\sigma)
 =\Vec{z}_0+(m-h)\lambda\Vec{u}+h\Vec{\delta}.
\end{equation*}
Since $\Vec{z}_0(j)=\Vec{x}_1(j)$ and $\Vec{u}(j)=0$, the $j$-th coordinate is $\Vec{x}_1(j)+h\Vec{\delta}(j)\ge\Vec{x}_1(j)$.
For $i\ne j$, the $i$-th coordinate is at least $\lambda\Vec{u}(i)$, which is at least $\Drop(\sigma)(i)$ by the definition of $\lambda$.
Thus the next copy of $\sigma$ is enabled, and the whole path $\sigma^m$ is enabled.

To verify the needed bounds, note that $\norm{\Vec{z}_0},m\le\norm{\Vec{z}}$ and $\max\{\lambda\norm{\Vec{u}},|\sigma|\}\le\PolyF{H}$.
By \cref{clm:encoded-prefix-lift},
\begin{equation*}
 \begin{aligned}
 \norm{\Vec{x}'}+1
 &\le \norm{\Vec{x}_0}+1+m\lambda\norm{\Vec{u}}\\
 &\le \PolyF{H}(E+\norm{\Vec{z}}).
 \end{aligned}
\end{equation*}
Writing $c_0$ for the constant in \cref{clm:encoded-prefix-lift}, we obtain
\begin{equation*}
 \begin{aligned}
 |\rho|&=|\eta|+m|\sigma|\\
 &\le (H+E+\norm{\Vec{z}})^{c_0}+\PolyF{H}\norm{\Vec{z}}\\
 &\le (H+E+\norm{\Vec{z}})^c
 \end{aligned}
\end{equation*}
for a constant $c$, since $H+E+\norm{\Vec{z}}\ge2$.
\end{claimproof}

Let $V'$ be the suffix of $V$ starting with the SCC of $p_\ast$.
The suffix $p_\ast(\Vec{x}_1)\xrightarrow{\pi_1}q(\Vec{y})$ in \eqref{eq:index-two-witness-decomposition} shows that $p_\ast(\mathcal{H}+\{\Vec{\delta}\}^*)\reach q(Y)$ in $V'$, since $\Vec{x}_1\in\mathcal{H}+\{\Vec{\delta}\}^*$ and $\Vec{y}\in Y$.
For the linear reduction, we seek a linear subset of $\mathcal{H}+\{\Vec{\delta}\}^*$ that retains $\Vec{\delta}$ as a period, still reaches $q(Y)$, and has a base norm linear in $E$.
We use the following lemma to construct this subset, whose proof is given in \cref{app:hybrid-to-linear}.
\begin{restatable}{lemma}{HybridToLinear}
\label{lem:hybrid-to-linear}
Let $\mathcal{H}=\Vec{c}+\Hybrid{F_1}{\Vec{w}}{K}+F_0^*$ be a hybrid set in $\NN^3$ with $\Vec{w}\ge\Vec{1}$.
Put $X^+=\Vec{c}+(F_0\cup F_1)^*$ and let $\mathcal{V}^{+}=(V',r(X^+),q(Y))$ have parameters $k',H^+,E^+$.
Suppose $r(\mathcal{H})\reach q(Y)$ in $V'$ and $\mathcal{V}^{+}$ belongs to a class that has LEP with polynomial $f$.
Then there is a linear set $X'=\Vec{c}'+F_0^*\subseteq\mathcal{H}$ such that $r(X')\reach q(Y)$ in $V'$ and
\begin{equation*}
 \norm{\Vec{c}'}\le\norm{\Vec{c}}+3\norm{\Vec{w}}\norm{F_1}(H^+)^{f(k')}E^+.
\end{equation*}
\end{restatable}

Put $F=F_0\cup\{\Vec{\delta}\}$ and $\mathcal{V}^{+}=(V',p_\ast(\Vec{c}+(F\cup F_1)^*),q(Y))$ with parameters $H^+$ and $E^+$.
The period $\Vec{\delta}\ge\Vec{1}$ gives the source of $\mathcal{V}^{+}$ pumping index three.
When $\Cclass=\Cclass_{22}$, we have $\iota(Y)=2$ and $\mathcal{V}^{+}\in\Cclass_{23}$, and when $\Cclass=\Cclass_{23}$, we have $\iota(Y)=3$ and $\mathcal{V}^{+}\in\Cclass_{33}$.
Thus $\mathcal{V}^{+}$ belongs to $\Cclass'$, which has LEP with polynomial $f$ by the hypothesis of the theorem.
Applying \cref{lem:hybrid-to-linear} to $\mathcal{H}+\{\Vec{\delta}\}^*$ with free periods $F$ gives a reachable instance $\mathcal{V}'=(V',p_\ast(X'),q(Y))$, where $X'=\Vec{c}'+F^*\subseteq\mathcal{H}+\{\Vec{\delta}\}^*$.
Since $\iota(X')=3$ and the target is unchanged, $\mathcal{V}'\in\Cclass'$ is a terminal instance for both pairs.
The suffix $V'$ gives $k'\le k$ and $\Size(V')\le\Size(V)$.
The period and base bounds give $D',H^+\le\PolyF{H}$ and $E^+\le\PolyF{H}E$.
Since $k'\le k$ gives $f(k')\le f(k)$, we obtain
\begin{equation*}
 E'\le\PolyF{H}(H^+)^{f(k')}E^+\le H^{g(k)}E
\end{equation*}
for a polynomial $g$.
Since $X'\subseteq\mathcal{H}+\{\Vec{\delta}\}^*$, any witness $\pi'$ from $p_\ast(\Vec{z})$ to $q(\Vec{t})$ in $\mathcal{V}'$ lifts to $\rho\pi'$, where $\rho$ is the run given by \cref{clm:positive-period-lift} at $\Vec{z}$.
The lift keeps the target vector $\Vec{t}$ and adds $|\rho|$ transitions, so the claim gives the required endpoint and length bounds.
This gives the required one-step reduction.

Choose a polynomial $g$ and a constant $c$ that dominate the respective polynomials and length exponents in the forward-diagonal, diagonal-avoiding, and diagonal-reaching cases.
With these bounds, the union of the resulting one-step chains and the singleton chains for terminal instances witnesses $\Cclass\reduceto\Cclass'$.

\subsection{Sources with Pumping Index at Most One}
\label{subsec:sources-pumping-index-at-most-one}

In this subsection, we prove \cref{thm:pumping-class-reductions} for the pairs $(\Cclass_{00},\Cclass_{01})$, $(\Cclass_{01},\Cclass_{11})$, $(\Cclass_{11},\Cclass_{12})$, and $(\Cclass_{12},\Cclass_{22})$.
Fix one of these four pairs $(\Cclass,\Cclass')$ and assume that $\Cclass'$ has LEP with a nondecreasing polynomial $f$.
Fix a reachable extended instance $\mathcal{V}\in\Cclass$.
If $\mathcal{V}$ is already terminal, the reduction is vacuous.
Otherwise, write $\mathcal{V}=(V,p(X),q(Y))$, where $X=\Vec{a}+P^*$ and $Y=\Vec{b}+R^*$.
Without loss of generality, we assume $\iota(X)\le\iota(Y)$.
Then $\iota(X)=0$ in the first two pairs and $\iota(X)=1$ in the last two.

\paragraph{Forward-Diagonal Case.}
\label{par:axis-forward-diagonal}
If the augmented instance of $\mathcal{V}$ is forward diagonal, \cref{lem:forward-diagonal-source} gives a linear reduction from $\mathcal{V}$ to $\mathcal{V}'=(V,p(X'),q(Y))$, where $X'=\Vec{a}+(P\cup\{\Vec{\delta}\})^*$ for some $\Vec{\delta}\ge\Vec{1}$.
By definition, $\iota(X')=3$, and with the target unchanged, $\mathcal{V}'$ belongs to $\Cclass'$ for each of the four pairs.
In each case, the new instance is terminal, giving the required one-step reduction.

\paragraph{An Inner-Product Bound for the First SCC.}
\label{par:axis-first-scc-bound}
Write $V=(V_1)u_1\cdots u_{k-1}(V_k)$, with $V_1=(Q_1,T_1)$.
When the augmented instance is not forward diagonal, we treat the witness prefix in $V_1$ separately by bounding an inner product along it.
Fix a witness $p(\Vec{x})\xrightarrow{\pi}q(\Vec{y})$ for $\mathcal{V}$ in $V$, with $\Vec{x}\in X$ and $\Vec{y}\in Y$.
We decompose $\pi$ as
\begin{equation}
 \label{eq:axis-witness-decomposition}
 p(\Vec{x})\xrightarrow{\pi_0}q_1(\Vec{y}_0)
 \xrightarrow{u_1}p_2(\Vec{x}_1)\xrightarrow{\pi_1}q(\Vec{y}).
\end{equation}
If $k=1$, $V$ consists of $V_1$ alone, so we take $\pi_0=\pi$.

The following claim bounds an inner product along $\pi_0$.
\begin{claim}
\label{clm:axis-source-band}
There are $\Vec{n}\in\NN^3\setminus\{\Vec{0}\}$ and $B\in\NN$ such that $P\subseteq\ker{\Vec{n}}$ and for every configuration $w(\Vec{z})$ along $\pi_0$, we have
\begin{equation*}
 0\le\Inner{\Vec{n},\Vec{z}}\le B.
\end{equation*}
We can choose $B$ and $\Vec{n}$ so that
\begin{equation*}
 B\le\PolyF{\Size(V)}E,\qquad
 \norm{\Vec{n}}\le\PolyF{\Size(V)}.
\end{equation*}
Moreover, if $V_1$ has a cycle $\gamma$ with $\Inner{\Vec{n},\Eff(\gamma)}>0$, then $B\le\PolyF{\Size(V)}$.
\end{claim}
\begin{claimproof}[Proof of \cref{clm:axis-source-band}]
Let $U$ be $V_1$ with a loop of effect $\Vec{e}_i$ at $p$ for each $i\in I(X)$, where $\Vec{e}_i$ is the $i$-th unit vector. Then $\Size(U)\le\PolyF{\Size(V_1)}$.
We distinguish two cases according to whether the cycle cone of $U$ contains a strictly positive vector.
\begin{caselist}
 \item $\Cone(U)\cap\QQ_{>0}^3\ne\varnothing$.\par
 The construction in the proof of \cref{lem:short_pumping_cycle} gives a cycle $\gamma_w$ in $U$ at each state $w\in Q_1$ with
 \begin{equation*}
  \Eff(\gamma_w)\ge\Vec{1},\qquad |\gamma_w|\le\PolyF{\Size(U)}\le\PolyF{\Size(V_1)}.
 \end{equation*}
 However, the augmented instance is not forward diagonal, so there is no covering run in $U$ from $p(\Vec{a})$ to $w(\Drop(\gamma_w))$ for any $w\in Q_1$.
 Otherwise, the argument in the proof of \cref{lem:short_pumping_cycle} would give a diagonal cycle enabled at $p(\Vec{a})$ in $V[+P,-R]$.
 Put $B_0:=\max_{w\in Q_1}\norm{\Drop(\gamma_w)}\le\PolyF{\Size(V_1)}$, so no $w(B_0\Vec{1})$ is coverable from $p(\Vec{a})$ in $U$.
 Then, applying Rackoff extraction \cite[Lemma~3.3]{CFZ2026} to $U$ with $B_0$, we get a bound $B$ such that every run in $U$ from $p(\Vec{a})$ has a coordinate that stays below $B$ throughout, where $B\le\PolyF{\Size(U),B_0}\le\PolyF{\Size(V_1)}$.
 By construction, $U$ has a loop at $p$ with effect $\Vec{e}_i$ for every $i\in I(X)$, so it is obvious that there is a coordinate $j_0\in[3]\setminus I(X)$ that stays below $B$ along $\pi_0$.
 Take $\Vec{n}=\Vec{e}_{j_0}$, so $P\subseteq\ker{\Vec{n}}$.

 \item $\Cone(U)\cap\QQ_{>0}^3=\varnothing$.\par
 Let $A$ be the matrix whose columns are the distinct simple-cycle effects of $U$.
 Each simple cycle has at most $|Q_1|$ transitions, so each column of $A$ has norm at most $|Q_1|\Size(U)$.
 Since $A\Vec{\lambda}\ge\Vec{1}$ has no nonnegative solution, Farkas' lemma gives $\Vec{n}\in\QQ_{\ge0}^3$ such that
 \begin{equation*}
  A^{\mathsf{T}}\Vec{n}\le\Vec{0},\qquad \Inner{\Vec{1},\Vec{n}}>0.
 \end{equation*}
 After clearing denominators, we apply \cref{lem:linear_system} to $A^{\mathsf{T}}\Vec{n}\le\Vec{0}$ and $\Inner{\Vec{1},\Vec{n}}\ge1$ to obtain a nonnegative integer solution with $\norm{\Vec{n}}\le\PolyF{\Size(V_1)}$.
 For each $i\in I(X)$, the column of $A$ for the loop we added at $p$ with effect $\Vec{e}_i$ gives $\Vec{n}(i)=0$, so $P\subseteq\ker{\Vec{n}}$.
 Fix a prefix $\eta$ of $\pi_0$ from $p(\Vec{x})$ to $w(\Vec{z})$, with $\Vec{x}\in X$.
 Since $P\subseteq\ker{\Vec{n}}$, we have $\Inner{\Vec{n},\Vec{x}}=\Inner{\Vec{n},\Vec{a}}$.
 Deleting simple cycles from $\eta$ gives a simple path $\eta'$ from $p$ to $w$ with at most $|Q_1|-1$ transitions.
 Since $\Inner{\Vec{n},\Eff(\gamma)}\le0$ for every deleted cycle $\gamma$, we have
 \begin{equation*}
  \begin{aligned}
   \Inner{\Vec{n},\Vec{z}}
   &=\Inner{\Vec{n},\Vec{a}}+\Inner{\Vec{n},\Eff(\eta)}\\
   &\le\Inner{\Vec{n},\Vec{a}}+\Inner{\Vec{n},\Eff(\eta')}\\
   &\le\Inner{\Vec{n},\Vec{a}}+3(|Q_1|-1)\norm{\Vec{n}}\Size(V_1)=:B\le\PolyF{\Size(V)}E.
  \end{aligned}
 \end{equation*}
\end{caselist}

In both cases, $B\le\PolyF{\Size(V)}E$.
Moreover, a cycle $\gamma$ in $V_1$ with $\Inner{\Vec{n},\Eff(\gamma)}>0$ can occur only in Case I, where $B\le\PolyF{\Size(V_1)}\le\PolyF{\Size(V)}$.
\end{claimproof}

\paragraph{Hybrid Representation.}
\label{par:axis-hybrid-representation}
By \cref{clm:axis-source-band}, we can encode the value $\Inner{\Vec{n},\Vec{z}}$ along $\pi_0$ in the states.
Let $\widetilde{V}=(\widetilde{Q},\widetilde{T})$ be the $3$-VASS, where
\begin{equation*}
 \begin{aligned}
  \widetilde{Q}&=Q_1\times\{0,\ldots,B\},\\
  \widetilde{T}&=\bigl{\{}((w,m),\Vec{v},(w',m+\Inner{\Vec{n},\Vec{v}}))\in\widetilde{Q}\times\ZZ^3\times\widetilde{Q}:(w,\Vec{v},w')\in T_1\bigr{\}}.
 \end{aligned}
\end{equation*}
Take the sequential sub-VASS of $\widetilde{V}$ determined by the encoded run of $\pi_0$.
If $k>1$, add a new state $\widehat{r}=(p_2,\Inner{\Vec{n},\Vec{x}_1})$ and the transition
\begin{equation*}
 \widehat{u}:=\bigl{(}(q_1,\Inner{\Vec{n},\Vec{y}_0}),\Eff(u_1),\widehat{r}\bigr{)}.
\end{equation*}
Otherwise, let $\widehat{r}$ be the last state of the encoded run of $\pi_0$.
Put $r=p_2$ if $k>1$, and set $r=q$ and $\Vec{x}_1=\Vec{y}$ if $k=1$.
Denote the resulting sequential VASS by $\widehat{V}$, with starting state $\widehat{p}=(p,\Inner{\Vec{n},\Vec{a}})$ and final state $\widehat{r}$.
The encoding of $\pi_0$, followed by $\widehat{u}$ if $k>1$, gives a witness for $\widehat{p}(X)\reach\widehat{r}(\{\Vec{x}_1\})$ in $\widehat{V}$.
By our construction, every run in $\widehat{V}$ from $\widehat{p}(\Vec{x})$ to $\widehat{r}(\Vec{z})$ with $\Vec{x}\in X$ satisfies $\Inner{\Vec{n},\Vec{z}}=\Inner{\Vec{n},\Vec{x}_1}$ and corresponds to a run in $V$ from $p(\Vec{x})$ to $r(\Vec{z})$ of the same length.

Write $\widehat{V}=(\widehat{V}_1)\widehat{u}_1\cdots\widehat{u}_{\widehat{k}-1}(\widehat{V}_{\widehat{k}})$.
Then $\widehat{V}$ satisfies the following properties.
\begin{enumerate}[label=(\roman*),ref=\roman*]
    \item\label{item:axis-component-count} $\widehat{k}\le |Q_1|(B+1)+1\le\PolyF{\Size(V)}E$.
    \item\label{item:axis-bridge-norm} For all $1\le i<\widehat{k}$, $\norm{\Eff(\widehat{u}_i)}\le\Size(V)$.
    \item\label{item:axis-component-size} For all $i\in[\widehat{k}]$, $\Size(\widehat{V}_i)\le\PolyF{\Size(V)}$.
    \item\label{item:axis-cycle-space} $\CycleSpace(\widehat{V})\subseteq\ker{\Vec{n}}$.
\end{enumerate}

Properties (\ref{item:axis-component-count}) and (\ref{item:axis-bridge-norm}) follow directly from the construction.
For (\ref{item:axis-component-size}), appending $\widehat{u}$ when $k>1$ adds only the singleton component $\{\widehat{r}\}$, which already satisfies the size bound, so it suffices to consider the components from $\widetilde{V}$.
If $V_1$ has a cycle $\gamma$ with $\Inner{\Vec{n},\Eff(\gamma)}>0$, then $B\le\PolyF{\Size(V)}$ by \cref{clm:axis-source-band}.
The entire encoding then has size polynomial in $\Size(V)$, giving $\Size(\widehat{V}_i)\le\Size(\widehat{V})\le\PolyF{\Size(V)}$.
Otherwise, $\Inner{\Vec{n},\Eff(\gamma)}\le0$ for every cycle $\gamma$ in $V_1$.
If $(w,m)$ and $(w,m')$ lie in the same component from $\widetilde{V}$, the paths between them in both directions project to cycles in $V_1$.
The inner products of their effects with $\Vec{n}$ are $m'-m$ and $m-m'$, both nonpositive, so $m=m'$.
Thus each component from $\widetilde{V}$ contains at most one copy of each state and transition of $V_1$, giving the bound $\Size(\widehat{V}_i)\le\Size(V_1)$ in this case.
For (\ref{item:axis-cycle-space}), each cycle starts and ends with the same label $m$, so the inner product of its effect with $\Vec{n}$ is zero.

Since $P\subseteq\ker{\Vec{n}}$ and $\Rank(P)\le1$, \cref{geo:hybrid-propagation} gives a finite union
\begin{equation*}
 \Reach_{\widehat{V}}^{\widehat{r}}(\widehat{p}(X))
 =\bigcup_i\mathcal{H}_i,
 \qquad \mathcal{H}_i=\Vec{c}_i+\Hybrid{P_i}{\Vec{w}_i}{K_i},
\end{equation*}
Each $\mathcal{H}_i$ has $P_i\subseteq\ker{\Vec{n}}$ and satisfies
\begin{equation*}
 \norm{\Vec{c}_i}\le\PolyF{H}(\norm{\Vec{a}}+\widehat{k}+1)\le\PolyF{H}E,
 \qquad
 \norm{P_i}\le\PolyF{\Size(V)}D,\qquad
 \norm{\Vec{w}_i}\le\PolyF{H}.
\end{equation*}
Choose $i$ with $\Vec{x}_1\in\mathcal{H}_i$ and let $\mathcal{H}=\mathcal{H}_i+P^*$.
By monotonicity and $X+P^*=X$, we have $\mathcal{H}_i+P^*\subseteq\Reach_{\widehat{V}}^{\widehat{r}}(\widehat{p}(X))$.
Write $\mathcal{H}=\Vec{c}+\Hybrid{F_1}{\Vec{w}}{K}+F_0^*$ with $P\subseteq F_0$. Then
\begin{equation*}
    \max\{\norm{F_0},\norm{F_1}\}\le\max\{\norm{P},\norm{P_i}\}\le\PolyF{\Size(V)}D.
\end{equation*}

\paragraph{Component-Decreasing Reduction.}
\label{par:axis-component-decreasing}
We now construct a component-decreasing reduction from $\mathcal{V}$, whose augmented instance is not forward diagonal, using the witness decomposition \eqref{eq:axis-witness-decomposition} and the hybrid set $\mathcal{H}$.

\begin{itemize}
 \item If $k=1$, then $r=q$ and $\Vec{x}_1\in\mathcal{H}\cap Y$.
 By \cref{lem:hybrid_set_intersection}, choose $\Vec{z}\in\mathcal{H}\cap Y$ with $\norm{\Vec{z}}+1\le\PolyF{H}E$.
 Take the zero-component instance $\mathcal{V}'=(V',q(\{\Vec{z}\}),q(\{\Vec{z}\}))$ on $q$, which has $k'=0$, $\Size(V')=2$, $D'=1$, and $E'=2\norm{\Vec{z}}+1\le\PolyF{H}E$.

 \item If $k>1$, put $V'=(V_2)u_2\cdots u_{k-1}(V_k)$.
 Since $\Vec{x}_1\in\mathcal{H}$ and $\Vec{y}\in Y$, the suffix $r(\Vec{x}_1)\xrightarrow{\pi_1}q(\Vec{y})$ in the witness decomposition \eqref{eq:axis-witness-decomposition} shows that $r(\mathcal{H})\reach q(Y)$ in $V'$.
 To construct a linear source, we choose $\Vec{z}\in\mathcal{H}$ with $r(\Vec{z})\reach q(Y)$ in $V'$ and fix its coefficients on $F_1$ to form the new base, keeping $F_0$ as the free periods.
 As in the \hyperref[par:index-two-diagonal-reaching-witness]{Diagonal-Reaching Witness Case} of the preceding subsection, we drop the bound on the total weight to obtain $X^+=\Vec{c}+(F_0\cup F_1)^*$ and set $\mathcal{V}^{+}=(V',r(X^+),q(Y))$ with parameters $H^+$ and $E^+$.
 Since $P\subseteq F_0$, we have $\iota(X^+)\ge\iota(X)$.
 \begin{itemize}
  \item If $\iota(X^+)>\iota(X)$, then $\mathcal{V}^{+}\in\Cclass'$, which has LEP with polynomial $f$.
  By \cref{lem:hybrid-to-linear}, we obtain $X'=\Vec{c}'+F_0^*\subseteq\mathcal{H}$ with $r(X')\reach q(Y)$ in $V'$.
  Since $H^+\le\PolyF{H}$, $E^+\le\PolyF{H}E$, and $k'=k-1$, the lemma gives $\norm{\Vec{c}'}\le H^{g(k)}E$ for a polynomial $g$.
  \item If $\iota(X^+)=\iota(X)$, we construct $X'$ directly.
  If $\iota(X)=0$, then $\mathcal{H}=\{\Vec{c}\}$ and we take $X'=\mathcal{H}$.
  If $\iota(X)=1$, all periods of $X^+$ lie on the axis $I(X)=\{j\}$.
  Choose $\ell\Vec{e}_j\in P$, where $\ell>0$ and $\Vec{e}_j$ is the $j$-th unit vector.
  For the vector $\Vec{x}_1$ from the original witness \eqref{eq:axis-witness-decomposition}, choose a representation in $\mathcal{H}$
  \begin{equation*}
   \Vec{x}_1=\Vec{c}+\Vec{p}+\sum_{i=1}^{m}\Vec{f}_i,
   \qquad \Vec{p}\in F_0^*,\quad \Vec{f}_i\in F_1\ (i\in[m]),
  \end{equation*}
  with $m$ minimal.
  If $m\ge\ell$, two of the $\ell+1$ prefix sums of $\Vec{f}_1(j),\ldots,\Vec{f}_\ell(j)$ have the same remainder upon division by $\ell$.
  Thus for some $0\le h<t\le\ell$,
  \begin{equation*}
   \sum_{i=h+1}^{t}\Vec{f}_i\in\{\ell\Vec{e}_j\}^*\subseteq F_0^*.
  \end{equation*}
  Moving this sum into $\Vec{p}$ still satisfies the weight bound and decreases $m$.
  Hence $m\le\ell-1$. Put $\Vec{c}'=\Vec{c}+\sum_{i=1}^{m}\Vec{f}_i$, so $\Vec{x}_1\in X'=\Vec{c}'+F_0^*\subseteq\mathcal{H}$ and
  \begin{equation*}
   \norm{\Vec{c}'}\le\norm{\Vec{c}}+m\norm{F_1}\le\norm{\Vec{c}}+(\ell-1)\norm{F_1}\le\PolyF{H}E.
  \end{equation*}
 \end{itemize}

 Take the reachable instance $\mathcal{V}'=(V',r(X'),q(Y))$.
 Since $P\subseteq F_0$ and the target is unchanged, $\mathcal{V}'$ belongs to $\Cclass$.
 The suffix and the bounds on $F_0$ and $\Vec{c}'$ give
 \begin{equation*}
  \begin{aligned}
    &k'=k-1, \qquad && \qquad \Size(V')\le\Size(V),\\
    &D'\le\PolyF{\Size(V)}D, && \qquad E'=\norm{\Vec{c}'}+\norm{\Vec{b}}+1\le H^{g(k)}E
  \end{aligned}
 \end{equation*}
 for a polynomial $g$.
\end{itemize}

Then the proof of \cref{clm:encoded-prefix-lift} can also be applied to $\widehat{V}$ with final state $\widehat{r}$, using $\ker{\Vec{n}}$ in place of $\ker(\Vec{e}_j)$.
In both cases, for any witness $r(\Vec{z})\xrightarrow{\pi'}q(\Vec{t})$ for $\mathcal{V}'$ with $\Vec{z}\in\mathcal{H}$ and $\Vec{t}\in Y$, we have some $\Vec{x}'\in X$ such that there is a run $p(\Vec{x}')\xrightarrow{\eta}r(\Vec{z})$ in $V$ with $\norm{\Vec{x}'}+1\le\PolyF{H}(E+\norm{\Vec{z}})$ and $|\eta|\le(H+E+\norm{\Vec{z}})^c$ for a constant $c$.
Then $\eta\pi'$ is a run from $p(\Vec{x}')$ to $q(\Vec{t})$ and satisfies
\begin{equation*}
 \norm{\Vec{x}'}+\norm{\Vec{t}}+1\le\PolyF{H}(E+\norm{\Vec{z}}+\norm{\Vec{t}}),
 \qquad |\eta\pi'|\le|\pi'|+(H+E+\norm{\Vec{z}}+\norm{\Vec{t}})^c.
\end{equation*}
This gives the required component-decreasing reduction.

Since we can construct a component-decreasing reduction whenever the augmented instance of $\mathcal{V}$ is not forward diagonal, iterating the reductions above from any reachable non-terminal instance in $\Cclass$ gives a finite chain ending at a terminal instance.
If we encounter a non-terminal instance whose augmented instance is forward diagonal, the next reduction takes it directly to a terminal instance.
Choose a polynomial $g$ and a constant $c$ that dominate the respective polynomials and length exponents in the forward-diagonal and component-decreasing cases.
With these bounds, the union of the resulting chains and the singleton chains for terminal instances witnesses $\Cclass\reduceto\Cclass'$.

\section{Conclusion}
\label{sec:future}

Ten years after the proof of the PSPACE-completeness of the 2-VASS reachability problem~\cite{DBLP:conf/lics/BlondinFGHM15}, a completeness result of the 3-VASS reachability problem is finally proved.
And surprisingly it is also PSPACE-complete.
The work reported in this paper continues the work of~\cite{EXPSPACE2026}; the latter is a follow-up of the pioneering work of~\cite{CJLO2025}.
The technically involved proof in this paper reveals a lot of the intrinsic properties (say LEP) of 3-VASS. 
If this work says anything about the reachability hierarchy of VASS, it is that there is unlikely a single proof that allows one to pin down all the complexity classes $\mathfrak{R}_4,\mathfrak{R}_5,\mathfrak{R}_6\cdots$.
Another angle to attack the issue is to study the reachability hierarchy of VAS (the stateless vector addition systems).
It is well-known that $d$-VASS can be simulated by $(d{+}3)$-VAS~\cite{DBLP:journals/tcs/HopcroftP79}, and recently an opposite  conversion from VAS to VASS has been built~\cite{ChenFF2026VAS}.
Knowledge about one reachability hierarchy can certainly narrow down the search space of particular complexity classes in the other hierarchy. 
At the moment, we only know that it is \PSPACE-complete for $3$-, $4$-, and $5$-VAS~\cite{KaminskiL26,CFZ2026,ChenFF2026VAS}.
\section*{AI Usage Disclosure}
\addcontentsline{toc}{section}{AI Usage Disclosure}

ChatGPT and Codex were used to assist with mathematical exploration, candidate proof generation, proof checking, and manuscript preparation. 
The authors take full responsibility for the mathematical content and correctness of this work.
\bibliography{references}
\clearpage
\appendix
\crefalias{section}{appendix}
\crefalias{subsection}{appendix}
\crefalias{subsubsection}{appendix}
\section{\texorpdfstring{Proofs for~\Cref{sec:preliminaries}}{Linear Equations and Inequalities}}
\label{app:linear_equations_and_inequalities}

In this appendix, we prove~\cref{lem:linear_system}, which decomposes the set of nonnegative integer solutions of a system of linear equations and inequalities into linear sets and bounds the representation norm.
For a matrix $A$, let $\Delta_r(A)$ denote the maximum absolute value of the determinants of all square submatrices of $A$ of order at most $r$.
We include the empty minor, whose determinant is $1$.
Throughout this appendix, we fix a linear system
\[
    A\Vec{x}=\Vec{b},\qquad
    C\Vec{x}\ge\Vec{d},\qquad
    \Vec{x}\in\NN^n,
\]
where $A\in\ZZ^{m_1\times n}$, $C\in\ZZ^{m_2\times n}$, $\Vec{b}\in\ZZ^{m_1}$, and $\Vec{d}\in\ZZ^{m_2}$.
Let $r:=\Rank(A)$ and define the combined coefficient matrix $D$ and its augmented matrix $D'$ by
\[
    D:=\begin{pmatrix}A\\ C\end{pmatrix},
    \qquad
    D':=\begin{pmatrix}A & \Vec{b}\\ C & \Vec{d}\end{pmatrix}.
\]
We establish the following result directly, from which~\cref{lem:linear_system} follows.

\begin{lemma}
    \label{lem:linear_system_delta}
    There exist finite sets $X_0,P\subseteq\NN^n$ such that
    \begin{align*}
        \{\Vec{x}\in\NN^n:A\Vec{x}=\Vec{b},\ C\Vec{x}\ge\Vec{d}\}
        &=\bigcup_{\Vec{x}_0\in X_0}(\Vec{x}_0+P^*),
        &\norm{X_0}&\le(n+1-r)\cdot\Delta_{\Rank(D')}(D'),\\
        \{\Vec{x}\in\NN^n:A\Vec{x}=\Vec{0},\ C\Vec{x}\ge\Vec{0}\}
        &=P^*,
        &\norm{P}&\le(n-r)\cdot\Delta_{\Rank(D)}(D).
    \end{align*}
\end{lemma}

Before proving the above lemma, we show how it implies~\cref{lem:linear_system}.

\begin{proof}[Proof of~\cref{lem:linear_system}]
    We first establish the following bounds on the subdeterminants of $D$ and $D'$.
    \begin{claim}
        \label{clm:subdeterminant_bounds}
        The following inequalities hold:
        \[
            \Delta_{\Rank(D)}(D)\le M,
            \qquad
            \Delta_{\Rank(D')}(D')
            \le M\cdot\max\{1,\norm{\Vec{b}},\norm{\Vec{d}}\}.
        \]
    \end{claim}
    \begin{claimproof}
        We first consider a nonsingular square submatrix
        $H=(H_1\ \cdots\ H_k)$ of $D$ of order $h$, where $H_i$ is a submatrix of $B_i$ with $h_i$ columns.
        Since the columns of $H$ are linearly independent, we have $h_i\le r_i$ for every $i\in[k]$ and $h\le\Rank(D)$.
        Expanding the determinant, we obtain
        \[
            |\det(H)|
            \le h!\prod_{i=1}^k\norm{H_i}^{h_i}
            \le (\sum_{i=1}^k r_i+1)!\prod_{i=1}^k\norm{B_i}^{r_i}
            \le M.
        \]
        This proves the first inequality.

        Now consider a nonsingular square submatrix $H'$ of $D'$ of order $h\le\Rank(D')$.
        If $H'$ does not contain the augmented column, the above bound applies directly.
        Otherwise, write $H'=(H_1\ \cdots\ H_k\ \Vec{u})$, where $H_i$ is a submatrix of $B_i$ with $h_i$ columns and $\Vec{u}$ is a restriction of the augmented column.
        Again, we have $h_i\le r_i$ for every $i\in[k]$.
        Expanding the determinant, we obtain
        \[
            \begin{aligned}
                |\det(H')|
                \le h!\norm{\Vec{u}}\prod_{i=1}^k\norm{H_i}^{h_i}\le (\sum_{i=1}^k r_i+1)!\prod_{i=1}^k\norm{B_i}^{r_i}
                \cdot\max\{\norm{\Vec{b}},\norm{\Vec{d}}\} \le M\cdot\max\{\norm{\Vec{b}},\norm{\Vec{d}}\}.
            \end{aligned}
        \]
        Combining the two cases yields the second inequality.
    \end{claimproof}
    If $\Vec{b}=\Vec 0$ and $\Vec{d}=\Vec{0}$, we take $X_0=\{\Vec{0}\}$, and the result follows from~\cref{lem:linear_system_delta,clm:subdeterminant_bounds}.
    Otherwise, $\max\{\norm{\Vec{b}},\norm{\Vec{d}}\}\ge 1$, and both desired bounds follow directly from~\cref{lem:linear_system_delta,clm:subdeterminant_bounds}.
    This completes the proof.
\end{proof}

\paragraph{Linear Equations.}
We first consider the case of systems consisting only of linear equations.

\begin{lemma}
    \label{lem:linear_equation_delta}
    There exist finite sets $X_0,P\subseteq\NN^n$ such that
    \begin{align*}
        \{\Vec{x}\in\NN^n:A\Vec{x}=\Vec{b}\}
        &=\bigcup_{\Vec{x}_0\in X_0}(\Vec{x}_0+P^*),
        &\norm{X_0}&\le(n+1-r)\cdot\Delta_r(A\ \Vec{b}),\\
        \{\Vec{x}\in\NN^n:A\Vec{x}=\Vec{0}\}
        &=P^*,
        &\norm{P}&\le(n-r)\cdot\Delta_r(A).
    \end{align*}
\end{lemma}

We establish the desired bounds using the theory of Graver bases.
For two vectors $\Vec{u},\Vec{v}\in\ZZ^n$, we write $\Vec{u}\sqsubseteq\Vec{v}$ if $\Vec{u}(i)\Vec{v}(i)\ge0$ and $|\Vec{u}(i)|\le|\Vec{v}(i)|$ for every $i\in[n]$.
The \emph{Graver basis} of an integer matrix $A\in\ZZ^{m\times n}$, denoted by $\mathcal{G}(A)$, is the set of all minimal nonzero integer solutions to $A\Vec{x}=\Vec{0}$ under $\sqsubseteq$.
We recall the following properties of Graver bases.

\begin{lemma}[{\cite[Lemmas~3.2 and~3.20]{onn2010nonlinear}}]
    \label{lem:graver_basis}
    Let $A\in\ZZ^{m\times n}$ be a matrix of rank $r$.
    Every integer solution $\Vec{x}$ to $A\Vec{x}=\Vec{0}$ can be expressed as a sum of vectors $\Vec{g}\in\mathcal{G}(A)$ satisfying $\Vec{g}\sqsubseteq\Vec{x}$.
    Moreover,
    \[
        \norm{\mathcal{G}(A)}\le(n-r)\cdot \Delta_r(A).
    \]
\end{lemma}

In particular, the set of nonnegative integer solutions to $A\Vec{x}=\Vec{0}$ is exactly $(\mathcal{G}(A)\cap\NN^n)^*$.

\begin{proof}[Proof of~\cref{lem:linear_equation_delta}]
    Let $P:=\mathcal{G}(A)\cap\NN^n$.
    By~\cref{lem:graver_basis}, we have
    \[
        \{\Vec{x}\in\NN^n:A\Vec{x}=\Vec{0}\}=P^*,
        \qquad
        \norm{P}\le(n-r)\cdot\Delta_r(A).
    \]
    
    If the system $A\Vec{x}=\Vec{b}$ has no nonnegative integer solution, we take $X_0=\varnothing$.
    Otherwise, $\Vec{b}$ belongs to the column space of $A$, and hence
    $\Rank(A\ -\Vec{b})=r$.
    Consider the homogeneous system $A\Vec{x}-y\Vec{b}=\Vec{0}$ with $n+1$ variables.
    Let $F:=\mathcal{G}(A\ -\Vec{b})\cap\NN^{n+1}$ and define
    \[
        X_0:=\{\Vec{x}\in\NN^n:(\Vec{x},1)\in F\}.
    \]
    Let $\Vec{x}\in\NN^n$ be an arbitrary solution to $A\Vec{x}=\Vec{b}$.
    Then by~\cref{lem:graver_basis}, $(\Vec{x},1)\in F^*$ and hence can be expressed as a finite sum of vectors in $F$.
    Since all vectors in $F$ are nonnegative and integral, any decomposition of $(\Vec{x},1)$ into vectors in $F$ contains exactly one summand whose last coordinate is one, while all other summands have their last coordinates equal to zero.
    Projecting onto the first $n$ coordinates, we obtain $\Vec{x}=\Vec{x}_0+\Vec{z}$ for some $\Vec{x}_0\in X_0$ and $\Vec{z}\in\NN^n$ satisfying $A\Vec{z}=\Vec{0}$.
    Conversely, every such sum is a nonnegative integer solution to $A\Vec{x}=\Vec{b}$.
    Therefore,
    \[
        \{\Vec{x}\in\NN^n:A\Vec{x}=\Vec{b}\}
        =\bigcup_{\Vec{x}_0\in X_0}(\Vec{x}_0+P^*).
    \]
    Finally, by~\cref{lem:graver_basis}, we have
    \[
        \norm{X_0}
        \le\norm{F}
        \le(n+1-r)\cdot\Delta_r(A\ -\Vec{b})
        =(n+1-r)\cdot\Delta_r(A\ \Vec{b}),
    \]
    which completes the proof.
\end{proof}

\paragraph{Linear Equations and Linear Inequalities.}
By introducing slack variables, we can extend the preceding lemma to systems consisting of both linear equations and inequalities.

\begin{proof}[Proof of~\cref{lem:linear_system_delta}]
    By introducing slack variables $\Vec{z}\in\NN^{m_2}$, we obtain the equivalent system
    \[
        \widetilde{D}\begin{pmatrix}
            \Vec{x}\\ \Vec{z}
        \end{pmatrix}:=
        \begin{pmatrix}
            A & 0\\
            C & -I_{m_2}
        \end{pmatrix}
        \begin{pmatrix}
            \Vec{x}\\ \Vec{z}
        \end{pmatrix}
        =
        \begin{pmatrix}
            \Vec{b}\\ \Vec{d}
        \end{pmatrix},
    \]
    where $I_{m_2}$ denotes the $m_2\times m_2$ identity matrix. 
    The slack-variable block $-I_{m_2}$ gives $\Rank(\widetilde{D})=\Rank(A)+m_2=r+m_2$.
    Let $\widetilde{D}'$ denote the augmented matrix of $\widetilde{D}$.

    \begin{claim}
        \label{clm:slack_subdeterminants}
        The following equalities hold:
        \[
            \Delta_{\Rank(\widetilde{D})}(\widetilde{D})
            =\Delta_{\Rank(D)}(D),
            \qquad
            \Delta_{\Rank(\widetilde{D}')}(\widetilde{D}')
            =\Delta_{\Rank(D')}(D').
        \]
    \end{claim}
    
    \begin{claimproof}
        Consider a nonsingular square submatrix $H$ of $\widetilde{D}$.
        Since each column of $H$ corresponding to a slack variable contains exactly one nonzero entry, which is $-1$, expanding the determinant along these columns yields $|\det(H)|=|\det(H_0)|$ for some square submatrix $H_0$ of $D$.
        Conversely, every square submatrix of $D$ is also a submatrix of $\widetilde{D}$.
        This proves the first equality.
        The second equality follows by the same argument applied to $\widetilde{D}'$ and $D'$.
    \end{claimproof}
    
    Applying~\cref{lem:linear_equation_delta} to this system, we obtain finite sets $\widetilde{X}_0,\widetilde{P}\subseteq\NN^{n+m_2}$ such that
    \begin{align*}
        \{(\Vec{x},\Vec{z})\in\NN^{n+m_2}:
        A\Vec{x}=\Vec{b},\ C\Vec{x}-\Vec{z}=\Vec{d}\}
        &=\bigcup_{\Vec{u}\in\widetilde{X}_0}(\Vec{u}+\widetilde{P}^*),\\
        \{(\Vec{x},\Vec{z})\in\NN^{n+m_2}:
        A\Vec{x}=\Vec{0},\ C\Vec{x}-\Vec{z}=\Vec{0}\}
        &=\widetilde{P}^*.
    \end{align*}
    Moreover, by~\cref{clm:slack_subdeterminants}, we have
    \begin{align*}
        \norm{\widetilde{X}_0}
        &\le(n+m_2+1-r-m_2)\cdot
        \Delta_{\Rank(\widetilde{D})}(\widetilde{D}')
        \le(n+1-r)\cdot\Delta_{\Rank(D')}(D'),\\
        \norm{\widetilde{P}}
        &\le(n+m_2-r-m_2)\cdot
        \Delta_{\Rank(\widetilde{D})}(\widetilde{D})
        =(n-r)\cdot\Delta_{\Rank(D)}(D).
    \end{align*}
    Let $X_0$ and $P$ be the projections of $\widetilde{X}_0$ and $\widetilde{P}$ onto the first $n$ coordinates, respectively.
    The desired decomposition and norm bounds follow immediately.
\end{proof}

\section{\texorpdfstring{Proofs for~\cref{sec:overview}}{Proofs for the Reduction Strategy}}
\label{app:overview}

\subsection{\texorpdfstring{Proof of~\cref{lem:terminal-intersection}}{Intersection of Terminal Endpoint Sets}}
\label{app:terminal-intersection}

\TerminalIntersection*

\begin{proof}[Proof of \cref{lem:terminal-intersection}]
The runs from $r(X)$ to $r(Y)$ are precisely the empty runs at $r(\Vec{z})$ for $\Vec{z}\in X\cap Y$.
Assume $X\cap Y\ne\varnothing$.
If $\Vec{a}=\Vec{b}$, the common base $\Vec{z}=\Vec{a}$ satisfies $\norm{\Vec{z}}+1\le E$.
Otherwise, $P\Vec{\lambda}-R\Vec{\mu}=\Vec{b}-\Vec{a}$ has a nonnegative integer solution.
Let $A=(P\;\;-R)$, $n=|P|+|R|\le 2(D+1)^3$, and $\rho=\Rank(A)\le 3$.
Apply \cref{lem:linear_system} to $A$ as one column block with no inequality rows, so that $M=(\rho+1)!\norm{A}^\rho$.
A base solution satisfies
\begin{equation*}
  \norm{(\Vec{\lambda},\Vec{\mu})}
  \le (n+1-\rho)(\rho+1)!D^\rho\norm{\Vec{b}-\Vec{a}}
  \le 24(n+1)D^3\norm{\Vec{b}-\Vec{a}}.
\end{equation*}
For $\Vec{z}=\Vec{a}+P\Vec{\lambda}$, we obtain
\begin{equation*}
 \norm{\Vec{z}}+1
 \le \norm{\Vec{a}}+1+nD\norm{(\Vec{\lambda},\Vec{\mu})}
 \le \bigl{(}1+24n(n+1)D^4\bigr{)}E
 \le \bigl{(}1+144(D+1)^{10}\bigr{)}E.
\end{equation*}
Thus the bound holds with $g(D)=1+144(D+1)^{10}$.
\end{proof}

\subsection{\texorpdfstring{Proof of~\cref{prop:lep-transfer}}{Transfer of the Linear Endpoint Property}}
\label{app:lep-transfer}

\LEPTransfer*

\begin{proof}[Proof of \cref{prop:lep-transfer}]
Fix a graph $G$ witnessing $\Cclass\reduceto\Cclass'$ with a nondecreasing polynomial $g$ and a constant $c$, and a reachable $\mathcal{V}\in\Cclass$ with parameters $k,D,H,E$.
Choose a path $\mathcal{V}_0,\ldots,\mathcal{V}_m$ in $G$ from $\mathcal{V}_0=\mathcal{V}$ to a sink.
Every edge before the last is a component-decreasing reduction, so $m\le k+1$.

\paragraph{Bounds along the Path.}
Write $V_i$ for the VASS of $\mathcal{V}_i$ and $k_i,D_i,H_i,E_i$ for its parameters.
Every instance $\mathcal{V}_i$ on the path satisfies $\Size(V_i)\le\Size(V)$ and $k_i\le k$, so $g(k_i)\le g(k)$.

\begin{itemize}
 \item For $m>0$, \eqref{eq:period-growth} applies to the edges $\mathcal{V}_i\to \mathcal{V}_{i+1}$ with $0\le i<m-1$.
 Thus
 \begin{equation*}
  D_{i+1}\le D_i\Size(V_i)^{g(k_i)}
  \le D_i\Size(V)^{g(k)}
 \end{equation*}
 Iterating from $D_0=D$ gives $D_i\le D\Size(V)^{ig(k)}$ for $0\le i<m$.
 On the edge $\mathcal{V}_{m-1}\to \mathcal{V}_m$, \cref{def:linear-reduction} gives
 \begin{equation*}
  \begin{aligned}
  D_m &\le H_{m-1}^{g(k_{m-1})}\le H_{m-1}^{g(k)}\\
  &\le \bigl{(}\Size(V)+D_{m-1}\bigr{)}^{g(k)}\\
  &\le \bigl{(}\Size(V)+D\Size(V)^{(m-1)g(k)}\bigr{)}^{g(k)}\\
  &\le H^{g(k)+(m-1)g(k)^2}
  \le H^{g(k)+kg(k)^2}.
  \end{aligned}
 \end{equation*}

 \item Since $g(k)\ge1$ and $m\le k+1$, we have $D_i\le H^{g(k)+kg(k)^2}$ for $0\le i\le m$, including $D_0=D$ when $m=0$.
 Hence
 \begin{equation*}
  H_i=\Size(V_i)+D_i
  \le \Size(V)+H^{g(k)+kg(k)^2}
  \le H^{1+g(k)+kg(k)^2}.
 \end{equation*}

 \item Iterating $E_{i+1}\le H_i^{g(k_i)}E_i$ gives, for every $0\le i\le m$,
 \begin{equation*}
  E_i\le E\prod_{j=0}^{i-1} H_j^{g(k_j)}
  \le H^{i g(k)(1+g(k)+kg(k)^2)}E.
 \end{equation*}
\end{itemize}

Set $a(k)=(k+1)g(k)(1+g(k)+kg(k)^2)$.
For every $0\le i\le m$,
\begin{equation*}
 D_i\le H^{a(k)},\qquad H_i\le H^{a(k)},\qquad E_i\le H^{a(k)}E.
\end{equation*}

\paragraph{Witness at the Sink.}
The sink $\mathcal{V}_m$ belongs to $\Cclass'$ or is a zero-component instance.
Write $\Vec{x}_m,\Vec{y}_m$ for the endpoint vectors of the run $\pi_m$ at $\mathcal{V}_m$.
If $\mathcal{V}_m\in\Cclass'$, LEP with a nondecreasing polynomial $h_{\Cclass'}$ gives a run $\pi_m$ satisfying
\begin{equation*}
 \begin{aligned}
 \norm{\Vec{x}_m}+\norm{\Vec{y}_m}+1
 &\le H_m^{h_{\Cclass'}(k_m)}E_m,\\
 |\pi_m|
 &\le (H_m+\norm{\Vec{x}_m}+\norm{\Vec{y}_m}+1)^{h_{\Cclass'}(k_m)}.
 \end{aligned}
\end{equation*}
If $\mathcal{V}_m$ is a zero-component instance, take $\pi_m$ empty at the common point $\Vec{x}_m=\Vec{y}_m=\Vec{z}$ from \cref{lem:terminal-intersection}.
Since $H_m\ge D_m+1\ge2$, the polynomial factor in $D_m$ is bounded by a power of $H_m$.
Thus for some fixed $h_0\ge1$,
\begin{equation*}
 2\norm{\Vec{z}}+1\le H_m^{h_0}E_m,\qquad |\pi_m|=0.
\end{equation*}
With $h(k)=h_{\Cclass'}(k)+h_0$, we obtain LEP at the sink in both cases:
\begin{equation*}
 \begin{aligned}
 \norm{\Vec{x}_m}+\norm{\Vec{y}_m}+1
 &\le H_m^{h(k_m)}E_m\le H^{a(k)(h(k)+1)}E,\\
 |\pi_m|
 &\le (H_m+\norm{\Vec{x}_m}+\norm{\Vec{y}_m}+1)^{h(k)}.
 \end{aligned}
\end{equation*}

\paragraph{Backwards Lifting.}
We now lift $\pi_m$ backwards along the path, and for the run $\pi_i$ at $\mathcal{V}_i$ with endpoint vectors $\Vec{x}_i,\Vec{y}_i$, set $N_i:=\norm{\Vec{x}_i}+\norm{\Vec{y}_i}+1$.
With $b(k)=a(k)(g(k)+h(k)+1)$, we have
\begin{equation*}
 H_i^{g(k_i)}\le H^{b(k)},\qquad E_i\le H^{b(k)}E,\qquad N_m\le H^{b(k)}E.
\end{equation*}
It follows from \cref{def:linear-reduction} that, for $0\le i<m$,
\begin{equation*}
 N_i+E\le H^{b(k)}(E_i+N_{i+1})+E
 \le H^{2b(k)+1}(N_{i+1}+E).
\end{equation*}
Iterating from $N_m+E\le H^{b(k)+1}E$ gives, with $d(k)=(k+2)(2b(k)+1)$,
\begin{equation*}
 N_i+E\le H^{(m-i)(2b(k)+1)+b(k)+1}E
 \le H^{d(k)}E.
\end{equation*}
The endpoints of $\pi_0$ dominate their bases, so $E\le N_0$ and $H_i,E_i,N_i\le(H+N_0)^{d(k)+1}$ for all $i$.
Taking $c\ge1$, \cref{def:linear-reduction} gives
 \begin{align*}
 |\pi_0|
 &\le |\pi_m|+\sum_{i=0}^{m-1}(H_i+E_i+N_{i+1})^c\\
 &\le (k+2)(H+N_0)^{(d(k)+3)(h(k)+c)}.
 \end{align*}
Since $k+2\le H^{k+1}$, both $N_0\le H^{f(k)}E$ and $|\pi_0|\le(H+N_0)^{f(k)}$ hold for
\begin{equation*}
 f(k)=(d(k)+3)(h(k)+c)+k+1.
\end{equation*}
This completes the proof of the proposition.
\end{proof}

\section{\texorpdfstring{Proofs for~\Cref{sec:slps}}{Proofs for Shaping Runs in Geometrically 2-Dimensional 3-SLPS}}
\label{app:slps_proofs}

\subsection{Runs with One Safe Coordinate}
\label{app:one_safe_coordinate}

\OneSafeCoordinate*

\begin{proof}
    Let $B \le \PolyF{\norm{\Lambda}}$ be the threshold given by~\cref{lem:two_safe_coordinates}.
    If $|\Lambda| = 0$, the claim holds trivially by taking $\Lambda' = \Lambda$.
    Hence, we assume that $|\Lambda| > 0$.

    Since $\Vec{s} \xrightarrow{\Lambda}_{\mathbb{I}} \Vec{t}$ and the number of midpoints is fixed, we can always find a witnessing run $\pi$ from $\Vec{s}$ to $\Vec{t}$ maximizing the number of internal midpoints whose first coordinate is at most $B$.
    By cutting $\Lambda$ at the positions of all such midpoints, we obtain a decomposition $\Lambda = \Gamma_1\cdots\Gamma_m$ into nonempty infixes, with $0 \le m \le |\Lambda|$, and the corresponding decomposition of $\pi$ into subruns
    \[
        \Vec{s} = \Vec{s}_1 \xrightarrow{\pi_1}_{\mathbb{I}} \Vec{t}_1 = \Vec{s}_2 \xrightarrow{\pi_2}_{\mathbb{I}}\cdots \xrightarrow{\pi_m}_{\mathbb{I}} \Vec{t}_m = \Vec{t},
    \]
    where each $\pi_i$ is captured by $\Gamma_i$.
    By construction, $\Vec{t}_i(1) = \Vec{s}_{i+1}(1) \le B$ for every $i \in [m-1]$.
    \begin{claim}
        \label{clm:two_safe_coordinates}
        For every $i \in [m]$, coordinates $1$ and $3$ are $B$-safe for $(\Gamma_i,\mathbb{I},\Vec{s}_i,\Vec{t}_i)$.
    \end{claim}
    \begin{claimproof}
        Every run of the infix instance extends to a run of the original instance by replacing $\pi_i$. Thus coordinate $3$ inherits its $B$-safety.
        If coordinate $1$ were not $B$-safe, some run $\Vec{s}_i\xrightarrow{\rho}_{\mathbb{I}}\Vec{t}_i$ would have an internal midpoint $\Vec{x}$ with $\Vec{x}(1) < B$.
        By replacing $\pi_i$ with $\rho$ in $\pi$, we obtain another witnessing run $\pi'$ from $\Vec{s}$ to $\Vec{t}$ captured by $\Lambda$.
        Then $\Vec{x}$ is an internal midpoint of $\pi'$ whose first coordinate is at most $B$.
        By construction, $\pi_i$ contains no such internal midpoint.
        Since replacing $\pi_i$ with $\rho$ preserves all midpoints at its endpoints and outside it, and $\rho$ contains at least one such internal midpoint $\Vec{x}$, $\pi'$ has strictly more internal midpoints whose first coordinate is at most $B$ than $\pi$, contradicting the choice of $\pi$.
    \end{claimproof}
    For each $i \in [m]$, by~\cref{clm:two_safe_coordinates}, we can apply~\cref{lem:two_safe_coordinates} to $\Gamma_i$ and obtain a detailing $\Gamma_i'$ of $\Gamma_i$ such that $\Vec{s}_i\xrightarrow{\Gamma'_i}_{\mathbb{I}}\Vec{t}_i$ and 
    \[
        |\Gamma_i'| \le \PolyF{\norm{\Lambda}}\cdot(|\Gamma_i|+1).
    \]
    Moreover, each $\Gamma_i'$ contains at most two loops, and if it contains two loops, at least one has nonzero effect in coordinate $1$.
    Concatenating these detailings, we obtain a detailing $\Lambda' := \Gamma_1'\cdots\Gamma_m'$ of $\Lambda$ with
    \[
        |\Lambda'| = \sum_{i \in [m]}|\Gamma_i'|
        \le \PolyF{\norm{\Lambda}}\cdot\left(\sum_{i \in [m]}|\Gamma_i|+m\right)
        \le \PolyF{\norm{\Lambda}}\cdot(|\Lambda|+1).
    \]
    After removing all empty $\Gamma_i'$ from this decomposition, the first coordinate at every boundary midpoint between consecutive fragments is still at most $B$.
    Hence, $\Lambda'$ captures a $(1,B)$-returning run from $\Vec{s}$ to $\Vec{t}$, completing the proof.
\end{proof}

\subsection{Structuring a Single Returning Block}
\label{app:two_safe_coordinates}

We devote this subsection to the proof of~\cref{lem:two_safe_coordinates}.
Throughout the proof, let $M := \max\{1,\norm{\Lambda}\}$ and $B := 2M^3$.
The reason for choosing this value of $B$ will become clear shortly.
Fix an infix $\Gamma = \alpha_0\beta_1^*\alpha_1\cdots\beta_k^*\alpha_k$ of $\Lambda$ and endpoints $\Vec{s},\Vec{t} \in X_{\mathbb{I}}$ satisfying $\Vec{s}\xrightarrow{\Gamma}_{\mathbb{I}}\Vec{t}$.
Suppose that coordinates $1$ and $3$ are both $B$-safe for $(\Gamma,\mathbb{I},\Vec{s},\Vec{t})$.
Recall that $\CycleSpace(\Gamma) \subseteq \ker\Vec{n}$ and that some $\Vec{v} \in \ker\Vec{n}$ satisfies $\Vec{v}(1) \neq 0$.
Unless otherwise specified, all runs and reachability are interpreted with respect to $\mathbb{I}$.

\subsubsection{Shifting Loop Exponents}
\label{subsubsec:shifts}

\paragraph{Shifts.}
Recall that every path $\pi = \alpha_0\beta_1^{e_1}\alpha_1\cdots\beta_k^{e_k}\alpha_k$ captured by $\Gamma$ is uniquely determined by its exponent vector $\Vec{e} = (e_1,\ldots,e_k) \in \NN^k$.
A \emph{shift} of $\pi$ modifies $\Vec{e}$ to $\Vec{e}' = \Vec{e}+\Vec{\lambda} \ge \Vec{0}$ to obtain the corresponding path $\pi'$, where $\Vec{\lambda} \in \ZZ^k$ is a nonzero vector satisfying $\sum_{i \in [k]}\Vec{\lambda}(i)\beta_i = \Vec{0}$ and $\Vec{\lambda}(\max\Supp(\Vec{\lambda})) < 0$.
We say that the shift is \emph{feasible} if $\Vec{s}\xrightarrow{\pi'}_{\mathbb{I}}\Vec{t}$.

\paragraph{Reverse Lexicographic Order.}
We define the \emph{reverse lexicographic order} $\le_{\rm rlex}$ on $\NN^k$ as follows.
For two distinct vectors $\Vec{e},\Vec{e}' \in \NN^k$, let
$j := \max\{i \in [k]:\Vec{e}(i) \neq \Vec{e}'(i)\}$.
We write $\Vec{e}' <_{\rm rlex}\Vec{e}$ if $\Vec{e}'(j) < \Vec{e}(j)$.
By definition, a shift preserves the total effect and strictly decreases the reverse lexicographic order of the exponent vector, as stated in the following observation.

\begin{observation}
    \label{obs:shift}
    If $\pi'$ is obtained from $\pi$ by a shift, then
    $\Eff(\pi') = \Eff(\pi)$ and $\Vec{e}' <_{\rm rlex}\Vec{e}$,
    where $\Vec{e}$ and $\Vec{e}'$ are the exponent vectors of $\pi$ and $\pi'$, respectively.
\end{observation}

In view of~\cref{obs:shift}, among all runs from $\Vec{s}$ to $\Vec{t}$ captured by $\Gamma$ under the $\mathbb{I}$-semantics, we fix a run $\pi$ whose exponent vector $\Vec{e}$ is minimal with respect to $\le_{\rm rlex}$.
Such a run exists since $\le_{\rm rlex}$ is a well-order on $\NN^k$.
By minimality, $\pi$ admits no feasible shift.

\paragraph{Feasibility of Shifts.}
We first consider the algebraic condition for a shift.
Intuitively, whenever a loop effect lies in the span of some preceding loop effects, we can decrease its exponent by adjusting the exponents of at most two preceding loops.
\cref{lem:shift_norm} guarantees that such adjustments are polynomially bounded in $M$. 

\begin{restatable}{lemma}{ShiftNormBound}
    \label{lem:shift_norm}
    Let $\Vec{u}_1,\ldots,\Vec{u}_m$ be loops of $\Gamma$ such that $\Vec{u}_m \in \Span\{\Vec{u}_1,\ldots,\Vec{u}_{m-1}\}$.
    Then there exists a vector $\Vec{\lambda} \in \ZZ^m$ satisfying $\Vec{\lambda}(m) < 0$, $\norm{\Vec{\lambda}} \le 2M^2$ and $\sum_{i \in [m]} \Vec{\lambda}(i)\cdot\Vec{u}_i = 0$.
    Moreover, $|\Supp(\Vec{\lambda})| \le 3$.
\end{restatable}

\begin{proof}
    Since all loop effects lie in $\ker\Vec{n}$, there exist $r \le 2$ linearly independent vectors $\Vec{u}_{i_1},\ldots,\Vec{u}_{i_r}$ with $i_1,\ldots,i_r \in [m-1]$ spanning $\Vec{u}_m$.
    Let $A = (\Vec{u}_{i_1}\ \cdots\ \Vec{u}_{i_r}\ \Vec{u}_m)$.
    Since $\Vec{u}_m$ lies in the span of the basis vectors, the system $A\Vec{x} = \Vec{0}$ admits a rational solution with $\Vec{x}(r+1) = -1$.
    Clearing denominators yields an integer solution $\Vec{x}'$ with $\Vec{x}'(r+1) \le -1$.
    By~\cref{lem:graver_basis}, $\Vec{x}'$ is a sum of elements of the Graver basis of $A$ conformal to $\Vec{x}'$, at least one of which, say $\Vec{g}$, satisfies $\Vec{g}(r+1) < 0$.
    Every subdeterminant of $A$ has absolute value at most $r!\norm{A}^r \le 2M^2$ as  $\norm{A} \le M$.
    The same lemma gives $\norm{\Vec{g}} \le (r+1-r)\cdot 2M^2 = 2M^2$.
    Extending $\Vec{g} \in \ZZ^{r+1}$ by zero entries at the remaining positions, we obtain the desired vector $\Vec{\lambda}$.
\end{proof}

We call a loop $\beta_i$ \emph{large} if $\Vec{e}(i) \ge 2M^2$.
By~\cref{lem:shift_norm}, any three large loops, or any two linearly dependent large loops, admit a shift.
We claim that such a shift changes each midpoint by a vector of norm at most $2M^2\norm{\Gamma} \le B$.
Indeed, since at most three loop exponents are modified and the total effect is preserved, the change at any midpoint is either zero or, up to sign, the change contributed by a single loop.
Since coordinates $1$ and $3$ are both $B$-safe, no such shift can violate their nonnegativity constraints.
If such a shift exists, then, since $\pi$ admits no feasible shift, we must have $2 \notin \mathbb{I}$, and some internal midpoint $\Vec{x}$ of $\pi$ must satisfy $\Vec{x}(2) < B$.

The following lemma refines this conclusion by locating such a midpoint and giving a sharper bound on its second coordinate.

\begin{restatable}{lemma}{ShiftToLowpoint}
    \label{lem:shift_to_lowpoint}
    For $1 \le i < j \le k$, let $\mathcal{M}_{ij}$ denote the set of midpoints of $\pi$ from the exit of $\beta_i^{e_i}$ to the entry of $\beta_j^{e_j}$, including both endpoints.
    Let $\Vec{\lambda}$ define a shift of $\pi$ with $\norm{\Vec{\lambda}} \le 2M^2$ and $|\Supp(\Vec{\lambda})| \le 3$.
    Then $2 \notin \mathbb{I}$. 
    Moreover, the following hold.
    \begin{enumerate}
        \item If $\Supp(\Vec{\lambda}) = \{i,j\}$ with $i < j$, then some $\Vec{x} \in \mathcal{M}_{ij}$ satisfies $\Vec{x}(2) < \Vec{\lambda}(j)\beta_j(2) = -\Vec{\lambda}(i)\beta_i(2)$.
        \item If $\Supp(\Vec{\lambda}) = \{i,j,h\}$ with $i < j < h$, then either $\Vec{x}(2) < -\Vec{\lambda}(i)\beta_i(2)$ for some $\Vec{x} \in \mathcal{M}_{ij}$, or $\Vec{x}(2) < \Vec{\lambda}(h)\beta_h(2)$ for some $\Vec{x} \in \mathcal{M}_{jh}$.
    \end{enumerate}
\end{restatable}

\begin{proof}
    Since the exponent vector of $\pi$ is minimal under $\le_{\rm rlex}$ among all runs from $\Vec{s}$ to $\Vec{t}$ captured by $\Gamma$, by~\cref{obs:shift}, every shift strictly decreases the exponent vector in this order, so $\pi$ admits no feasible shift.
    Let $\pi'$ be the path obtained by applying $\Vec{\lambda}$ to $\pi$. 
    Each midpoint changes by at most $2M^3 = B$. By $B$-safety, the shift respects all nonnegativity constraints in coordinates $1$ and $3$. Its infeasibility therefore implies $2 \notin \mathbb{I}$ and a negative second coordinate at some midpoint of $\pi'$.
    \begin{description}
        \item[Case 1: $\Supp(\Vec{\lambda}) = \{i,j\}$.]
        Since the shift only changes vectors between the entry of $\beta_i$ and the exit of $\beta_j$, there must be a midpoint $\Vec{x} \in \mathcal{M}_{ij}$ whose second coordinate becomes negative after the shift.
        After the shift, the corresponding midpoint becomes
        \[
            \Vec{x}' = \Vec{x}+\Vec{\lambda}(i)\beta_i = \Vec{x}-\Vec{\lambda}(j)\beta_j.
        \]
        Together with $\Vec{x}'(2) < 0$, this yields
        $\Vec{x}(2) < \Vec{\lambda}(j)\beta_j(2) = -\Vec{\lambda}(i)\beta_i(2)$, as desired.
        \item[Case 2: $\Supp(\Vec{\lambda}) = \{i,j,h\}$.]
        Similarly, there exists a midpoint $\Vec{x} \in \mathcal{M}_{ih}$ whose corresponding midpoint $\Vec{x}'$ after the shift satisfies $\Vec{x}'(2) < 0$.
        If $\Vec{x} \in \mathcal{M}_{ij}$, then $\Vec{x}' = \Vec{x}+\Vec{\lambda}(i)\beta_i$, which implies $\Vec{x}(2) < -\Vec{\lambda}(i)\beta_i(2)$.
        Otherwise, $\Vec{x} \in \mathcal{M}_{jh}$ and
        \[
            \Vec{x}' = \Vec{x}+\Vec{\lambda}(i)\beta_i+\Vec{\lambda}(j)\beta_j
            = \Vec{x}-\Vec{\lambda}(h)\beta_h,
        \]
        which implies $\Vec{x}(2) < \Vec{\lambda}(h)\beta_h(2)$, as desired.
    \end{description}
    In either case, we obtain the desired inequality, completing the proof.
\end{proof}

Using the notation $\mathcal{M}_{ij}$ from the preceding lemma, we obtain the following corollary.
The condition $\beta_i(2) = 0$ is particularly useful: shifting the exponent of $\beta_i$ does not affect coordinate $2$.
In this case, the corollary applies to any subsequent large loop $\beta_j$, regardless of the values of the intervening midpoints.

\begin{restatable}{corollary}{LargeLoopShiftCorollary}
    \label{cor:shift}
    Let $\beta_i,\beta_j$ be two large loops with $i < j$.
    Suppose that $\beta_i(2) = 0$ or that $\Vec{x}(2) \ge B$ for every $\Vec{x} \in \mathcal{M}_{ij}$.
    Then the following hold.
    \begin{enumerate}
        \item $\beta_i$ and $\beta_j$ are linearly independent.
        \item If there is a large loop after $\beta_j$, then $2 \notin \mathbb{I}$.
        Moreover, every such loop $\beta_h$ satisfies $\beta_h(2) < 0$, and there exists $\Vec{x} \in \mathcal{M}_{jh}$ such that $\Vec{x}(2) < B$.
    \end{enumerate}
\end{restatable}

\begin{proof}
    Note that every large loop has nonzero effect, since otherwise decreasing its exponent by one would yield a feasible shift.
    Suppose towards a contradiction that $\beta_i$ and $\beta_j$ are linearly dependent.
    By~\cref{lem:shift_norm}, there exists a shift $\Vec{\lambda}$ with $\Supp(\Vec{\lambda}) = \{i,j\}$ and $\norm{\Vec{\lambda}} \le 2M^2$.
    By~\cref{lem:shift_to_lowpoint}, we have $2 \notin \mathbb{I}$, and some $\Vec{x} \in \mathcal{M}_{ij}$ satisfies 
    \[
        \Vec{x}(2) < \Vec{\lambda}(j)\beta_j(2) = -\Vec{\lambda}(i)\beta_i(2) \le B.
    \]
    By assumption, we must have $\beta_i(2) = 0$.
    But then $\Vec{x}(2) < -\Vec{\lambda}(i)\beta_i(2) = 0$, contradicting the validity of $\pi$.
    Hence, $\beta_i$ and $\beta_j$ are linearly independent.

    Now consider any large loop $\beta_h$ with $h > j$.
    Since $\beta_i$ and $\beta_j$ are linearly independent, by~\cref{lem:shift_norm}, there exists a shift $\Vec{\lambda}$ supported on $\{i,j,h\}$ with $\Vec{\lambda}(h) < 0$ and $\norm{\Vec{\lambda}} \le 2M^2$.
    If both earlier coefficients are nonzero, apply the three-position case of~\cref{lem:shift_to_lowpoint}. If $\Vec{\lambda}(i) = 0$, its two-position case gives a low midpoint in $\mathcal{M}_{jh}$. If $\Vec{\lambda}(j) = 0$, the two-position case gives a low midpoint in $\mathcal{M}_{ih} = \mathcal{M}_{ij}\cup\mathcal{M}_{jh}$, with threshold $-\Vec{\lambda}(i)\beta_i(2) = \Vec{\lambda}(h)\beta_h(2)$. By~\cref{lem:shift_to_lowpoint}, $2 \notin \mathbb{I}$.
    Thus either $\Vec{x}(2) < -\Vec{\lambda}(i)\beta_i(2) \le B$ for some $\Vec{x} \in \mathcal{M}_{ij}$, or $\Vec{x}(2) < \Vec{\lambda}(h)\beta_h(2) \le B$ for some $\Vec{x} \in \mathcal{M}_{jh}$.
    As argued above, the former case contradicts our assumption.
    Hence, the latter must hold.
    Since $\Vec{x}(2) \ge 0$ and $\Vec{\lambda}(h) < 0$, we conclude that $\beta_h(2) < 0$, as desired.
\end{proof}

\subsubsection{Bounding and Unfolding Loop Exponents}
\label{subsubsec:bound_unfold}

We first bound the total exponent of all but at most three loops and unfold the loops covered by this bound. We then adjust the remaining exponents as needed to obtain a detailing with at most two loops.
Unfolding the loops that are not large is straightforward, as their total exponent is at most $2M^2k$.
It therefore remains to determine which large loops can also be unfolded without incurring excessive growth in the length of the detailing.

\paragraph{Bounding Exponents of Same-Sign Loops.}
Our key observation is that when coordinate $2$ is an $\NN$-counter, if a midpoint $\Vec{x}$ satisfies $\Vec{x}(2) < B$ and all subsequent large loops decrease coordinate $2$, then the total exponent of these large loops is bounded.
Indeed, only the bridges and the loops that are not large can increase coordinate $2$, and their total contribution is bounded by $\PolyF{M}\cdot|\Gamma|$.
Consequently, the sum of the exponents of the subsequent large loops is at most $B+\PolyF{M}\cdot|\Gamma|$.
More precisely, we have the following lemma.

\begin{restatable}{lemma}{BoundingDecreasing}
    \label{lem:bounding_decreasing}
    Let $\Gamma'$ be an infix of $\Gamma$ whose loops are $\beta_i,\ldots,\beta_j$, and let $\Vec{x}\xrightarrow{\rho}_{\mathbb{I}}\Vec{y}$ be the corresponding subrun of $\pi$ with $2 \notin \mathbb{I}$.
    Suppose that either
    $\Vec{x}(2) < B$ and every large loop $\beta_h$ in $\Gamma'$ satisfies $\beta_h(2) < 0$, or
    $\Vec{y}(2) < B$ and every large loop $\beta_h$ in $\Gamma'$ satisfies $\beta_h(2) > 0$.
    Then
    \[
        \sum_{h = i}^j e_h
        \le \PolyF{M}\cdot(|\Gamma'|+1).
    \]
\end{restatable}

We first establish a general estimate on the total effect of a subset of loops.

\begin{lemma}
    \label{lem:exponent_balance}
    Let $\Theta$ be a $d$-SLPS with $\ZZ$-counter set $\mathbb{I} \subseteq [d]$ and loops $\beta_1,\ldots,\beta_m$, and let $\Vec{u}\xrightarrow{\rho}_{\mathbb{I}}\Vec{v}$ be a run captured by $\Theta$ with exponent vector $\Vec{e}$.
    Let $I_1,I_2$ be a partition of $[m]$ and let $\iota \in [d]$.
    Suppose that there exists $\sigma \in \{-1,1\}$ such that
    $\sigma\beta_h(\iota) > 0$ for every $h \in I_1$.
    Then
    \[
        \sum_{h \in I_1}e_h
        \le \sigma(\Vec{v}(\iota)-\Vec{u}(\iota))
        +\norm{\Theta}\left(|\Theta|+\sum_{h \in I_2}e_h\right).
    \]
\end{lemma}

\begin{proof}
    Let $b$ be the total effect of the bridges of $\Theta$ in coordinate $\iota$.
    Since $\sigma\beta_h(\iota) \ge 1$ for every $h \in I_1$, we have
    \[
        \begin{aligned}
            \sigma(\Vec{v}(\iota)-\Vec{u}(\iota))
            &= \sigma b+\sum_{h \in I_1}e_h\sigma\beta_h(\iota)
            +\sum_{h \in I_2}e_h\sigma\beta_h(\iota)\\
            &\ge -|b|+\sum_{h \in I_1}e_h
            -\sum_{h \in I_2}e_h|\beta_h(\iota)|\\
            &\ge -\norm{\Theta}|\Theta|+\sum_{h \in I_1}e_h
            -\norm{\Theta}\sum_{h \in I_2}e_h\\
            &= \sum_{h \in I_1}e_h
            -\norm{\Theta}\left(|\Theta|+\sum_{h \in I_2}e_h\right).
        \end{aligned}
    \]
    Rearranging yields the desired inequality.
\end{proof}

We now use~\cref{lem:exponent_balance} to prove~\cref{lem:bounding_decreasing} directly.
Note that the assumption $2 \notin \mathbb{I}$ guarantees nonnegativity in coordinate $2$, which is essential for bounding the term $\sigma(\Vec{y}(2)-\Vec{x}(2))$ from above.

\begin{proof}[Proof of~\cref{lem:bounding_decreasing}]
    Let $I_1 \subseteq [i,j]$ be the set of indices of large loops in $\Gamma'$, and let $I_2 := [i,j]\setminus I_1$.
    By assumption, there exists $\sigma \in \{-1,1\}$ such that $\sigma\beta_h(2) > 0$ for every $h \in I_1$ and $\sigma(\Vec{y}(2)-\Vec{x}(2)) < B$.
    Applying~\cref{lem:exponent_balance}, we obtain
    \[
        \sum_{h \in I_1}e_h
        \le B+M\left(|\Gamma'|+\sum_{h \in I_2}e_h\right).
    \]
    Using $e_h < 2M^2$ for every $h \in I_2$, we obtain
    \[
        \begin{aligned}
            \sum_{h = i}^j e_h
            &= \sum_{h \in I_1}e_h+\sum_{h \in I_2}e_h\\
            &\le B+M|\Gamma'|+(M+1)\sum_{h \in I_2}e_h\\
            &\le B+M|\Gamma'|+2M^2(M+1)|I_2|\\
            &\le \PolyF{M}\cdot(|\Gamma'|+1),
        \end{aligned}
    \]
    where the last inequality follows from $|I_2| \le |\Gamma'|$ and $B = 2M^3$.
    This completes the proof.
\end{proof}

\paragraph{Bounding All but Three Loop Exponents.}
We now examine the large loops of $\pi$ from left to right.
\cref{cor:shift} allows us to constrain the signs of large loop effects in coordinate $2$ and to locate midpoints where this coordinate is small.
Using~\cref{lem:bounding_decreasing}, we bound the total exponent of all but at most three loops by $\PolyF{M}\cdot(|\Gamma|+1)$.

\begin{restatable}{lemma}{ThreeLoopDetailing}
    \label{lem:three_loop_detailing}
    There exists a set $I \subseteq [k]$ with $|I| \le 3$ such that $\beta_i$ is large for every $i \in I$ and
    \[
        \sum_{i \in [k]\setminus I}e_i
        \le \PolyF{M}\cdot(|\Gamma|+1).
    \]
\end{restatable}

\begin{proof}
    Let $J \subseteq [k]$ be the set of indices of the large loops of $\pi$.
    If $2 \in \mathbb{I}$, three large loops would admit a shift of norm at most $2M^2$ supported on their positions, contradicting~\cref{lem:shift_to_lowpoint}. Thus $|J| \le 2$, and taking $I = J$ gives the bound $2M^2k$ on the remaining exponents. Assume henceforth that $2 \notin \mathbb{I}$.
    Among all consecutive pairs $i < j$ in $J$ such that $\beta_i(2) = 0$ or $\Vec{x}(2) \ge B$ for every $\Vec{x} \in \mathcal{M}_{ij}$, choose the pair $(i_0,j_0)$ with the smallest first index, if such a pair exists.
    \begin{description}
        \item[Case 1: No such pair exists.]
        Then, for every consecutive pair $i < j$ in $J$, we have $\beta_i(2) \ne 0$ and can choose a midpoint $\Vec{x}_i \in \mathcal{M}_{ij}$ with $\Vec{x}_i(2) < B$.
        If $J \ne \varnothing$, these midpoints together with $\Vec{s}$ and $\Vec{t}$ divide $\Gamma$ into a sequence of infixes $\Gamma_i$, each containing exactly one large loop $\beta_i$.
        \begin{claim}
            \label{clm:single_exponent}
            For every $j \in J\setminus\{\min J, \max J\}$, it holds that $e_j \le \PolyF{M} \cdot (|\Gamma_j|+1)$.
        \end{claim}
        \begin{claimproof}
            Fix such a $j$.
            Then there exist $i,h \in J$ such that $i < j < h$ are three consecutive indices in $J$.
            By construction, the subrun $\Vec{x}_i\xrightarrow{\pi_j}_{\mathbb{I}}\Vec{x}_j$ of $\pi$ is captured by $\Gamma_j$, where $\Vec{x}_i(2),\Vec{x}_j(2) < B$.
            Moreover, $\beta_j$ is the only large loop in $\Gamma_j$ and satisfies $\beta_j(2) \neq 0$.
            Thus, regardless of the sign of $\beta_j(2)$, we can apply~\cref{lem:bounding_decreasing} to obtain $e_j \le \PolyF{M}\cdot(|\Gamma_j|+1)$.
        \end{claimproof}
        Taking $I := \{\min J,\max J\}$ if $J \ne \varnothing$ and $I := \varnothing$ otherwise, we obtain
        \[
            \begin{aligned}
                \sum_{i \in [k]\setminus I}e_i
                &= \sum_{i \in [k]\setminus J}e_i
                +\sum_{i \in J\setminus I}e_i\\
                &\le 2M^2k
                +\PolyF{M}\cdot\sum_{i \in J\setminus I}(|\Gamma_i|+1)\\
                &\le \PolyF{M}\cdot(|\Gamma|+1),
            \end{aligned}
        \]
        where the last inequality follows from $|J| \le k \le |\Gamma|$ and the fact that the infixes $\Gamma_i$ are pairwise disjoint.
        Thus, the desired bound holds with $|I| \le 2$.
        \item[Case 2: Such a pair $(i_0,j_0)$ exists.]
        Let $J_1 := [1,i_0-1]$, $J_2 := [i_0+1,j_0-1]$, and $J_3 := [j_0+1,k]$.
        We take $I := \{i_0,j_0\}\cup\{\min J\}$ and bound the total exponent of the loops indexed by $[k]\setminus I$.
        \begin{itemize}
            \item For $J_1$, consider the prefix of $\Gamma$ ending with $\beta_{i_0}^*$.
            By the choice of $(i_0,j_0)$, no consecutive pair of large loops in this prefix satisfies the assumption of~\cref{cor:shift}.
            Since $[1,i_0]\setminus\{\min J,i_0\} = J_1\setminus I$, the same argument as in Case~1 yields
            \[
                \sum_{i \in J_1\setminus I}e_i
                \le \PolyF{M}\cdot(|\Gamma|+1).
            \]
    
            \item Since $i_0$ and $j_0$ are consecutive in $J$, there are no large loops indexed by $J_2$.
            Hence,
            \[
                \sum_{i \in J_2}e_i \le 2M^2k.
            \]
    
            \item If $J_3\cap J = \varnothing$, we similarly have $\sum_{i \in J_3}e_i \le 2M^2k$.
            Otherwise, let $h_0 := \min(J_3\cap J)$.
            By~\cref{cor:shift}, there exists a midpoint $\Vec{x}_0 \in \mathcal{M}_{j_0h_0}$ such that $\Vec{x}_0(2) < B$.
            Consider the suffix $\Gamma'$ of $\Gamma$ starting at the position of $\Vec{x}_0$.
            By~\cref{cor:shift}, every large loop $\beta_h$ in $\Gamma'$ satisfies $\beta_h(2) < 0$.
            Hence, by~\cref{lem:bounding_decreasing}, we have
            \[
                \sum_{i \in [h_0,k]}e_i
                \le \PolyF{M}\cdot(|\Gamma'|+1).
            \]
            Since there are no large loops indexed by $[j_0+1,h_0-1]$, it follows that
            \[
                \begin{aligned}
                    \sum_{i \in J_3}e_i
                    &= \sum_{i \in [j_0+1,h_0-1]}e_i
                    +\sum_{i \in [h_0,k]}e_i\\
                    &\le 2M^2k+\PolyF{M}\cdot(|\Gamma'|+1)\\
                    &\le \PolyF{M}\cdot(|\Gamma|+1).
                \end{aligned}
            \]
        \end{itemize}
        Combining these bounds, we obtain
        \[
            \sum_{i \in [k]\setminus I}e_i
            = \sum_{i \in J_1\setminus I}e_i
            +\sum_{i \in J_2}e_i
            +\sum_{i \in J_3}e_i
            \le \PolyF{M}\cdot(|\Gamma|+1).
        \]
    \end{description}
    Therefore, the desired bound holds in both cases.
\end{proof}

\subsubsection{\texorpdfstring{Proofs of~\Cref{lem:two_safe_coordinates}}{Proofs of Lemma \getrefnumber{lem:two_safe_coordinates}}}

Now we can establish~\cref{lem:two_safe_coordinates}.
For convenience, we restate the lemma as follows.

\TwoSafeCoordinates*

We first relate the length of a detailing to the sum of the exponents of the unfolded loops.

\begin{lemma}
    \label{lem:detailing_length}
    Let $\Theta$ be an SLPS with $m$ loops, and let $I \subseteq [m]$.
    Let $\Theta'$ be the detailing of $\Theta$ defined by $\Vec{f} \in \NN_\infty^m$ such that $\Vec{f}(i) = \infty$ if and only if $i \in I$.
    Then $\Theta'$ contains exactly $|I|$ loops and satisfies
    \[
        |\Theta'|
        = |\Theta|-m+|I|+\sum_{i \in [m]\setminus I}\Vec{f}(i)
        \le |\Theta|+\sum_{i \in [m]\setminus I}\Vec{f}(i).
    \]
    Moreover, $\norm{\Theta'} \le \norm{\Theta}$.
\end{lemma}

\begin{proof}
    Each loop indexed by $i \in [m]\setminus I$ contributes $\Vec{f}(i)$ instead of one to the length, while all other parts remain unchanged.
    This gives the stated length and loop count.
    Moreover, unfolding introduces no new vector effects, so $\norm{\Theta'} \le \norm{\Theta}$.
\end{proof}

\begin{proof}[Proof of~\cref{lem:two_safe_coordinates}]
    We now return to the setting of~\cref{lem:two_safe_coordinates}.
    Recall that $B := 2M^3$.
    Let $\Gamma = \alpha_0\beta_1^*\alpha_1\cdots\beta_k^*\alpha_k$ be an infix of $\Lambda$, and let $\Vec{s},\Vec{t} \in X_{\mathbb{I}}$ satisfy $\Vec{s}\xrightarrow{\Gamma}_{\mathbb{I}}\Vec{t}$.
    Suppose that coordinates $1$ and $3$ are $B$-safe for $(\Gamma,\mathbb{I},\Vec{s},\Vec{t})$.
    Among all such runs, we fix a run $\pi$ whose exponent vector $\Vec{e} = (e_1,\ldots,e_k)$ is minimal in the reverse lexicographic order.
    Recall also that some $\Vec{v} \in \ker\Vec{n}$ satisfies $\Vec{v}(1) \neq 0$.
    
    By~\cref{lem:three_loop_detailing}, there exists a set $I \subseteq [k]$ of indices of large loops with $|I| \le 3$ such that
    \[
        \sum_{i \in [k]\setminus I}e_i
        \le \PolyF{M}\cdot(|\Gamma|+1).
    \]
    Unfolding all loops indexed by $[k]\setminus I$ according to $\Vec{e}$ yields a detailing $\widehat{\Gamma}$ of $\Gamma$ capturing $\pi$.
    By~\cref{lem:detailing_length}, $\widehat{\Gamma}$ contains at most three loops and satisfies
    \[
        |\widehat{\Gamma}|
        \le |\Gamma|+\sum_{i \in [k]\setminus I}e_i
        \le \PolyF{M}\cdot(|\Gamma|+1).
    \]
    \begin{description}
        \item[Case 1: The remaining loops are linearly independent.]
        Since their effects lie in $\ker\Vec{n}$, we have $|I| \le 2$.
        Moreover, if $|I| = 2$, these two loops span $\ker\Vec{n}$.
        By our assumption that some $\Vec{v} \in \ker\Vec{n}$ satisfies $\Vec{v}(1) \neq 0$, the two loops cannot both have zero effect in coordinate $1$.
        Hence, $\widehat{\Gamma}$ is already a desired detailing.
        
        \item[Case 2: The remaining loops are linearly dependent.]
        Write $\widehat{\Gamma} = \gamma_0\Theta\gamma_m$, where
        \[
            \Theta = \eta_1^*\gamma_1\eta_2^*\cdots\gamma_{m-1}\eta_m^*
        \]
        with $1 \le m \le 3$.
        We establish the following claim.

        \begin{claim}
            \label{clm:dependent_loop_elimination}
            Let $\Theta = \eta_1^*\gamma_1\eta_2^*\cdots\gamma_{m-1}\eta_m^*$ be a $3$-SLPS with $1 \le m \le 3$ and $M := \max\{1,\norm{\Theta}\}$.
            Let $\mathbb{I} \subseteq [3]$ be the set of $\ZZ$-counter indices, and let $\iota \in [3]$ and $\Vec{u},\Vec{v} \in X_{\mathbb{I}}$ satisfy $\Vec{u}\xrightarrow{\Theta}_{\mathbb{I}}\Vec{v}$.
            Suppose that every coordinate other than $\iota$ is $2M^3$-safe for $(\Theta,\mathbb{I},\Vec{u},\Vec{v})$.
            Then there exists a detailing $\Theta'$ of $\Theta$ such that $\Vec{u}\xrightarrow{\Theta'}_{\mathbb{I}}\Vec{v}$, the loop effects of $\Theta'$ are linearly independent, and
            \[
                |\Theta'| \le \PolyF{M}\cdot(|\Theta|+1).
            \]
        \end{claim}
        
        Let $\Vec{u}$ and $\Vec{v}$ be the endpoints of the subrun of $\pi$ corresponding to $\Theta$.
        We show that~\cref{clm:dependent_loop_elimination} applies to $\Theta$ with $\iota = 2$.
        Every run from $\Vec{u}$ to $\Vec{v}$ captured by $\Theta$ can be extended to a run from $\Vec{s}$ to $\Vec{t}$ captured by $\Gamma$.
        Moreover, every internal midpoint of the former run is either an internal midpoint of the latter run or lies along an unfolded loop segment whose entry and exit vectors are both internal midpoints of the latter run.
        By monotonicity along loop segments, every such midpoint $\Vec{x}$ satisfies $\Vec{x}(i) \ge B$ for each $i \in \{1,3\}\setminus\mathbb{I}$.
        Since $\norm{\Theta} \le \norm{\Gamma} \le M$, applying~\cref{clm:dependent_loop_elimination} yields a detailing $\Theta'$ of $\Theta$ with linearly independent loop effects such that $\Vec{u}\xrightarrow{\Theta'}_{\mathbb{I}}\Vec{v}$ and
        \[
            |\Theta'| \le \PolyF{M}\cdot(|\Theta|+1).
        \]
        Taking $\Gamma' := \gamma_0\Theta'\gamma_m$, we obtain a detailing of $\Gamma$ such that $\Vec{s}\xrightarrow{\Gamma'}_{\mathbb{I}}\Vec{t}$ and
        \[
            |\Gamma'|
            = |\gamma_0|+|\Theta'|+|\gamma_m|
            \le \PolyF{M}\cdot(|\widehat{\Gamma}|+1)
            \le \PolyF{M}\cdot(|\Gamma|+1).
        \]
        Since the remaining loop effects are linearly independent, the argument in Case~1 shows that $\Gamma'$ also satisfies the desired structural requirements.
    \end{description}
   
    In all cases, we obtain the desired detailing $\Gamma'$, completing the proof.
\end{proof}

\begin{claimproof}[Proof of~\cref{clm:dependent_loop_elimination}]
    If $\eta_1,\ldots,\eta_m$ are linearly independent, we simply take $\Theta' = \Theta$.
    Hence, we may assume that they are linearly dependent.
    For the rest of this proof, we extend the notion of a shift by requiring only that $\Vec{\lambda}$ has at least one negative entry, rather than that its rightmost nonzero entry is negative.
    Let $R := M|\Theta|+2M^3+2M^2+1$.
    Among all runs from $\Vec{u}$ to $\Vec{v}$ captured by $\Theta$, choose a run $\pi$ whose exponent vector $\Vec{e} = (e_1,\ldots,e_m)$ minimizes $\min\{e_1,\ldots,e_m\}$.
    We aim to show that $\min\{e_1,\ldots,e_m\} \le R$.
    Otherwise, we shall construct a feasible shift that can be repeatedly applied until some exponent becomes at most $R$, contradicting our choice of $\pi$.
    
    Since $\eta_1,\ldots,\eta_m$ are linearly dependent and $m \le 3$, their span has dimension at most two.
    By the same argument as in~\cref{lem:shift_norm}, there exists a vector $\Vec{\lambda} = (\lambda_1,\ldots,\lambda_m) \in \ZZ^m$ satisfying
    \[
        \sum_{i \in [m]}\lambda_i\eta_i = \Vec{0},
        \qquad
        \min_{i \in [m]}\lambda_i < 0,
        \qquad
        \norm{\Vec{\lambda}} \le 2M^2.
    \]
    Suppose that $\min\{e_1,\ldots,e_m\} \ge R$.
    Since $\norm{\Vec{\lambda}} \le 2M^2 \le R$, both $\Vec{e}+\Vec{\lambda}$ and $\Vec{e}-\Vec{\lambda}$ are nonnegative.
    Moreover, at least one of $\Vec{\lambda}$ and $-\Vec{\lambda}$ has a negative entry.
    Thus, at least one of them defines a shift of $\pi$.
    We next show that the sign can be chosen so that the resulting shift is feasible.

    For each $a \in [m-1]$, define
    \[
        \Vec{\Delta}_a := \sum_{b = 1}^a\lambda_b\eta_b.
    \]
    Applying the shift $\Vec{\lambda}$ changes every midpoint along $\gamma_a$, including its endpoints, by $\Vec{\Delta}_a$.
    Since $m \le 3$, there are at most two such displacements, each of which is either $\lambda_1\eta_1$ or $-\lambda_m\eta_m$.
    Consequently, $\norm{\Vec{\Delta}_a} \le 2M^3$ for every $a \in [m-1]$.
    By assumption, both signs preserve nonnegativity in every coordinate outside $\mathbb{I}\cup\{\iota\}$. If $\iota \in \mathbb{I}$, we can use $\Vec{\lambda}$ itself, which has a negative entry and is feasible whenever all exponents are at least $R$. For $\iota \notin \mathbb{I}$, we choose the sign as follows.

    We now examine the midpoints along each bridge $\gamma_a$ to determine where a shift may violate nonnegativity in coordinate $\iota$.
    Let $J := \{a \in [m-1]:\eta_a(\iota) \le 0 \le \eta_{a+1}(\iota)\}$.
    For every $a \in [m-1]\setminus J$, we have either $\eta_a(\iota) > 0$ or $\eta_{a+1}(\iota) < 0$.
    If $\eta_a(\iota) > 0$, then each repetition of $\eta_a$ increases coordinate $\iota$ by at least one, while each vector along $\gamma_a$ decreases it by at most $M$.
    Hence, every midpoint $\Vec{x}$ along $\gamma_a$ satisfies $\Vec{x}(\iota) \ge e_a-M|\gamma_a|$.
    Symmetrically, if $\eta_{a+1}(\iota) < 0$, then $\Vec{x}(\iota) \ge e_{a+1}-M|\gamma_a|$.
    In either case, we have
    \[
        \Vec{x}(\iota)
        \ge \min\{e_a,e_{a+1}\}-M|\gamma_a|
        \ge R-M|\Theta|
        > 2M^3.
    \]
    Hence, both shifts induced by $\pm\Vec{\lambda}$ preserve nonnegativity at all midpoints along $\gamma_a$ for $a \notin J$.

    It remains to consider $\gamma_a$ for $a \in J$.
    We observe that $\Vec{\Delta}_a(\iota)$ is the same for every $a \in J$.
    Indeed, if $|J| \ge 2$, then necessarily $m = 3$ and $J = \{1,2\}$.
    By the definition of $J$, we have $\eta_1(\iota) \le 0 \le \eta_2(\iota) \le 0 \le \eta_3(\iota)$, and hence $\Vec{\Delta}_2(\iota)-\Vec{\Delta}_1(\iota) = \lambda_2\eta_2(\iota) = 0$.
    If $\Vec{\Delta}_a(\iota) \ge 0$ for every $a \in J$, we keep $\Vec{\lambda}$ unchanged, since it already has a negative entry.
    Otherwise, since all $\Vec{\Delta}_a(\iota)$ for $a \in J$ are equal, we negate $\Vec{\lambda}$ to make $\Vec{\Delta}_a(\iota) > 0$ for every $a \in J$.
    In the latter case, fix any $a \in J$.
    Since $m \le 3$, either $a = 1$ or $a = m-1$.
    If $a = 1$, then $\lambda_1\eta_1(\iota) = \Vec{\Delta}_a(\iota) > 0$ and $\eta_1(\iota) \le 0$, implying $\lambda_1 < 0$.
    Otherwise, $-\lambda_m\eta_m(\iota) = \Vec{\Delta}_a(\iota) > 0$ and $\eta_m(\iota) \ge 0$, implying $\lambda_m < 0$.
    In either case, $\Vec{\lambda}$ has at least one negative entry and satisfies $\Vec{\Delta}_a(\iota) \ge 0$ for every $a \in J$.
    Thus, $\Vec{\lambda}$ defines a feasible shift.
    Since the above argument applies to every witnessing run whose exponents are all at least $R$, we can repeatedly apply the same shift until some exponent becomes less than $R$, contradicting our choice of $\pi$.
    Therefore, $\min\{e_1,\ldots,e_m\} \le R$.

    Choose $a \in [m]$ attaining this minimum and unfold $\eta_a^*$ according to $e_a$.
    The resulting detailing $\widehat{\Theta}$ captures $\pi$, contains $m-1$ loops, and satisfies
    \[
        |\widehat{\Theta}|
        \le |\Theta|+e_a
        \le |\Theta|+R
        \le \PolyF{M}\cdot(|\Theta|+1).
    \]
    If the remaining loop effects are still linearly dependent, we set aside the initial and final bridges of $\widehat{\Theta}$ and repeat the argument, noting that the midpoint hypothesis is preserved by monotonicity along unfolded loop segments.
    After at most three iterations, we obtain a detailing $\Theta'$ with linearly independent loop effects and $|\Theta'| \le \PolyF{M}\cdot(|\Theta|+1)$.
    This completes the proof.
\end{claimproof}

\subsection{Characterizing Runs in the General Case}
\subsubsection{\texorpdfstring{Proofs of~\Cref{obs:drift}}{Proofs of Observation \getrefnumber{obs:drift}}}
\label{app:drift}

\ConfigurationDrift*

\begin{proof}
    Removing all loop iterations from the run from $\Vec{s}$ to $\Vec{x}_i$ yields a path with effect $\Vec{\Sigma}_i$.
    Since every loop effect lies in $\ker\Vec{n}$, we have
    \[
        \delta(\Vec{x}_i)
        = \Inner{\Vec{n},\Vec{s}+\Vec{\Sigma}_i}
        = \delta_{\Vec{s}}^i.
    \]
    Moreover, $\Vec{\Sigma}_i$ and $\Vec{\Sigma}_j$ differ by at most $|j-i|$ bridge vectors.
    We have
    \[
        |\delta(\Vec{x}_j)-\delta(\Vec{x}_i)|
        = |\Inner{\Vec{n},\Vec{\Sigma}_j-\Vec{\Sigma}_i}|
        \le 3\norm{\Vec{n}}\norm{\Vec{\Sigma}_j-\Vec{\Sigma}_i}
        \le 3\norm{\Vec{n}}\norm{\Lambda}|j-i|.
    \]
    The first inequality then follows from the second by considering positions $0$ and $i$, since $\Vec{x}_0 = \Vec{s}$.
\end{proof}

\subsubsection{\texorpdfstring{Proofs of~\Cref{lem:drift_dichotomy}}{Proofs of Lemma \getrefnumber{lem:drift_dichotomy}}}
\label{app:drift_dichotomy}

\DriftDichotomy*

\begin{proof}
    Note that $\delta(\Vec{x}_i) = \sum_{j \in [3]}\Vec{n}(j)\Vec{x}_i(j)$.
    Suppose that two coordinates of $\Vec{n}$ have the same nonzero sign, and let $\iota$ be the remaining coordinate.
    By~\cref{obs:drift}, we have
    \[
        \sum_{j \ne \iota}|\Vec{n}(j)|\Vec{x}_i(j)
        = |\sum_{j \ne \iota}\Vec{n}(j)\Vec{x}_i(j)|
        = |\delta_{\Vec{s}}^i-\Vec{n}(\iota)\Vec{x}_i(\iota)|
        \le |\delta_{\Vec{s}}^i|+\norm{\Vec{n}}\Vec{x}_i(\iota).
    \]
    Since $\Vec{x}_i \in \NN^3$ and $|\Vec{n}(j)| \ge 1$ for every $j \ne \iota$, the first statement follows.
    Otherwise, $\Vec{n}$ has at most one positive and at most one negative coordinate.
    Since $\Vec{n}$ is nonzero, by changing its sign if necessary, we may assume that it has exactly one negative coordinate.
    The remaining two coordinates are nonnegative, and at least one of them is zero.
    Hence, up to a permutation of the coordinates, we have $\Vec{n}(1) \ge 0$, $\Vec{n}(2) = 0$, and $\Vec{n}(3) < 0$.
\end{proof}

\subsubsection{\texorpdfstring{Proofs of~\Cref{thm:normal_form}}{Proofs of Theorem \getrefnumber{thm:normal_form}}}
\label{app:normal_form}

It remains to prove the three claims in Case~II. We use the notation of~\cref{subsec:general_case}, with $\Vec{n} = (a,0,-c)$, $a \ge 0$, $c > 0$, and $\mathbb{I} = \{3\}$.

\DriftThresholdTest*
\begin{claimproof}
    If $a > 0$, the identity $c\Vec{x}_i(3) = a\Vec{x}_i(1)-\delta_{\Vec{s}}^i$ shows that $\Vec{x}_i(3) \ge 0$ exactly when $\Vec{x}_i(1) \ge \lceil\delta_{\Vec{s}}^i/a\rceil$. Combining this with $\Vec{x}_i(1) \ge 0$ gives the stated threshold.
    If $a = 0$, choose a witnessing run from $\Vec{s}$ to $\Vec{t}$. Its third coordinate at position $i$ is $-\delta_{\Vec{s}}^i/c \ge 0$. By~\cref{obs:drift}, every path from $\Vec{s}$ captured by $\Lambda$ has this same third coordinate at position $i$. Thus $\delta_{\Vec{s}}^i \le 0$ and $h_i = 0$, giving the equivalence in this case as well.
\end{claimproof}

\RelaxedRunEquivalence*
\begin{claimproof}
    Fix a vector of loop exponents $\Vec{e}$ and let $\pi$ and $\widehat{\pi}$ be the corresponding paths captured by $\Lambda$ and $\widehat{\Lambda}$, respectively.
    We show that $\Vec{s}\xrightarrow{\pi}\Vec{t}$ if and only if $\widehat{\Vec{s}}\xrightarrow{\widehat{\pi}}_{\mathbb{I}}\widehat{\Vec{t}}$.
    For each $i \in [0,|\Lambda|]$, let $\Vec{x}_i$ and $\widehat{\Vec{x}}_i$ be the midpoint vectors at position $i$ along $\pi$ and $\widehat{\pi}$ starting from $\Vec{s}$ and $\widehat{\Vec{s}}$, respectively.
    By construction, the two midpoint vectors differ only in the first coordinate, with
    \[
        \widehat{\Vec{x}}_i = \Vec{x}_i-(h_i,0,0).
    \]
    In particular, $\Vec{x}_{|\Lambda|} = \Vec{t}$ if and only if $\widehat{\Vec{x}}_{|\Lambda|} = \widehat{\Vec{t}}$.
    Moreover, by~\cref{clm:drift_threshold_test}, we have
    \[
        \Vec{x}_i \in \NN^3
        \iff \Vec{x}_i(1) \ge h_i\text{ and }\Vec{x}_i(2) \ge 0
        \iff \widehat{\Vec{x}}_i \in X_{\mathbb{I}}.
    \]
    Since the validity of a run is determined by its midpoints, this establishes the desired one-to-one correspondence.
    It remains to bound the length and norm of $\widehat{\Lambda}$.
    By construction, we have $|\widehat{\Lambda}| = |\Lambda|$.
    By the definition of $h_i$ and~\cref{obs:drift}, we have
    \[
        |h_{i+1}-h_i|
        \le |\delta_{\Vec{s}}^{i+1}-\delta_{\Vec{s}}^i|
        \le 3\norm{\Vec{n}}\norm{\Lambda}.
    \]
    Consequently $\norm{\widehat{\Lambda}} \le (1+3\norm{\Vec{n}})\cdot\norm{\Lambda}$.
\end{claimproof}

\RelaxedReturningDetailing*

\begin{claimproof}
    Let $\widehat{\pi}$ be a $(2,\widehat{B})$-returning run from $\widehat{\Vec{s}}$ to $\widehat{\Vec{t}}$ captured by $\widehat{\Lambda}'$.
    By~\cref{clm:relaxed_run_equivalence}, there exists a run $\pi$ from $\Vec{s}$ to $\Vec{t}$ captured by $\Lambda$ with the same loop exponents as $\widehat{\pi}$.
    Unfolding the same loops with the same exponents as in $\widehat{\Lambda}'$ yields a detailing $\Lambda'$ of $\Lambda$ capturing $\pi$, with $|\Lambda'| = |\widehat{\Lambda}'|$.

    Let $\widehat{\Lambda}' = \widehat{\Gamma}_1\cdots\widehat{\Gamma}_m$ be a decomposition witnessing that $\widehat{\pi}$ is $(2,\widehat{B})$-returning, and let $\Lambda' = \Gamma_1\cdots\Gamma_m$ be the corresponding decomposition of $\Lambda'$.
    Since $\Gamma_j$ and $\widehat{\Gamma}_j$ contain exactly the same loop vectors for every $j \in [m]$, each $\Gamma_j$ satisfies the first condition of a returning run.
    Moreover, since the transformation modifies only the first coordinate of the source vector and the bridge vectors, the second counter has the same value at every step of $\pi$ and $\widehat{\pi}$.
    Hence, the second counter is at most $\widehat{B}$ at every boundary between consecutive blocks of $\pi$.
    Therefore, $\pi$ is $(2,\widehat{B})$-returning.

    Finally, by~\cref{prop:one_safe_coordinate,clm:relaxed_run_equivalence}, we have
    \[
        |\Lambda'| = |\widehat{\Lambda}'|
        \le \PolyF{\norm{\widehat{\Lambda}}}\cdot(|\widehat{\Lambda}|+1)
        \le \PolyF{\norm{\Lambda},\norm{\Vec{n}}}\cdot(|\Lambda|+1)
    \]
    and $\widehat{B} \le \PolyF{\norm{\widehat{\Lambda}}} \le \PolyF{\norm{\Lambda},\norm{\Vec{n}}}$.
\end{claimproof}

Taking the prefix to be empty and $\Vec{z} = \Vec{s}$ completes Case~II.
\section{\texorpdfstring{Proofs for~\cref{sec:hybrid_repr}}{Proofs for Hybrid-Sets for Geometrically 2-Dimensional Reachability}}
\label{app:hybrid_repr}

In this appendix we provide proofs omitted from~\cref{sec:hybrid_repr}.
We start with the analysis of SLPS.

\subsection{Geometrically 2-Dimensional 3-SLPS}
As in the main text of~\cref{sec:hybrid_repr}, we fix a geometrically 2-dimensional 3-SLPS $\Lambda$. The goal of this subsection is to prove the following lemmas.

\SLPSHybridPropagation*

\SLPSArithmeticSlice*

Let's fix a hybrid set $S = \Vec{s} + \Hybrid{P}{\Vec{w}}{K}$ as in the assumptions of both lemmas.
Consider any run $\Vec{x} \xrightarrow{\Lambda} \Vec{y}$, where $\Vec{x} \in S$.
Let $\Vec{n} \in \ZZ^3$ be nonzero such that $\CycleSpace(\Lambda) \subseteq \ker \Vec{n}$ and $P \subseteq \ker \Vec{n}$.
Observe that $\Inner{\Vec{n}, \Vec{x}} = \Inner{\Vec{n}, \Vec{s}}$.
According to \cref{thm:normal_form}, there exists a run captured by $\Lambda$ of the form 
\begin{equation*}
    \Vec{x} \xrightarrow{\pi_{\text{pre}}} \Vec{z} 
    \xrightarrow{\pi_{\text{suf}}} \Vec{y}
\end{equation*}
such that 
\begin{enumerate}
    \item either $\pi_{\text{pre}} = \varepsilon$ is empty and $\Vec{z} = \Vec{x}$, or $\pi_{\text{pre}} \ne \varepsilon$ is non-empty and $\norm{\Vec{z}} \le \PolyF{\norm{\Lambda}, \norm{\Vec{n}}} \cdot (|\Inner{\Vec{n}, \Vec{s}}| + |\Lambda| + 1)$;
    \item the suffix $\pi_{\text{suf}}$ is an $(\iota, B)$-returning run captured by a detailing $\Lambda_{\text{suf}}$ of some suffix of $\Lambda$, where $\iota \in [3]$ and $B \in \NN$, and 
    \begin{equation*}
        |\Lambda_{\text{suf}}| \le \PolyF{\norm{\Lambda}, \norm{\Vec{n}}} \cdot (|\Lambda| + 1), \qquad B \le \PolyF{\norm{\Lambda}, \norm{\Vec{n}}}.
    \end{equation*}
\end{enumerate}
We define $S_{\text{suf}}$ to be $S$ when $\pi_{\text{pre}}$ is empty, and let it be $\{\Vec{z}\}$ otherwise.
Let $W$ be the set collecting all tuples $(S_{\text{suf}}, \Lambda_{\text{suf}}, \iota, B)$ that is produced from~\cref{thm:normal_form} from all runs $\Vec{x} \xrightarrow{\Lambda} \Vec{y}$ where $\Vec{x}$ ranges over $S$.
It should be clear that 
\begin{equation} \label{eq:ret-decomp}
    \Reach_\Lambda(S) = \bigcup_{(S_{\text{suf}}, \Lambda_{\text{suf}}, \iota, B) \in W} \Reach^{(\iota, B)}_{\Lambda_{\text{suf}}}(S_{\text{suf}}),
    \tag{\textsc{RetDecomp}}
\end{equation}
where $\Reach^{(\iota, B)}_{\Lambda_{\text{suf}}}$ is the set of reachable points through an $(\iota, B)$-returning run.

In the following we fix a tuple $(S_{\text{suf}}, \Lambda_{\text{suf}}, \iota, B) \in W$ and consider the set $\Reach^{(\iota, B)}_{\Lambda_{\text{suf}}}(S_{\text{suf}})$.
According to \cref{thm:normal_form}, the SLPS $\Lambda_{\text{suf}}$ admits an $(\iota, B)$-returning run.
Hence by \cref{def:returning-run}, it can be decomposed into 
\begin{equation*}
    \Lambda_{\text{suf}} = \Gamma_0 \Gamma_1 \cdots \Gamma_k
\end{equation*}
where each block $\Gamma_i$ is a non-empty SLPS containing at most two loops.
Moreover, some $\Vec{v} \in \ker \Vec{n}$ satisfies $\Vec{v}(\iota) \ne 0$.
In particular, this implies that $\Vec{n}$ and $\Vec{e}_{\iota}$ are not parallel.
In the following we analyze each block $\Gamma_i$ of $\Lambda_{\text{suf}}$.
At first, we give a useful conversion from hybrid sets whose periods are one-dimensional into arithmetic sets.

\paragraph{One-Dimensional Hybrid Sets.}

\begin{lemma} \label{lem:arithmetic_of_hybrid_of_rank_one}
    Let $S = \Vec{s} + \Hybrid{P}{\Vec{w}}{K} \subseteq \NN^3$ be a hybrid set where $\Rank(P) \le 1$. Then there exists $\Vec{d} \in \NN^3$ with $\norm{\Vec{d}} \le \norm{P}$ such that $S$ is equal to a finite union of arithmetic sets $\Vec{t} + \Vec{d}^{\le T}$ where $T \in \NN \cup \{\infty\}$ and $\Vec{t} \in \NN^3$ satisfy $\norm{\Vec{t}} \le \norm{\Vec{s}} + \norm{P}^2$.
\end{lemma}

\begin{proof}
    If $\Rank(P) = 0$, we trivially have $S = \Vec{s} + \Vec{0}^{\le 0}$. 
    In the following we assume $\Rank(P) = 1$.
    Write $P=\{\Vec{p}_1,\ldots,\Vec{p}_m\}$. Since $\Rank(P)=1$, we can write each period as $\Vec{p}_i=a_i\Vec{v}$ for a common vector $\Vec{v}\in\NN^3$ and positive integers $a_i$.
    Indeed, $\Vec{v}$ can be obtained from any nonzero $\Vec{p}_i$ by dividing each entry by the greatest common divisor of all entries.
    Choose $j\in[m]$ minimizing $\Vec{w}(j)/a_j$ and set $\Vec{d}=\Vec{p}_j$. 
    This guarantees that $\norm{\Vec{d}} \le \norm{P}$.

    Fix $\Vec{x}\in S$, and write it as 
    \begin{equation*}
        \Vec{x} = \Vec{s} + \sum_{i = 1}^m \Vec{\lambda}(i) \Vec{p}_i,
    \end{equation*}
    where $\Inner{\Vec{w}, \Vec{\lambda}} \le K$.
    Choose $\Vec{\lambda}$ so that the sum $L := \sum_{i \ne j} \Vec{\lambda}(i)$ is minimal.
    We claim that $L < a_j$. 
    Otherwise, consider the chain
    \begin{equation*}
        \Vec{\lambda} =: \Vec{\lambda}_L > \Vec{\lambda}_{L-1} > \cdots > \Vec{\lambda}_0
    \end{equation*}
    where $\Vec{\lambda}_{t - 1}$ is obtained from $\Vec{\lambda}_t$ by decreasing exactly one coordinate $i \ne j$ by one.
    As $L \ge a_j$, there must be two positions $t_1 > t_2$ satisfying 
    \begin{equation*}
        \sum_{i \ne j} \Vec{\lambda}_{t_1}(i) a_i \equiv 
        \sum_{i \ne j} \Vec{\lambda}_{t_2}(i) a_i \pmod{a_j}.
    \end{equation*}
    Hence $\sum_{i \ne j} \Vec{\lambda}_{t_1}(i) a_i = \sum_{i \ne j} \Vec{\lambda}_{t_2}(i) a_i + q \cdot a_j$ for some $q > 0$.
    Now we define $\Vec{\lambda}' \in \NN^m$ satisfying 
    \begin{equation*}
        \Vec{\lambda}'(i) = \begin{cases}
            \Vec{\lambda}(i) - (\Vec{\lambda}_{t_1}(i) - \Vec{\lambda}_{t_2}(i)), & i \ne j,\\
            \Vec{\lambda}(j) + q, & i = j
        \end{cases}.
    \end{equation*}
    It is easy to verify that $\Vec{x} = \Vec{s} + \sum_{i = 1}^m \Vec{\lambda}'(i) \Vec{p}_i$ as well. Moreover, the total weight does not increase:
    \begin{align*}
        \Inner{\Vec{w}, \Vec{\lambda}'} - \Inner{\Vec{w}, \Vec{\lambda}}
        &= q\,\Vec{w}(j) - \sum_{i \ne j}
            \bigl(\Vec{\lambda}_{t_1}(i) - \Vec{\lambda}_{t_2}(i)\bigr)\Vec{w}(i)\\
        &= q\,\Vec{w}(j) - \sum_{i \ne j}
            \frac{w(i)}{a_i} \bigl(\Vec{\lambda}_{t_1}(i) - \Vec{\lambda}_{t_2}(i)\bigr) a_i \\
        &\le q\,\Vec{w}(j) - \frac{\Vec{w}(j)}{a_j}
            \sum_{i \ne j} \bigl(\Vec{\lambda}_{t_1}(i) - \Vec{\lambda}_{t_2}(i)\bigr)a_i
         = 0.
    \end{align*}
    The existence of $\Vec{\lambda}'$ contradicts the minimality of $L$. Hence we conclude that $L < a_j$.
    Now let 
    \begin{equation*}
        T = \left\{
            \Vec{\lambda} \in \NN^m : \Vec{\lambda}(j) = 0, \, \sum_{i \ne j} \Vec{\lambda}(i) < a_j, \, \Inner{\Vec{w}, \Vec{\lambda}} \le K
        \right\}.
    \end{equation*}
    To each $\Vec{\lambda} \in T$, we associate the following number
    \begin{equation*}
        K_{\Vec{\lambda}} := \left\lfloor 
            \frac{K - \Inner{\Vec{w}, \Vec{\lambda}}}{\Vec{w}(j)} 
        \right\rfloor,
    \end{equation*}
    which could be $\infty$ if $\Vec{w}(j) = 0$
    By the above argument, we know that 
    \begin{equation*}
        S = \bigcup_{\Vec{\lambda} \in T} \left( \Vec{s} + P \Vec{\lambda} + \Vec{p}_j^{\le K_{\Vec{\lambda}}} \right).
    \end{equation*}
    Now we have represented $S$ as a finite union of arithmetic sets $\Vec{t} + \Vec{d}^{\le K'}$ as desired, where the base vector satisfies
    \begin{align*}
        \norm{\Vec{t}} \le \norm{\Vec{s}} + a_j \cdot \norm{P} \le \norm{\Vec{s}} + \norm{P}^2
    \end{align*}
    as $a_j \le \norm{\Vec{p}_j} \le \norm{P}$.
\end{proof}

Now we move back to the analysis of $\Lambda_\text{suf} = \Gamma_0 \Gamma_1 \cdots \Gamma_k$.

\paragraph{The First Block.}
We start with the first block $\Gamma_0$.
Let $S_{\text{suf}}$ be written as $\Vec{s}_s + \Hybrid{P_s}{\Vec{w}_s}{K_s}$.
Notice that there are two cases: (i) either $S_{\text{suf}} = S$, (ii) or $S_{\text{suf}} = \{\Vec{z}\}$ satisfying 
\begin{equation*}
    \norm{\Vec{z}} \le \PolyF{\norm{\Lambda}, \Vec{n}} \cdot (|\Inner{\Vec{n}, \Vec{s}}| + |\Lambda| + 1) \le 
    \PolyF{\norm{\Lambda}, \Vec{n}} \cdot (\norm{\Vec{s}} + |\Lambda| + 1).
\end{equation*}
In either case we have $\norm{\Vec{s}_s} \le \PolyF{\norm{\Lambda}, \Vec{n}} \cdot (\norm{\Vec{s}} + |\Lambda| + 1)$ and $\norm{P_s} \le \norm{P}$, $\norm{\Vec{w}_s} \le \norm{\Vec{w}}$.
After the first block $\Gamma_0$, the coordinate $\iota$ should be bounded by $B$ in an $(\iota, B)$-returning run. Hence we enumerate all possible values $\ell$ below $B$.

\begin{lemma} \label{lem:first-block-propagation}
    Let $\ell \le B$ be a non-negative integer. The reachability set $\Reach_{\Gamma_0}(S_\text{suf}) \cap \{\Vec{x} \in \NN^3 : \Vec{x}(\iota) = \ell\}$ is a finite union of arithmetic sets $\Vec{t} + \Vec{d}^{\le K'}$ where $\Vec{t}, \Vec{d} \in \NN^3$ satisfies $\Vec{d} \in \ker\Vec{n} \cap \ker\Vec{e}_{\iota}$ and
    \begin{equation*}
        \norm{\Vec{t}} \le \PolyF{\norm{\Lambda}, \norm{P}, \norm{\Vec{n}}} \cdot (\norm{\Vec{s}} + |\Lambda| + 1),
        \quad 
        \norm{\Vec{d}} \le \PolyF{\norm{\Lambda}, \norm{P}, \norm{\Vec{n}}}.
    \end{equation*}
    Moreover, if $\Rank(P) = 1$, the period bound improves to $\norm{\Vec{d}} \le \PolyF{\norm{\Lambda}, \norm{\Vec{n}}} \cdot (\norm{P} + 1)$.
\end{lemma}

\begin{proof}
    We assume $\Gamma_0 =: \alpha_0 \beta_1^* \alpha_1 \beta_2^* \alpha_2$. Notice that by~\cref{thm:normal_form}, $\Gamma_0$ may contain one or zero loops. Here we require there are exactly two loops, which might be empty.
    We describe the runs of $\Gamma_0$ by a system $\mathcal{E}$ of linear inequalities. The variables will be $n_1, n_2 \in \NN$, $\Vec{\lambda} \in \NN^{|P_s|}$, and $\Vec{t} \in \NN^3$.
    Write $\Vec{u}=\Vec{s}_s+P_s\Vec{\lambda}$ for the starting vector, $\Vec{a}_j=\Eff(\alpha_j)$ and $\Vec{b}_j=\Eff(\beta_j)$.
    The constraints include the following inequalities.
    \begin{equation}
        \begin{aligned}
            \Vec{u} &\ge \Drop(\alpha_0),\\
            \Vec{u}+\Vec{a}_0+n_1\Vec{b}_1 &\ge \Drop(\alpha_1),\\
            \Vec{u}+\Vec{a}_0+n_1\Vec{b}_1+\Vec{a}_1+n_2\Vec{b}_2 &\ge \Drop(\alpha_2).
        \end{aligned}
        \tag{$\mathcal{E}$-I}\label{eq:first-block-inequalities}
    \end{equation}
    These conditions keep both endpoints of each loop segment non-negative, so every intermediate repetition is also valid.
    Finally, the target satisfy
    \begin{equation}
        \Vec{t}=\Vec{u}+\sum_{j=0}^2\Vec{a}_j+n_1\Vec{b}_1+n_2\Vec{b}_2,
        \qquad \Vec{t}(\iota)=\ell.
        \tag{$\mathcal{E}$-E}\label{eq:first-block-equalities}
    \end{equation}
    Let $T$ be the set of solutions to $\mathcal{E}$ projected onto $\Vec{t}$. It is easy to verify that  
    \begin{equation*}
        T = \Reach_{\Gamma_0}(\Vec{s}_s + P_s^*) \cap \{\Vec{x} \in \NN^3 : \Vec{x}(\iota) = \ell\}.
    \end{equation*}
    We first apply~\cref{lem:linear_system} to capture $T$ by semilinear sets.
    Let $B$ be the coefficient matrix of $\mathcal{E}$. 
    We view every equality constraint as two opposite inequalities. 
    Also let $\Vec{b}$ collects all constant terms in $\mathcal{E}$.
    Notice that we may partition the columns of $B$ into 3 blocks: $B_P$ contains the coefficients regarding the periods $P_s$, whose columns are repetitions of vectors in $P_s$; $B_\beta$ contains the coefficients regarding the loop effects, whose columns are repetitions of $\Eff(\beta_j)$; and $B_I$ contains coefficients regarding the equality constraints, whose columns have entries in $\{-1, 0, 1\}$. Their norms and ranks satisfy:
    \begin{equation}
        \begin{alignedat}{2}
            \norm{B_P}     &\le \norm{P_s} \le \norm{P},                           &\qquad r_P := \Rank(B_P)     &\le \Rank(P) \le 2;\\
            \norm{B_\beta} &\le \norm{\Gamma_0} \le \norm{\Lambda_{\text{suf}}} \le \norm{\Lambda}, &\qquad r_\beta := \Rank(B_\beta) &\le 2;\\
            \norm{B_I}     &= 1,                                    &\qquad r_i := \Rank(B_I)     &\le 3.
        \end{alignedat}
        \tag{\textsc{Mat}}\label{eq:first-block-matrix-parameters}
    \end{equation}
    Towards applying~\cref{lem:linear_system}, we define the following number 
    \begin{equation*}
        M := (r_P + r_\beta + r_i + 1)! \cdot \norm{B_P}^{r_P} \cdot \norm{B_\beta}^{r_\beta} \cdot \norm{B_I}^{r_I} 
        \le \bigO(1) \cdot \norm{P}^{r_P} \cdot \norm{\Lambda}^2.
    \end{equation*}
    Moreover, the constant term $\Vec{b}$ has norm bounded by 
    \begin{equation*}
        D := \norm{\Vec{b}} \le \norm{\Vec{s}_s} + \norm{\Gamma_0} \cdot |\Gamma_0| + \ell \le \norm{\Vec{s}_s} + \norm{\Lambda} \cdot |\Lambda_{\text{suf}}| + B.
    \end{equation*}
    Notice that the number of variables is $|P_s| + \bigO(1) \le \bigO(1 + \norm{P}^2)$.
    Now we apply~\cref{lem:linear_system} to $\mathcal{E}$. 
    By projecting the solutions of $\mathcal{E}$ onto the variable $\Vec{t}$, there exist finite sets $T_0, R \subseteq \NN^3$ such that $T = \bigcup_{\Vec{t} \in T_0} \Vec{t} + R^*$, and that 
    \begin{align*}
        \norm{T_0} &\le \bigO(1 + \norm{P}^2) \cdot M \cdot D \le \PolyF{\norm{\Lambda}, \norm{P}, \norm{\Vec{n}}} \cdot (\norm{\Vec{s}} + |\Lambda| + 1), \\
        \norm{R} &\le \bigO(1 + \norm{P}^2) \cdot M \le \PolyF{\norm{\Lambda}, \norm{P}, \norm{\Vec{n}}}.
    \end{align*}
    At this point we should take into consideration the constraint $\Inner{\Vec{w}_s, \Vec{\lambda}} \le K_s$ of the hybrid source set $S_{\text{suf}}$.
    We enumerate $R =: \{\Vec{r}_1, \ldots, \Vec{r}_m\}$. Let $\Vec{r}_i^\lambda \in \NN^{|P_s|}$ be the homogeneous solution of $\mathcal{E}$ corresponding to $\Vec{r}_i$ projected to $\Vec{\lambda}$. 
    If there are multiple solutions corresponding to $\Vec{r}_i$, we pick $\Vec{r}_i^\lambda$ so that $\Inner{\Vec{w}_s, \Vec{r}_i^\lambda}$ is minimal.
    We define the vector $\Vec{w}' \in \NN^{m}$ by 
    \begin{equation*}
        \Vec{w}'(i) := \Inner{\Vec{w}_s, \Vec{r}_i^\lambda}.
    \end{equation*}
    For each $\Vec{t}_0 \in T_0$ we define $\lambda_{\Vec{t}_0}$ to be the inhomogeneous solution of $\mathcal{E}$ corresponding to $\Vec{t}_0$ projected to $\Vec{\lambda}$.
    Again we need to make $\Inner{\Vec{w}_s, \lambda_{\Vec{t}_0}}$ minimal.
    Let $K_{\Vec{t}_0} := K_s - \Inner{\Vec{w}_s, \lambda_{\Vec{t}_0}}$.
    It is easy to verify that 
    \begin{equation*}
        \Reach_{\Gamma_0}(S_\text{suf}) \cap \{\Vec{x} \in \NN^3 : \Vec{x}(\iota) = \ell\} = 
        \bigcup_{\substack{\Vec{t}_0 \in T_0 \\ K_{\Vec{t}_0} \ge 0}} \Vec{t}_0 + \Hybrid{R}{\Vec{w}'}{K_{\Vec{t}_0}}.
    \end{equation*}
    Moreover, from the constraint $\Vec{x}(\iota) = \ell$ we must have $R \subseteq \ker \Vec{e}_{\iota}$.
    Also, since $R$ are solutions to the homogeneous version of $\mathcal{E}$, it can be verified that $R \subseteq (P \cup \{\beta_1, \beta_2\})^*$. Hence $R \subseteq \ker \Vec{n}$ as well.
    As $\Vec{n}$ is not parallel to $\Vec{e}_{\iota}$, we know that $\Rank(R) \le 1$.
    Now by~\cref{lem:arithmetic_of_hybrid_of_rank_one}, it can be represented as a finite union of arithmetic sets $\Vec{t} + \Vec{d}^{\le K'}$ where $\Vec{d} \in R \subseteq \ker\Vec{n}\cap \ker\Vec{e}_{\iota}$, and
    \begin{align*}
        \norm{\Vec{t}} &\le \norm{T_0} + \norm{R}^2 \le \PolyF{\norm{\Lambda}, \norm{P}, \norm{\Vec{n}}} \cdot (\norm{\Vec{s}} + |\Lambda| + 1),\\
        \norm{\Vec{d}} &\le \norm{R} \le \PolyF{\norm{\Lambda}, \norm{P}, \norm{\Vec{n}}}.
    \end{align*}
    We are left with the case $\Rank(P) \le 1$.
    
    \proofparagraph{Source with Rank-One Periods.}
    In the case $\Rank(P) \le 1$, the source set $S_{\text{suf}} = \Vec{s}_s + \Hybrid{P_s}{\Vec{w}_s}{K_s}$ also satisfy $\Rank(P_s) \le 1$. By~\cref{lem:arithmetic_of_hybrid_of_rank_one}, it can be represented as a finite union of arithmetic sets $\Vec{t} + \Vec{d}^{\le J}$, where 
    \begin{equation*}
        \norm{\Vec{t}} \le \norm{\Vec{s}_s} + \norm{P_s}^2, 
        \qquad 
        \norm{\Vec{d}} \le \norm{P_s}.
    \end{equation*}
    We only need to prove the lemma for each single arithmetic set. 
    As in the general case, we describe the reachability set 
    \begin{equation*}
        T = \Reach_{\Gamma_0}(\Vec{t} + \Vec{d}^*) \cap \{\Vec{x} \in \NN^3 : \Vec{x}(\iota) = \ell\}
    \end{equation*}
    as the solutions to a system of linear inequalities $\mathcal{E}$.
    Notice that in this case the variable $\lambda$ becomes a scalar. And the total number of variables in $\mathcal{E}$ is a constant.
    Moreover, the bounds in~\cref{eq:first-block-matrix-parameters} improves to $r_P \le 1$. Hence the bounds for $M$ improves to $M \le \bigO(1) \cdot (\norm{P} + 1) \cdot \norm{\Lambda}^2$.
    Similarly, we apply~\cref{lem:linear_system} to represent $T = \bigcup_{\Vec{t} \in T_0} \Vec{t} + R^*$. In particularly, we now have 
    \begin{equation*}
        \norm{R} \le \bigO(1) \cdot M \le \PolyF{\norm{\Lambda}, \norm{\Vec{n}}} \cdot (\norm{P} + 1).
    \end{equation*}
    Following the procedures in the general case to impose the bound $\lambda \le J$, we obtain the desired arithmetic sets $\Vec{t}' + \Vec{d}'^{\le K'}$ with 
    \begin{align*}
        \norm{\Vec{t}'} &\le \norm{T_0} + \norm{R}^2 \le \PolyF{\norm{\Lambda}, \norm{P}, \norm{\Vec{n}}} \cdot (\norm{\Vec{s}} + |\Lambda| + 1),\\
        \norm{\Vec{d}'} &\le \norm{R} \le \PolyF{\norm{\Lambda}, \norm{\Vec{n}}} \cdot (\norm{P} + 1).
    \end{align*}
    This concludes the lemma.
\end{proof}

\paragraph{Middle Blocks.}
We now handle the middle blocks $\Gamma_1, \ldots, \Gamma_{k-1}$ of $\Lambda_{\text{suf}}$. On an $(\iota, B)$-returning run, both endpoint of each middle block have their $\iota$-th coordinate bounded by $B$. From~\cref{lem:first-block-propagation}, the input to the first middle block $\Gamma_1$ is an arithmetic set. So we also seek an arithmetic set output in each block.
In the following we fix a block $\Gamma = \Gamma_i$ for some $1 \le i < k$.
According to~\cref{thm:normal_form}, $\Gamma$ contains at most two loops. If it contains exactly two loops then at least one has nonzero effect in coordinate $\iota$.
Denote $L := \ker \Vec{n} \cap \ker \Vec{e}_{\iota}$ be the intersection line. We first handle the case where $L$ contains a non-zero non-negative vector.

\begin{lemma} \label{lem:middle-blocks-propagarion-infinite}
    Fix $\ell,\ell'\in[0,B]$.
    Let $S=\Vec{s}+\Vec{p}^{\le J}$ be an arithmetic set with $\Vec{s}(\iota)=\ell$ and $\Vec{p}\in L$.
    Assume that $L$ contains a nonzero non-negative vector.
    Then the reachability set $\Reach_{\Gamma}(S)\cap\{\Vec{x}\in\NN^3:\Vec{x}(\iota)=\ell'\}$
    is a finite union of arithmetic sets $\Vec{t}+(\Vec{d})^{\le K}$ with $\Vec{t}(\iota)=\ell'$ and $\Vec{d}\in L$, such that
    \begin{align*}
        \norm{\Vec{t}} \le \norm{\Vec{s}} + \PolyF{\norm{\Lambda}, \norm{\Vec{n}}} \bigl(|\Gamma| + \norm{\Vec{p}} + 1\bigr), \quad
        \norm{\Vec{d}} \le \max\{\norm{\Vec{p}}, \PolyF{\norm{\Lambda}, \norm{\Vec{n}}}\}.
    \end{align*}
\end{lemma}

\begin{proof}
    Assume $\Gamma = \alpha_0 \beta_1^* \alpha_1 \beta_2^* \alpha_2$.
    Notice that any point in $R := \Reach_{\Gamma}(S)\cap\{\Vec{x}\in\NN^3:\Vec{x}(\iota)=\ell'\}$ must be reachable by some run of the form 
    \begin{equation*}
        \Vec{s} + j \Vec{p} \xrightarrow{\alpha_0 \beta_1^{k_1} \alpha_1 \beta_2^{k_2} \alpha_2} \Vec{y}.
    \end{equation*}
    We study which parameters $j, k_1, k_2$ yield valid run with target $\Vec{y}$ satisfying $\Vec{y}(\iota) = \ell'$.
    
    First we look at the effect in coordinate $\iota$. Notice that $\Vec{p} \in \ker \Vec{e}_{\iota}$ thus $\Vec{p}(\iota) = 0$. We denote $\delta := \ell' - \ell - \Eff(\alpha_0\alpha_1\alpha_2)(\iota) \le 2B + |\Gamma| \cdot \norm{\Lambda}$. Then $k_1, k_2 \in \NN$ must satisfy 
    \begin{equation*}
        k_1 \cdot \beta_1(\iota) + k_2 \cdot \beta_2(\iota) = \delta.
    \end{equation*}
    We assume the solutions to the above equation are non-empty; otherwise $R = \emptyset$ and the lemma holds trivially.
    Now the set of $(k_1, k_2) \in\NN^2$ satisfying the above equation is an arithmetic set $\Vec{k}_0 + \Vec{u}^{\le T}$ where $T \in \NN\cup \{\infty\}$.
    \begin{itemize}
        \item $\Vec{u} := (-\beta_2(\iota), \beta_1(\iota)) / \gcd(\beta_2(\iota), \beta_1(\iota))$, in particular $\norm{\Vec{u}} \le \norm{\Lambda}$;
        \item We can pick a base solution $\Vec{k}_0 \in \NN^2$ such that $\norm{\Vec{k}_0} \le |\delta| + \norm{\Lambda}^2$. Indeed, if one of $\beta_1(\iota)$ or $\beta_2(\iota)$ is zero, this fact is trivial. Otherwise, we assume $\beta_1(\iota) > 0$ by flipping the signs if needed. If $\beta_2(\iota) > 0$ as well, we must have $k_1, k_2 \le |\delta|$ for any solution $k_1, k_2$. Otherwise, we pick $\Vec{k}_0 = (q, r)$ from the non-negative solutions where $r$ is minimal. We must have either $q < \Vec{u}(1) \le -\beta_2(\iota)$ or $r < \Vec{u}(2) \le \beta_1(\iota)$, as otherwise they can be decreased by subtracting $\Vec{u}$. In either cases we can derive $\norm{\Vec{k}_0} \le |\delta| + \norm{\Lambda}^2$.
    \end{itemize}
    Notice that $L = \ker\Vec{n} \cap \ker\Vec{e}_{\iota}$ can be expressed as $\Span{\Vec{v}}$ where $\Vec{v}$ can be chosen as the cross-product of $\Vec{n}$ and $\Vec{e}_{\iota}$. 
    We require $\Vec{v} \ge \Vec{0}$ as $L$ contains a non-zero non-negative vector.
    We further divide $\Vec{v}$ by the greatest common divisor of its entries. We have $\norm{\Vec{v}} \le \norm{\Vec{n}}$. Notice that we have assumed $\Vec{p} \in L$. Thus $\Vec{p} = a \Vec{v}$ for some $a \in \NN$. In the following, we define 
    \begin{equation*}
        \Vec{h} := \Vec{u}(1) \beta_1 + \Vec{u}(2) \beta_2, 
        \qquad 
        \Vec{h}_0 := \Vec{k}_0(1) \beta_1 + \Vec{k}_0(2) \beta_2.
    \end{equation*}
    In particular, $\Vec{h} \in \CycleSpace(\Gamma)\cap\ker\Vec{e}_{\iota} \subseteq L$. Hence $\Vec{h} = h \Vec{v}$ for some $h \in \ZZ$. 
    We have $|h|\norm{\Vec{v}} = \norm{\Vec{h}} \le 2\norm{\Lambda}^2$.
    The two parameters $k_1, k_2$ can be replaced by a single parameter $t$ representing the multiple of $\Vec{u}$. We now impose the non-negative constraints as in~\cref{eq:first-block-inequalities}. The parameters $j, t$ must satisfy 
    \begin{equation}
    \begin{aligned}
        \Vec{s} + j \Vec{p} &\ge \Drop(\alpha_0),\\
        \Vec{s} + j \Vec{p} + \Eff(\alpha_0)
            + \bigl(\Vec{k}_0(1) + t\Vec{u}(1)\bigr)\beta_1 &\ge \Drop(\alpha_1),\\
        \Vec{s} + j \Vec{p} + \Eff(\alpha_0\alpha_1)
            + \Vec{h}_0 + t\Vec{h} &\ge \Drop(\alpha_2).
    \end{aligned}
    \tag{$\mathcal{E}'$} \label{eq:middle-block-jt}
    \end{equation}
    Each $j\le J, t\le T$ satisfying the above conditions corresponds to a reachable point $\Vec{y}(j, t)$ in $R$, where
    \begin{equation*}
        \Vec{y}(j, t) = \Vec{s} + \Vec{f} + (aj + ht) \Vec{v}
    \end{equation*}
    where $\Vec{f} := \Eff(\alpha_0 \alpha_1 \alpha_2) + \Vec{h}_0$. In other words, $R = \{\Vec{y}(j, t) : j \le J, t \le T, j, t\text{ satisfy }\mathcal{E}'\}$.
    
    Notice that each inequality in~\cref{eq:middle-block-jt} can be reformulated as the form
    \begin{equation} \label{eq:middle-block-jt-normal-form}
        \Vec{s} + j \cdot a\Vec{v} + \Vec{c}_i + t \Vec{d}_i \ge \Vec{0}.
    \end{equation}
    Observe that $\norm{\Vec{d}_i} \le 2\norm{\Lambda}^2 + 1$. 
    Let $F = \max\{\norm{\Vec{f}}, \max_i \norm{\Vec{c}_i}\}$, we have 
    \begin{equation*}
        F \le 2|\Gamma| \cdot \norm{\Gamma} + \norm{\Vec{h}_0} + \norm{\Vec{k}_0} \norm{\Gamma} \le \PolyF{\norm{\Lambda}, \norm{\Vec{n}}} \cdot (|\Gamma| + 1).
    \end{equation*}
    For each fixed $j \in \NN$, the set of values $t \in \NN$ such that $j, t$ satisfy~\cref{eq:middle-block-jt} form an interval $[t_j^L, t_j^R]$ which might be infinite. Notice that we always have $t_j^L \le \max_i\norm{\Vec{c}_i} \le F$, as only positive entries in some $\Vec{d}_i$ may impose a lower bound. The corresponding reachable points $R_j := \{\Vec{y}(j, t): t \in [t_j^L, t_j^R] \cap [0, T]\}$ now become an arithmetic set (if not an empty set) with period $|h|\Vec{v}$. There might be infinitely many $j$. In the following we show that the union of these sets $R_j$ can be merged into finitely many arithmetic sets.
    
    \proofparagraph{Case 1. $a = 0$.}
    If $a = 0$, or equivalently $\Vec{p} = \Vec{0}$, then the choice of $j$ does not matter. Let $[t_0^L, t_0^R] \cap [0, T] =: [L, U]$. Now we have 
    \begin{equation*}
        R = \Vec{s} + \Vec{f} + \begin{cases}
            L \Vec{h} + \Vec{h}^{\le U - L}, & h \ge 0,\\
            U \Vec{h} + (-\Vec{h})^{\le U - L}, & h < 0.
        \end{cases}
    \end{equation*}
    Notice that $h < 0$ forces $U$ to be finite.
    It is easy to verify that the base and period satisfy the desired bound in both cases.
    
    \proofparagraph{Case 2. $a > 0$ and $h = 0$.}
    If $h = 0$, or equivalently $\Vec{h} = \Vec{0}$, the set $R$ does not vary upon $t$. 
    Let $j_*\in [0, J]$ be minimal such that \ref{eq:middle-block-jt} has a solution $(j_*, t_*)$. We minimize $t_*$ among such solutions.
    Notice that we must have $t_* = t_{j_*}^L \le F$.
    With $j := F \cdot (2\norm{\Lambda}^2 + 2)$, it is easy to verify that $(j, t_*)$ satisfy~\ref{eq:middle-block-jt} as $t_* \le F$.
    Therefore, $j_* \le F \cdot (2\norm{\Lambda}^2 + 2)$.
    It is easy to verify that for all $j \in [j_*, J]$, the pair $(j, t_*)$ satisfy~\ref{eq:middle-block-jt}.
    Hence,
    \begin{equation*}
        R = (\Vec{s} + \Vec{f} + j_* \cdot \Vec{p}) + \Vec{p}^{\le J - j_*}.
    \end{equation*}
    By the minimality of $j_*$, we know that $(j_* - 1, t_*)$ is not a solution of~\ref{eq:middle-block-jt}. We thus cannot have $a \cdot (j_* - 1) \ge F \cdot (2 \norm{\Lambda}^2 + 2)$. Therefore 
    \begin{equation} \label{eq:bound_j_star_p}
        \norm{j_* \Vec{p}} = aj_* \norm{\Vec{v}} \le F \cdot (2 \norm{\Lambda}^2 + 2) \norm{\Vec v} + a \norm{\Vec v} \le F \cdot (2 \norm{\Lambda}^2 + 2) \norm{\Vec n} + \norm{\Vec{p}}.
    \end{equation}
    Now it is easy to verify that the base and period satisfy the desired bound.
    
    \proofparagraph{Case 3. $a > 0$ and $h \ne 0$.}
    Denote $H := F + a \cdot (2 \norm{\Lambda}^2 + 2)$. We first argue that we may assume that for each $j \in [0, J]$ such that $aj \ge H$, the pair $(j, t)$ satisfies~\ref{eq:middle-block-jt} for all $t = 0, 1, \ldots, a$.
    Indeed, for coordinates $\kappa$ such that $\Vec{v}(\kappa) > 0$, \cref{eq:middle-block-jt-normal-form} must be valid as $\Vec{s}(\kappa)$, $\Vec{c}_i(\kappa)$ and $t\Vec{d}_i(\kappa)$ are bounded and $j \cdot a\Vec{v}(\kappa)$ is large enough.
    If there are coordinates $\kappa$ such that $\Vec{v}(\kappa) = 0$, then~\cref{eq:middle-block-jt-normal-form} limits the value of $t$ to some interval $[t^L, t^R]\subseteq [0, T]$. In case $t^R < T$ we just update $T$ by $t^R$. In case $t^L > 0$, we may substitute $t$ with $t - t^L$, update $T$ by $T - t^L$, and merge $t^L\Vec{d}_i$ into $\Vec{c}_i$. Notice that $t^L \le F$. After the modification the bound $\max\norm{\Vec{f}}, \max_i\norm{\Vec{c}_i}\} \le \PolyF{\norm{\Lambda}, \norm{\Vec{n}}} \cdot (|\Gamma| + 1)$ is still valid.
    
    First, suppose that $T < a$. In this case, we only need to consider finitely many $t \in [0, T]$. Fix such a $t$, let $j_t \in [0, J]$ be minimal such that $(j_t, t)$ satisfy~\ref{eq:middle-block-jt}. Notice that any $j$ satisfying $aj \ge F + a \cdot (2\norm{\Lambda} + 1)$ will validate~\cref{eq:middle-block-jt-normal-form}. Hence $a(j_t - 1) \le F + a \cdot (2\norm{\Lambda} + 1)$. This implies $aj_t \le F + a \cdot (2\norm{\Lambda} + 2)$. As in Case 2, we have 
    \begin{equation} \label{eq:reachable_t_le_T}
        R = \bigcup_{t \le T} \left(
            \Vec{s} + \Vec{f} + j_t \cdot \Vec{p} +ht \cdot \Vec v + \Vec{p}^{\le J - j_t}.
        \right)
    \end{equation}
    Similar to~\cref{eq:bound_j_star_p}, we now have 
    \begin{equation*}
        \norm{j_t \Vec{p}} = aj_t \norm{\Vec{v}} \le F\norm{\Vec{v}} + a \cdot (2\norm{\Lambda} + 2)\norm{\Vec{v}} \le F\cdot \norm{\Vec n} + (2 \norm{\Lambda}^2 + 2) \cdot \norm{\Vec{p}}.
    \end{equation*}
    It is easy to verify that the base and period satisfy the desired bound.
    
    Finally we consider the case that $T \ge a$. For each $j \in [0, J]$ such that $aj < H$, we represent $R_j$ as in Case 1. 
    In particular, let $[t_j^L, t_j^R] \cap [0, T] =: [L, U]$. We have 
    \begin{equation} \label{eq:arithmetic_of_R_j}
        R_j = \Vec{s} + \Vec{f} + j \cdot \Vec{p} + \begin{cases}
            L \Vec{h} + \Vec{h}^{\le U - L}, & h \ge 0,\\
            U \Vec{h} + (-\Vec{h})^{\le U - L}, & h < 0.
        \end{cases}
    \end{equation}
    It is easy to verify that each such representation satisfies the desired base and period bounds.
    
    Now we consider $j \in [0, J]$ such that $aj \ge H$.
    From~\cref{eq:middle-block-jt-normal-form}, recall that we may assume that for each $t = 0, 1, \ldots, a$, the pair $(j, t)$ satisfies~\ref{eq:middle-block-jt}.
    Denote $e := |h|$. 
    Similar to~\cref{eq:arithmetic_of_R_j}, each $R_j$ is an arithmetic set with period $e \Vec{v}$, which contains $\Vec{c} + j\Vec{p}$ for some $\Vec{c} \in \NN^d$ satisfying $\norm{\Vec{c}} \le \norm{\Vec{s}} + F \cdot (2\norm{\Lambda}^2 + 1)$. 
    Now consider the set $R_{j+e}$. Its period is the same as $R_j$. Moreover, we have 
    \begin{equation*}
        \begin{cases}
            \Vec{y}(j + e, 0) = \Vec{y}(j, a) \in R_j \cap R_{j+e}, & \text{ if } h > 0,\\
            \Vec{y}(j + e, a) = \Vec{y}(j, 0) \in R_j \cap R_{j+e}, & \text{ if } h < 0.
        \end{cases}
    \end{equation*}
    Hence $R_j$ and $R_{j+e}$ has non-empty intersection. This means that $R_j \cup R_{j + e}$ is an arithmetic set with common period $e \Vec{v}$.
    This fact generalizes to the union of all $R_j$ with $j$ belonging to the same residual class modulo $e$.
    Let $j_0 := \lceil H / a \rceil$.
    Let $R_{\equiv j} := \bigcup_{\substack{j' \in [j_0, J] \\ j' \equiv j \pmod{e}}} R_{j'}$. 
    Then $R_{\equiv j}$ is an arithmetic set with period $e\Vec{v}$.
    In order to bound its base norm, we just show that this set contains a point with bounded norm.
    Let $j_*$ be minimal in the same residual class as $j$. We have $H \le a j_* \le H + ae$. 
    By the previous argument, $R_{j_*}$ contains a point $\Vec{c} + j_*\Vec{p}$, whose norm is bounded by 
    \begin{equation*}
        \norm{\Vec{s}} + F \cdot (2\norm{\Lambda}^2 + 1) + H + ae \le \norm{\Vec{s}} + \PolyF{\norm{\Lambda}, \norm{\Vec{n}}}(|\Gamma| + \norm{\Vec{p}} + 1).
    \end{equation*}
    This also bounds the base norm of $R_{\equiv j}$.
    
    To conclude, $R$ is decomposed into a finite union of $R_j$ with $aj < H$, together with the finite union of $R_{\equiv j}$ with $j = 0, \ldots, e - 1$.
    Each subset has an arithmetic-set representation with the desired base and period bounds.
\end{proof}

Now we consider the case where $L = \ker \Vec{n} \cap \ker \Vec{e}_{\iota}$ contains no non-zero non-negative vectors. 
In this case we can handle all the middle blocks as a whole.
Let $\Pi_k := \Gamma_0 \Gamma_1 \cdots \Gamma_{k-1}$ be the prefix of $\Lambda_{\text{suf}}$ before the last block.
\begin{lemma} \label{lem:lem:middle-blocks-propagarion-finite}
    Assume that $L$ contains no nonzero non-negative vectors. Then every point $\Vec{y}$ in the reachability set 
    $\Reach_{\Pi_k}(S_{\text{suf}}) \cap \{\Vec{x} \in \NN^3 : \Vec{x}(\iota) \le B\}$ satisfies 
    \begin{equation*}
        \norm{\Vec{y}} \le \PolyF{\norm{\Lambda}, \norm{\Vec{n}}} \cdot (\norm{\Vec{s}} + |\Lambda| + 1).
    \end{equation*}
\end{lemma}

\begin{proof}
    Let $\{\kappa,\gamma\}:=[3]\setminus\{\iota\}$ be the coordinates other than $\iota$. We claim that $\Vec{n}(\kappa) \cdot \Vec{n}(\gamma) > 0$.
    If $\Vec{n}(\kappa)=0$ or $\Vec{n}(\gamma)=0$, the corresponding unit vector $\Vec{e}_{\kappa} \ge \Vec{0}$ or $\Vec{e}_{\gamma} \ge \Vec{0}$ belongs to $L$, contradicting the assumption.
    If $\Vec{n}(\kappa) \cdot \Vec{n}(\gamma) < 0$, then
    \begin{equation*}
        |\Vec{n}(\gamma)|\Vec{e}_\kappa+|\Vec{n}(\kappa)|\Vec{e}_\gamma \in (L\cap\NN^3)\setminus\{\Vec{0}\}.
    \end{equation*}
    This again contradicts the assumption.
    Thus $\Vec{n}(\kappa) \cdot \Vec{n}(\gamma)>0$. Replacing $\Vec{n}$ by $-\Vec{n}$ if needed, we have $\Vec{n}(\kappa), \Vec{n}(\gamma) \ge 1$.

    Fix a run $\Vec{x}\xrightarrow{\Pi_k}\Vec{y}$ with $\Vec{x}\in S_{\text{suf}}$ and $\Vec{y}(\iota)\le B$.
    Let $\alpha$ be obtained from $\Pi_k$ by removing all loops, and let $\beta_1,\ldots,\beta_m$ be the loops of $\Pi_k$, repeated $k_1,\ldots,k_m$ times in this run.
    Since $P_s\subseteq\ker\Vec{n}$ and $\beta_i\in\ker\Vec{n}$, we have
    \begin{align*}
        |\Inner{\Vec{n},\Vec{y}}| &= |\Inner{\Vec{n},\Vec{s}_s}+\Inner{\Vec{n},\Eff(\alpha)}|
        \le 3 \norm{\Vec{n}} (\norm{\Vec{s}_s} + |\Pi_k| \norm{\Lambda}).
    \end{align*}
    Using $0\le \Vec{y}(\iota)\le B$, we obtain
    \begin{align*}
        \max\{\Vec{y}(\kappa), \Vec{y}(\gamma)\}
        &\le \Vec{n}(\kappa)\Vec{y}(\kappa) + \Vec{n}(\gamma)\Vec{y}(\gamma) = \Inner{\Vec{n}, \Vec{y}} - \Vec{n}(\iota)\Vec{y}(\iota) \le |\Inner{\Vec{n},\Vec{y}}|+B \norm{\Vec{n}},\\
        \norm{\Vec{y}}
        &\le \max\{B,|\Inner{\Vec{n},\Vec{y}}|+B \norm{\Vec{n}}\}
         \le 3 \norm{\Vec{n}} \bigl(\norm{\Vec{s}_s} + |\Pi_k| \norm{\Lambda} \bigr) + B \norm{\Vec{n}}.
    \end{align*}
    Finally, the bound on the $\norm{\Vec{s}_s}$ and~\cref{thm:normal_form} give
    \begin{align*}
        \norm{\Vec{s}_s} &\le \PolyF{\norm{\Lambda},\norm{\Vec{n}}}\bigl(\norm{\Vec{s}}+|\Lambda|+1\bigr),\\
        |\Pi_k| &\le |\Lambda_{\text{suf}}| \le \PolyF{\norm{\Lambda},\norm{\Vec{n}}}(|\Lambda|+1),
        \qquad B\le\PolyF{\norm{\Lambda},\norm{\Vec{n}}}.
    \end{align*}
    These bounds yield $\norm{\Vec{y}}\le\PolyF{\norm{\Lambda},\norm{\Vec{n}}}\bigl(\norm{\Vec{s}}+|\Lambda|+1\bigr)$.
\end{proof}

\paragraph{The Last Block.}
Finally we consider the last block $\Gamma_k$ of $\Lambda_{\text{suf}}$. In case it is the only block of $\Lambda_{\text{suf}}$, we shall not assume its source is an arithmetic set. 
In the following, recall that $\Vec{n} \in \ZZ^3$ is a normal vector to $\CycleSpace(\Lambda)$.

\begin{lemma} \label{lem:last-block-propagarion}
    Let $S = \Vec{s} + \Hybrid{P}{\Vec{w}}{K}$ where $P \subseteq \ker \Vec{n}$. The set $\Reach_{\Gamma_k}(S)$ is a finite union of hybrid sets $\Vec{t} + \Hybrid{R}{\Vec{w}'}{K'}$ with $R \subseteq \ker\Vec{n}$, each satisfying 
    \begin{gather*}
        \norm{\Vec{t}} \le \PolyF{\norm{\Lambda}, \norm{P}, \norm{\Vec{n}}} \cdot (\norm{\Vec{s}} + |\Lambda| + 1),
        \norm{\Vec{w}'} \le \PolyF{\norm{\Lambda}, \norm{P}, \norm{\Vec{n}}} \cdot (\norm{\Vec{w}} + 1),\\
        \norm{R} \le \PolyF{\norm{\Lambda}, \norm{P}, \norm{\Vec{n}}}.
    \end{gather*}
    If $\Rank(P) \le 1$, the period norm improves to $\norm{R} \le \PolyF{\norm{\Lambda}, \norm{\Vec{n}}} \cdot (\norm{P} + 1)$.
\end{lemma}

\begin{lemma} \label{lem:last-block-propagarion-intersect}
    Under the same assumption as~\cref{lem:last-block-propagarion},
    let $\ell \in \ZZ$, and let $\Vec{n}' \in \ZZ^3$ be a non-zero vector not parallel to $\Vec{n}$. 
    Denote $N := \max\{\norm{\Vec{n}}, \norm{\Vec{n}'}\}$.
    The set $\Reach_{\Gamma_k}(S) \cap \{\Vec{x} \in \NN^3 : \Inner{\Vec{n}', \Vec{x}} = \ell\}$ is a finite union of arithmetic sets $\Vec{t} + \Vec{d}^{\le K'}$ with $\Vec{d} \in \ker\Vec{n} \cap \ker \Vec{n}'$, each satisfying 
    \begin{gather*}
        \norm{\Vec{t}} \le \PolyF{\norm{\Lambda}, \norm{P}, N} \cdot (\norm{\Vec{s}} + |\Lambda| + |\ell| + 1), 
        \qquad
        \norm{\Vec{d}} \le \PolyF{\norm{\Lambda}, \norm{P}, N}.
    \end{gather*}
    If $\Rank(P) \le 1$, the period norm improves to $\norm{\Vec{d}} \le \PolyF{\norm{\Lambda}, N} \cdot (\norm{P} + 1)$.
\end{lemma}

We prove these two lemmas together. The argument follows closely to the proof of~\cref{lem:first-block-propagation}

\begin{proof}[Proof of~\cref{lem:last-block-propagarion,lem:last-block-propagarion-intersect}]
    Suppose $\Gamma_k =: \alpha_0 \beta_1^* \alpha_1 \beta_2^* \alpha_2$. Let $\Vec{n}' \in \ZZ^3$ be a vector not parallel to $\Vec{n}$.
    Similar to the proof of~\cref{lem:first-block-propagation}, we introduce a system of linear inequalities $\mathcal{E}_k$ to characterize the reachability sets.
    The variables are $\Vec{\lambda} \in \NN^{|P|}$, $n_1, n_2 \in \NN$, and $\Vec{t} \in \NN^3$.
    Let $\Vec{u} = \Vec{s} + P \Vec{\lambda}$, $\Vec{a}_j := \Eff(\alpha_j)$, and $\Vec{b}_j := \Eff(\beta_j)$.
    The constraints include~\cref{eq:first-block-inequalities} and the following equality
    \begin{equation*}
        \Vec{t} = \Vec{u} + \sum_{j = 0}^2 \Vec{a}_j + n_1 \Vec{b}_1 + n_2 \Vec{b}_2.
    \end{equation*}
    Moreover, for~\cref{lem:last-block-propagarion-intersect} we impose the following equality:
    \begin{equation} \label{eq:last-block-ell}
        \Inner{\Vec{n}', \Vec{t}} = \ell.
        \tag{$\mathcal{E}_k^\ell$}
    \end{equation}

    In both cases we first leave out the weight restriction $\Inner{\Vec{w},\Vec{\lambda}}\le K$.
    Projecting the solutions onto $\Vec{t}$ gives exactly the points reachable from $\Vec{s}+P^*$, intersected with $\{\Vec{x} \in \NN^3 : \Inner{\Vec{n}', \Vec{x}} = \ell\}$ with \ref{eq:last-block-ell} imposed.

    To apply~\cref{lem:linear_system}, write the coefficient matrix as $B=(B_P\ B_\beta\ B_I)$, as in~\eqref{eq:first-block-matrix-parameters}.
    The columns of $B_P$ correspond to the source coefficients $\Vec{\lambda}$ and contain copies of the periods in $P$ up to sign.
    The two columns of $B_\beta$ correspond to the loop counts $n_1,n_2$ and contain the respective loop effects $\Vec{b}_1,\Vec{b}_2$ up to sign.
    The three columns of $B_I$ correspond to the target coordinates $\Vec{t}$ and contain the identity matrix from the target equation.
    Equation~\eqref{eq:last-block-ell} contributes the row $(\Vec{n}')^\top$ to $B_I$ and a zero row to each of the other two blocks. Thus
    \begin{align*}
        \norm{B_P}     &\le \norm{P}, &
        r_P := \Rank(B_P) &\le \Rank(P)\le 2,\\
        \norm{B_\beta} &\le \norm{\Gamma_k}\le \norm{\Lambda}, &
        r_\beta := \Rank(B_\beta) &\le 2,\\
        \norm{B_I} &= \begin{cases}
            1 & \text{without~\eqref{eq:last-block-ell}},\\
            \max\{1,\norm{\Vec{n}'}\} & \text{with~\eqref{eq:last-block-ell}},
        \end{cases} &
        r_I := \Rank(B_I) &= 3.
    \end{align*}
    Write $N:=\norm{\Vec{n}}$ for~\cref{lem:last-block-propagarion} and $N:=\max\{\norm{\Vec{n}},\norm{\Vec{n}'}\}$ for~\cref{lem:last-block-propagarion-intersect}. Towards applying~\cref{lem:linear_system}, we define
    \begin{align*}
        M := (r_P+r_\beta+r_I+1)!\,
              \norm{B_P}^{r_P}\norm{B_\beta}^{r_\beta}\norm{B_I}^{r_I}
          \le \bigO(1)\,(\norm{P}+1)^{r_P}(\norm{\Lambda}+1)^2 N^3.
    \end{align*}
    Let $\Vec{b}$ collect the constant terms of $\mathcal{E}_k$, including $\ell$ when~\eqref{eq:last-block-ell} is imposed. Then
    \begin{equation*}
        D:=\norm{\Vec{b}}\le
        \begin{cases}
            \norm{\Vec{s}}+|\Gamma_k|\norm{\Lambda}       & \text{without~\eqref{eq:last-block-ell}},\\
            \norm{\Vec{s}}+|\Gamma_k|\norm{\Lambda}+|\ell| & \text{with~\eqref{eq:last-block-ell}}.
        \end{cases}
    \end{equation*}
    The system has $|P|+5 \le \bigO(\norm{P}^2 + 1)$ variables. By~\cref{lem:linear_system}, its solution set is a finite union of sets $\Vec{f}+G^*$ with
    \begin{equation*}
        \norm{\Vec{f}}\le (|P|+6) M D,
        \qquad
        \norm{G}\le (|P|+5) M.
    \end{equation*}
    For a solution $\Vec{h}$ of~$\mathcal{E}_k$, write $\Vec{\lambda}^{\Vec{h}}$ and $\Vec{t}^{\Vec{h}}$ for $\Vec{h}$ projected onto variables $\Vec{\lambda}$ and $\Vec{t}$, respectively.
    To impose the total weight constraints on $\Vec{\Lambda}$, put $K_{\Vec{f}}=K-\Inner{\Vec{w},\Vec{\lambda}^{\Vec{f}}}$.
    Each $\Vec{g}\in G$ contributes period $\Vec{t}^{\Vec{g}}$ with total weight $\Inner{\Vec{w},\Vec{\lambda}^{\Vec{g}}}$.
    Thus the concerned reachability sets with source being $\Vec{s} + \Hybrid{P}{\Vec{w}}{K}$ forms the hybrid sets
    \begin{equation*}
        \bigcup_{\Vec{f}, K_{\Vec{f}} \ge 0}\Vec{t}^{\Vec{f}}+\Hybrid{R}{\Vec{w}'}{K_{\Vec{f}}},
        \qquad
        \text{where }
        R=\{\Vec{t}^{\Vec{g}}:\Vec{g}\in G\}\setminus\{\Vec{0}\},
        \quad
        w'_{\Vec{r}}=\min_{\Vec{g}\in G:\,\Vec{t}^{\Vec{g}}=\Vec{r}}
                          \Inner{\Vec{w},\Vec{\lambda}^{\Vec{g}}} .
    \end{equation*}
    In particular, $\norm{R}\le\norm{G}$ and $\norm{\Vec{w}'}\le |P|\,\norm{\Vec{w}}\,\norm{G}$.
    It is easy to see that these norms meet the required bounds.
    Notice that for each $\Vec{g} \in G$, the corresponding period in $R$ satisfies
    $\Vec{t}^{\Vec{g}}=P\Vec{\lambda}^{\Vec{g}}+n_1^{\Vec{g}}\Vec{b}_1+n_2^{\Vec{g}}\Vec{b}_2\in\ker\Vec{n}$.
    This proves the general case of~\cref{lem:last-block-propagarion}.
    
    For~\cref{lem:last-block-propagarion-intersect},
    notice that with \eqref{eq:last-block-ell}, we also have $\Inner{\Vec{n}',\Vec{t}^{\Vec{g}}}=0$ for every $\Vec{g}\in G$.
    Hence in this case $R \subseteq \ker\Vec{n} \cap \ker \Vec{n}'$.
    Since $\Vec{n}$ and $\Vec{n}'$ are not parallel, we have $\Rank(R)\le1$.
    By~\cref{lem:arithmetic_of_hybrid_of_rank_one}, each hybrid set above is a finite union of arithmetic sets $\Vec{t}' + \Vec{d}^{\le K'}$ with base norm at most $\norm{\Vec{t}'} \le \norm{\Vec{t}_{\Vec{f}}}+\norm{R}^2$ and period norm at most $\norm{\Vec{d}} \le \norm{R}$.
    The periods lie in $\ker\Vec{n}\cap\ker\Vec{n}'$ as well, since~\cref{lem:arithmetic_of_hybrid_of_rank_one} chooses a period $\Vec{d}$ from $R$.
    This proves the general case in~\cref{lem:last-block-propagarion-intersect}.

    \proofparagraph{Source with Rank-One Periods.}
    If $\Rank(P)\le1$, first apply~\cref{lem:arithmetic_of_hybrid_of_rank_one} to $S$.
    For each resulting arithmetic set $\Vec{a}+\Vec{p}^{\le J}$ we have
    $\norm{\Vec{a}}\le\norm{\Vec{s}}+\norm{P}^2$ and $\norm{\Vec{p}}\le\norm{P}$.
    Repeat the argument as before.
    There are now only six variables in $\mathcal{E}_k$, and also $r_P = \Rank(B_P) \le 1$.
    Its contribution to the period bound in~\cref{lem:linear_system} is therefore at most $\norm{P}+1$, giving
    \begin{equation*}
        \norm{R}\le\norm{G}\le\PolyF{\norm{\Lambda},N}\,(\norm{P}+1).
    \end{equation*}
    Following the same argument of imposing the total weight constraint $\lambda \le J$, we obtain the required improvement on $\norm{R}$ (and on $\Vec{d}$ for~\cref{lem:last-block-propagarion-intersect}).
\end{proof}

\paragraph{Putting All Together.} Now we have enough tools to prove~\cref{guard:hybrid-propagation} and~\cref{slps:arithmetic-slice}.

\begin{proof}[Proof of~\cref{guard:hybrid-propagation,slps:arithmetic-slice}]
    Recall the discussion at the beginning of this subsection.
    From the decomposition~(\ref{eq:ret-decomp}), we may fix a tuple $(S_{\text{suf}}, \Lambda_{\text{suf}}, \iota, B) \in W$ and focus on the corresponding reachability set
    \begin{equation*}
        R = \Reach_{\Lambda_{\text{suf}}}^{(\iota, B)}(S_{\text{suf}}).
    \end{equation*}
    For~\cref{guard:hybrid-propagation}, we show that $R$ can be represented as a finite union of hybrid sets with required norm bounds. For~\cref{slps:arithmetic-slice}, let $\Vec{n}'$ be a non-zero vector not parallel to $\Vec{n}$, and let $\ell \in \ZZ$. We show that $R \cap \{\Vec{x} \in \NN^3 : \Inner{\Vec{n}', \Vec{x}} = \ell\}$ can be represented as a finite union of arithmetic sets with required norm bounds.
    
    Let $\Lambda_{\text{suf}} = \Gamma_0\Gamma_1 \cdots \Gamma_k$ satisfy the form given by~\cref{thm:normal_form}. 
    If $k = 0$ then we are done with~\cref{lem:last-block-propagarion} and~\cref{lem:last-block-propagarion-intersect}. In the following we assume $k \ge 1$.
    In an $(\iota, B)$-returning run, the configuration after each prefix $\Gamma_0\cdots \Gamma_i$ with $i \le k - 1$ must have $\iota$-th coordinate bounded by $B$.
    Therefore, we fix the values $\ell_0,\ldots,\ell_{k-1}\in[0,B]$ of coordinate $\iota$ after each $\Gamma_i$.
    Put $S_{0}=S_{\text{suf}}$ and, for $1\le i\le k$, let
    \begin{equation*}
        S_i=\Reach_{\Gamma_{i - 1}}(S_{i-1})\cap
        \{\Vec{x}\in\NN^3:\Vec{x}(\iota)=\ell_{i-1}\}.
    \end{equation*}
    Each $S_i$ is the input to $\Gamma_i$ in an $(\iota, B)$-returning run with the specified coordinate $\iota$.
    Write $L=\ker\Vec{n}\cap\ker\Vec{e}_{\iota}$.

    If $L$ contains no nonzero nonnegative vector, every point of $S_k$ is reachable through $\Pi_k$ and has $\iota$-th coordinate $\ell_{k-1}\le B$.
    Thus~\cref{lem:lem:middle-blocks-propagarion-finite} implies that $S_k$ is finite with norm bound
    \begin{equation*}
        \norm{S_k}=\max_{\Vec{y}\in S_k}\norm{\Vec{y}}
        \le \PolyF{\norm{\Lambda},\norm{\Vec{n}}}\cdot(\norm{\Vec{s}}+|\Lambda|+1).
    \end{equation*}

    Suppose now that $L$ contains a nonzero nonnegative vector.
    By~\cref{lem:first-block-propagation}, $S_1$ is a finite union of arithmetic sets $\Vec{a}_1+\Vec{p}_1^{\le J_1}$ satisfying
    \begin{align*}
        \norm{\Vec{a}_1} &\le \PolyF{\norm{\Lambda},\norm{P},\norm{\Vec{n}}}\cdot(\norm{\Vec{s}}+|\Lambda|+1),\\
        \norm{\Vec{p}_1} &\le \PolyF{\norm{\Lambda},\norm{P},\norm{\Vec{n}}}.
    \end{align*}
    If $\Rank(P)=1$, the period bound improves to $\norm{\Vec{p}_1}\le\PolyF{\norm{\Lambda},\norm{\Vec{n}}}\cdot(\norm{P}+1)$.
    The periods $\Vec{p}_1$ lies in $L$ by \cref{lem:first-block-propagation}.
    Apply~\cref{lem:middle-blocks-propagarion-infinite} to each such arithmetic set in turn through $\Gamma_1,\ldots,\Gamma_{k-1}$.
    For each $\Vec{a}_i+\Vec{p}_i^{\le J_i}$ in the representation of $S_i$, the resulting members $\Vec{a}_{i+1}+\Vec{p}_{i+1}^{\le J_{i+1}}$ of the representation of $S_{i+1}$ satisfy
    \begin{equation*}
        \norm{\Vec{p}_{i+1}}\le\max\{\norm{\Vec{p}_i},C\},
        \qquad
        \norm{\Vec{a}_{i+1}}\le\norm{\Vec{a}_i}+
            C\bigl(|\Gamma_i|+\norm{\Vec{p}_i}+1\bigr),
    \end{equation*}
    where $C=\PolyF{\norm{\Lambda},\norm{\Vec{n}}}$ is a fixed polynomial for each $1 \le i < k$.
    Hence all period norms along each such sequence are at most $\max\{\norm{\Vec{p}_1},C\}$. And the base norm at the end is bounded by
    \begin{equation*}
        \norm{\Vec{a}_k}\le\norm{\Vec{a}_1}
          +C\bigl(|\Lambda_{\text{suf}}|+(k-1)(\max\{\norm{\Vec{p}_1},C\}+1)\bigr).
    \end{equation*}
    Recall that $k\le|\Lambda_{\text{suf}}|\le \PolyF{\norm{\Lambda},\norm{\Vec{n}}} \cdot (|\Lambda| + 1)$ by~\cref{thm:normal_form}.

    In both cases for $L$, each arithmetic set $\Vec{a}+\Vec{p}^{\le J}$ in the representation of $S_k$ therefore satisfies
    \begin{equation*}
        \norm{\Vec{a}}\le\PolyF{\norm{\Lambda},\norm{P},\norm{\Vec{n}}}
            (\norm{\Vec{s}}+|\Lambda|+1),
        \qquad
        \norm{\Vec{p}}\le\PolyF{\norm{\Lambda},\norm{P},\norm{\Vec{n}}}.
    \end{equation*}
    If $\Rank(P)\le1$, the application of~\cref{lem:first-block-propagation} further gives
    $\norm{\Vec{p}_1}\le\PolyF{\norm{\Lambda},\norm{\Vec{n}}}\cdot(\norm{P}+1)$
    and thus
    $\norm{\Vec{p}}\le\PolyF{\norm{\Lambda},\norm{\Vec{n}}}(\norm{P}+1)$.

    We write the input to $\Gamma_k$ as $S_k=\bigcup_{j\in I}(\Vec{a}_j+\Vec{p}_j^{\le J_j})$, where $I$ is finite and every $\Vec{p}_j$ lies in $L$.
    By~\cref{lem:last-block-propagarion}, $\Reach_{\Gamma_k}(S_k)$ is a finite union of hybrid sets of the form $\Vec{t}+\Hybrid{Q}{\Vec{w}'}{K'}$ with $Q\subseteq\ker\Vec{n}$.
    Using the bounds on $\Vec{a}_j$ and $\Vec{p}_j$ above, and the fact that the input weight is at most $1$ (they are arithmetic sets), gives
    \begin{align*}
        \norm{\Vec{t}} &\le \PolyF{\norm{\Lambda},\norm{P},\norm{\Vec{n}}}\cdot(\norm{\Vec{s}}+|\Lambda|+1),\\
        \norm{Q}, \norm{\Vec{w}'} &\le \PolyF{\norm{\Lambda},\norm{P},\norm{\Vec{n}}}.
    \end{align*}

    For~\cref{slps:arithmetic-slice}, put $N=\max\{\norm{\Vec{n}},\norm{\Vec{n}'}\}$.
    By~\cref{lem:last-block-propagarion-intersect}, $\Reach_{\Gamma_k}(S_k)\cap\{\Vec{x}\in\NN^3:\Inner{\Vec{n}',\Vec{x}}=\ell\}$ is a finite union of arithmetic sets of the form $\Vec{t}'+\Vec{d}^{\le K'}$ with $\Vec{d}\in\ker\Vec{n}\cap\ker\Vec{n}'$.
    The bases and periods satisfy
    \begin{align*}
        \norm{\Vec{t}'} &\le \PolyF{\norm{\Lambda},\norm{P},N}\cdot(\norm{\Vec{s}}+|\Lambda|+|\ell|+1),\\
        \norm{\Vec{d}}  &\le \PolyF{\norm{\Lambda},\norm{P},N}.
    \end{align*}
    Moreover, if $\Rank(P)\le1$, from our above argument and by~\cref{lem:last-block-propagarion,lem:last-block-propagarion-intersect}, the two period bounds improve to
    \begin{equation*}
        \norm{Q}\le\PolyF{\norm{\Lambda},\norm{\Vec{n}}}\cdot(\norm{P}+1),
        \qquad
        \norm{\Vec{d}}\le\PolyF{\norm{\Lambda},N}\cdot(\norm{P}+1).
    \end{equation*}

    The above argument is valid for every choice of $\ell_0, \ldots, \ell_{k-1} \in [0,B]$. Taking the union among all these possibilities, we get the desired hybrid-set representation of the reachability $R$, or its intersection with $\{\Vec{x} \in \NN^3 : \Inner{\Vec{n}', \Vec{x}} = \ell\}$. This concludes the proof of both lemmas.
\end{proof}

\subsection{Geometrically 2-Dimensional 3-VASS and Uniform Half-Space 3-VASS}

In this subsection we move on to geometrically 2-dimensional 3-VASS and uniform half-space 3-VASS. They can be turned into geometrically 2-dimensional 3-SLPS thanks to the following result. 

\begin{lemma}\label{lem:geo-vass-to-slps}
    Let $V$ be a geometrically $2$-dimensional $3$-VASS, $p$, $q$ be two states of $V$.
    There exists a finite family $\Xi$ of geometrically 2-dimensional SLPS such that for each $\Lambda \in \Xi$, we have 
    \begin{equation*}
        \CycleSpace(\Lambda) \subseteq \CycleSpace(V), 
        \qquad 
        |\Lambda|, \norm{\Lambda} \le \PolyF{\Size(V)}.
    \end{equation*}
    Moreover, $p(\Vec{x}) \xrightarrow{*} q(\Vec{y})$ in $V$ if and only if there exists $\Lambda \in \Xi$ such that $\Vec{x} \xrightarrow{\Lambda} \Vec{y}$.
\end{lemma}

\begin{proof}
    It was shown in \cite[Theorem~3.4]{FYZ2024} that there exists a finite family of linear path schemes $\Gamma$ characterizing the reachability relation from $p$ to $q$ in $V$, whose transitions come from $V$, and such that $|\Gamma| \le \PolyF{\Size(V)}$. 
    Following~\cite[Lemmas~5.2 and~5.3]{JACM2021}, every such linear path scheme $\Gamma$ can be converted into a finite family SLPS $\Lambda$. Intuitively speaking, each cycle $\beta^*$ of $\Gamma$ are turned into either $\beta$, or $\beta\,\Eff(\beta)^*\,\beta$, or an empty path nondeterministically.
    Hence $|\Lambda| \le 3|\Gamma| \le \PolyF{\Size(V)}$ and $\norm{\Lambda} \le 3|\Gamma| \cdot \norm{\Gamma} \le \PolyF{\Size(V)}$, and $\CycleSpace(\Lambda) \subseteq \CycleSpace(\Gamma) \subseteq \CycleSpace(V)$.
\end{proof}

\subsubsection{Geometrically 2-Dimensional 3-VASS}

Let $V=(V_1)u_1(V_2)\cdots u_{k-1}(V_k)$ be a sequential $3$-VASS that is geometrically 2-dimensional.
As in~\cref{eq:M-of-geo-2d-3-vass}, put
\begin{equation*}
    M=1+\max_{1\le i\le k}\Size(V_i)+\max_{1\le i<k}\norm{\Eff(u_i)}.
\end{equation*}
For states $p,q$ and $S\subseteq\NN^3$, we write
\begin{equation*}
    \Reach_V^q(p(S))=\{\Vec{y}\in\NN^3 : p(\Vec{x})\reach q(\Vec{y}) \text{ in } V \text{ for some }\Vec{x}\in S\}.
\end{equation*}

\VASSHybridPropagation*

For the second lemma with an extra inner-product constraint, let $\Vec{n}_1,\Vec{n}_2\in\ZZ^3$ be nonzero and nonparallel, let $\ell\in\ZZ$, and put $N=\max\{\norm{\Vec{n}_1},\norm{\Vec{n}_2}\}$.

\begin{restatable}{lemma}{VASSArithmeticSlice}\label{geo:arithmetic-slice}
    Let $V$ be a sequential $3$-VASS with $k$ SCCs and $\CycleSpace(V)\subseteq\ker\Vec{n}_1$, and let $M$ be as in~\eqref{eq:M-of-geo-2d-3-vass}.
    Let $S=\Vec{s}+\Hybrid{P}{\Vec{w}}{K}$ be a hybrid set with $P\subseteq\ker\Vec{n}_1$.
    For any states $p,q$ of $V$, the set
    \[
        \Reach_V^q(p(S))\cap\{\Vec{x}\in\NN^3:\Inner{\Vec{n}_2,\Vec{x}}=\ell\}
    \]
    is a finite union of arithmetic sets $\Vec{t}+\Arith{\Vec{d}}{K'}$ with $\Vec{d}\in\ker\Vec{n}_1\cap\ker\Vec{n}_2$, each rendering true the following.
    \[
       \norm{\Vec{t}}\le\PolyF{M,\norm{P},N}\cdot(\norm{\Vec{s}}+k+|\ell|+1)
        \text{ and } \norm{\Vec{d}}\le\PolyF{M,\norm{P},N}.
    \]
    Moreover, if $\Rank(P)\le1$, the second inequality can be strengthened to $\norm{\Vec{d}}\le\PolyF{M,N}\cdot(\norm{P}+1)$.
\end{restatable}

In both lemmas, to show the polynomial dependence in $M$ and the linear dependence in $k$, we need to convert $V$ into SLPS in a component-by-component fashion.

\begin{proof}[Proof of~\cref{geo:hybrid-propagation,geo:arithmetic-slice}]
    Without loss of generality we may assume that $p \in V_1$ and $q \in V_k$.
    Write the bridge $u_i=(q_i,\Eff(u_i),p_{i+1})$ for $1\le i<k$, and put $p_1=p$ and $q_k=q$.
    For each $i\in[k]$, we apply~\cref{lem:geo-vass-to-slps} to $V_i$ with entry state $p_i$ and exit state $q_i$ and obtain a finite family $\Xi_i$ of geometrically 2-dimensional SLPSes.
    Let $\Xi$ consist of all SLPSes of the form
    \begin{equation*}
        \Lambda=\Lambda_1\,\Eff(u_1)\,\Lambda_2\cdots\Eff(u_{k-1})\,\Lambda_k,
    \end{equation*}
    where each $\Lambda_i$ belongs to $\Xi_i$.
    In other words, we concatenate all the SLPSes for individual components using the bridges of $V$.
    By~\cref{lem:geo-vass-to-slps} it is easy to see that
    \begin{equation*}
        \Reach_V^q(p(S))=\bigcup_{\Lambda\in\Xi}\Reach_\Lambda(S).
    \end{equation*}

    Since $\Size(V_i)\le M$, for each $\Lambda_i \in \Xi_i$ we have $|\Lambda_i|,\norm{\Lambda_i}\le \PolyF{M}$. After the concatenation we have
    \begin{equation*}
        \norm{\Lambda}\le \PolyF{M},\qquad
        |\Lambda|=\sum_{i=1}^k|\Lambda_i|+k-1\le k(\PolyF{M}+1).
    \end{equation*}

    For~\cref{geo:hybrid-propagation}, apply~\cref{guard:hybrid-propagation} to each $\Lambda \in \Xi$ with source $S$ and normal $\Vec{n}$.
    This represents $\Reach_\Lambda(S)$ as a finite union of hybrid sets of the form $\Vec{t}+\Hybrid{R}{\Vec{w}'}{K'}$ with $R\subseteq\ker\Vec{n}$.
    Using the bounds on $|\Lambda|$ and $\norm{\Lambda}$ above, we get the desired bounds for $\norm{\Vec{t}}$, $\norm{\Vec{w}'}$, and $\norm{R}$.

    For~\cref{geo:arithmetic-slice}, apply~\cref{slps:arithmetic-slice} to each $\Lambda \in \Xi$ with source $S$, normals $\Vec{n}_1,\Vec{n}_2$, and the given $\ell$.
    This represents $\Reach_\Lambda(S)\cap\{\Vec{x}\in\NN^3:\Inner{\Vec{n}_2,\Vec{x}}=\ell\}$ as a finite union of arithmetic sets of the form $\Vec{t}+\Arith{\Vec{d}}{K'}$ with $\Vec{d}\in\ker\Vec{n}_1\cap\ker\Vec{n}_2$.
    Again using the bounds on $|\Lambda|$ and $\norm{\Lambda}$ above, we get the desired bounds for $\norm{\Vec{t}}$ and $\norm{\Vec{d}}$.
\end{proof}

\subsubsection{Uniform Half-Space 3-VASS}
Now we move on to band-respecting runs in a uniform half-space 3-VASS.

Recall from~\cref{sec:hybrid-lep} that a sequential $3$-VASS $V=(V_1)u_1(V_2)\cdots u_{k-1}(V_k)$ is a \emph{uniform half-space $3$-VASS} if there are collinear nonzero vectors $\Vec{n}_1,\ldots,\Vec{n}_k\in\ZZ^3$ such that $\Inner{\Vec{n}_i,\Eff(\gamma)}\ge0$ for every $i\in[k]$ and every simple cycle $\gamma$ in $V_i$.
Now let $\Vec{n}\in\ZZ^3$ be a nonzero vector spanning the line $\Span{\Vec{n}_1, \ldots, \Vec{n}_k}$.
For $B\in\NN$, recall that a run $\pi$ in $V$ is \emph{$B$-band-respecting} if every configuration $r(\Vec{z})$ of $V_i$ visited by $\pi$ satisfies $|\Inner{\Vec{n}_i,\Vec{z}}|\le B$.
For states $p,q$ and a set $S \subseteq \NN^3$, we write
\begin{equation*}
    \Reach_V^{q,\le B}(p(S))
    =\{\Vec{y}\in\NN^3 : \exists \Vec{x} \in S, p(\Vec{x})\xrightarrow{\pi}q(\Vec{y})
        \text{ for some $B$-band-respecting run }\pi\}.
\end{equation*}
We first show that such reachability sets can be captured by geometrically 2-dimensional 3-VASS.
In the following, we use the notation 
\begin{equation*}
    M(V) := 1 + \max_{1 \le i \le k} \Size(V_i) + \max_{1 \le i < k} \norm{\Eff(u_i)}
\end{equation*}
to denote the metric defined by~\cref{eq:M-of-geo-2d-3-vass}.

\begin{lemma}\label{geo:raw-encoding}
    Let $V=(Q,T)$ and $\Vec{n}$ be as above, let $B\in\NN$. 
    Let $S=\Vec{s}+\Hybrid{P}{\Vec{w}}{K}\subseteq\NN^3$ be a hybrid set satisfying $P\subseteq\ker\Vec{n}$.
    For any states $p,q$ of $V$ there is a finite family $\mathcal{W}$ of triples $(W,p_W,q_W)$, where $W$ is a sequential $3$-VASS with distinguished states $p_W$ and $q_W$,
    each being geometrically $2$-dimensional with $\CycleSpace(W)\subseteq\ker\Vec{n}$, having at most $(2B+1)|Q|$ components, and satisfying $\Size(W)\le(2B+1)\Size(V)$ and $M(W)\le2M(V)$.
    Moreover, 
    \[
        \Reach_V^{q,\le B}(p(S))
        =\bigcup_{\substack{(W,p_W,q_W)\in\mathcal{W}}}
            \Reach_W^{q_W}(p_W(S)).
    \]
    Let $\Vec{x}\in S$, $\Vec{y}\in\NN^3$ and let $(W, p_W, q_W) \in \mathcal{W}$. Every run in $W$ from $p_W(\Vec{x})$ to $q_W(\Vec{y})$ maps to a $B$-band-respecting run in $V$ from $p(\Vec{x})$ to $q(\Vec{y})$ of the same length.
\end{lemma}

\begin{proof}
    Write each component $V_i$ of $V$ as $V_i = (Q_i, T_i)$.
    We first construct a $3$-VASS $\widehat V$ from $V$ by encoding the inner-product with $\Vec{n}$ into its states. The state set of $\widehat{V}$ is $\widehat{Q} := \bigcup_{1 \le i \le k}\{r_h : r \in Q_i, h \in \ZZ, a_i h \in [-B, B]\}$, where we recall that $a_i \in \ZZ$ satisfies $a_i \vec{n} = \vec{n}_i$.
    Each transition $(u,\Vec{e},v)\in T$ yields a transition $(u_h,\Vec{e},v_{h'})$ in $\widehat{V}$ whenever $h'=h+\Inner{\Vec{n},\Vec{e}}$ and $u_h, v_{h'} \in \widehat{Q}$.

    Put $\ell=\Inner{\Vec{n},\Vec{s}}$. Since $P\subseteq\ker\Vec{n}$, we have $\Inner{\Vec{n},\Vec{x}}=\ell$ for every $\Vec{x}\in S$.
    If $p_{\ell}$ is not a valid state in $\widehat{Q}$, then $p(S)$ lies outside the $B$-band, and we just take $\mathcal{W}=\varnothing$.
    Otherwise, consider a run from $p_{\ell}(\Vec{x})$ with $\Vec{x}\in S$. 
    Let $r_h(\Vec{z})$ be a configuration visited by this run. 
    Then we can derive $h = \Inner{\Vec{n}, \vec{z}}$ by induction on the length of the run.
    If $r$ is a state in $Q_i$, then $r_h$ is a valid state in $\widehat{Q}$ if and only if $|\Inner{\Vec{n}_i, \Vec{z}}| \le B$.

    For each path in $\widehat V$ from $p_{\ell}$ to some $q_h$, let $W$ be the sequential 3-VASS whose components are exactly the SCCs it visits, connected by the bridges it uses.
    The resulting triples $(W,p_{\ell},q_h)$ form a finite family $\mathcal{W}$. By the above argument it is easy to verify that 
    \[
        \Reach_V^{q,\le B}(p(S))
        =\bigcup_{\substack{(W,p_\ell,q_h)\in\mathcal{W}}}
            \Reach_W^{q_h}(p_\ell(S)).
    \]
    Moreover, each run from $p_\ell(\Vec{x})$ to $q_h(\Vec{y})$ in $W$ maps to a $B$-band-respecting run in $V$ of the same length.
    
    By our construction, every cycle of $W$ preserve the inner product with $\Vec{n}$, so $\CycleSpace(W)\subseteq\ker\Vec{n}$.
    Since $|a_i|\ge1$, each state has at most $2B+1$ copies in $\widehat{Q}$. The same holds for each transition. We deduce that $W$ has at most $(2B+1)|Q|$ components and that $\Size(W)\le(2B+1)\Size(V)$.

    Let $W_i$ be a component of $W$. We argue that $W_i$ contains at most one copy $r_h$ of each state $r$ of $V_j$.
    Indeed, if there are $r_{h}$ and $r_{h'}$ inside the same component, the path from $r_h$ to $r_{h'}$ must come from a cycle $\theta$ in $V$ on $r$. 
    Similarly, the path from $r_{h'}$ back to $r_{h}$ come from another cycle $\theta'$
    We deduce $a_j(h' - h) = \Inner{\Vec{n}, \Eff(\theta)} \ge 0$ as $\Vec{n}$ has non-negative inner product with any cycle. Symmetrically we have $a_j(h - h') \ge 0$ as well. Therefore $h = h'$.
    This shows that $\Size(W_i)\le M(V) - 1$.
    On the other hand, each bridge of $W$ comes from a transition in $V$, so its norm is also bounded by $M(V)-1$. It follows that $M(W)\le1+2(M(V)-1)\le2M(V)$.
\end{proof}

Now we prove the hybrid-set representation lemma for uniform 3-VASS.
We remark that here $\Vec{n}$ may be any nonzero integer vector spanning $\Span{\Vec{n}_1, \ldots, \Vec{n}_k}$.

\UniformHalfSpaceHybrid*

\UniformHalfSpaceArithmeticSlice*

\begin{proof}[Proof of~\cref{lem:uniform-half-space-hybrid,lem:uniform-half-space-arithmetic-slice}]
    Let $\Vec{n}_0$ be obtained from $\Vec{n}$ by dividing by the greatest common divisor of its coordinates.
    Apply~\cref{geo:raw-encoding} to $V, \Vec{n}_0$ with the states $p, q$ gives a family $\mathcal{W}$ of triples $(W, p_W, q_W)$ with $\CycleSpace(W) \subseteq \ker\Vec{n}$ such that 
    \begin{equation*}
        \Reach_V^{q,\le B}(p(S))
        =\bigcup_{\substack{(W,p_W,q_W)\in\mathcal{W}}}
            \Reach_W^{q_W}(p_W(S)).
    \end{equation*}
    Therefore we just need to represent each $\Reach_W^{q_W}(p_W(S))$ as the required hybrid or arithmetic sets.
    
    Fix a triple $(W, p_W, q_W) in \mathcal{W}$.
    Let $k_W$ be the number of components of $W$. By~\cref{geo:raw-encoding} and the definition of $M(V)$,
    \begin{equation*}
        M(W)\le 2M(V)\le 2+4\Size(V),\qquad
        k_W\le (2B+1)|Q|\le (2B+1)\Size(V).
    \end{equation*}
    
    For~\cref{lem:uniform-half-space-hybrid} we apply~\cref{geo:hybrid-propagation} to represent $\Reach_W^{q_W}(p_W(S))$ as a finite union of hybrid sets $\Vec{t}+\Hybrid{R}{\Vec{w}'}{K'}$ with $R\subseteq\ker\Vec{n}$.
    Since $\norm{\Vec{s}}+k_W+1\le 2\Size(V)(\norm{\Vec{s}}+B+1)$, the base bound of~\cref{geo:hybrid-propagation} yields the desired bound on $\norm{\Vec{t}}$.
    On the other hand, taking $M(W) \le \bigO(\Size(V))$ in~\cref{geo:hybrid-propagation} gives the desired bounds for $\norm{\Vec{w}'}$ and $\norm{R}$.
    If $\Rank(P)\le1$, the the same lemma also gives $\norm{R}\le\PolyF{M(W),\norm{\Vec{n}}}(\norm{P}+1)\le\PolyF{\Size(V),\norm{\Vec{n}}}(\norm{P}+1)$.

    For~\cref{lem:uniform-half-space-arithmetic-slice} we apply~\cref{geo:arithmetic-slice} with normal vectors $\Vec{n},\Vec{m}$ to represent the intersection $\Reach_W^{q_W}(p_W(S))  \cap \{\Vec{x} \in \NN^3 : \Inner{\Vec{m},\Vec{x}}=\ell\}$ as a finite union of arithmetic sets $\Vec{t}+\Arith{\Vec{d}}{K'}$ with $\Vec{d}\in\ker\Vec{n}\cap\ker\Vec{m}$.
    We have $\norm{\Vec{s}}+k_W+|\ell|+1\le(2\Size(V)+1)(\norm{\Vec{s}}+B+|\ell|+1)$, so the base bound of~\cref{geo:arithmetic-slice} yields the desired bound on $\norm{\Vec{t}}$.
    Taking $M(W)\le\bigO(\Size(V))$ in the period bound gives $\norm{\Vec{d}}\le\PolyF{\Size(V),\norm{P},N}$.
    If $\Rank(P)\le1$, the same lemma gives $\norm{\Vec{d}}\le\PolyF{M(W),N}(\norm{P}+1)\le\PolyF{\Size(V),N}(\norm{P}+1)$.
\end{proof}

\subsection{Hybrid-Set Representation for General Half-Space 3-VASS}

Now we are at the stage to prove a hybrid-set representation lemma for general half-space 3-VASS.
Recall that a sequential 3-VASS $V=(V_1)u_1(V_2)\cdots u_{k-1}(V_k)$ is a \emph{half-space $3$-VASS} if there are nonzero vectors $\Vec{n}_1,\ldots,\Vec{n}_k\in\ZZ^3$ such that $\Inner{\Vec{n}_i,\Eff(\gamma)}\ge0$ for every $i\in[k]$ and every simple cycle $\gamma$ in $V_i$.
Again we consider $B$-band-respecting runs.

\HalfSpaceHybrid*

\begin{proof}
    Write $V=(V_1)u_1(V_2)\cdots u_{k-1}(V_k)$.
    As in~\cref{sec:hybrid-lep}, let $0=i_0<\cdots<i_\ell=k$ be induces that that each sub-VASS
    \begin{equation*}
        U_j := (V_{i_{j-1} + 1})u_{i_{j-1} + 1}(V_{i_{j-1} + 2}) \cdots u_{i_{j}-1}(V_{i_{j}}),
        \qquad j = 1, \ldots, \ell
    \end{equation*}
    is a uniform half-space 3-VASS, and that $\Vec{n}_{i_{j}}$ is not parallel to $n_{i_{j}+1}$.
    For each $j\in[\ell]$, let $\Vec{m}_j$ be obtained from $\Vec{n}_{i_{j-1}+1}$ by dividing by the greatest common divisor of its coordinates.
    If $\ell=1$, the result follows from~\cref{lem:uniform-half-space-hybrid}. Suppose in the sequel that $\ell\ge2$.

    For $j<\ell$, write $e_j=u_{i_j}=(s_j,\Vec{c}_j,r_j)$ for the bridge from state $s_j$ in $U_j$ to state $r_j$ in $U_{j+1}$. Let $r_0=p$ and $S_0=S$.
    Fix $b_j\in[-B,B]$ as the value of the inner product with $\Vec{n}_{i_j+1}$ immediately after $e_j$. For $1\le j<\ell$, the set of vectors reachable at $r_j$ is
    \begin{equation*}
        S_j:=\bigl(\Vec{c}_j+\Reach_{U_j}^{s_j,\le B}(r_{j-1}(S_{j-1}))\bigr)
        \cap\{\Vec{z}\in\NN^3:\Inner{\Vec{n}_{i_j+1},\Vec{z}}=b_j\}.
    \end{equation*}
    Finally, put $S_\ell:=\Reach_{U_\ell}^{q,\le B}(r_{\ell-1}(S_{\ell-1}))$.
    Then $\Reach_V^{q,\le B}(p(S))$ is the union of $S_\ell$ over all choices of $b_1,\ldots,b_{\ell-1}$.

    \proofparagraph{The First Block $U_1$.}
    We start by considering $S_1$, which consists of points reachable after $U_1$ and the bridge $e_1$.
    Every $\Vec{z}\in S_1$ satisfies $\Inner{\Vec{n}_{i_1+1},\Vec{z}}=b_1$.
    Just before the bridge $e_1$, the inner product with $\Vec{n}_{i_1+1}$ must be
    $\lambda_1=b_1-\Inner{\Vec{n}_{i_1+1},\Vec{c}_1}$,
    where recall that $\Vec{c}_1 = \Eff(e_1)$, and thus $|\lambda_1|\le B+3N^2$.
    Since $P\subseteq\ker\Vec{n}_1=\ker\Vec{m}_1$,
    we can apply~\cref{lem:uniform-half-space-arithmetic-slice} to $U_1$ from $p(S)$ to $s_1$, with the nonparallel normals $\Vec{m}_1,\Vec{n}_{i_1+1}$ and the inner-product value $\lambda_1$. 
    The corresponding reachability set is a finite union of arithmetic sets $\Vec{t}+\Arith{\Vec{d}_1}{K'}$ with $\Vec{d}_1\in\ker\Vec{m}_1\cap\ker\Vec{m}_2$.
    Now $S_1$ can be represented as the union of $(\Vec{t}+\Arith{\Vec{d}_1}{K'} + \Vec{c}_1) \cap \NN^3$.
    For each arithmetic set, let $I=\{h\in\NN:h\le K',\ \Vec{t}+h\Vec{d}_1+\Vec{c}_1\ge\Vec{0}\}$. If $I=\varnothing$, we ignore this set.
    Otherwise put $h_0=\min I$. Since $\Vec{d}_1\ge\Vec{0}$, $I$ contains exactly those coefficients $h$ with $h_0\le h\le K'$.
    The intersection is therefore $\Vec{a}_1+\Arith{\Vec{d}_1}{J_1}$, where $\Vec{a}_1=\Vec{t}+h_0\Vec{d}_1+\Vec{c}_1$ and $J_1=K'-h_0$.
    Moreover, notice that $h_0\le\norm{\Vec{c}_1}$ as $\Vec{d}_1 \ge \Vec{0}$.
    So $\norm{\Vec{a}_1}\le\norm{\Vec{t}}+\norm{\Vec{c}_1}(\norm{\Vec{d}_1}+1)$.
    Using the bound on $|\lambda_1|$ and~\cref{lem:uniform-half-space-arithmetic-slice}, we obtain
    \begin{align*}
        \norm{\Vec{a}_1}&\le\PolyF{N,\norm{P}}(\norm{\Vec{s}}+B+1),\\
        \norm{\Vec{d}_1}&\le\PolyF{N,\norm{P}}.
    \end{align*}
    Let $c \in \NN$ be a constant large enough such that the coefficient $\PolyF{N,\norm{P}} \le c(N + \norm{P})^c$.

    \proofparagraph{The Intermediate Blocks $U_2,\ldots,U_{\ell-1}$.}
    Suppose $2\le j<\ell$ and take an arithmetic set $\Vec{a}_{j-1}+\Arith{\Vec{d}_{j-1}}{J_{j-1}}$ in the representation of $S_{j-1}$.
    Its period lies in $\ker\Vec{m}_{j - 1}\cap\ker\Vec{m}_j$, so it can be viewed as a hybrid set whose periods have rank at most one.
    Just before the bridge $e_j$, the counter vector $\Vec{x}$ at $s_j$ must satisfy $\Inner{\Vec{n}_{i_j+1},\Vec{x}}=\lambda_j$, where $\lambda_j=b_j-\Inner{\Vec{n}_{i_j+1},\Vec{c}_j}$ and $|\lambda_j|\le B+3N^2$.
    By~\cref{lem:uniform-half-space-arithmetic-slice} with the nonparallel normals $\Vec{m}_j,\Vec{n}_{i_j+1}$, the vectors reachable at $s_j$ from this input at $r_{j-1}$ that satisfy the equality form a finite union of arithmetic sets.
    For each such set $\Vec{t}+\Arith{\Vec{d}_j}{K'}$, take $(\Vec{t}+\Arith{\Vec{d}_j}{K'}+\Vec{c}_j)\cap\NN^3$ as in the first block.
    The nonempty intersections represent $S_j$ as a finite union of arithmetic sets $\Vec{a}_j+\Arith{\Vec{d}_j}{J_j}$ with $\Vec{d}_j\in\ker\Vec{m}_j\cap\ker\Vec{m}_{j+1}$.
    The first-block estimate gives $\norm{\Vec{a}_j}\le\norm{\Vec{t}}+\norm{\Vec{c}_j}(\norm{\Vec{d}_j}+1)$, and the rank-one period bound applies to $\Vec{d}_j$.
    Take the constant $c$ from the first block large enough to cover also the fixed polynomial factors in the estimates from~\cref{lem:uniform-half-space-arithmetic-slice} and those for the last block from~\cref{lem:uniform-half-space-hybrid}. Write $A=c(N+\norm{P})^c$.
    We may thus take $N+\norm{\Vec{d}_1}\le A$ and $\norm{\Vec{a}_1}+B+1\le A(\norm{\Vec{s}}+B+1)$. For $2\le j<\ell$, the two bounds give
    \begin{align*}
        \norm{\Vec{a}_j}+B+1 &\le c(N+\norm{\Vec{d}_{j-1}})^c(\norm{\Vec{a}_{j-1}}+B+1),\\
        N+\norm{\Vec{d}_j} &\le cN^c(N+\norm{\Vec{d}_{j-1}}).
    \end{align*}
    Since $cN^c\le A$, induction gives $N+\norm{\Vec{d}_j}\le A^j$. 
    Taking this into the estimation of the base norm, by induction we deduce
    \[
        \norm{\Vec{a}_j}+B+1\le A^{j+cj(j-1)/2}(\norm{\Vec{s}}+B+1).
    \]

    \proofparagraph{The Last Block $U_\ell$.}
    For each arithmetic set $\Vec{a}_{\ell-1}+\Arith{\Vec{d}_{\ell-1}}{J_{\ell-1}}$ in $S_{\ell-1}$, apply~\cref{lem:uniform-half-space-hybrid} in $U_\ell$ from $r_{\ell-1}$ to $q$.
    The input has rank at most one, and its period lies in $\ker\Vec{m}_\ell=\ker\Vec{n}_k$.
    Taking the union over these inputs represents $S_\ell$ as a finite union of hybrid sets $\Vec{t}+\Hybrid{R}{\Vec{w}'}{K'}$ with $R\subseteq\ker\Vec{n}_k$. By the choice of $c$, the estimates of the lemma, including the input weight factor of at most two, give
    \begin{align*}
        \norm{\Vec{t}} &\le c(N+\norm{\Vec{d}_{\ell-1}})^c(\norm{\Vec{a}_{\ell-1}}+B+1),\\
        \norm{R} &\le cN^c(\norm{\Vec{d}_{\ell-1}}+1),\\
        \norm{\Vec{w}'} &\le c(N+\norm{\Vec{d}_{\ell-1}})^c.
    \end{align*}
    Taking the norm estimations of $S_{\ell-1}$, we have
    \[
        \norm{\Vec{t}}\le A^{\ell+c\ell(\ell - 1)/2}(\norm{\Vec{s}}+B+1),
        \qquad \norm{R}\le A^\ell,\qquad \norm{\Vec{w}'}\le A^{1+c(\ell-1)}.
    \]
    Finally, take the union of $S_\ell$ over all $b_1,\ldots,b_{\ell-1}\in[-B,B]$, we obtain the representation for $\Reach_V^{q,\le B}(p(S))$. Since $\ell\le k$, we have $\ell+c\ell(\ell - 1)/2\le ck^2$ and $1+c(\ell-1)\le ck$. Thus $A^c$ is a fixed polynomial in $N,\norm{P}$ giving the desired bounds in the lemma.
\end{proof}

\subsection{LEP for Half-Space 3-VASS}
\label{app:banded_half_space_lep}
We prove the main theorem following the approach outlined in~\cref{sec:hybrid-lep}.
Before proceeding, we give a separate proof of~\cref{lem:hybrid_set_intersection}, which will be used several times in this paper.

\subsubsection{Intersection of Hybrid Sets}
\label{app:hybrid_set_intersection}

\HybridSetIntersection*

\begin{proof}
    Since $H\cap H'\ne\varnothing$, there exist nonnegative integer vectors $\Vec{\lambda}$ and $\Vec{\lambda}'$ satisfying
    \[
        R\Vec{\lambda}-R'\Vec{\lambda}'=\Vec{t}'-\Vec{t},
        \qquad
        \Inner{\Vec{w},\Vec{\lambda}}\le K,
        \qquad
        \Inner{\Vec{w}',\Vec{\lambda}'}\le K'.
    \]
    Applying~\cref{lem:linear_system} to the equality alone, we obtain a solution $(\Vec{\mu},\Vec{\mu}')$ with $\Vec{\mu}\le\Vec{\lambda}$ and $\Vec{\mu}'\le\Vec{\lambda}'$.
    Since the coefficient matrix $(R\ -R')$ has rank at most $3$ and at most $(\norm{R}+1)^3+(\norm{R'}+1)^3$ columns, we have
    \[
        \norm{(\Vec{\mu},\Vec{\mu}')}
        \le\PolyF{\norm{R},\norm{R'}}\norm{\Vec{t}'-\Vec{t}}.
    \]
    Since both $\Vec w$ and $\Vec w'$ are nonnegative, we have
    \[
        \Inner{\Vec{w},\Vec{\mu}}
        \le\Inner{\Vec{w},\Vec{\lambda}}\le K,
        \qquad
        \Inner{\Vec{w}',\Vec{\mu}'}
        \le\Inner{\Vec{w}',\Vec{\lambda}'}\le K'.
    \]
    Hence, $\Vec{y}:=\Vec{t}+R\Vec{\mu}=\Vec{t}'+R'\Vec{\mu}'$ belongs to $H\cap H'$.
    Moreover,
    \[
        \norm{\Vec{y}}
        \le\norm{\Vec{t}}+|R|\norm{R}\norm{\Vec{\mu}}
        \le\PolyF{\norm{R},\norm{R'}}
        (\norm{\Vec{t}}+\norm{\Vec{t}'}+1),
    \]
    as required.
\end{proof}

\subsubsection{Establishing LEP for Band-Respecting Reachability}

We are now ready to prove~\cref{thm:banded_half_space_lep}, whose statement is restated as follows.

\BandedHalfSpaceLEP*

Throughout the proof, let $V=(V_1)u_1(V_2)u_2\cdots u_{k-1}(V_k)$ and $\Vec{n}_1,\ldots,\Vec{n}_k$ be as in~\cref{thm:banded_half_space_lep}.
We first address the second part of the theorem by bounding the length of a $B$-band-respecting run between fixed endpoints $\Vec{x}$ and $\Vec{y}$, leaving the selection of these endpoints to a later stage.

\paragraph{Induction Base.}
We first establish a length bound in the case $k=1$.
Reusing the notation of the theorem, we state the following lemma.

\begin{lemma}
    \label{lem:single_scc_banded_run_length}
    Suppose that $k=1$.
    If there is a $B$-band-respecting run from $p(\Vec{x})$ to $q(\Vec{y})$, then there is such a run $\pi$ with
    \[
        |\pi|\le\PolyF{N,B,\norm{\Vec{x}},\norm{\Vec{y}}}.
    \]
\end{lemma}

\begin{proof}
    Let $\rho$ be a $B$-band-respecting run from $p(\Vec{x})$ to $q(\Vec{y})$ in $V$.
    By definition, every configuration $r(\Vec{z})$ along $\rho$ satisfies $|\Inner{\Vec{n}_1,\Vec{z}}|\le B$.
    As in~\cref{geo:raw-encoding}, we construct a geometrically $2$-dimensional $3$-VASS $V'$ with source state $p'$ and target state $q'$ such that $\mathcal V' = (V',p'(\Vec{x}),q'(\Vec{y}))$ is reachable and $\Size(V')\le(2B+1)\Size(V)$.
    Moreover, every run from $p'(\Vec{x})$ to $q'(\Vec{y})$ in $V'$ induces a $B$-band-respecting run from $p(\Vec{x})$ to $q(\Vec{y})$ in $V$ of the same length.
    Applying~\cref{lem:geometric_two_dimensional_run_length} to $V'$, we obtain
    \[
        \MinLen_{V'}(p'(\Vec{x}),q'(\Vec{y}))
        \le\PolyF{\Size(V'),\norm{\Vec{x}},\norm{\Vec{y}}}
        \le\PolyF{N,B,\norm{\Vec{x}},\norm{\Vec{y}}}.
    \]
    Therefore, there also exists a $B$-band-respecting run $\pi$ from $p(\Vec{x})$ to $q(\Vec{y})$ with 
    \[
        |\pi|\le\PolyF{N,B,\norm{\Vec{x}},\norm{\Vec{y}}},
    \]
    which completes the proof.
\end{proof}

\paragraph{Bounding Counter Vectors at Bridges.}
To proceed by induction on $k$, we need to split the original instance into two instances, each with strictly fewer SCCs.
To this end, we first prove~\cref{lem:bounded_bridge_configuration}, which allows us to choose a small intermediate counter vector at any given bridge.

\BandedSwitchingPoint*

\begin{proof}
    We split $V$ into two sequential VASS
    \[
        V_{\rm pre}:=(V_1)u_1\cdots(V_i)u_i,
        \qquad
        V_{\rm suf}:=(V_{i+1})u_{i+1}\cdots(V_k).
    \]
    Here, the target state $r_i$ of $u_i$ is included in $V_{\rm pre}$ as a singleton SCC with no internal transitions and normal vector $\Vec{n}_{i+1}$.
    We also fix a $B$-band-respecting run $\rho$ from $p(\Vec{x})$ to $q(\Vec{y})$ and decompose it immediately after $u_i$ as
    \[
        p(\Vec{x})\xrightarrow{\rho_1}r_i(\Vec{z}_0)
        \xrightarrow{\rho_2}q(\Vec{y}),
    \]
    where $\rho_1$ is a run in $V_{\rm pre}$ and $\rho_2$ is a run in $V_{\rm suf}$.
    \begin{claim}
        Both $\rho_1$ and $\rho_2$ are $B$-band-respecting in $V_{\rm pre}$ and $V_{\rm suf}$, respectively.
    \end{claim}
    \begin{claimproof}
        Since $V_{\rm suf}$ inherits the normal vectors from $V$, the run $\rho_2$ is $B$-band-respecting in $V_{\rm suf}$.
        For $\rho_1$, it suffices to consider the last SCC of $V_{\rm pre}$, since all preceding SCCs retain their original normal vectors.
        Note that the only configuration visited by $\rho_1$ in this SCC is $r_i(\Vec{z}_0)$.
        Since $r_i$ belongs to $V_{i+1}$ in $V$ and $\rho$ is $B$-band-respecting, we have $|\Inner{\Vec{n}_{i+1},\Vec{z}_0}|\le B$.
        Hence, $\rho_1$ is also $B$-band-respecting in $V_{\rm pre}$.
    \end{claimproof}

    Applying~\cref{lem:half-space-hybrid} to $V_{\rm pre}$ with source $p(\{\Vec{x}\})$, we obtain a hybrid set $H_1=\Vec{a}_1+\Hybrid{P_1}{\Vec{w}_1}{K_1}$ such that $\norm{\Vec{a}_1}\le\PolyF{N}^{k^2}(\norm{\Vec{x}}+B+1)$, $\norm{P_1}\le\PolyF{N}^{k}$, and
    \[
        \Vec{z}_0\in H_1\subseteq\Reach_{V_{\rm pre}}^{r_i,\le B}(p(\{\Vec{x}\})).
    \]
    Similarly, applying~\cref{lem:half-space-hybrid} to ${V_{\rm suf}}^{\rev}$ with source $q(\{\Vec{y}\})$, we obtain a hybrid set $H_2=\Vec{a}_2+\Hybrid{P_2}{\Vec{w}_2}{K_2}$ such that $\norm{\Vec{a}_2}\le\PolyF{N}^{k^2}(\norm{\Vec{y}}+B+1)$, $\norm{P_2}\le\PolyF{N}^{k}$, and
    \[
        \Vec{z}_0\in H_2\subseteq\Reach_{{V_{\rm suf}}^{\rev}}^{r_i,\le B}(q(\{\Vec{y}\})).
    \]
    Since $\Vec{z}_0\in H_1\cap H_2$, by~\cref{lem:hybrid_set_intersection}, there exists a vector $\Vec{z}\in H_1\cap H_2$ such that
    \[
        \norm{\Vec{z}}
        \le\PolyF{\norm{P_1},\norm{P_2}}
        (\norm{\Vec{a}_1}+\norm{\Vec{a}_2}+1)
        \le\PolyF{N}^{k^2}
        (\norm{\Vec{x}}+\norm{\Vec{y}}+B+1).
    \]

    Since $\Vec{z}\in H_1$, there exists a $B$-band-respecting run $\pi_1$ from $p(\Vec{x})$ to $r_i(\Vec{z})$ in $V_{\rm pre}$, which ends with $u_i$ by construction.
    Similarly, since $\Vec{z}\in H_2$, there exists a $B$-band-respecting run $\pi_2$ from $r_i(\Vec{z})$ to $q(\Vec{y})$ in $V_{\rm suf}$.
    It is straightforward that $\pi_1\pi_2$ is a $B$-band-respecting run in $V$.
\end{proof}

\paragraph{Completing the Induction.}
We are now ready to establish the length bound by induction on $k$.

\begin{lemma}
    \label{lem:banded_run_length}
    If there is a $B$-band-respecting run from $p(\Vec{x})$ to $q(\Vec{y})$ in $V$, then there is such a run $\pi$ with
    \[
        |\pi|\le\PolyF{N}^{k^3}\cdot
        \PolyF{\norm{\Vec{x}}+\norm{\Vec{y}}+B+1}.
    \]
\end{lemma}

\begin{proof}
    We proceed by induction on $k$.
    We show that there exist a fixed nondecreasing polynomial $f$ and a constant $c\ge1$ such that every reachable instance with a $B$-band-respecting run from $p(\Vec{x})$ to $q(\Vec{y})$ has such a run $\pi$ satisfying
    \[
        |\pi|\le f(N)^{k^3}
        (\norm{\Vec{x}}+\norm{\Vec{y}}+B+1)^c.
    \]
    The base case $k=1$ follows from~\cref{lem:single_scc_banded_run_length}.
    Suppose that $k>1$ and that the above bound holds for all half-space $3$-VASS with strictly fewer than $k$ SCCs.
    
    By~\cref{lem:bounded_bridge_configuration}, there exists a $B$-band-respecting run of the form
    \[
        p(\Vec{x})\xrightarrow{\rho_1}q_1(\Vec{z}')
        \xrightarrow{u_1}r_1(\Vec{z})
        \xrightarrow{\rho_2}q(\Vec{y}),
    \]
    where $\rho_1$ is a run in $V_1$, $\rho_2$ is a run in $(V_2)u_2\cdots(V_k)$, and
    \[
        \norm{\Vec{z}}\le\PolyF{N}^{k^2}(\norm{\Vec{x}}+\norm{\Vec{y}}+B+1).
    \]
    Since $\Vec{z}'=\Vec{z}-\Eff(u_1)$, we also have
    \[
        \norm{\Vec{z}'}\le\norm{\Vec{z}}+\norm{\Eff(u_1)} \le \norm{\Vec{z}} + N.
    \]
    Hence, for some fixed polynomial $g$, we have
    \[
        \max\{\norm{\Vec{x}}+\norm{\Vec{z}'}+B+1,
        \norm{\Vec{z}}+\norm{\Vec{y}}+B+1\}
        \le g(N)^{k^2}(\norm{\Vec{x}}+\norm{\Vec{y}}+B+1).
    \]
    It is straightforward that both $\rho_1$ and $\rho_2$ are $B$-band-respecting.
    We apply the induction hypothesis to the two instances $(V_1,p(\Vec{x}),q_1(\Vec{z}'))$ and $((V_2)u_2\cdots(V_k),r_1(\Vec{z}),q(\Vec{y}))$, which have $1$ and $k-1$ SCCs, respectively, and inherit their normal vectors from $V$.
    This gives $B$-band-respecting runs $\pi_1$ and $\pi_2$ with the same endpoints as $\rho_1$ and $\rho_2$, respectively, satisfying
    \[
        |\pi_1|, |\pi_2| \le f(N)^{(k-1)^3} \cdot (g(N)^{k^2}(\norm{\Vec{x}}+\norm{\Vec{y}}+B+1))^c.
    \]
    Let $\pi:=\pi_1u_1\pi_2$.
    Then the length of the new run is bounded by
    \begin{align*}
        |\pi|
        &=|\pi_1|+|\pi_2|+1\\
        &\le 2f(N)^{(k-1)^3}g(N)^{ck^2}
        (\norm{\Vec{x}}+\norm{\Vec{y}}+B+1)^c+1\\
        &\le f(N)^{(k-1)^3+k^2+1}
        (\norm{\Vec{x}}+\norm{\Vec{y}}+B+1)^c\\
        &\le f(N)^{k^3}
        (\norm{\Vec{x}}+\norm{\Vec{y}}+B+1)^c,
    \end{align*}
    where we choose $f$ sufficiently large so that $f(N)\ge\max\{3,g(N)^c\}$, and the last inequality follows from $(k-1)^3+k^2+1\le k^3$ for $k>1$.
    This completes the induction.
\end{proof}

To complete the proof of~\cref{thm:banded_half_space_lep}, it remains to choose two endpoints $\Vec{x}\in S$ and $\Vec{y}\in H$ satisfying the norm bound and connected by a $B$-band-respecting run.

\begin{proof}[Proof of~\cref{thm:banded_half_space_lep}]
    We first choose two endpoints $\Vec{x}\in S$ and $\Vec{y}\in H$ satisfying the norm bound, and then show that they can be connected by a short $B$-band-respecting run.

    \proofparagraph{Projecting $S$ and $H$ into the Corresponding Planes.}
    Since $P$ and $R$ are not necessarily contained in $\ker\Vec{n}_1$ and $\ker\Vec{n}_k$, respectively, we cannot directly apply~\cref{lem:half-space-hybrid}.
    Fix a $B$-band-respecting run from $p(\Vec{x}_0)$ to $q(\Vec{y}_0)$ with $\Vec{x}_0\in S$ and $\Vec{y}_0\in H$.
    We first show how to obtain hybrid subsets of $S$ and $H$ whose periods satisfy this requirement.

    \begin{claim}
        \label{clm:orthogonal_endpoint_sets}
        There exist hybrid sets $S_0\subseteq S$ and $H_0\subseteq H$ containing $\Vec{x}_0$ and $\Vec{y}_0$, respectively.
        Their bases $\Vec{s}_0,\Vec{t}_0$ and period sets $P_0,R_0$ satisfy
        \begin{align*}
            P_0&\subseteq\ker\Vec{n}_1,
            & R_0&\subseteq\ker\Vec{n}_k,\\
            \norm{P_0}&\le\PolyF{N,\norm{P}},
            & \norm{R_0}&\le\PolyF{N,\norm{R}},\\
            \norm{\Vec{s}_0}&\le\PolyF{N,\norm{P}}(\norm{\Vec{s}}+B+1),
            & \norm{\Vec{t}_0}&\le\PolyF{N,\norm{R}}(\norm{\Vec{t}}+B+1).
        \end{align*}
    \end{claim}

    \begin{claimproof}
        We prove the claim for $S$; the proof for $H$ is analogous.
        Since $\Vec{x}_0\in S$, there exists $\Vec{\lambda}_0\in\NN^{|P|}$ such that
        \[
            \Vec{x}_0=\Vec{s}+P\Vec{\lambda}_0,
            \qquad
            \Inner{\Vec{w},\Vec{\lambda}_0}\le K.
        \]
        Let $b:=\Inner{\Vec{n}_1,\Vec{x}_0}$.
        Since the chosen run is $B$-band-respecting, we have $|b|\le B$ and $\Vec \lambda_0$ is a nonnegative integer solution of the equation
        \[
            \Inner{\Vec{n}_1,P\Vec{\lambda}}
            =b-\Inner{\Vec{n}_1,\Vec{s}},
            \qquad \Vec{\lambda}\in\NN^{|P|}.
        \]
        By applying~\cref{lem:linear_system} to this equation, we obtain finite sets $X_0,G\subseteq\NN^{|P|}$ such that its solution set is $\bigcup_{\Vec{\mu}\in X_0}(\Vec{\mu}+G^*)$.
        Since the coefficient matrix has rank at most one and $|P|\le(\norm{P}+1)^3$, we have
        \[
            \norm{X_0}\le\PolyF{N,\norm{P}}(\norm{\Vec{s}}+B+1),
            \qquad
            \norm{G}\le\PolyF{N,\norm{P}}.
        \]
        Note that $\Vec{\lambda}_0$ is a solution, which implies that there exists $\Vec{\mu}\in X_0$ such that $\Vec{\lambda}_0\in\Vec{\mu}+G^*$.
        As in the proof of~\cref{lem:last-block-propagarion-intersect}, we can construct a hybrid set
        $S_0=\Vec{s}_0+\Hybrid{P_0}{\Vec{w}_0}{K_0}$, where
        \[
            \Vec{s}_0:=\Vec{s}+P\Vec{\mu},
            \qquad P_0:=PG,
            \qquad \Vec{w}_0:=G^{\mathsf T}\Vec{w},
            \qquad K_0:=K-\Inner{\Vec{w},\Vec{\mu}}.
        \]
        For convenience, we identify the sets $P$, $G$, and $P_0$ with the matrices whose columns are their elements here.
        By construction, $\Vec{x}_0\in S_0\subseteq S$.
        Since every $\Vec{g}\in G$ satisfies $\Inner{\Vec{n}_1,P\Vec{g}}=0$, we have $P_0\subseteq\ker\Vec{n}_1$.
        Moreover, one has that
        \begin{align*}
            \norm{\Vec{s}_0}
            &\le\norm{\Vec{s}}+|P|\norm{P}\norm{X_0}
            \le\PolyF{N,\norm{P}}(\norm{\Vec{s}}+B+1),\\
            \norm{P_0}
            &\le|P|\norm{P}\norm{G}
            \le\PolyF{N,\norm{P}}.
        \end{align*}
        The hybrid set $H_0$ can be constructed analogously.
    \end{claimproof}

    \proofparagraph{Selecting Endpoints.}
    We apply \cref{lem:half-space-hybrid} to $V$ with source $p(S_0)$ to obtain a hybrid set $H'$ with base $\Vec{t}'$ and period set $R'$ such that $\norm{\Vec{t}'}\le\PolyF{N,\norm{P}}^{k^2}(\norm{\Vec{s}}+B+1)$, $\norm{R'}\le\PolyF{N,\norm{P}}^k$, and
    \[
        \Vec{y}_0\in H'\subseteq\Reach_V^{q,\le B}(p(S_0)).
    \]
    Since $\Vec{y}_0\in H_0\cap H'$, by~\cref{lem:hybrid_set_intersection}, there exists $\Vec{y}\in H_0\cap H'$ such that
    \[
        \norm{\Vec{y}}
        \le\PolyF{\norm{R_0},\norm{R'}}
        (\norm{\Vec{t}_0}+\norm{\Vec{t}'}+1)
        \le\PolyF{N,\norm{P},\norm{R}}^{k^2}
        (\norm{\Vec{s}}+\norm{\Vec{t}}+B+1).
    \]
    Since $\Vec{y}\in H'$, we also have
    \[
        S_0\cap\Reach_{V^{\rev}}^{p,\le B}(q(\{\Vec{y}\}))\ne\varnothing.
    \]
    Repeating the above argument in $V^{\rev}$ with source $q(\{\Vec{y}\})$, we obtain a vector $\Vec{x}\in S_0$ from which $q(\Vec{y})$ is reachable by a $B$-band-respecting run, with
    \[
        \norm{\Vec{x}}
        \le\PolyF{N,\norm{P},\norm{R}}^{k^2}
        (\norm{\Vec{s}}+\norm{\Vec{t}}+B+1).
    \]

    \proofparagraph{Bounding Reachability Distance.}
    By~\cref{lem:banded_run_length}, there exists a $B$-band-respecting run $\pi$ from $p(\Vec{x})$ to $q(\Vec{y})$ such that
    \[
        |\pi|
        \le\PolyF{N}^{k^3}
        \cdot\PolyF{\norm{\Vec{x}}+\norm{\Vec{y}}+B+1}.
    \]
    Substituting the above bounds on $\norm{\Vec{x}}$ and $\norm{\Vec{y}}$, we obtain
    \[
        |\pi|
        \le\PolyF{N,\norm{P},\norm{R}}^{k^3}
        \cdot\PolyF{\norm{\Vec{s}}+\norm{\Vec{t}}+B+1}.
    \]
    This completes the proof of~\cref{thm:banded_half_space_lep}.
\end{proof}
\section{\texorpdfstring{Proofs for ~\cref{sec:c33_lep}}{Proofs for Linear Endpoint Property for Class C33}}
\label{app:c33_lep}
\subsection{The Wide Case}

\subsubsection{\texorpdfstring{Proof of~\Cref{prop:short_integer_run}}{Proof of Proposition \getrefnumber{prop:short_integer_run}}}

\ShortIntegerRun*

\begin{proof}
    Write $V=(Q,T)$.
    By~\cite[Proposition~4.11]{JACM2021}, we choose an LPS $\Lambda=\alpha_0\beta_1^*\alpha_1\cdots\beta_m^*\alpha_m$ over $V$ that captures a $\ZZ$-run from $p(\Vec a)$ to $q(\Vec b)$ with
    \[
        |\Lambda|\le |Q|\cdot(|Q|+|T|)\le\Size(V)^2,
        \qquad m\le |T|\le\Size(V),\qquad \norm{\Lambda}\le \norm{T},
    \]
    Let $\rho=\alpha_0\cdots\alpha_m$ and let $A$ be the matrix whose $i$-th column is $\Eff(\beta_i)$ and $\Vec c:=\Vec b-\Vec a-\Eff(\rho)$.
    An exponent vector of $\Lambda$ gives a $\mathbb Z$-run in $\Lambda$ between the given endpoints exactly when it solves the following system.
    \[
        A\Vec\lambda=\Vec c,\qquad
        \Vec\lambda\in\NN^m.
    \]
    Since $q(\Vec b)$ is reachable from $p(\Vec a)$, we also know that this system is feasible.
    
    If $m=0$, the path $\rho$ already gives the required run of length at most $|\Lambda|$.
    Otherwise, the system has $d$ equations and $m$ variables, and we have
    \[
        \norm{A}\le|\Lambda|\cdot\norm{T}\le\Size(V)^3,
        \qquad
        \norm{\Vec c}\le\norm{\Vec a}+\norm{\Vec b}+\Size(V)^3.
    \]
    Since the system is feasible, $\Rank(A\ \Vec c)=\Rank(A) \le d$.
    Applying~\cref{lem:linear_system} to this system, we obtain a nonnegative integer solution $\Vec\lambda$ satisfying
    \[
        \norm{\Vec\lambda}\le
        \PolyF{\Size(V)}(\norm{\Vec a}+\norm{\Vec b}+1).
    \]
    Unfolding $\Lambda$ with these loop exponents gives a $\ZZ$-run $\sigma$ from $p(\Vec a)$ to $q(\Vec b)$.
    Its length satisfies
    \[
        \begin{aligned}
            |\sigma|
            =|\rho|+\sum_{i=1}^m\Vec\lambda(i)|\beta_i|\le|\Lambda|(1+\norm{\Vec\lambda})
            \le\PolyF{\Size(V)}(\norm{\Vec a}+\norm{\Vec b}+1).
        \end{aligned}
    \]
    This completes the proof.
\end{proof}

\subsubsection{\texorpdfstring{Proof of~\Cref{lem:short_pumping_cycle}}{Proof of Lemma \getrefnumber{lem:short_pumping_cycle}}}

\Shortpumpcycle*
The key ingredient is the following result from~\cite{CGOSZ2026}, which provides short covering runs with a length bound independent of the source configuration.

\begin{lemma}[Theorem 14,~\cite{CGOSZ2026}]
    \label{lem:short_covering_run}
    If there exists a run in $V$ from $p(\Vec a)$ to $r(\Vec y')$ with $\Vec y'\ge \Vec y$, then there exists a run from $p(\Vec a)$ to $r(\Vec z)$ with $\Vec z\ge \Vec y$ of length at most $\PolyF{\Size(V)+\norm{\Vec y}}$.
\end{lemma}

Previous analyses of diagonal $3$-VASS use diagonality to obtain a run from $p(\Vec{a})$ to a configuration at $p$ covering $\Vec{a}+\Vec{1}$, and then apply~\cref{lem:short_covering_run} directly to obtain a fireable pumping cycle.
Since the covering target depends on $\Vec{a}$, the resulting cycle length also depends on $\norm{\Vec{a}}$.
We use a more refined argument here by first constructing a cycle $\alpha$ at $p$ of length bounded by $\PolyF{\Size(V)}$ and with $\Eff(\alpha)\ge\Vec 1$.
The resulting cycle $\alpha$ may not be fireable from $p(\Vec{a})$, but it can be fired from any configuration $p(\Vec{c})$ with $\Vec{c}\ge\Drop(\alpha)$.
We can therefore apply~\cref{lem:short_covering_run} to obtain a short cycle $\beta$ covering the drop of $\alpha$.
Concatenating this run with sufficiently many repetitions of $\alpha$ gives the fireable pumping cycle we need.
\begin{proof}[Proof of~\cref{lem:short_pumping_cycle}]
    Every cycle at $p$ lies in the strongly connected component containing $p$.
    Restricting to this component preserves diagonality at $p$ and can only decrease the size of the VASS.
    Thus we may assume that $V=(Q,T)$ is strongly connected.
    Let $\theta_1,\ldots,\theta_m$ be all the simple cycles with distinct simple-cycle effects in $V$.
    Hence $m\le (2|Q|\cdot\norm T+1)^3$.
    Let $C$ be the matrix whose $i$-th column is $\Eff(\theta_i)$.
    Clearly $\Rank(C)\leq 3$ and $\norm{C}\le |Q|\cdot\norm T$.
    The effect of every cycle in $V$ can be expressed as $C\Vec\lambda$ for some $\Vec\lambda\in\NN^m$.
    Since $p(\Vec{a})$ is diagonal, the system $C\Vec{\lambda}\geq \Vec 1$ has a non-negative solution.
    By~\cref{lem:linear_system}, it admits a non-negative solution $\Vec\lambda_0$ satisfying
    \[
        \|\Vec\lambda_0\|
        \le \PolyF{\Size(V)}.
    \]
    Since $V$ is strongly connected, there exists a cycle $\eta$ of length bounded by $|Q|^2$ that starts from $p$, visits every state of $V$ and returns to $p$.
    Now let $h=|Q|^2{\cdot}\|T\|+1$.
    Since $\eta$ visits every state of $V$, it visits at least one state of each cycle $\theta_i$.
    We insert $h\Vec\lambda_0(i)$ copies of $\theta_i$ at the first occurrence along $\eta$ of a state belonging to $\theta_i$, rotating $\theta_i$ to start at that state.
    Each insertion preserves the underlying path from $p$ back to $p$.
    The resulting cycle $\theta$ therefore has effect
    \[
        \Eff(\theta)
        =\Eff(\eta)
          +h\sum_{i=1}^m\Vec\lambda_0(i)\Eff(\theta_i)
        \ge \Eff(\eta)+h\Vec 1
        \ge -|Q|^2{\cdot}\|T\|\Vec 1
          +(|Q|^2{\cdot}\|T\|+1)\Vec 1
        =\Vec 1.
    \]
    Thus $\Eff(\theta)$ is positive.
    Its length is bounded by
    \[
        |\theta|
        =|\eta|+h\sum_{i=1}^m\Vec\lambda_0(i)|\theta_i|
        \le |Q|^2+hm|Q|{\cdot}\|\Vec\lambda_0\|
        \le\PolyF{\Size(V)}.
    \]
    Moreover, $\norm {\Drop(\theta)} \le \PolyF{\Size(V)}$.
    
    Since $p(\Vec{a})$ is diagonal, there exists a run from $p(\Vec a)$ to $p(\Vec z)$ with $\Vec z \ge \Drop(\theta)$.
    By~\cref{lem:short_covering_run}, there exists a run $\pi_0$ from $p(\Vec a)$ to $p(\Vec a+\Eff(\pi_0))$ such that $\Vec a+\Eff(\pi_0)\ge\Drop(\theta)$ and
    \[
        |\pi_0|
        \le \PolyF{|Q|+\norm T+\norm{\Drop(\theta)}+1}
        \le\PolyF{\Size(V)}.
    \]
    Now define $\alpha:=\pi_0\theta^{|\pi_0|{\cdot}\|T\|+1}$.
    Since $\Vec a+\Eff(\pi_0)\ge\Drop(\theta)$, the first copy of $\theta$ is fireable after $\pi_0$.
    As $\Eff(\theta)\ge\Vec 1$, each subsequent copy is also fireable by monotonicity.
    Thus $\alpha$ induces a run from $p(\Vec a)$, and
    \[
        \Eff(\alpha)
        =\Eff(\pi_0)+(|\pi_0|{\cdot}\|T\|+1)\Eff(\theta)
        \ge -|\pi_0|{\cdot}\|T\|\Vec 1
          +(|\pi_0|{\cdot}\|T\|+1)\Vec 1
        =\Vec 1.
    \]
    Finally,
    \[
        |\alpha|
        =|\pi_0|+(|\pi_0|{\cdot}\|T\|+1)|\theta|
        \le\PolyF{\Size(V)}.
    \]
    This completes the proof.
\end{proof}

\subsection{The Non-Wide Case}
\subsubsection{\texorpdfstring{Proof of~\Cref{lem:sequential_cone_distance}}{Proof of Lemma \getrefnumber{lem:sequential_cone_distance}}}

\Distancebound*

\begin{proof}
    W.l.o.g. assume that $q$ is in $V_k$.
    Let the run be $\pi=\pi_1u_1\pi_2u_2\ldots u_{k-1}\pi_k$, that is
    \[
        p(\Vec a) = p_1(\Vec a)\xrightarrow{\pi_1} q_1(\Vec w_1)\xrightarrow{u_1\pi_2}q_2(\Vec w_2)\xrightarrow{u_2\pi_3}\cdots\xrightarrow{u_{k-2}\pi_{k-1}} q_{k-1}(\Vec w_{k-1})\xrightarrow{u_{k-1}\pi_k} q_k(\Vec w_k) = q(\Vec z).
    \]
    Let $D_i$ be the matrix whose columns are all the distinct effects of simple cycles in $V_i$.
    By repeatedly deleting the cycles in $\pi$, we finally get a short path $\pi'=\pi'_1u_1\pi'_2u_2\ldots u_{k-1}\pi'_k$ that has no cycles.
    By construction, there exist $\Vec\lambda_1,\ldots,\Vec\lambda_k$ such that
    \[
        \Eff(\pi)=\Eff(\pi')+\sum_{i=1}^k D_i\Vec\lambda_i.
    \]
    The run therefore yields a nonnegative integer solution to the following system.
    \begin{equation}
        \label{eq:cycle_decomposition_system}
        \Vec x_i = \Vec a +\sum_{j=1}^i \Eff(\pi'_j)+\sum_{j=1}^i D_j\Vec y_j+\sum_{j=1}^{i-1}\Eff(u_j) \quad \text{for all $1\le i\le k$}.
    \end{equation}
    The variables are $\{\Vec x_i, \Vec y_i\}_{i\in[k]}$.
    Let $\{\Vec w_i, \Vec\lambda_i\}_{i\in[k]}$ be the solution to~\cref{eq:cycle_decomposition_system} defined by $\pi$.
    By~\cref{lem:linear_system} this solution decomposes into a minimal solution $\{\Vec u_i, \Vec\eta_i\}_{i\in[k]}$ and a nonnegative integer solution $\{\Vec v_i, \Vec\epsilon_i\}_{i\in[k]}$ to the homogeneous system.
    They satisfy the following equalities.
    \[
        \begin{aligned}
            \Vec w_i&= \Vec u_i + \Vec v_i,\quad \Vec\lambda_i=\Vec\eta_i+\Vec\epsilon_i \quad \text{for all $1\le i\le k$;}\\
             \Vec u_i &= \Vec a +\sum_{j=1}^i \Eff(\pi'_j)+\sum_{j=1}^i D_j\Vec \eta_j+\sum_{j=1}^{i-1}\Eff(u_j) \quad \text{for all $1\le i\le k$};\\
              \Vec v_i &= \sum_{j=1}^i D_j\Vec \epsilon_j \quad \text{for all $1\le i\le k$}.
        \end{aligned}
    \]
    Let $\Vec c = \Vec v_k= \sum_{j=1}^k D_j\Vec\epsilon_j$.
    Since $\Vec v_i= \sum_{j=1}^i D_j\Vec\epsilon_j\ge \Vec 0$ for every $i\in [k]$, one has $\Vec c\in \SeqCone(V)$.
    Now $\Vec z-\Vec c = \Vec w_k - \Vec v_k = \Vec u_k$.
    We only have to bound $\norm{\Vec u_k}$.
    In~\cref{eq:cycle_decomposition_system}, each column of $D_i$ has norm at most $|Q|\cdot\norm T$, so $D_i$ has at most $(2|Q|\cdot\norm T+1)^3 = \PolyF{|Q|\cdot\norm T}$ columns.
    Moreover, the simple paths $\pi'_i$, together with the bridges $u_i$, have total length at most $|Q|$.
    Thus~\cref{eq:cycle_decomposition_system} consists of $\mathcal{O}(k)$ equations, $\PolyF{|Q|\cdot\norm T}$ variables.
    The coefficient norm is at most $\PolyF{|Q|\cdot\norm T}$, and the constant norm is at most $\norm{\Vec a}+\PolyF{|Q|\cdot\norm T}$.
    By~\cref{lem:linear_system},
    \[
        \norm{\Vec u_k}\le \PolyF{|Q|\cdot\norm T}^k(\norm{\Vec a}+1)= \PolyF{\Size(V)}^k(\norm{\Vec a}+1),
    \]
    which completes the proof.
\end{proof}

\subsubsection{\texorpdfstring{Proof of~\Cref{clm:small_sequential_cone_generators}}{Proof of Claim \getrefnumber{clm:small_sequential_cone_generators}}}

In the proof of~\cref{lem:separating_normal}, we need a small bound on the norm of the integer generators of sequential cones.
\begin{restatable}{claim}{SmallSequentialConeGenerators}
    \label{clm:small_sequential_cone_generators}
    $\SeqCone(V)$ is generated by finitely many integer vectors of norm at most $\PolyF{\Size(V)}^k$.
\end{restatable}

\begin{proof}
    For each $i\in[k]$, let $D_i$ be the matrix whose columns are the distinct simple cycle effects in $V_i$.
    Consider the homogeneous system of integer inequalities
    \begin{equation}
        \label{eq:sequential_cone_prefix_constraints}
        \sum_{j=1}^i D_j\Vec \lambda_j \ge 0, \quad \Vec \lambda_j \ge 0 \quad \text{for }1\le i\le k.
    \end{equation}
    Each $\sum_{j=1}^k D_j\Vec \lambda_j$ is an element in $\SeqCone(V)$.
    Each $D_j$ has norm at most $|Q|\cdot\norm T$ and at most $(2|Q|\cdot\norm T+1)^3$ columns.
    Thus~\cref{eq:sequential_cone_prefix_constraints} has $\mathcal{O}(k)$ inequalities, $\PolyF{|Q|\cdot\norm T}$ variables, and the coefficient norm is at most $(|Q|\cdot\norm T)$.
    By~\cref{lem:linear_system}, its nonnegative integer solutions are generated by finitely many minimal solutions with norm at most $\PolyF{|Q|\cdot\norm T}^k = \PolyF{\Size(V)}^k$.
    $\SeqCone(V)$ is given by the nonnegative rational combination of these generators.
\end{proof}

\subsubsection{\texorpdfstring{Proof of~\Cref{lem:separating_normal}}{Proof of Lemma \getrefnumber{lem:separating_normal}}}

\Separatevector*

\begin{proof}
    Fix some $i$.
    Let $\mathcal{K}$ be the following set
    \begin{equation}
        \label{eq:separation_cone}
        \mathcal{K}:= \SeqCone(V_1,\ldots,V_{i-1})+\Cone(V_i)-\SeqCone(V_k^{\rev},\ldots,V_{i+1}^{\rev}).
    \end{equation}
    It suffices to find a nonzero integer vector $\Vec n_i$ satisfying
    \[
        \norm{\Vec n_i}\le\PolyF{\Size(V)}^k
        \qquad\text{and}\qquad
        \Inner{\Vec n_i,\mathcal{K}}\ge0.
    \]
    Indeed, each summand in~(\ref{eq:separation_cone}) contains $\Vec0$ and is therefore contained in $\mathcal{K}$.
    Thus the latter inequality implies that $\Vec n_i$ is what we look for.

    We first show that every non-negative vector in $\mathcal{K}$ belongs to $\SeqCone(V)$, i.e., $\mathcal{K}\cap \QQ_{\ge 0}^3 \subseteq \SeqCone(V)$.
    Let $\Vec z\in \mathcal{K}\cap\QQ_{\ge0}^3$.
    By definition, there exist vectors $\Vec v_j\in\Cone(V_j)$ for $1\le j\le i$ and $\Vec v_j\in\Cone(V_j^{\rev})$ for $i+1\le j\le k$ such that $\Vec z =\sum_{j=1}^{i-1}\Vec v_j+\Vec v_i -\sum_{j=i+1}^{k}\Vec v_j$,
    \[
        \sum_{j=1}^{h}\Vec v_j
        \ge\Vec0
          \ \ \ \text{for every }1\le h<i, \ \ \text{and}\ \
        \sum_{j=h}^{k}\Vec v_j
        \ge\Vec0
          \ \ \ \text{for every }i<h\le k.
    \]
    Consider the sequence of vectors
    \[
        \Vec v_1,\ldots,\Vec v_i,
        -\Vec v_{i+1},\ldots,-\Vec v_k.
    \]
    Each vector belongs to the cycle cone of its corresponding SCC.
    For $1\le j< i$ the prefix sum is non-negative since $\sum_{j=1}^{i-1}\Vec v_j\in \SeqCone(V_1,\ldots, V_{i-1})$.
    For every $i\le t\le k$, we have
    \[
        \sum_{j=1}^{i}\Vec v_j-\sum_{j=i+1}^{t}\Vec v_j
        =
        \Vec z+\sum_{j=t+1}^{k}\Vec v_j
        \ge\Vec0.
    \]
    Thus all prefix sums are nonnegative, and hence $\Vec z\in\SeqCone(V)$.

    Notice that $V$ is non-wide.
    Hence there exists a vector $\Vec v\in\QQ_{\ge0}^3\setminus\SeqCone(V)$, which also does not belong to $\mathcal{K}$.
    Since $\mathcal{K}$ is a rational polyhedral cone and $\Vec v\notin\mathcal{K}$, Farkas' lemma~\cite[Corollary~7.1d]{DBLP:books/daglib/0090562} yields, after scaling, a vector $\Vec n_{\Vec v}\in\ZZ^3$ such that
    \[
        \Inner{\Vec n_{\Vec v},\mathcal{K}}\ge0
        \quad\text{and}\quad
        \Inner{\Vec n_{\Vec v},\Vec v}<0.
    \]
    Let $S$ be a diagonal matrix with diagonal entries in $\{-1,1\}$ such that $S\Vec n_{\Vec v}\in\NN^3$.
    Write $\mathcal{K}=\Cone(\Vec g_1,\ldots,\Vec g_m)$, where $\Vec g_j\in\ZZ^3$ and $\norm{\Vec g_j}\le\PolyF{\Size(V)}^k$ for every $j\in[m]$.
    By~\cref{lem:linear_system}, the set of solutions to the homogeneous system
    \[
        \Inner{\Vec g_j,S\Vec y}\ge0\quad\text{for all }j\in[m],
        \qquad \Vec y\in\NN^3
    \]
    is of the form $P^*$ for some finite set $P\subseteq\NN^3$ with $\norm{P}\le\PolyF{\Size(V)}^k$, since the coefficient matrix has rank at most $3$ and norm at most $\PolyF{\Size(V)}^k$.
    Since $S\Vec n_{\Vec v}\in P^*$ and $\Inner{\Vec n_{\Vec v},\Vec v}<0$, there exists $\Vec p\in P$ such that $\Inner{S\Vec p,\Vec v}<0$.
    Taking $\Vec n_i:=S\Vec p$, we obtain
    \[
        \Inner{\Vec n_i,\mathcal{K}}\ge0,
        \qquad
        \Inner{\Vec n_i,\Vec v}<0,
        \qquad
        \norm{\Vec n_i}\le\PolyF{\Size(V)}^k,
    \]
    as desired.
\end{proof}

\subsubsection{\texorpdfstring{Proof of~\Cref{cor:nonwide_run_band}}{Proof of Corollary \getrefnumber{cor:nonwide_run_band}}}

\Corbands*

\begin{proof}
    For every $V_i$, we apply~\cref{lem:separating_normal} to get a normal vector $\Vec n_i$ with $\norm{\Vec n_i}\le \PolyF{\Size(V)}^k$ rendering true the following.
    \begin{enumerate}
        \item $\Inner{\Vec n_i,\Cone(V_i)}\ge 0$.
        \item $\Inner{\Vec n_i,\SeqCone(V_1,\ldots,V_{i-1})}\ge0$ and $\Inner{\Vec n_i,\SeqCone(V_k^{\rev},\ldots,V_{i+1}^{\rev})}\le0$.
    \end{enumerate}
    Fix a run from $p(\Vec a)$ to $q(\Vec b)$ and a configuration $r(\Vec z)$ on it with $r$ in $V_i$.
    Apply~\cref{lem:sequential_cone_distance} to the prefix of this run from $p(\Vec a)$ to $r(\Vec z)$.
    There exists $\Vec c_1 \in \SeqCone(V_1,\dots, V_i)$ such that $\norm{\Vec z -\Vec c_1} \le \PolyF{\Size(V)}^k(\norm{\Vec a} + 1)$.
    Denote $\Vec u_1 = \Vec z -\Vec c_1$.
    Apply~\cref{lem:sequential_cone_distance} again to the reversal of the suffix from $r(\Vec z)$ to $q(\Vec b)$, which is a run from $q(\Vec b)$ to $r(\Vec z)$ in $V^{\rev}$.
    There exists another $\Vec c_2\in \SeqCone(V_k^{\rev},\ldots,V_{i}^{\rev})$ such that $\Vec u_2 = \Vec z - \Vec c_2$ and $\norm{\Vec u_2} \le \PolyF{\Size(V)}^k(\norm{\Vec b} + 1)$.
    Since
    \[
        \SeqCone(V_1,\dots ,V_i) = (\SeqCone(V_1,\dots ,V_{i-1}) + \Cone (V_i)) \cap \QQ^3_{\ge 0},
    \]
    we have $\Inner{\Vec n_i, \Vec c_1}\ge 0$.
    Symmetrically, we have $\Inner{\Vec n_i, \Vec c_2}\le 0$.
    Consequently,
    \[
        \begin{aligned}
            \Inner{\Vec n_i,\Vec z} & = \Inner{\Vec n_i, \Vec u_1 + \Vec c_1} \ge \Inner{\Vec n_i, \Vec u_1} \ge - \PolyF{\Size(V)}^k (\norm{\Vec a} + 1), \\
            \Inner{\Vec n_i,\Vec z} & = \Inner{\Vec n_i, \Vec u_2 + \Vec c_2} \le \Inner{\Vec n_i, \Vec u_2} \le  \PolyF{\Size(V)}^k (\norm{\Vec b} + 1).
        \end{aligned}
    \]
    The two inequalities imply that $|\Inner{\Vec n_i, \Vec z}| \le B$ for some $B\le \PolyF{\Size(V)}^k (\norm{\Vec a} + \norm{\Vec b} + 1)$.
\end{proof}
\section{\texorpdfstring{Proofs for~\cref{sec:reductions}}{Proofs for LEP-Reflecting Reductions}}
\label{app:reductions}

\subsection{\texorpdfstring{Proof of~\cref{lem:forward-diagonal-source}}{From Forward Diagonality to Pumping Index Three}}
\label{app:forward-diagonal-source}

\ForwardDiagonalSource*

\begin{proof}[Proof of \cref{lem:forward-diagonal-source}]
Write $X=\Vec{a}+P^*$ and $Y=\Vec{b}+R^*$, and let $W=V[+P,-R]$ be the augmented VASS.
Since $P,R\subseteq\{0,\ldots,D\}^3$, $W$ has at most $|P|+|R|\le2(D+1)^3$ transitions outside $V$, each of norm at most $D$.
Thus $\Size(W)\le\PolyF{H}$.
By \cref{lem:short_pumping_cycle}, there is a cycle $\alpha$ enabled at $p(\Vec{a})$ with $|\alpha|\le\PolyF{\Size(W)}$ and $\Eff(\alpha)\ge\Vec{1}$.

Delete from $\alpha$ the transitions in $\{(q,-\Vec{v},q):\Vec{v}\in R\}$.
Since these effects are nonpositive, the resulting cycle $\gamma$ is enabled at $p(\Vec{a})$.
Define the new source period by
\begin{equation*}
 \Vec{\delta}:=\Eff(\gamma)\ge\Eff(\alpha)\ge\Vec{1}.
\end{equation*}
Let $\Vec{f}\in P^*$ be the total effect along $\gamma$ of the transitions in $\{(p,\Vec{u},p):\Vec{u}\in P\}$.
Every transition of $W$ has effect norm at most $H$, so $\max\{\norm{\Vec{f}},\norm{\Vec{\delta}}\}\le H|\gamma|\le H|\alpha|\le\PolyF{H}$.

Fix $\Vec{z}=\Vec{a}+P\Vec{\lambda}+m\Vec{\delta}\in X'$.
Since $\Vec{\delta}\ge\Vec{1}$, monotonicity gives $p(\Vec{a}+P\Vec{\lambda})\xrightarrow{\gamma^m}p(\Vec{z})$ in $W$.
Move all occurrences of the loops in $\{(p,\Vec{u},p):\Vec{u}\in P\}$ to the beginning of this run, which is possible because their effects are nonnegative.
The suffix $\eta$ after these loops is a run in $V$ from $p(\Vec{x})$ to $p(\Vec{z})$, where $\Vec{x}=\Vec{a}+P\Vec{\lambda}+m\Vec{f}\in X$.
Since $m\le\norm{\Vec{z}}$, we have $\norm{\Vec{x}}\le(1+\norm{\Vec{f}})\norm{\Vec{z}}$ and $|\eta|\le m|\gamma|\le|\gamma|\norm{\Vec{z}}$.

The new instance is reachable since $X\subseteq X'$, and it satisfies $D'\le\PolyF{H}$ and $E'=E$.
For any run $\pi'$ from $p(\Vec{z})$ to $q(\Vec{y})$ with $\Vec{y}\in Y$, the run $\eta\pi'$ goes from $p(\Vec{x})$ to $q(\Vec{y})$ in $V$.
It satisfies $\norm{\Vec{x}}+\norm{\Vec{y}}+1\le(1+\norm{\Vec{f}})(\norm{\Vec{z}}+\norm{\Vec{y}}+1)$ and $|\eta\pi'|\le|\pi'|+|\gamma|\norm{\Vec{z}}$.
This gives a linear reduction from $\mathcal{V}$ to $(V,p(X'),q(Y))$ by \cref{def:linear-reduction}.
\end{proof}

\subsection{\texorpdfstring{Proof of~\cref{lem:hybrid-to-linear}}{From Hybrid Sets to Linear Sets}}
\label{app:hybrid-to-linear}

\HybridToLinear*

\begin{proof}[Proof of \cref{lem:hybrid-to-linear}]
If $F_1=\varnothing$, it suffices to directly take $X'=\mathcal{H}=\Vec{c}+F_0^*$.
Otherwise, $\mathcal{V}^{+}$ is reachable since $\mathcal{H}\subseteq X^+$, so LEP gives $\Vec{z}_*\in X^+$ with $r(\Vec{z}_*)\reach q(Y)$ and $\norm{\Vec{z}_*}\le(H^+)^{f(k')}E^+$.
Since $X^+$ drops the linear constraint on the coefficients of $F_1$, $\Vec{z}_*$ may lie outside $\mathcal{H}$.
Write $\Vec{z}_*=\Vec{c}+F_1\Vec{\mu}_*+F_0\Vec{\nu}_*$.
Write $\norm{\Vec{v}}_1:=\sum_i|\Vec{v}(i)|$.
Since the periods in $F_1$ are nonzero and nonnegative, $\norm{\Vec{\mu}_*}_1\le\norm{\Vec{z}_*-\Vec{c}}_1\le3\norm{\Vec{z}_*}$.

Our choice of $\Vec{z}\in\mathcal{H}$ with $r(\Vec{z})\reach q(Y)$ depends on whether $\Vec{\mu}_*$ satisfies the linear constraint.
Fixing the coefficients $\Vec{\mu}$ on $F_1$ in a representation of the chosen point gives $X'=\Vec{c}'+F_0^*$, where $\Vec{c}'=\Vec{c}+F_1\Vec{\mu}$.
\begin{itemize}
 \item If $\Inner{\Vec{w},\Vec{\mu}_*}\le K$, we have $\Vec{z}_*\in\mathcal{H}$.\par
 Thus we can use $\Vec{z}=\Vec{z}_*$ itself and take $\Vec{\mu}=\Vec{\mu}_*$.
 \item If $\Inner{\Vec{w},\Vec{\mu}_*}>K$, then $\Vec{z}_*$ may lie outside $\mathcal{H}$.\par
 In this case, $K<\Inner{\Vec{w},\Vec{\mu}_*}\le3\norm{\Vec{w}}\norm{\Vec{z}_*}$.
 So we take any $\Vec{z}\in\mathcal{H}$ with $r(\Vec{z})\reach q(Y)$ and choose a representation whose coefficients $\Vec{\mu}$ on $F_1$ satisfy $\Inner{\Vec{w},\Vec{\mu}}\le K$.
\end{itemize}

In both cases, $\Inner{\Vec{w},\Vec{\mu}}\le K$ and
\begin{equation*}
 \norm{\Vec{\mu}}_1\le\Inner{\Vec{w},\Vec{\mu}}\le\Inner{\Vec{w},\Vec{\mu}_*}
 \le3\norm{\Vec{w}}\norm{\Vec{z}_*}.
\end{equation*}
Then $\Vec{z}\in X'\subseteq\mathcal{H}$, so $r(X')\reach q(Y)$, and
\begin{equation*}
 \norm{\Vec{c}'}\le\norm{\Vec{c}}+\norm{F_1}\norm{\Vec{\mu}}_1
 \le\norm{\Vec{c}}+3\norm{\Vec{w}}\norm{F_1}(H^+)^{f(k')}E^+.
\end{equation*}
\end{proof}

\end{document}